%% file: arxiv.tex
\documentclass[10pt,letterpaper]{article}
\usepackage[romannum,nohyperref]{rg-preprint}
\newcolumntype{L}[1]{>{\raggedright\arraybackslash}p{#1}}
\newcommand{\onlinecite}[1]{\citenum{#1}}

\newif\ifcommunication
\usepackage{graphicx}
\usepackage{amsmath,amssymb,booktabs}
\usepackage{siunitx}
\newcounter{procedure}
\usepackage{algpseudocode}
\usepackage{placeins}
\PassOptionsToPackage{hyphens}{url}
\usepackage{url}
\DeclareSIUnit{\Bohr}{Bohr}
\DeclareSIUnit{\kcal}{kcal}
\DeclareSIUnit{\GB}{GB}
\DeclareSIUnit{\GiB}{GiB}

\makeatletter
\newcommand{\defV}[2]{\@namedef{V@#1}{#2}}
\newcommand{\V}[1]{\@ifundefined{V@#1}%
  {\PackageError{numbers}{Undefined number #1}{}}{\@nameuse{V@#1}}}

\newcommand{\defSIref}[2]{\@namedef{SIref@#1}{#2}}
\newcommand{\SIref}[1]{\@ifundefined{SIref@#1}%
  {\PackageWarning{sirefs}{Undefined SI label #1}\textbf{S??}}%
  {\@nameuse{SIref@#1}}}
\makeatother
\input{numbers}
\input{snellius-nums}
\input{joint}
\input{response}
\input{hydrogen}
\input{coupled}
\input{precision}

\newcommand{\AUTHORCONTRIBUTIONS}{\textbf{Rohit Goswami:} Conceptualization, Methodology, Software, Validation, Formal analysis, Investigation, Data curation, Visualization, Writing~\textendash~original draft, Writing~\textendash~review \& editing.}

\input{matched-nums}
\renewcommand{\SIref}[1]{\ref{#1}}
\newcommand{\MSref}[1]{\ref{#1}}
\usepackage[colorlinks=true,linkcolor=rglink,citecolor=rglink,urlcolor=rglink,bookmarksnumbered=true]{hyperref}
\begin{document}

\title{Dealiased and chirped cosine instantons with a Hill determinant for ring-polymer tunneling factors}
\author{Rohit Goswami}
\date{}
\rgshorttitle{Cosine instantons and Hill determinants}
\rgorcid{0000-0002-2393-8056}
\rgaffil{TurtleTech ehf., Reykjavik, Iceland \quad$\cdot$\quad SURF B.V., Amsterdam, The Netherlands}
\rgemail{rgoswami@ieee.org}
\rgkeywords{ring-polymer instanton, tunneling, Hill determinant, spectral method, malonaldehyde.}
\maketitle
\begin{abstract}
In ring-polymer instanton theory, adding beads to resolve fluctuations enlarges the saddle-point search for the tunneling path, and the primitive \(N\)-bead discretization converges only as \(N^{-2}\).
We separate path optimization from fluctuation convergence under a single tolerance in \(\ln\kappa\) by combining a dealiased cosine expansion of the orbit with an adaptive matrix Hill determinant, so the determinant cutoff \(J\) can be increased without repeating the Newton search.
Treating high frequencies with an exact Matsubara product and exterior traces improves the observed convergence on the symmetric Eckart barrier from \(J^{-1}\) to approximately \(J^{-5}\).
For H~+~CH\(_4\) at tolerance \V{tol}, the Rust solver runs in \V{comp.cbe300.rustSec}~s at 300~K and \V{comp.cbe150.rustSec}~s at 150~K on one core, achieving \V{comp.cbe300.rustVsIpiSpd}- and \V{comp.cbe150.rustVsIpiSpd}-fold speedups over three-ring i-PI extrapolation, and cuts malonaldehyde Hessians at 100~K from \V{ml.ladderHess} to \V{ml.hess}.
A hyperbolic chirp concentrates quadrature and Gaussian-process nodes near sharp barrier crossings without altering the path measure, and at a minimum Fourier transformation preserves Hessian sparsity for a 1000-molecule ice crystal.
Across the crossover temperature \(T_c\), the second-order WKB Goswami factor \(G(\beta)\) lowers the maximum one-dimensional error for \(0.6\le\beta/\beta_c\le1.5\) from \V{gos.win.maxKemble}\% with Kemble transmission to \V{gos.win.maxG}\%, while Abel inversion stays within \V{inv.sym.maxInv}\% through \(\beta/\beta_c=3\) on symmetric non-Eckart barriers.
Below crossover, directional derivatives and a prefix sum evaluate the first \(\hbar\) correction in linear time at fixed rank.
Molecular applications span H~+~CH\(_4\), malonaldehyde, and hydrogen elimination from ammonia borane.
\end{abstract}

\section{Introduction}\label{sec:intro}

In semiclassical rate theory the path of a tunneling particle is a periodic orbit on the inverted potential energy surface~\cite{miller1975,coleman1977,callan1977}.
The forces along this orbit, the instanton, determine its shape, while the prefactor in the rate depends on the curvature of the potential in all directions.
At a continuous crossover the orbit contracts onto the barrier saddle as \(T\) approaches \(T_c\) from below.
The second derivative of the action with respect to the amplitude of the orbit then vanishes, and the steepest-descent integral diverges~\cite{affleck1981}.
Uniform theories remove this singularity by integrating a microcanonical instanton rate~\cite{richardson2016microcanonical}, extending Kemble's transmission formula to one and many dimensions~\cite{upadhyayula2023uniform,pollak2023multidim}, or matching the deep-tunneling and above-crossover regimes asymptotically~\cite{mcconnell2017,lawrence2024uniform}.

In molecular kinetics the instanton is customarily discretized as an \(N\)-bead ring polymer, where it appears as a first-order saddle point of the ring-polymer potential~\cite{mills1994,mills1995,richardson2009,richardson2011,rommel2011,rommel2011jcp}.
Richardson's trace derivation and subsequent review establish the working expressions~\cite{richardson2016,richardson2018}, implemented in i-PI~\cite{litman2024} and applied across gas-phase abstraction, surface diffusion, and coupled-cluster kinetics~\cite{andersson2009,andersson2011,beyer2016}.
For a smooth orbit the leading error in the primitive ring action is proportional to \(N^{-2}\).
Direct convergence to a tolerance \(\varepsilon\) therefore requires \(N\propto\varepsilon^{-1/2}\) beads.
Richardson extrapolation removes successive powers of \(N^{-2}\) at the cost of optimizing several rings and evaluating Hessians at their symmetry-unique beads.

A Gaussian process (GP) trained on energies and forces can reduce the number of electronic structure calculations needed to locate a saddle point or a minimum energy path~\cite{goswami2025,goswami2026pcau,goswami2026gpridge}.
Pruning the training set limits the cost of the fit~\cite{goswami2026pruning}, while aligning a climbing image with the lowest Hessian eigenmode accelerates convergence near the saddle~\cite{goswami2026ocineb}.
The savings vary with the reaction and the initial path~\cite{goswami2025bhm,goswami2026mexneb}.
For instantons, GP interpolation along the ring~\cite{laude2018} and line-integral methods with few images~\cite{asgeirsson2018,zhang2025} likewise reduce the cost of finding the orbit.
To obtain the rate on the same grid, the discretization must also resolve the fluctuations about that orbit.

For an orbit analytic in a strip about the real axis of the imaginary-time variable \(\tau\), the Fourier coefficients decay exponentially.
Fourier expansions of imaginary-time paths trace back to path-integral quantum transition-state theory~\cite{miller1975path}, and Kryvohuz located cosine instantons by Newton iteration while integrating the monodromy matrix along the orbit to obtain the prefactor~\cite{kryvohuz2011,kryvohuz2012}.
Trajectory differential equations likewise furnish prefactors for tunneling splittings~\cite{milnikov2001,erakovic2020}, and segmented propagation evaluates the determinant on discretized trajectories~\cite{winter2019}.

\begin{figure*}[t]
\centering
\includegraphics[width=\textwidth]{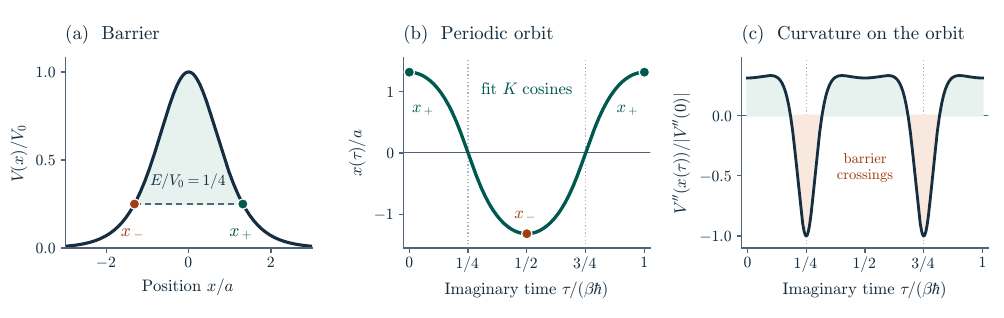}
\caption{The orbit and its curvature on a symmetric Eckart barrier.
(a)~The energy \(E\) fixes the turning points \(x_-\) and \(x_+\).
(b)~The instanton traverses the interval twice in one period.
(c)~At each passage through the barrier top (dotted lines), the curvature reaches a minimum.
Its Fourier coefficients couple the fluctuation modes.
The curves follow from Eq.~\eqref{eq:eckart-orbit}.}
\label{fig:orbit}
\end{figure*}

The distinction between convergence of the orbit and convergence of its fluctuations is apparent even for the one-dimensional barrier in Figure~\ref{fig:orbit}.
The leading cosine describes most of the displacement, while the curvature has two sharp minima per period, one at each barrier crossing.
The operator governing the fluctuations is a matrix Hill operator~\cite{hill1886,gelfand1960}.
In Fourier space its potential term couples modes \(j\) and \(k\) through the \((j-k)\)th Fourier coefficient of the Hessian.
Once these coefficients are resolved the fluctuation basis can be enlarged without repeating the saddle search.

We combine a dealiased cosine expansion of the orbit with an adaptive matrix Hill determinant for molecular instanton rates.
Newton iteration determines \(K\) cosine coefficients on the half-period.
We factor the fluctuation matrix over modes \(-J,\ldots,J\) and include higher frequencies through an exact Matsubara product and a series of traces that account for coupling across the cutoff.
A single tolerance in \(\ln\kappa\) controls the choices of \(K\) and \(J\).
At low temperatures a hyperbolic chirp concentrates quadrature and GP interpolation nodes near the barrier passages.

The dependence of the action on the period determines the longitudinal transmission as a function of energy.
We use it to integrate the thermal flux across \(T_c\) with the second-order WKB phase.
Farther below crossover the projected inverse of the fluctuation operator supplies the Green function of perturbatively corrected instanton theory~\cite{lawrence2023pc,dusek2026}.
Its factorization for ordered pairs of imaginary times allows us to evaluate the first correction in \(\hbar\) in a single sweep along the path.

\section{Theory}\label{sec:theory}

\subsection{Ring-polymer tunneling factor}\label{sec:ring}

Atomic units with \(\hbar=1\) are used throughout unless a power of \(\hbar\) is displayed explicitly.
A ring of \(N\) beads at inverse temperature \(\beta=1/(k_{\mathrm{B}}T)\) has the potential
\begin{equation}
\begin{split}
U_N(x)&=\sum_{i=1}^{N}\Biggl[
\sum_{a}\frac{m_a}{2\beta_N^{2}}(x_{i,a}-x_{i-1,a})^{2}+V(x_i)
\Biggr],\\
&\qquad x_0=x_N,\qquad \beta_N=\beta/N.
\end{split}
\label{eq:U}
\end{equation}
For a retracing orbit with both turning points on beads, \(m\) geometries generate \(N=2m-2\) beads in the order \((0,1,\ldots,m-1,m-2,\ldots,1)\).
The reflection \(i\mapsto N-i\) commutes with the mass-weighted Hessian \(H\) of \(U_N\), giving even and odd sectors of \(m\) and \(m-2\) blocks, respectively.
The six rigid motions of a nonlinear molecule are even.
The tangent to the orbit is odd and generates the continuum time-translation zero mode.
A finite ring has only discrete translation symmetry, so its phase eigenvalue can be small without vanishing exactly.

We remove the symmetry directions by bordering.
For any symmetric matrix \(H\) and orthonormal \(k\)-column basis \(Q\),
\begin{equation}
\det\begin{pmatrix} H & Q\\ Q^{\mathsf T} & 0\end{pmatrix}
=(-1)^{k}\det\bigl(Q_\perp^{\mathsf T}HQ_\perp\bigr),
\label{eq:border}
\end{equation}
where \(Q_\perp\) is an orthonormal basis for the orthogonal complement of \(Q\).
Denote the determinant on this complement by \(\det'H\).
For a nonlinear molecule we border the even sector with the six rigid motions and the odd sector with the phase tangent.
The product of the two bordered determinants is \((-1)^7\det'H\), with the unstable mode retained.
Division by the phase eigenvalue becomes ill-conditioned when it falls below the roundoff error of the full matrix (supplementary material Section~\SIref{sec:si-soft}).
With \(B_N=\sum_i\sum_a m_a(x_{i+1,a}-x_{i,a})^{2}\), the ring-polymer tunneling factor takes the form~\cite{richardson2018}
\begin{equation}
\begin{split}
\ln\kappa
&=7\ln N-(Nd-7)\ln\beta_N
-\tfrac12\ln|\det'H|\\
&\quad+\tfrac12\ln(2\pi N B_N/\beta)\\
&\quad+\tfrac12\bigl(\ln(8\pi)+\ln\det I_N
-3\ln\beta_N\bigr)-3\ln N\\
&\quad-\tfrac12\bigl(\ln(8\pi)+\ln\det I_{\ddagger}
-3\ln\beta\bigr)\\
&\quad+\sum_{a}\ln\bigl(2\sinh(\beta\omega_a/2)\bigr)-S_N,
\end{split}
\label{eq:kappa}
\end{equation}
where \(d\) is the number of Cartesian coordinates per bead, the sum runs over the stable saddle frequencies \(\omega_a\), and
\begin{equation}
S_N=\beta_N\sum_{i=1}^{N}(V_i-V_{\ddagger})+\frac{B_N}{2\beta_N}
\label{eq:action-bead}
\end{equation}
is the Euclidean action referenced to the saddle energy \(V_\ddagger\).
The phase integral contributes \(\tfrac12\ln(2\pi NB_N/\beta)\), and \(I_N\) and \(I_\ddagger\) are the inertia tensors of the ring and saddle.
The final sum comes from dividing by the harmonic vibrational partition function at the saddle.
In one dimension only the phase direction is removed, and the rotational and stable-mode factors are absent.
For the molecular reference rings we require one negative eigenvalue after projection and verify that the phase mode is separated from the vibrational spectrum (supplementary material Sections~\SIref{sec:si-soft} and~\SIref{sec:si-ladder}).

\subsection{Cosine orbit and dealiased Newton solve}\label{sec:cosine}

Choosing the turning points at \(\tau=0\) and \(\tau=\beta/2\) makes the orbit even in \(\tau\).
We write
\begin{equation}
x_a(\theta)=\sum_{k=0}^{K-1}c_{ka}\cos k\theta,
\qquad \theta=2\pi\tau/\beta.
\label{eq:cosine}
\end{equation}
Let \(S\) denote the unshifted Euclidean action, so that \(S_N\to S-\beta V_\ddagger\).
In the cosine basis,
\begin{equation}
S=\int_0^{\beta}\Biggl[\sum_a\frac{m_a}{2}\dot x_a^{2}+V(x)\Biggr]
\,d\tau
\label{eq:S}
\end{equation}
has a diagonal kinetic contribution,
\begin{equation}
\int_0^{\beta}\dot x_a^{2}\,d\tau
=\frac{\beta}{2}\sum_{k\ge 1}\nu_k^{2}c_{ka}^{2},
\qquad \nu_k=\frac{2\pi k}{\beta},
\label{eq:kinetic}
\end{equation}
and a periodic potential integral.
Stationarity in the \(K\)-mode cosine subspace yields the Galerkin equations \(\partial S/\partial c_{ka}=0\).
Because the time-translation zero mode is an odd sine series, restricting the orbit to cosines pins the time origin automatically without an explicit constraint, while the six rigid-body translations and rotations are bordered out of each Newton step via Eq.~\eqref{eq:border}.

The potential contributions to the gradient and Jacobian are projections of \(V_{,a}(x(\theta))\) onto \(\cos k\theta\) and of \(V_{,ab}(x(\theta))\) onto \(\cos k\theta\cos l\theta\), respectively.
We use the half-period grid~\cite{clenshaw1960}
\begin{equation}
\theta_j=\pi j/M,\quad j=0,\ldots,M,\qquad M=2K.
\label{eq:cc}
\end{equation}
For an even integrand the trapezoidal sum on this grid, with half weights at the endpoints, gives the same mean as the \(2M\)-point periodic rule.
Only Fourier modes at nonzero multiples of \(2M\) contribute to the quadrature error in the mean~\cite{trefethen2014}.
Multiplication by the basis functions therefore brings harmonics of the force at \(2M-k\) and of the Hessian at \(2M-k-l\) into the retained equations.
Since \(k,l\le K-1\), the first possible aliases at \(M=2K\) come from frequencies \(3K+1\) and \(2K+2\), respectively.
If the force and curvature are analytic in \(|\mathrm{Im}\,\theta|<\eta\), their \(n\)th coefficients are \(O(e^{-\eta' n})\) for any \(0<\eta'<\eta\).
With \(M=K\) the first force alias occurs at \(K+1\), of the order of the omitted harmonics~\cite{orszag1971,boyd2001}.
Dealiasing thus requires \(2K+1\) gradient and Hessian evaluations per Newton iteration on a retracing orbit.

\subsection{Hill determinant}\label{sec:hill}

Small fluctuations about the converged orbit obey the mass-weighted Jacobi operator \(L=-d^{2}/d\tau^{2}+W(\tau)\), where \(W(\tau)\) is the periodic mass-weighted Cartesian Hessian along the path.
In the truncated Fourier window \(|j|\le J\), this matrix Hill operator~\cite{hill1886} has side \((2J+1)d\) and block entries
\begin{equation}
L_{ja,kb}=\nu_j^{2}\,\delta_{jk}\delta_{ab}+\hat W_{j-k,ab}.
\label{eq:hill}
\end{equation}
Here \(\hat W_n\) is the \(n\)th Fourier coefficient of \(W\). The kinetic term is diagonal, and only the potential term couples different frequencies.

\begin{figure*}[tbp]\centering
\includegraphics[width=\textwidth]{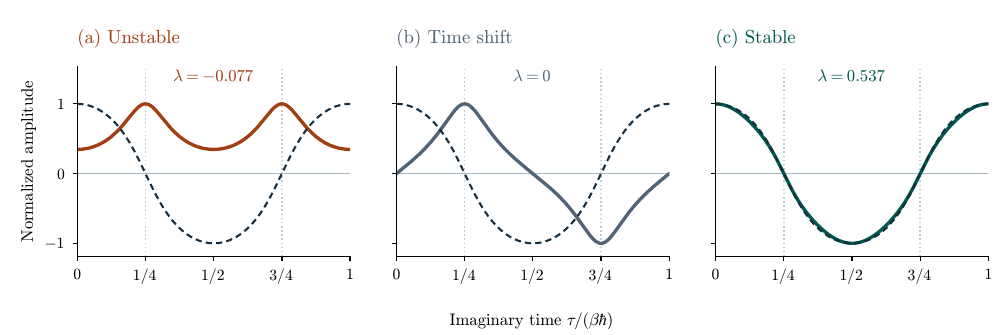}
\caption{Displacements about the Eckart orbit (dashed).
The solid curves give (a)~the nodeless unstable mode, (b)~the time-translation mode, proportional to the velocity, and (c)~the first stable mode, which moves the turning points in opposite directions.
Each curve is normalized to unit peak magnitude.
Eigenvalues are in units of the squared barrier frequency.}
\label{fig:modes}
\end{figure*}

For a normalized eigenfunction \(Lu=\lambda u\), displacement by \(su\) changes the action by \(\lambda s^2/2+O(s^3)\).
Figure~\ref{fig:modes} shows the negative mode, the phase tangent and the first stable mode for the Eckart instanton.

For each Cartesian coordinate the nonzero ring eigenvalues of the free operator \(L_0=-d^2/d\tau^2\) are \(4\sin^2(\pi j/N)/\beta_N^2\), \(1\le j<N\).
Their product is \(N^2\beta_N^{-2(N-1)}\).
Dividing by this product and taking the continuum limit gives for the first line of Eq.~\eqref{eq:kappa}
\begin{equation}
F=-\tfrac12\ln\left|\frac{\det'L}{\det'L_0}\right|-(d-n_z)\ln\beta,
\label{eq:raw}
\end{equation}
where \(n_z\) is the number of symmetry directions removed from \(L\) and all \(d\) constant modes are removed from \(L_0\).
Let \(B=\int_0^\beta\sum_a m_a\dot x_a^2\,d\tau\) and \(\bar I=\beta^{-1}\int_0^\beta I(x(\tau))\,d\tau\).
Since \(NB_N/\beta\to B\) and \(I_N/N\to\bar I\), the molecular tunneling factor is
\begin{equation}
\begin{split}
\ln\kappa={}&F+\tfrac12\ln(2\pi B)
 +\tfrac12\ln\frac{\det\bar I}{\det I_\ddagger}\\
 &+\sum_a\ln\bigl[2\sinh(\beta\omega_a/2)\bigr]
 +\beta V_\ddagger-S .
\end{split}
\label{eq:spectral-kappa}
\end{equation}
In one dimension \(d=n_z=1\) and only the phase and action terms accompany \(F\).

Write the curvature as \(W=\hat W_0+\delta W\).
For an eigenvalue \(\bar\omega_a^2\) of \(\hat W_0\), the positive Matsubara frequencies give the product
\begin{equation}
\prod_{j=1}^{\infty}\frac{\nu_j^{2}+\bar\omega_a^{2}}{\nu_j^{2}}
=\frac{\sinh(\beta\bar\omega_a/2)}{\beta\bar\omega_a/2},
\label{eq:sinh}
\end{equation}
continued as \(\sin z/z\), with \(z=\beta\sqrt{-\bar\omega_a^2}/2\), for \(\bar\omega_a^2<0\).
Removing the first \(J\) factors and squaring gives the contribution of the mean curvature at \(|j|>J\).
We organize the remaining terms by expanding in \(\delta W\),
\begin{equation}
\begin{split}
\ln\det(I+G\,\delta W)
&=-\tfrac12\mathrm{Tr}\bigl[(G\,\delta W)^{2}\bigr]\\
&\quad+\tfrac13\mathrm{Tr}\bigl[(G\,\delta W)^{3}\bigr]-\cdots,
\end{split}
\label{eq:cumulant}
\end{equation}
where \(G\) is the diagonal resolvent of the mean-curvature operator.
The first trace vanishes because \(\delta W\) has zero mean.
The expansion converges for spectral radius \(\rho(G\,\delta W)<1\).
We factor the low-frequency block directly, since it can contain negative and zero modes.
In the eigenbasis of \(\hat W_0\), the Fourier coefficient \(\tilde U_n\) of \(\delta W\) couples \(j\) and \(j+n\).
The exterior contribution includes pairs with \(\max(|j|,|j+n|)>J\), including those with one frequency inside the window.
For harmonics \(0<|n|\le n_* \ll J\), replacing each exterior pair of resolvents by its high-frequency limit gives
\begin{equation}
\delta_2\ln\det
\simeq-\frac12\sum_{0<|n|\le n_*}\sum_{ab}
|\tilde U_{n,ab}|^{2}
\Bigl(\frac{\beta}{2\pi}\Bigr)^{4}T_n(J),
\label{eq:tail}
\end{equation}
where for fixed \(n\) and \(J>|n|\), Euler--Maclaurin summation gives
\begin{equation}
T_n(J)=\sum_{\mathrm{exterior}}\frac{1}{j^{2}(j+n)^{2}}
=\frac{2}{3J^{3}}+\frac{|n|-1}{J^{4}}+O(J^{-5})
\label{eq:sext}
\end{equation}
(supplementary material Section~\SIref{sec:si-tail}).
The coefficient of \(J^{-4}\) vanishes only for \(|n|=1\).

In the calculation we sum over the resolved harmonics using the full resolvents.
Direct truncation omits an \(O(J^{-1})\) term from the mean curvature.
Including Eq.~\eqref{eq:sinh} leaves the \(O(J^{-3})\) pair contribution.
The two terms of Eq.~\eqref{eq:sext} account for this contribution through \(J^{-4}\).
When the full second-order sum is used, the leading missing trace is generally third order, \(O(J^{-5})\).
Section~\ref{sec:worked} isolates this error.
The adaptive solver also computes the third trace and uses its magnitude in the choice of \(J\).

\section{Convergence on the Eckart barrier}\label{sec:worked}

For the symmetric Eckart barrier \(V(x)=V_0\,\mathrm{sech}^{2}(x/a)\), both the orbit and the fluctuation determinant are known analytically.
Let \(\omega_b\) be the magnitude of the imaginary frequency at the barrier top, \(\alpha=2\pi V_0/(\hbar\omega_b)\) and \(b=\beta/\beta_c\), where \(\beta_c=2\pi/(\hbar\omega_b)\).
For \(b>1\),
\begin{gather}
x(\theta)=a\,\mathrm{asinh}(\rho\cos\theta),
\qquad \rho=\sqrt{b^{2}-1},
\label{eq:eckart-orbit}\\
S-\beta V_0=-\frac{\alpha(b-1)^{2}}{b},
\nonumber\\
\kappa=2\sqrt{\frac{\pi\alpha}{b}}\,
\exp\Bigl(\frac{\alpha(b-1)^{2}}{b}\Bigr),
\label{eq:eckart-kappa}
\end{gather}
In units \(\hbar=V_0=a=1\), taking \(\alpha=\V{wk.alpha}\) and \(b=\V{wk.b}\) gives \(S-\beta V_0=\V{wk.S}\), \(\int_0^\beta m\dot x^{2}\,d\tau=\V{wk.B}\) and \(\kappa=\V{wk.kappa}\).
Only odd cosines occur since \(x(\pi-\theta)=-x(\theta)\).

\begin{figure*}[!tbp]\centering\includegraphics[width=\textwidth]{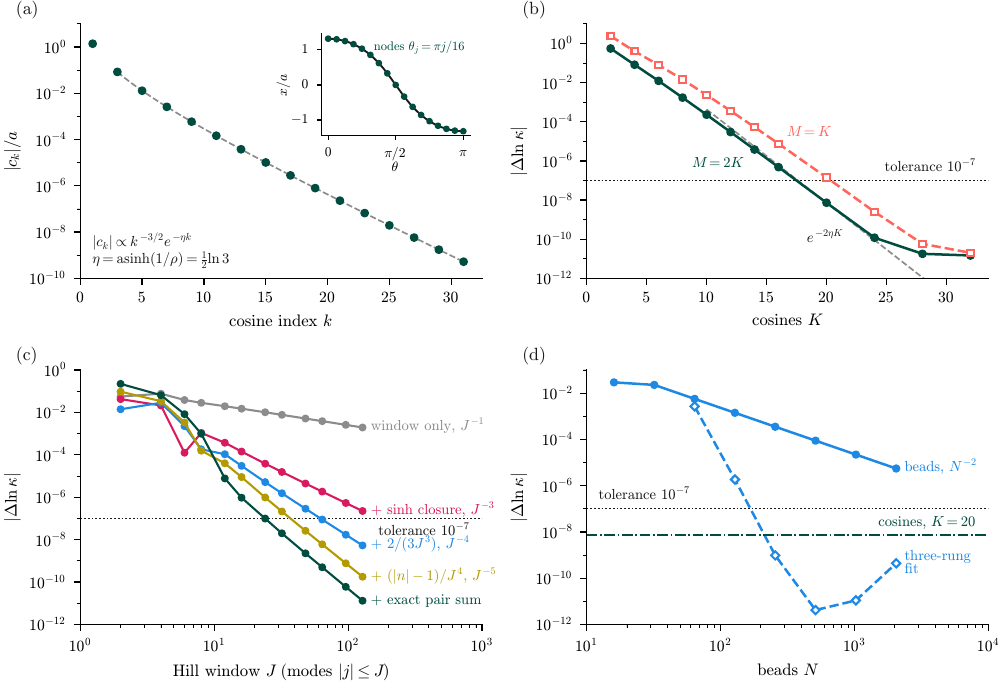}

\caption{Convergence on the Eckart barrier at \(\alpha=\V{wk.alpha}\) and \(\beta/\beta_c=\V{wk.b}\) relative to the closed form of Eq.~\eqref{eq:eckart-kappa}.
(a)~Cosine coefficients and their asymptotic decay. The inset shows the half-orbit.
(b)~Error in \(\ln\kappa\) with \(M=K\) and \(M=2K\) at \(J=\V{wk.Mref}\).
(c)~Effect of the exterior terms at fixed \(K=\V{wk.Kconv}\) and \(M=\V{wk.Mconv}\).
(d)~Primitive ring discretization and extrapolation in \(N^{-2}\).
The dotted line in (b)--(d) marks \(\varepsilon=\V{tol}\).}
\label{fig:worked}\end{figure*}

The square-root branch points of \(\operatorname{asinh}z\) at \(z=\pm i\) determine the convergence of the cosine series in Eq.~\eqref{eq:eckart-orbit}.
For \(b=2\) the nearest singularities lie at a distance \(\eta=\operatorname{asinh}(1/\rho)=\tfrac12\ln 3\) from the real \(\theta\) axis.
The nonzero coefficients therefore decay as \(k^{-3/2}e^{-\eta k}\) (Figure~\ref{fig:worked}a).
Stationarity makes the action error quadratic in the orbit error.
For the full \(\ln\kappa\), the measured decay rate near the tolerance is \V{wk.rateLogk} per cosine, close to \(2\eta=\V{wk.twoEta}\).
The error decreases from \V{wk.eBelow} at \(K=\V{wk.Kbelow}\) to \V{wk.eMeet} at \(K=\V{wk.Kmeet}\) (Figure~\ref{fig:worked}b).

With \(M=K\) the asymptotic slope changes little, yet the error remains \V{wk.ratioLo} to \V{wk.ratioHi} times larger and meets the tolerance only at \(K=\V{wk.KmeetAl}\).
The Newton residual alone gives no indication of aliasing.
At \(K=\V{wk.Kmeet}\) the residual on either grid is below \V{wk.gridRes}.
Reevaluating the force projection on a finer grid gives residuals of \V{wk.resDe} for \(M=2K\) and \V{wk.resAl} for \(M=K\).

At fixed orbit, truncating the Hill matrix gives an error proportional to \(J^{\V{wk.hillExp.trunc}}\) (Figure~\ref{fig:worked}c).
The Matsubara product changes the exponent to \(\V{wk.hillExp.closure}\).
Including one and two terms of Eq.~\eqref{eq:sext} gives \(\V{wk.hillExp.lead}\) and \(\V{wk.hillExp.two}\), respectively.
Summing the exterior pairs with the full resolvents gives an exponent of \(\V{wk.hillExp.exact}\) and meets the tolerance at \(J=\V{wk.hillMeet.exact}\).
At \(J=2\) the projected matrix lacks the required negative eigenvalue.

The primitive ring converges as \(N^{\V{wk.beadSlope}}\) and retains an error of \V{wk.beadLast} at \(N=\V{wk.beadLastN}\) (Figure~\ref{fig:worked}d).
A quadratic fit in \(1/N^2\) through \(N=\V{wk.richRungs}\) reduces the error to \V{wk.richErr}.
For a molecule this extrapolation requires a separate saddle search and a set of Hessians for each ring.

\begin{figure}[!htbp]
\centering
\includegraphics[width=0.72\textwidth]{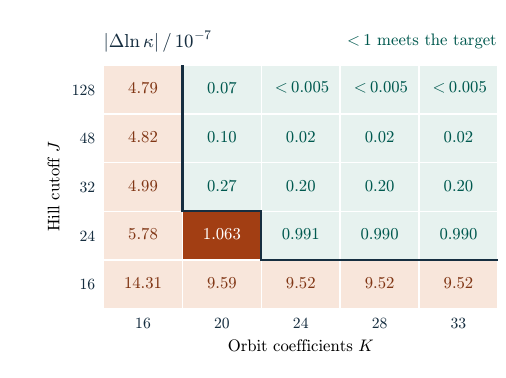}
\caption{Absolute error in \(\ln\kappa\) divided by \(\varepsilon=\V{tol}\) for the Eckart barrier.
The stepped line encloses the region of convergence.
The highlighted point \((20,24)\) would be accepted if the two truncations were tested separately.}
\label{fig:joint}
\end{figure}

The errors from the two Fourier truncations can reinforce one another.
In separate scans \((K,J)=(20,128)\) and \((33,24)\) underestimate \(\ln\kappa\) by \(\V{joint.K20J128}\) and \(\V{joint.K33J24}\), respectively.
At \((20,24)\) the error is \(\V{joint.K20J24}\), just above the tolerance.
Increasing \(J\) to 32 at the same orbit reduces the error to \(\V{joint.K20J32}\) (Figure~\ref{fig:joint}).

\section{Algorithm}\label{sec:alg}

Algorithm~\ref{alg:kappa} assigns half the tolerance \(\varepsilon\) in \(\ln\kappa\) to the action and half to the fluctuation term.
The latter corresponds to a change of \(\varepsilon\) in the log determinant by Eq.~\eqref{eq:raw}.
For H~+~CH\(_4\) and malonaldehyde we use \(\varepsilon=\V{tol}\), larger than the relative half-widths of the extrapolated references (supplementary material Sections~\SIref{sec:si-h2h} and~\SIref{sec:si-ladder}).

At each \(K\) we solve the Galerkin equations by Newton iteration to a mass-weighted residual below \(\varepsilon/2\) in atomic units.
Doubling \(K\) tests the action independently of this residual.
At a stationary orbit the error in the action is second order in the coefficient error, whereas the error in the determinant is generally first order.
For the prefactor we therefore refine the final orbit to a residual of \(\varepsilon/200\) or until the residual stops decreasing.

A damped Newton iteration can collapse onto the constant path at the barrier saddle, which remains stationary below \(T_c\).
We take a full step and reject it if the residual increases or if \(B\) drops below a quarter of its value at the start of the step.
For the initial path \(x_\ddagger+c\,u\cos\theta\), where \(u\) is the unstable saddle mode, the action first decreases with \(c\) when \(\beta>\beta_c\).
We bracket the first nonzero root of \(dS/dc\) and refine it by bisection.

An \(n\)-fold repeated orbit bifurcates from the saddle at \(\beta=n\beta_c\).
For \(\beta>2\beta_c\), continuation from a shorter period helps select the primitive branch.
The projected Jacobian of an accepted orbit must have exactly one negative eigenvalue.

For H~+~CH\(_4\) the orbit at 300~K converges directly from the unstable saddle mode.
At 150~K we continue the 300~K orbit to twice its period (supplementary material Section~\SIref{sec:si-settings}).

\begin{figure}[!tbp]
\refstepcounter{procedure}\label{alg:kappa}
\footnotesize
\hrule\smallskip
\noindent\textbf{Algorithm \theprocedure.} Tunneling factor from a cosine orbit and a Hill determinant.\par
\smallskip\hrule\smallskip
\begin{algorithmic}[1]
\Require \(V\), its gradient and Hessian, \(T<T_c\), and tolerance \(\varepsilon\)
\State locate the saddle, its stable frequencies \(\omega_a\), and its unstable mode \(u\)
\State bracket the amplitude \(c\) at which the action of \(x_\ddagger+c\,u\cos\theta\) is stationary, and set \(K=1\)
\Repeat \Comment{double the cosines}
\State \(K\gets 2K\)
\Repeat \Comment{Newton on the cosine coefficients}
\State evaluate Hessians at the nodes \(\theta_j=\pi j/M\), \(M=2K\)
\State solve the bordered Galerkin system and take the full step
\State reject a rise in residual or a drop in \(B\) below one quarter of its value at the start of the step
\Until{the mass-weighted residual is below \(\varepsilon/2\)}
\Until{two successive actions differ by at most \(\varepsilon/2\)}
\State on rejection or wrong index, continue from a warmer orbit with \(\beta_c<\beta_0<\beta\), or report failure
\State refine the residual for the prefactor
\State sample \(W\) at \(n_q\) equispaced times, with \(n_q\) the smallest power of two not below \(4M\)
\State search \(J\ge 2\) with \(4J<n_q\) using the exterior estimates. If none passes, double \(n_q\) and resample
\State assemble the Hill matrix of side \((2J+1)d\), border its \(n_z\) zero modes, and factor it by \(LDL^{\mathsf T}\)
\State normalize by the free product, add the exterior part of Eq.~\eqref{eq:sinh} and the second- and third-order traces
\State check the projected index and evaluate Eq.~\eqref{eq:spectral-kappa}
\Ensure \(\kappa\)
\end{algorithmic}
\smallskip\hrule
\end{figure}

The outermost modes \(-J\) and \(J\) couple through \(\hat W_{2J}\).
On a grid of \(n_q\) points this harmonic lies below the Nyquist frequency only for \(4J<n_q\).
We increase \(J\) until the omitted Fourier power and the third-order trace give estimated errors below \(\varepsilon\), resampling \(W\) if necessary.
These estimates apply to the sampled curvature (supplementary material Section~\SIref{sec:si-settings}).

For the accepted window, shift-invert iteration isolates the \(n_z\) modes nearest zero, provided they are separated from the physical spectrum.
We border the matrix with this basis and factor it by the Bunch--Kaufman \(LDL^{\mathsf T}\) algorithm.
Summing \(\ln|\det D_i|\) over the one- and two-dimensional pivot blocks \(D_i\) gives \(\ln|\det'|\).

\section{Nonuniform grids and temperature continuation}\label{sec:extensions}

\subsection{Chirped imaginary-time representation}\label{sec:chirped}

At low temperatures a barrier passage occupies only a narrow interval of width \(\tau_0\sim\omega_b^{-1}\) within the period \(\hbar\beta\).
For a passage of the form \(q(\tau)\sim\tanh[(\tau-\tau^*)/\tau_0]\), the nearest singularities are at \(\tau-\tau^*=\pm i\pi\tau_0/2\).
In the angle \(\theta=2\pi\tau/\beta\) their distance from the real axis is \(\eta=\pi^2\tau_0/\beta\).
A uniform Fourier expansion thus requires \(K=O(\beta\omega_b)\) modes at fixed accuracy.

In optical pulse shaping, the derivative of the phase sets the instantaneous frequency~\cite{goswami1994,goswami2003}.
We chirp the imaginary-time coordinate by making the phase \(u\) advance more rapidly near a barrier crossing.
We choose its inverse \(\tau(u)\) so that \(a(u)=d\tau/du>0\), \(\tau(0)=0\), \(\tau(2\pi)=\beta\) and \(\tau(2\pi-u)=\beta-\tau(u)\).
These conditions preserve the physical period and time-reversal symmetry.
For a crossing at \(w^*=\cos\theta^*\) we map \(s=\operatorname{asinh}[(\cos\theta-w^*)/\sigma]\) affinely onto \([-1,1]\) as the new cosine coordinate, with the width \(\sigma\) controlling node density near the crossing.

\begin{figure*}[tbp]\centering
\includegraphics[width=\textwidth]{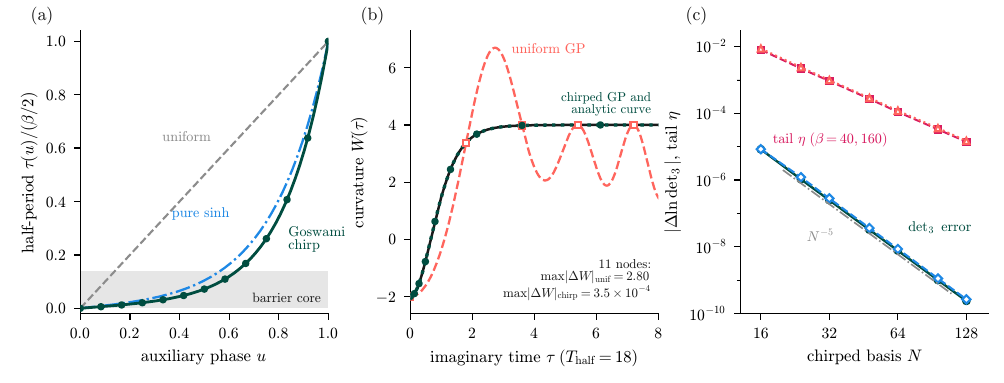}
\caption{Nonuniform sampling of the curvature.
(a)~The half-period time map for a uniform grid, a \(\sinh\) stretch (\(\alpha=4.5\)) and Eq.~\eqref{eq:chirped-deformed-cosine} with \(\delta_1=0.25\) and \(\delta_2=0.05\). The marks show 13 uniformly spaced values of \(u\).
(b)~GP interpolation of \(W(\tau)=4-6\operatorname{sech}^2(\tau)\) on \(0\le\tau\le18\) with 11 nodes.
The maximum error is \V{chirp.gp.unifErr} in the uniform cosine coordinate and \V{chirp.gp.chirpErr} in the chirped coordinate.
(c)~Error in \(\det_3\) (lower curves) and the Carleman--Fredholm tail indicator \(\eta\) (upper curves) at \(\beta=40\) and \(\beta=160\) (supplementary material Section~\SIref{sec:si-chirped-benchmarks}).}
\label{fig:chirped-map}
\end{figure*}

For rapid variation near the origin of a half-period grid, Figure~\ref{fig:chirped-map}a shows a deformed cosine map followed by a hyperbolic stretch.
With \(u\) in units of the half-period angle (\(0\le u\le1\)), we set
\begin{equation}
\begin{split}
 \vartheta(u)&=u-\frac{\delta_1}{\pi}\sin(\pi u)
                -\frac{\delta_2}{2\pi}\sin(2\pi u),\\
 \tau(u)&=\frac{\beta}{2}\,\frac{\sinh(\alpha\vartheta(u))}{\sinh\alpha},
\end{split}
 \label{eq:chirped-deformed-cosine}
\end{equation}
with \(|\delta_1|+|\delta_2|<1\), so the two harmonics adjust the initial and final slopes of \(\vartheta\) independently.
For a prescribed initial slope \(\tau_{\rm core}=\pi\sqrt{3}/\omega_b\) we solve \(\sinh\alpha/\alpha=(\beta/2)\vartheta'(0)/\tau_{\rm core}\) when the right-hand side exceeds unity.
For shorter periods we take the continuous limit at \(\alpha=0\).
For \(\alpha>0\), reflection about \(u=1\) preserves the first derivative while reversing the second, so exponential convergence of the reflected series depends on the behavior across the reflection boundary rather than smoothness on the half-period alone.

Returning to the full angular variable \(u\in[0,2\pi]\), we write the action and norm in mass-weighted coordinates as
\begin{equation}
\begin{split}
 S[q]&=T_{\mathrm{kin}}[q]+V_{\mathrm{pot}}[q]\\
     &=\int_0^{2\pi}\left[
 \frac{\left|q'(u)\right|^2}{2a(u)}
       +a(u)V(q(u))\right]du,\\
 \|v\|_\tau^2&=\int_0^{2\pi}a(u)|v(u)|^2du .
\end{split}
 \label{eq:chirped-action}
\end{equation}
On a stationary orbit of energy \(E=V-\tfrac12|\dot q|^2\), the action satisfies \(S=B+\beta E\), where \(B=2T_{\mathrm{kin}}\).
At fixed map shape \(dS/d\beta=E\).
Variation with respect to the path gives
\begin{equation}
\begin{split}
 R_u(u)&=\frac{\delta S}{\delta q(u)}
        =-\frac{d}{du}\!\left(\frac{q'(u)}{a(u)}\right)+a(u)\nabla V(q(u))\\
       &=-\frac{q''(u)}{a(u)}+\frac{a'(u)}{a(u)^2}q'(u)+a(u)\nabla V(q(u))\\
       &=a(u)R_\tau(u),
\end{split}
 \label{eq:chirped-el}
\end{equation}
The derivative of the Jacobian enters through the kinetic term.
Integration by parts in the weak form includes this term and preserves symmetry of the second variation.

To see the effect on the path measure, take \(\Delta\tau_j=\tau(u_{j+1})-\tau(u_j)>0\).
These intervals sum to \(\beta\) exactly in atomic units.
The short-time free-particle normalizations \((2\pi\Delta\tau_j)^{-d/2}\) cancel in a ratio of path integrals discretized with the same map.
The fluctuation bilinear form becomes
\begin{equation}
\begin{split}
 Q(v,w)=\int_0^{2\pi}\Bigl[&
 \frac{v'(u)^{\mathsf T}w'(u)}{a(u)}\\
 &+a(u)v(u)^{\mathsf T}W(\tau(u))w(u)\Bigr]du .
\end{split}
 \label{eq:chirped-hill}
\end{equation}
The physical inner product in Eq.~\eqref{eq:chirped-action} gives the Gram matrix \(M_{ij}=\int_0^{2\pi}a(u)B_i(u)B_j(u)\,du\) for basis functions \(B_i\).
The generalized eigenproblem \(Qv=\lambda Mv\) is equivalent to the symmetric problem for \(\tilde H=M^{-1/2}QM^{-1/2}\).
This congruence preserves the number of negative modes.
For a nonsingular sector the factor \(\det M\) cancels against the reference.
The phase tangent \(v_0=q'(u)/a(u)\), of squared norm \(B\), must be removed in the physical metric.
A Bunch--Kaufman factorization gives both the inertia and the log absolute determinant.

For GP interpolation of the curvature, the map changes both the placement of training points and their separation in the covariance function.
On the localized profile in Figure~\ref{fig:chirped-map}b, replacing the uniform cosine coordinate by \(\xi(\tau)=\cos(\pi u(\tau))\) on the normalized half period reduces the maximum interpolation error by a factor of \V{chirp.gp.gain} for 11 training points.
Panel (c) compares two regularizations of the fluctuation determinant, showing that subtracting both the first and second traces sharpens the decay of the high-frequency remainder from \(N^{-3}\) to \(N^{-5}\) (supplementary material Section~\SIref{sec:si-chirped-algebra}).

\subsection{Fourier-shift factorization}\label{sec:sparse}

When every bead shares the same Hessian \(H\), such as a condensed-phase cell held at a minimum, the ring-polymer Hessian is block circulant and its projected determinant factors over the \(N\) discrete Fourier shifts,
\begin{equation}
\begin{split}
\ln|\det A|
&=\sum_{\alpha\notin T}\ln|\mu_{\alpha}|\\
&\quad+\sum_{k=1}^{N-1}\ln|\det(H+\omega_k^{2} I)|,
\end{split}
\label{eq:shifts}
\end{equation}
with \(\omega_k^{2}=4\,s\sin^{2}(\pi k/N)\) for mass-weighted spring constant \(s\), where the zero shift contributes the eigenvalues \(\mu_\alpha\) of \(H\) outside the three uniform translations \(T\).
All shifts share the sparsity pattern of \(H\), so a single symbolic analysis suffices for the sparse Cholesky factorizations of the positive-definite shifts~\cite{chen2008}.
We use dense symmetric factorization for indefinite shifts.
Section~\ref{sec:ice} compares this product with dense block-Thomas factorization for 1000 molecules of ice.

\subsection{Temperature continuation}\label{sec:cont}

To construct a ring-polymer reference across temperatures, we continue an orbit in \(\beta\) at fixed bead number using a tangent predictor and half-ring Newton corrector, then double the bead count at each target temperature.
On a smooth, nondegenerate branch the symmetric discretization expands as
\begin{equation}
\ln\kappa(N)=L+c_2 N^{-2}+c_4 N^{-4}+O(N^{-6}),
\label{eq:series}
\end{equation}
so that successive differences \(D_N=\ln\kappa(N)-\ln\kappa(N/2)\) approach the ratio \(1/4\) when \(c_2\ne 0\).
Suppose all subsequent ratios remain between \(1/4\) and \(D_N/D_{N/2}\) with both endpoints in \((0,1)\).
Adding \(D_Nr/(1-r)\) to the finest \(\ln\kappa\) at each endpoint \(r\) then brackets \(L\).
The interval is conditional on this assumption about the omitted terms.
We report its midpoint and relative half-width in \(\kappa\).
Above \(T_c\), the parabolic approximation
\begin{equation}
\kappa=\theta/\sin\theta,\qquad\theta=\beta\omega_b/2,
\label{eq:theta}
\end{equation}
holds for \(\theta<\pi\) and diverges at \(\theta=\pi\)~\cite{mcconnell2017}.

\section{Corrections to the instanton rate}\label{sec:physical}

\subsection{Uniform transmission near crossover}\label{sec:transmission}

Along mass-weighted arc length \(s\) with local momentum \(\sigma(s)=\sqrt{2[V(s)-E]}\), the single-passage action \(W(E)=\int\sigma(s)\,ds\) relates to the closed-orbit abbreviated action through \(B(E)=2W(E)\).
Mapping \(s(\vartheta)=\bar s-\frac12\Delta s\cos\vartheta\) between turning points \(s_{\rm L}\) and \(s_{\rm R}\) removes the integrable turning-point singularity and evaluates both \(W(E)\) and the second-order WKB period correction~\cite{dunham1932,miller1968}
\begin{equation}
\begin{split}
 W_2(E)&=\frac{\hbar}{24}\frac{d}{dE}\oint V_{ss}\,d\tau,\\
 V_{ss}&=\hat t^{\mathsf T}\mathbf H\,\hat t
   +\nabla V\cdot\frac{\ddot q-(\ddot q\cdot\hat t)\,\hat t}{|\dot q|^2},
\end{split}
 \label{eq:w2}
\end{equation}
along the real Euclidean bounce of energy \(E\), where \(\hat t=\dot q/|\dot q|\) is the unit tangent, \(\mathbf H\) is the mass-weighted Hessian, and the second term in \(V_{ss}\) incorporates multidimensional path curvature.
Thus a gradient and a Hessian--vector product suffice to evaluate \(V_{ss}\) at each quadrature node.
For a parabolic barrier \(W_2=0\), while for the symmetric Eckart barrier \(W_2=-\pi^2/(4\alpha)\).

With \(W_0(E)=2W(E)/\hbar\), the second-order transmission probability is \(N(E)=1/\{1+\exp[W_0(E)+W_2(E)]\}\).
Taking \(W_2=0\) recovers Kemble transmission~\cite{kemble1935} and, on thermal averaging, the density-of-states instanton expression~\cite{fang2021dos}.
Let \(E^*\) satisfy \(\beta=-W_0'(E^*)\).
The \emph{Goswami factor} is the ratio of the thermal flux integral to its leading steepest-descent approximation,
\begin{equation}
\begin{split}
 I_{\mathrm{G}}(\beta)&=\beta\int dE\,e^{-\beta(E-V_\ddagger)}N(E),\\
 I_{\mathrm{SD}}(\beta)&=\beta\sqrt{\frac{2\pi}{W_0''(E^*)}}\,e^{-\beta(E^*-V_\ddagger)-W_0(E^*)},\\
 G(\beta)&=\frac{I_{\mathrm{G}}(\beta)}{I_{\mathrm{SD}}(\beta)}.
\end{split}
 \label{eq:goswami-factor}
\end{equation}
Below \(T_c\), multiplying the instanton rate by \(G(\beta)\) replaces the longitudinal steepest-descent factor by \(I_{\mathrm{G}}\), leaving the transverse fluctuations harmonic.
Above \(T_c\) we use \(I_{\mathrm{G}}\) directly in place of Eq.~\eqref{eq:theta}.
We interpolate \(W_0\) and \(W_2\) along a family of real orbits and continue them above the barrier by cubic and linear expansions, respectively.

Thermal integration removes the singularity at \(T_c\) even for \(W_2=0\).
The comparison with Kemble transmission therefore measures the effect of the second-order phase.
Where vibrational perturbation theory uses derivatives at the saddle~\cite{miller1990sctst,hernandez1993,pollak2022hbar2,upadhyayula2024hbar2,pollak2024hbar4}, Eq.~\eqref{eq:w2} samples the curvature along an entire family of orbits.
For deep tunneling we also reconstruct a one-dimensional barrier by Abel inversion of the period and curvature integrals and solve the scattering problem on that barrier~\cite{cole1978inversion,balantekin1983inversion}.
Supplementary material Section~\SIref{sec:si-goswami-algebra} gives the resulting \(G_{\mathrm{inv}}\) and a rational approximation \(G_{\mathrm{dyn}}\) to the phase correction.

\subsection{The first anharmonic correction}\label{sec:nlo}

Away from crossover, perturbatively corrected instanton theory retains the first power of \(\hbar\) beyond the Gaussian approximation~\cite{lawrence2023pc,dusek2026,escobarruiz2015}.
Write \(H=S^{(2)}\), \(T=S^{(3)}\) and \(Q=S^{(4)}\) for the derivatives of the action and \(A_0,A_1,A_2\) for the amplitude and its first two derivatives at the stationary path.
For orthonormal columns \(Z\) spanning the retained subspace, the projected propagator is \(G=Z(Z^{\mathsf T}HZ)^{-1}Z^{\mathsf T}\).
The relative correction to the leading term of \(\int A\,e^{-S/\hbar}\) is \(\hbar\Gamma+O(\hbar^2)\), with
\begin{equation}
\begin{split}
\Gamma={}&-\tfrac18Q_{ijkl}G_{ij}G_{kl}
+\tfrac1{12}T_{ijk}T_{lmn}G_{il}G_{jm}G_{kn}\\
&+\tfrac18T_{ijk}T_{lmn}G_{ij}G_{lm}G_{kn}
+\frac{A_{2,ij}G_{ij}}{2A_0}\\
&-\frac{A_{1,i}T_{jkl}G_{ij}G_{kl}}{2A_0}.
\end{split}
\label{eq:nlo-gamma}
\end{equation}
For a molecule, storing \(Q\) alone would require a fourth power of the dimension of the discretized path.
We factor \(G=\sum_i s_i L_i L_i^{\mathsf T}\), with \(s_i=\pm1\), and differentiate the gradient along a direction \(v\).
The resulting derivatives \(J_3(v)=T(v,v,\cdot)\) and \(J_4(v)=Q(v,v,v,\cdot)\) give the required mixed contractions by polarization,
\begin{equation}
\begin{aligned}
T(L_i,L_j,\cdot)={}&\tfrac14\bigl[J_3(L_i+L_j)-J_3(L_i-L_j)\bigr],\\
Q(L_i,L_i,L_j,L_j)={}&\tfrac16L_j\cdot\bigl[J_4(L_i+L_j)-J_4(L_i-L_j)\\
&-2J_4(L_j)\bigr],
\end{aligned}
\label{eq:polarization}
\end{equation}
For \(r\) retained directions these contractions require \(r^2+r\) directional evaluations.
They can be obtained by propagating Taylor coefficients through the gradient or by automatic differentiation~\cite{griewank2008,moses2021enzyme}.

For constant \(A\), the fourth derivative has a second interpretation.
In fixed projected coordinates let \(x(j)\) solve \(S'(x(j))=j\) and define \(\Delta_H=H_{ab}\partial_{j_a}\partial_{j_b}\) at \(j=0\).
Differentiating Jacobi's formula twice gives
\begin{equation}
\Gamma=-\tfrac18\Delta_H\ln|\det H|-\tfrac1{24}\Sigma_{\mathrm{sun}},
\label{eq:hill-identity}
\end{equation}
where \(\Sigma_{\mathrm{sun}}=T_{ijk}T_{lmn}G_{il}G_{jm}G_{kn}\).
Thus the fourth derivatives enter through the variation of the fluctuation determinant along forced orbits.

On a pinned arc the Green function of a second-order matrix operator has the form \(G(t,s)=L(t)R(s)^{\mathsf T}\) for \(t\le s\), where the \(d\times r\) factors have rank independent of the time grid.
Define \(\Phi_L(t)_{abc}=T_{ijk}(t)L_{ia}(t)L_{jb}(t)L_{kc}(t)\) and \(\Phi_R\) analogously.
For ordered nodes \(t_k\) with weights \(w_k\), let \(P_k=\sum_{j\le k}w_j\Phi_L(t_j)\).
Splitting the double sum into the two triangles of the time grid gives
\begin{equation}
\begin{split}
\Sigma_{\mathrm{sun}}={}&2\sum_k w_k\Bigl\langle P_k,\Phi_R(t_k)\Bigr\rangle\\
&-\sum_k w_k^2\langle\Phi_L(t_k),\Phi_R(t_k)\rangle,
\end{split}
\label{eq:prefix}
\end{equation}
The last term removes the double counting of equal times.
Updating \(P_k\) as the sum proceeds costs \(O(N)\) operations for \(N\) time nodes at fixed rank and \(O(r^3)\) working storage.
The contraction with two equal-time propagators requires only a vector sum.
The extensions to a closed orbit and to coupled channels are given in supplementary material Sections~\SIref{sec:si-transfers-theory} and~\SIref{sec:si-measure-theory}.

\section{Computational details}\label{sec:comp}

For H~+~CH\(_4\) we use the Corchado--Bravo--Espinosa-Garc\'ia (CBE) potential and its analytic Cartesian gradient~\cite{corchado2009}.
The timed calculations use central differences of the gradient with step \V{hessStep}.
Forward differentiation of the same gradient supplies independent Hessians for the reference rings.
For malonaldehyde, \texttt{dxtb} supplies GFN2-xTB energies, gradients and analytic Hessians~\cite{bannwarth2019,friede2024}.
For ammonia borane we reconstruct the density-functional surface of \'Asgeirsson, Arnaldsson and J\'onsson~\cite{asgeirsson2018}.
We compare the energies and gradients returned through \texttt{rgpot}~\cite{goswami2026rgpot} with direct ORCA calculations at the same geometries (supplementary material Section~\SIref{sec:si-borane}).
Supplementary material Sections~\SIref{sec:si-env}--\SIref{sec:si-ladder} give the timing protocol and the reference calculations.

\section{Results and discussion}\label{sec:results}

The benchmarks below progress in three stages.
We first examine convergence, Hessian counts, and grid choice on molecular barriers: hydrogen abstraction from methane, proton transfer in malonaldehyde, and hydrogen elimination from ammonia borane.
We next test physical corrections where the isolated harmonic instanton breaks down, covering uniform transmission across crossover and the first anharmonic correction below \(T_c\).
Finally, we assess scaling to large sparse Hessians, parallel CPU and GPU hardware, machine-learned potentials, and diffusion Monte Carlo surfaces.

\begin{figure*}[tbp]\centering
\includegraphics[width=\textwidth]{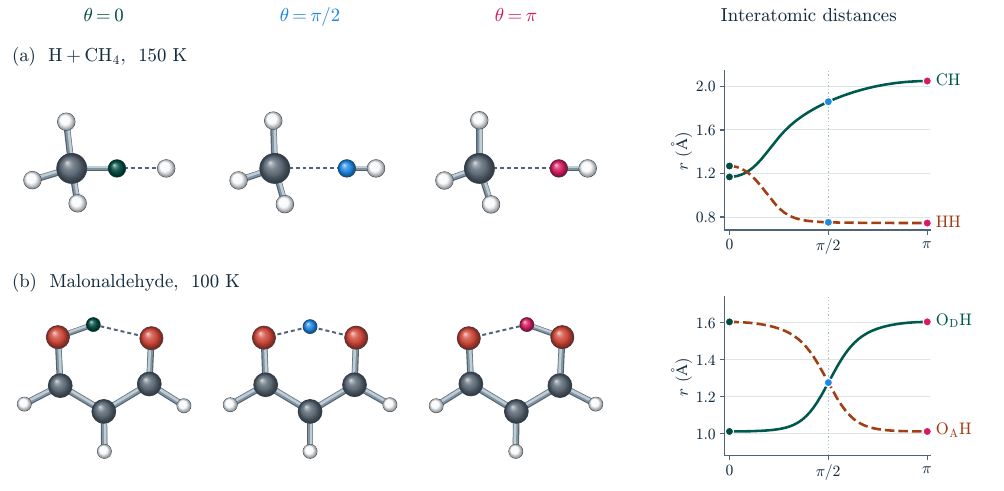}
\caption{Molecular instantons at the two turning points and halfway between them in imaginary time.
The colored atom is the transferring hydrogen.
The curves give its distances to the donor (solid) and acceptor (dashed), with dots at the phases of the three structures.
In the structures, dashed lines indicate H contacts longer than \(1.20\)~\AA.
(a)~Hydrogen abstraction from methane on the CBE surface at 150~K (\V{st.cbeK} cosines).
(b)~Proton transfer in malonaldehyde on the GFN2-xTB surface at 100~K (\V{st.maloK} cosines).
The donor oxygen \(\mathrm{O_D}\) is on the left.}
\label{fig:structures}
\end{figure*}

\subsection{Hydrogen abstraction from methane}\label{sec:h2h}

The instantons for hydrogen abstraction from methane and proton transfer in malonaldehyde each require \V{st.cbeK} cosines (Figure~\ref{fig:structures}).
Their time dependence differs markedly.
Halfway between the turning points in the abstraction reaction, the H--H distance is within \(0.01\)~\AA{} of its final value, although the C--H bond still has \(0.19\)~\AA{} to stretch.
In malonaldehyde, reflection about \(\theta=\pi/2\) interchanges the O--H distances, both \(1.28\)~\AA{} at the midpoint.

On cooling H~+~CH\(_4\) from 300 to 150~K, the thermal tunneling factor rises by a factor of nearly \(10^4\), from \(9.71\) to \(9.39\times10^4\) for the extrapolated ring references (supplementary material Table~\SIref{tab:si-ref}).
The number of cosines grows from \(K=\V{cos300}\) to \(\V{cos150}\), whereas the Hill cutoff increases from \(J=\V{cut300}\) to \(\V{cut150}\).

\begin{figure*}[tbp]\centering\includegraphics[width=\textwidth]{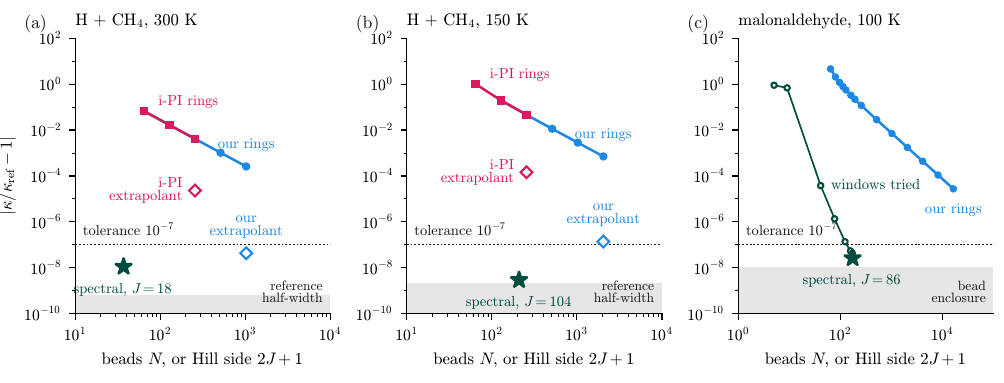}

\caption{Relative error in \(\kappa\) as a function of the number of beads \(N\) or Fourier modes \(2J+1\) per coordinate.
The grey bands show the uncertainty in the extrapolated references and the dotted lines mark \(\varepsilon=\V{tol}\).
(a,b)~H~+~CH\(_4\) at 300 and 150~K. Open diamonds denote extrapolation in \(N^{-2}\) and stars the spectral result.
(c)~Malonaldehyde at 100~K. Open circles show the trial Hill cutoffs and the star the final result.}
\label{fig:conv}\end{figure*}

Figure~\ref{fig:conv} compares the two discretizations using the same analytic CBE gradient (supplementary material Section~\SIref{sec:si-response}).
Even the largest rings in the frozen-Hessian sequence retain errors of \V{ringTop300} at 300~K and \V{ringTop150} at 150~K relative to the extrapolated limits, compared with \V{e.spec300} and \V{e.spec150} for the spectral calculation.
At 300~K, extrapolation in \(N^{-2}\) reaches comparable accuracy only after \V{beadHessOverSpec300} times as many Hessian evaluations, and at 150~K this ratio narrows to \V{beadHessOverSpec150} while the extrapolation falls short of \(\varepsilon=\V{tol}\) (supplementary material Table~\SIref{tab:h2h}).

The converged rate constants at 300 and 250~K are \V{lit.k300} and \V{lit.k250} \(\mathrm{cm^3\,molecule^{-1}\,s^{-1}}\), respectively.
These exceed the multiconfiguration time-dependent Hartree (MCTDH) results on the same CBE surface by factors of \V{lit.ratio300} and \V{lit.ratio250}~\cite{schiffel2010,beyer2016}.
The larger discrepancy occurs closer to \(T_c=\V{cv.Tc}\), where the orbit is shorter and easier to resolve.
We examine the contribution of the longitudinal fluctuation to the rate in Section~\ref{sec:methane-rate}.

\subsection{Malonaldehyde}\label{sec:malo}

For proton transfer in malonaldehyde, GFN2-xTB gives \(T_c=\V{ml.Tc}\) and a barrier of \V{ml.barrier}.
The barrier lies \V{ml.barrierGap} below that on the coupled-cluster surface of Wang \emph{et al.}~\cite{wang2008} used in tunneling-splitting calculations~\cite{cvitas2016,richardson2018}.
At 100~K the spectral calculation converges directly from the saddle with \(K=\V{ml.K}\) and \(J=\V{ml.J}\) (Figure~\ref{fig:conv}c).
The resulting \(\kappa=\V{ml.kappa}\) agrees with the extrapolated value \(\V{ml.kinf}\) to within a relative error of \V{ml.relWorst}.
The spectral calculation requires \V{ml.hess} Hessians and \V{ml.grad} gradients, compared with \V{ml.ladderHess} Hessians and \V{ml.ladderGrad} gradients for the sequence of rings.

The accuracy of the Hessian at a single geometry can determine whether extrapolation in \(N^{-2}\) succeeds.
With a central-difference step of \V{ml.fdStep}, the tunneling factor at \(N=\V{ml.Nhi}\) is smaller by a factor of \V{ml.fdRatio} than with analytic Hessians.
Most of the difference originates at the midpoint bead (supplementary material Section~\SIref{sec:si-mid}).
A normalized extended mode has squared amplitude of order \(1/N\) there, so a curvature error confined to this bead can introduce a term of order \(1/N\) in the eigenvalue.

\subsection{Comparison with ring-polymer and line-integral methods}\label{sec:competitors}

\begin{figure*}[tbp]\centering
\includegraphics[width=\textwidth]{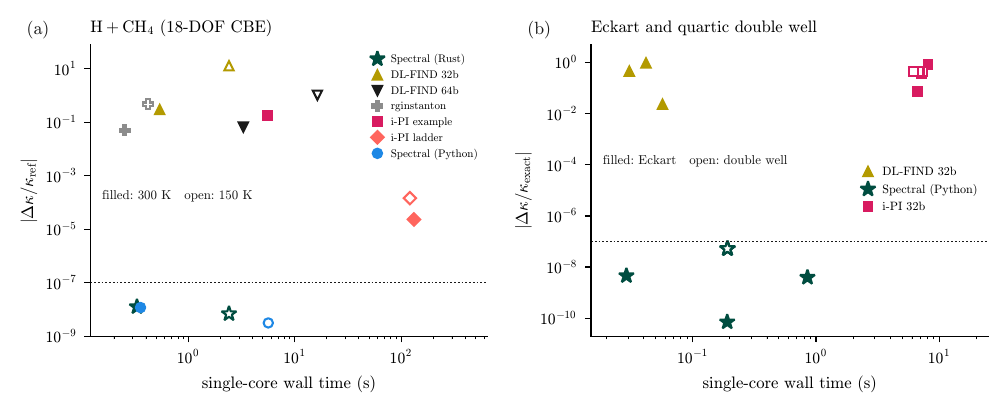}
\caption{Error in the tunneling factor as a function of elapsed time on one CPU core.
(a)~H~+~CH\(_4\) at 300~K (filled symbols) and 150~K (open symbols).
The i-PI results include extrapolation from 64, 128 and 256 beads. DL-FIND uses 32 and 64 beads.
(b)~Eckart barriers at \(\beta/\beta_c=2,4,8\) (filled symbols) and quartic double wells with \(0.25\le V_0\le 2\) (open symbols). Both bead methods use 32 beads.
Dotted lines mark \(\varepsilon=\V{tol}\).}
\label{fig:competitors-pareto}
\end{figure*}

Table~\ref{tab:competitors-main} and Figure~\ref{fig:competitors-pareto} compare the spectral method with i-PI~\cite{litman2024}, DL-FIND~\cite{kaestner2009dlfind}, and the line-integral (LI) instanton method~\cite{asgeirsson2018} on the same potentials.
For the Eckart barrier, Eq.~\eqref{eq:eckart-kappa} gives the exact instanton result even at \(\beta/\beta_c=8\).

\begin{table*}[tbp]\centering\scriptsize\setlength{\tabcolsep}{4.5pt}
\begin{tabular}{llrrr}
\toprule
system & solver & wall (s) & gradient equiv. & rel.\ err.\ in \(\kappa\) \\
\midrule
\input{tables/competitors-main.tex} 
\bottomrule
\end{tabular}
\caption{Single-core performance of four instanton methods.
The references are the extrapolated CBE result at matched inverse temperature and the analytic Eckart instanton factor.
The coupled well uses the nominal temperature (supplementary material Table~\SIref{tab:si-competitors-snellius}).
A full Hessian and a Hessian--vector product count as \(2d\) and two gradient evaluations, respectively.}
\label{tab:competitors-main}\end{table*}

On the CBE surface at 300~K, the Rust solver takes \V{comp.cbe300.rustSec}~s on one core, compared with \V{comp.cbe300.ipiLadderSec}~s for extrapolation from three i-PI rings.
At 150~K the times are \V{comp.cbe150.rustSec} and \V{comp.cbe150.ipiLadderSec}~s, respectively.
The speedup falls from \V{comp.cbe300.rustVsIpiSpd} to \V{comp.cbe150.rustVsIpiSpd} as the larger Hill matrix becomes more expensive to factor.
The relative errors in \(\kappa\) at the two temperatures are \(\V{comp.cbe300.rustErr}\) and \(\V{comp.cbe150.rustErr}\) for the spectral method and \(\V{comp.cbe300.ipiLadderErr}\) and \(\V{comp.cbe150.ipiLadderErr}\) for i-PI extrapolation.

Although the ten-image line-integral calculation runs faster at both temperatures, its relative error grows from \V{comp.cbe300.liErrPct}\% at 300~K to \V{comp.cbe150.liErrPct}\% at 150~K, while 64-bead DL-FIND gives \V{comp.cbe300.dlf64ErrPct}\% and \V{comp.cbe150.dlf64ErrPct}\%.
On the Eckart barrier at \(\beta/\beta_c=8\), the spectral calculation matches Eq.~\eqref{eq:eckart-kappa} to \V{comp.eck8.specErr}, whereas 32-bead i-PI and DL-FIND err by \V{comp.eck8.ipiErrPct}\% and \V{comp.eck8.dlfErrPct}\%.

For an expensive potential, the number of derivatives can matter more than the time spent on the determinant.
At 150~K the spectral calculation in Figure~\ref{fig:competitors-pareto}a uses \V{comp.cbe150.rustGrads} gradient equivalents, compared with \V{comp.cbe150.ipiLadderGrads} gradients for three-ring i-PI extrapolation.
Interpolating the curvature from a coarser grid reduces the spectral count to \V{comp.cbe150.interpGrads}.
In a separate calculation we combine interpolation with prediction of successive orbits, secant updates of the Newton matrix and reuse of Hessians during refinement.
This requires \V{comp.cbe150.carryGrads} gradient equivalents, \V{comp.cbe150.carryBelowLadderPct}\% fewer than i-PI, with a relative error of \(\V{comp.cbe150.carryErr}\) in \(\kappa\).
On the inexpensive CBE surface, the extra linear algebra outweighs the saving in derivatives (supplementary material Section~\SIref{sec:si-work}).

\subsection{Hydrogen elimination from ammonia borane}\label{sec:borane}

\begin{figure*}[tbp]\centering
\includegraphics[width=\textwidth]{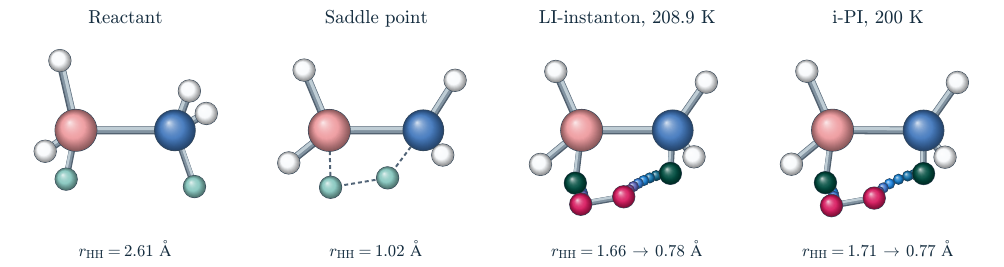}\par
\includegraphics[width=\textwidth]{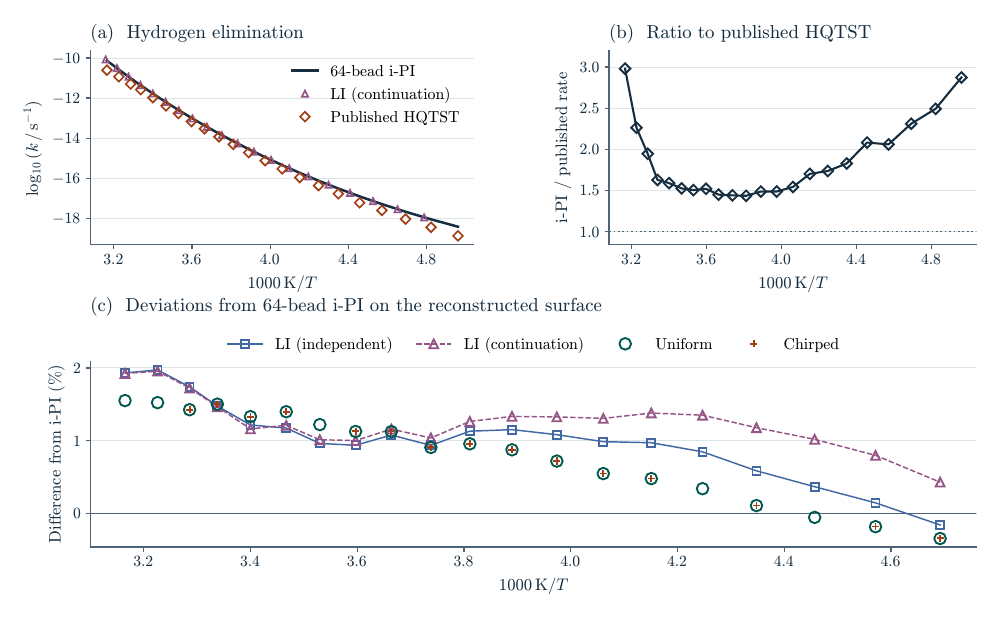}
\caption{Hydrogen elimination from ammonia borane.
Top, optimized reactant and saddle, the ten images of the line-integral (LI) path at \(208.9\)~K, and 13 of the 128 saved configurations of the i-PI half-orbit at \(200\)~K.
Boron is pink and nitrogen blue. The eliminating H atoms go from teal to magenta. The other atoms are shown at a central configuration of each path.
(a)~LI rates from continuation in energy, 64-bead i-PI rates and the published harmonic quantum transition-state theory (HQTST) rates from Fig.~4 of Ref.~\onlinecite{asgeirsson2018}.
(b)~Ratio of the 64-bead rates to the published values.
(c)~Differences from 64-bead i-PI on the reconstructed surface, \(100(k/k_{\mathrm{i\text{-}PI},64}-1)\).
The LI log rates are interpolated linearly in \(1/T\) over their sampled ranges.
The i-PI path at the top is from a separate 256-bead calculation.}
\label{fig:borane-rates}
\end{figure*}

In the reaction \(\mathrm{H_3BNH_3\to H_2BNH_2+H_2}\), one hydrogen leaves boron and the other leaves nitrogen (Figure~\ref{fig:borane-rates}).
The H--H distance decreases from \(1.66\) to \(0.78\)~\AA{} along the LI instanton at 208.9~K.
At the saddle it is \(1.02\)~\AA.
On the reconstructed density-functional surface, the electronic barrier is \V{borane.pyscf.electronic}~eV (\V{borane.pyscf.zpe}~eV including zero-point energy), and the imaginary saddle frequency \(\V{borane.saddle.imaginary}\,i\,\mathrm{cm}^{-1}\) gives a harmonic crossover temperature of \V{borane.pyscf.crossover}~K.

Between \V{borane.cross.lowT} and \V{borane.cross.highT}~K, the spectral rates on a uniform grid agree with 64-bead i-PI to within \V{borane.cross.uniform}\% (Figure~\ref{fig:borane-rates}c).
The i-PI rates themselves exceed the published values~\cite{asgeirsson2018} by factors of about 1.4 to 3 (Figure~\ref{fig:borane-rates}b).
Changing the discretization on the reconstructed surface thus accounts for little of the difference.

Interpolating the ten images of the fixed-energy LI path onto a 240-bead ring gives rates within \V{borane.cross.finite}\% of 64-bead i-PI and \V{borane.cross.limit}\% of the 32/64-bead extrapolation.
The interpolated path is only approximately stationary for the discrete action.
At the turning points the residual forces exceed the search tolerance (supplementary material Section~\SIref{sec:si-borane}).

\begin{figure*}[tbp]\centering
\includegraphics[width=\textwidth]{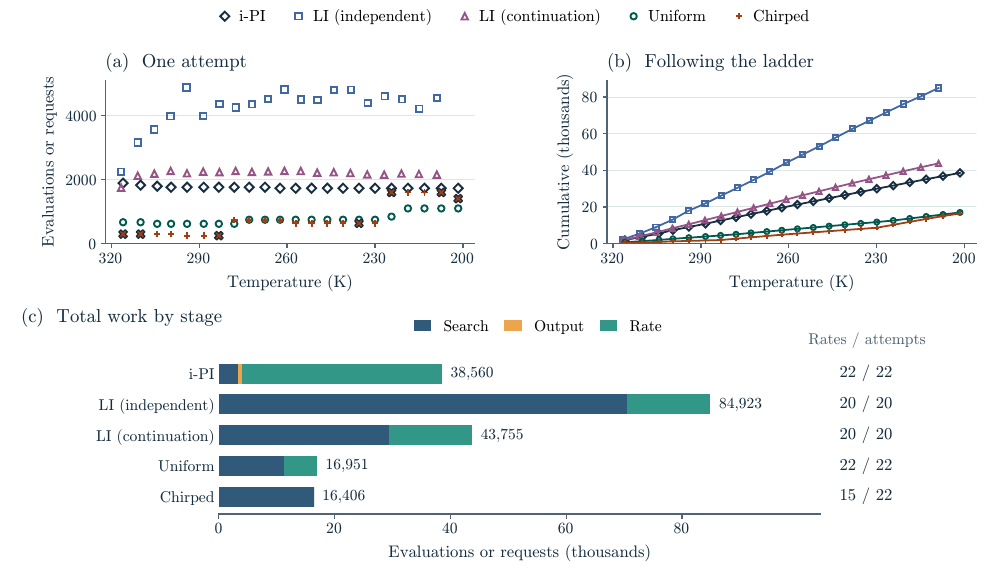}
\caption{Electronic-structure evaluations for hydrogen elimination from ammonia borane.
(a)~Counts per attempt from warm to cold. Plus signs denote returned chirped rates and crosses denote attempts that failed the determinant convergence test.
(b)~Cumulative counts include those attempts.
(c)~Totals by stage, with the number of rates obtained and attempted.
The bars count accepted gradients for i-PI (including finite-difference Hessians in the rate stage), geometry requests for LI-NEB, and gradient requests for the spectral solvers.
Analytic electronic Hessians are excluded from the spectral bars and total \V{borane.cost.uniform.totalHess} for the uniform grid and \V{borane.cost.chirped.totalHess} plus \V{borane.cost.chirped.refusedHess} (converged plus refused) for the chirped grid.
The bar lengths therefore cannot be used to compare elapsed times.}
\label{fig:borane-costs}
\end{figure*}

The work is distributed quite differently between the orbit search and the rate calculation (Figure~\ref{fig:borane-costs}).
In 64-bead i-PI, finite differences for the Hessians account for most of the \V{borane.cost.ipi.total} accepted gradients.
In LI-NEB the search dominates.
Continuing the band from one energy to the next reduces the number of geometry requests from \V{borane.cost.lineb.total} to \V{borane.continuation.requests} for \V{borane.cost.lineb.count} paths.

On a uniform grid the spectral determinant converges at all \V{borane.cost.uniform.count} temperatures.
Of \V{borane.cost.uniform.total} gradient requests, \V{borane.cost.uniform.totalFresh} require electronic structure calculations.
The solver also evaluates \V{borane.cost.uniform.totalHess} analytic Hessians.
Chirping reduces the number of gradient requests to \V{borane.cost.chirped.totalAll} but requires \V{borane.cost.chirped.totalHess} Hessians at the \V{borane.cross.chirpedCount} temperatures where the determinant converges and a further \V{borane.cost.chirped.refusedHess} at the \V{borane.spectral.refused} where it does not.
Where the chirped grid converges, its rates agree with 64-bead i-PI to within \V{borane.cross.chirped}\%.
Concentrating nodes near the barrier crossing improves interpolation for an isolated dip in the curvature (Figure~\ref{fig:chirped-map}b), but increases the number of distinct geometries and analytic Hessians required for this reaction (supplementary material Section~\SIref{sec:si-borane-cost}).

\subsection{Transmission through the crossover region}\label{sec:goswami}

At \(T_c\) the instanton contracts to the saddle, but the thermal flux still receives contributions from energies on both sides of the barrier top.
We test the phase in Eq.~\eqref{eq:goswami-factor} against quantum scattering for five families of one-dimensional barriers.
The reference transmission probabilities are analytic for the symmetric and asymmetric Eckart potentials and obtained by log-derivative integration for the other three.

\begin{figure*}[tbp]\centering
\includegraphics[width=\textwidth]{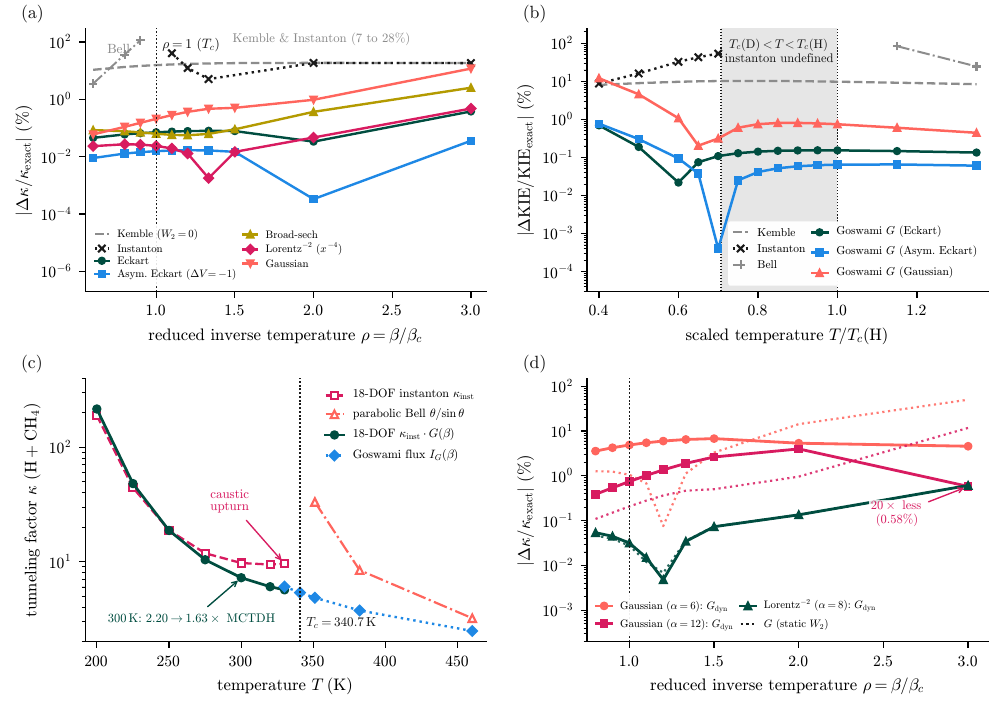}
\caption{Thermal transmission across \(T_c\).
(a)~Absolute relative errors in \(\kappa\) for symmetric and asymmetric Eckart, Gaussian, broad-sech and Lorentz\(^{-2}\) barriers at \(\alpha=12\).
(b)~Hydrogen isotope effects at \(\alpha_{\rm H}=8\). The shaded interval lies between the two crossover temperatures.
(c)~H~+~CH\(_4\) on the CBE surface. The isolated-orbit result turns upward as \(T\) approaches \(T_c\).
(d)~Second-order phase (dotted) and its Pad\'e approximation (solid) on the Gaussian and Lorentz\(^{-2}\) barriers.}
\label{fig:goswami}
\end{figure*}

Over \(0.6\le\rho=\beta/\beta_c\le1.5\), Kemble transmission gives errors of \V{gos.win.minKemble}--\V{gos.win.maxKemble}\% in \(\kappa\).
Including the second-order phase reduces the maximum error over \V{gos.win.rows} combinations of barrier and temperature to \V{gos.win.maxG}\% (Figure~\ref{fig:goswami}a).
Only the steep Gaussian barrier at \(\alpha=6\) gives errors exceeding \V{gos.win.maxGrest}\%.

For the symmetric Eckart barrier the curvature integral gives an energy-independent \(W_2\).
At \(\rho=1\) and \(\alpha=12\) the signed error is \V{gos.eck12.r1.G3}\%, compared with \V{gos.h2h.eck12.r1.uni}\% for Lawrence's leading uniform approximation~\cite{lawrence2024uniform}.
Second-order vibrational perturbation theory at the saddle, including its constant term~\cite{miller1990sctst,hernandez1993}, is at least as accurate on this barrier.
For the Gaussian, Lorentz\(^{-2}\) and broad-sech potentials, \(W_2\) varies with energy.
Evaluating Eq.~\eqref{eq:w2} along the orbit family gives smaller errors than the saddle expansion in \V{gos.h2h.nonEck.gWins} of \V{gos.h2h.nonEck.rows} cases and reduces the maximum error from \V{gos.h2h.nonEck.sctstMax}\% to \V{gos.h2h.nonEck.gMax}\%.

The isotope effect poses a particular difficulty between \(T_c(\mathrm D)=T_c(\mathrm H)/\sqrt2\) and \(T_c(\mathrm H)\), where only hydrogen has a real instanton (Figure~\ref{fig:goswami}b).
The uniform flux integral gives a continuous H/D rate ratio throughout this interval.
The largest relative errors are \V{gos.kieEck.gap.maxG}\% for symmetric Eckart, \V{gos.kieAsym.gap.maxG}\% for asymmetric Eckart and \V{gos.kieGau.gap.maxG}\% for Gaussian barriers.

At low temperatures the integral becomes sensitive to the phase far below the barrier top.
On the Gaussian barrier at \(\rho=3\) and \(\alpha=12\), the signed error is \V{gos.gau12.r3.G}\% with the second-order phase and \V{gos.gau12.r3.Gdyn}\% with its Pad\'e approximant.
The latter is less accurate near crossover (Figure~\ref{fig:goswami}d).

Abel inversion circumvents the expansion of the phase by reconstructing the potential from the period and curvature integral.
On the three symmetric non-Eckart barriers the maximum error is \V{inv.sym.maxInv}\% through \(\rho=3\).
For an exoergic reaction the real orbits sample only the part of the product well above the reactant threshold.
The accuracy then depends on how the potential is continued below threshold (supplementary material Section~\SIref{sec:si-goswami-algebra}).

\subsection{The thermal rate of H~+~CH\texorpdfstring{\(_4\)}{4}}\label{sec:methane-rate}

As the methane instanton contracts, the frequency of the fluctuation in its amplitude tends to zero.
The isolated-orbit prediction for \(\ln\kappa\) consequently turns upwards, from \V{gos.cbe.t320.base} at 320~K to \V{gos.cbe.t330.base} at 330~K (Figure~\ref{fig:goswami}c).
Integrating the longitudinal transmission with harmonic transverse modes gives the opposite trend, from \V{gos.cbe.t320.up} to \V{gos.cbe.t330.up}, and a finite \(\kappa\) at \(T_c\).

\begin{figure*}[tbp]
\centering
\includegraphics[width=\textwidth]{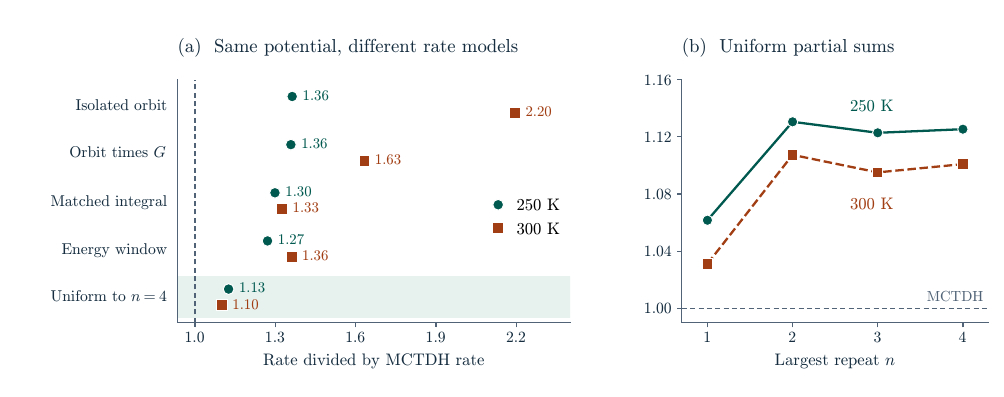}
\caption{Hydrogen abstraction from methane on the CBE potential.
(a) Rate ratios at 250~K (circles) and 300~K (squares), with unity marking the MCTDH result~\cite{schiffel2010,karandashev2017}.
Each row uses the same transition-state normalization.
The energy window integrates harmonic transverse levels over a finite range of longitudinal energies.
The shaded row is a partial sum of the uniform series~\cite{lawrence2024uniform}.
(b) Successive partial sums on an expanded scale. The points at \(n=4\) use 256 beads per primitive period.
Supplementary material Section~\SIref{sec:si-response} gives the individual terms, conventions and resolution checks.}
\label{fig:rate-models}
\end{figure*}

Figure~\ref{fig:rate-models} compares the resulting rates with MCTDH on the CBE surface~\cite{schiffel2010,karandashev2017}.
At 300~K the Goswami factor \(G=\V{gos.cbe.t300.G}\) reduces the ratio of the instanton rate to the quantum rate from \V{lit.ratio300} to \V{gos.cbe.t300.mctdhRatio}.
At 250~K, \(G=\V{gos.cbe.t250.G}\) and the ratio remains \V{gos.cbe.t250.mctdhRatio}.
Solving the scattering problem on the Abel-reconstructed barrier changes the 300~K longitudinal flux by only \V{inv.cbe.t300.gap}\%.

To include the energy dependence of the transverse fluctuations we match the action and amplitude along the orbit family to the saddle normal form (supplementary material Eq.~\SIref{eq:matched-molecule}).
The rate ratios become \V{mcbe.t300.ratio} at 300~K and \V{mcbe.t250.ratio} at 250~K.
The matched expression gives \(\ln\kappa=\V{mcbe.tc.lnU}\) at \(T_c\) and approaches the isolated-orbit result on cooling.

In Lawrence's uniform expansion~\cite{lawrence2024uniform} successive terms involve repetitions of the primitive orbit.
Retaining the sign of the unstable eigenvalue in the response gives first-term ratios of \V{response.first300} at 300~K and \V{response.first250} at 250~K.
The second term moves both rates farther from MCTDH.
The partial sums through four repetitions give \V{response.n4300} and \V{response.n4250}, respectively, with the fourth term still sensitive to the resolution of the complex orbit.

Anharmonic fluctuations perpendicular to the orbit affect both the instanton and the reactant partition functions.
At 300~K, integrating the Boltzmann weight of the nonquadratic transverse action changes their logarithms by \(\V{fluct.cbe.t300.orbit}\pm\V{fluct.cbe.t300.orbitBar}\) and \(\V{fluct.cbe.t300.reactant}\pm\V{fluct.cbe.t300.reactantBar}\), respectively.
The change in \(\ln k\) is only \(\V{fluct.cbe.t300.ratio}\pm\V{fluct.cbe.t300.ratioBar}\).
At 250~K the cancellation is less pronounced and the correction is \(\V{fluct.cbe.t250.ratio}\pm\V{fluct.cbe.t250.ratioBar}\).

The two softest stable modes transform as an \(E\) doublet of \(C_{3v}\).
Integration over a disk of four thermal radii in this plane gives \V{response.disk300.128.4} times the harmonic integral at 300~K and \V{response.disk250.128.4} times at 250~K.
Multiplying this correction by the uniform result would count the same soft fluctuations twice.
At the saddle two transverse fundamentals nearly coincide with three two-quantum states of a lower pair of modes.
The cubic coupling exceeds the detuning, so we diagonalize the five-state block jointly (supplementary material Section~\SIref{sec:si-resonance}).

\subsection{Anharmonic fluctuations}\label{sec:nlo-results}

The two cubic vertices in Eq.~\eqref{eq:nlo-gamma} couple every pair of points on the orbit.
For a Green function of rank \V{loops.rank} on each time-ordered triangle, the prefix sum in Eq.~\eqref{eq:prefix} agrees with direct contraction to \V{loops.maxGap} and reduces the time on \V{loops.denseN} points from \V{loops.denseMs} to \V{loops.prefixMs}~ms.
At \V{loops.topN} points the sum takes \V{loops.topMs}~ms, whereas the dense Green matrix alone would occupy \V{loops.topGiB}~GiB.
On a periodic orbit a second branch of the Green function connects the points across the time boundary.
For \V{gt.d} transverse coordinates, the cost per point of the resulting recurrence varies by a factor of \V{gt.perNodeSpread} between \V{gt.nMin} and \V{gt.nMax} points (supplementary material Eq.~\SIref{eq:transfer-prefix}).
At the largest size the parallel speedup is \V{gt.speedupMax} on \V{gt.threadsMax} cores.

On the coupled Eckart--Morse barrier of Du\v{s}ek \emph{et al.}~\cite{dusek2026}, the instanton lies at the Morse minimum.
Varying the coupling width \(\sigma_e\) leaves both the path and its harmonic determinant unchanged.
The entire dependence of the rate on \(\sigma_e\) is therefore anharmonic.
At \(\beta=2\beta_c\) and \(\sigma_e=4\), our coupled-channel calculation gives \(k=\V{em.four.ours}\times10^{-11}\)~a.u., close to the cumulant result of \(3.56\times10^{-11}\)~a.u.\ in Table~II of Ref.~\onlinecite{dusek2026}.
The difference from the quantum rate of \(\V{em.four.published}\times10^{-11}\)~a.u.\ in that table exceeds the change on refining our scattering calculation.
The supplementary material (Section~\SIref{sec:si-eckart-morse}) gives the convergence tests and the uncoupled and wide-coupling limits.

For H~+~CH\(_4\), \(C_{3v}\) symmetry precludes harmonic mixing between the soft \(E\) doublet and the unstable \(A_1\) mode but permits a cubic coupling linear in the unstable displacement and quadratic in the doublet.
Imposing stationarity in the remaining modes introduces their signed inverse Hessian into the quartic coefficient of the doublet.
At 150~K this contribution cancels \V{dbl.cancelPct}\% of the bare quartic.
On the 64-bead ring, integration out to \V{dbl.diskRadius} thermal radii reduces the local harmonic weight by \V{dbl.diskCorrPct}\%.
This integral excludes both the exterior of the disk and the reactant normalization (supplementary material Section~\SIref{sec:si-doublet}).

\subsection{Scaling of the shifted-Hessian determinant}\label{sec:ice}

\begin{figure}[!htbp]\centering\includegraphics[width=0.72\textwidth]{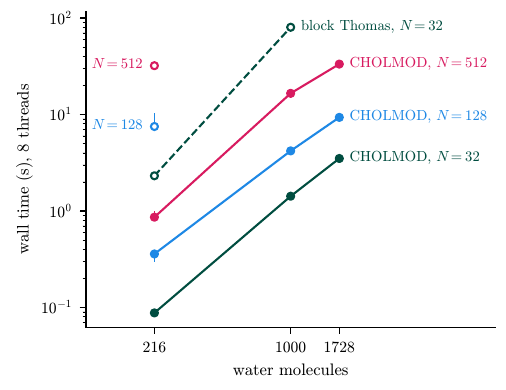}

\caption{Time to evaluate the projected ring determinant for mW ice with \V{ice.threads} threads.
Colors denote bead numbers. Filled symbols show the sparse Fourier product and open symbols the dense block-Thomas factorization. Whiskers span the measured times.}
\label{fig:chol}\end{figure}

For a constant ring at a potential minimum, the Fourier shifts in Eq.~\eqref{eq:shifts} decouple and isolate the linear-algebra cost of the fluctuation determinant.
In mW ice at 250~K~\cite{molinero2009}, every shifted Hessian retains the sparsity of the force field (Figure~\ref{fig:chol}).
For 1000 molecules and 32 beads, dense block-Thomas factorization takes about 80~s.
Fourier transformation of the bead index reduces this to 3.5~s for dense shifted matrices and to 1.5~s with sparse Cholesky factorization in CHOLMOD, an overall speedup of about 56 (supplementary material Section~\SIref{sec:si-ice-cost}).

\begin{figure*}[!t]\centering
\includegraphics[width=\textwidth]{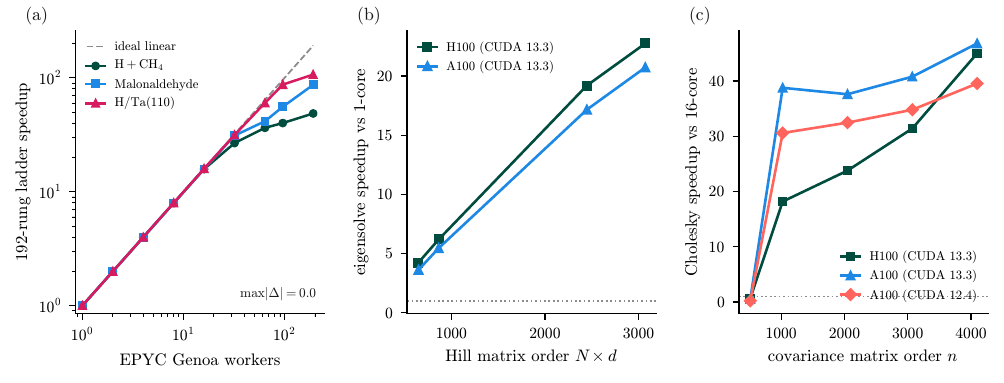}
\caption{Parallel speedup for the chirped representation.
(a)~Coupled wells at 192 temperatures on one AMD EPYC 9654 node, relative to one core. The labels H~+~CH\(_4\), malonaldehyde and H/Ta(110) denote the 18-, 27- and 51-dimensional models.
(b)~Eigendecomposition and exterior correction on H100 and A100 accelerators, relative to single-core LAPACK.
(c)~Cholesky factorization of the GP covariance matrix, relative to a 16-thread CPU calculation.
The abscissae in (b) and (c) give the matrix dimension.}
\label{fig:hpc-scaling}
\end{figure*}

\subsection{Parallel evaluation of the fluctuation determinant}\label{sec:hpc}

The chirped Hill determinants at different temperatures can be evaluated independently.
To vary the number of coordinates \(d\) at fixed path resolution we prescribe a path through a quartic double well coupled to \(d-1\) harmonic coordinates (supplementary material Section~\SIref{sec:si-parallel}).
For 192 temperatures on 192 cores the speedups over one core are \V{hpc.lap.cbe192Speedup}, \V{hpc.lap.malo192Speedup} and \V{hpc.lap.ta192Speedup} at \(d=18\), 27 and 51, respectively (Figure~\ref{fig:hpc-scaling}a).

Both the determinant and the Morse index follow from the pivots of an \(LDL^{\mathsf T}\) factorization.
At \(d=51\), using these pivots in place of a full eigensolve, together with Fourier assembly of the Jacobian and contraction of the third trace, reduces the time for a single path from \V{hpc.old.ta1OrbitSec} to \V{hpc.new.ta1OrbitSec}~s.
The shortest time for 192 paths in parallel changes little (supplementary material Section~\SIref{sec:si-ldlt}).

For the 192-dimensional model, the eigensolve and exterior correction run \V{hpc.h100.iceEigSpd} times faster on an H100 than on one CPU core.
The speedup for the full calculation at the prescribed path is \V{hpc.h100.iceSpd} (Figure~\ref{fig:hpc-scaling}b).
For Cholesky factorization of a GP covariance matrix of order 4096, the H100 gives a speedup of \V{gpr.h100.chol4096Spd} over 16 CPU threads (Figure~\ref{fig:hpc-scaling}c).

\begin{figure*}[!t]\centering
\includegraphics[width=\textwidth]{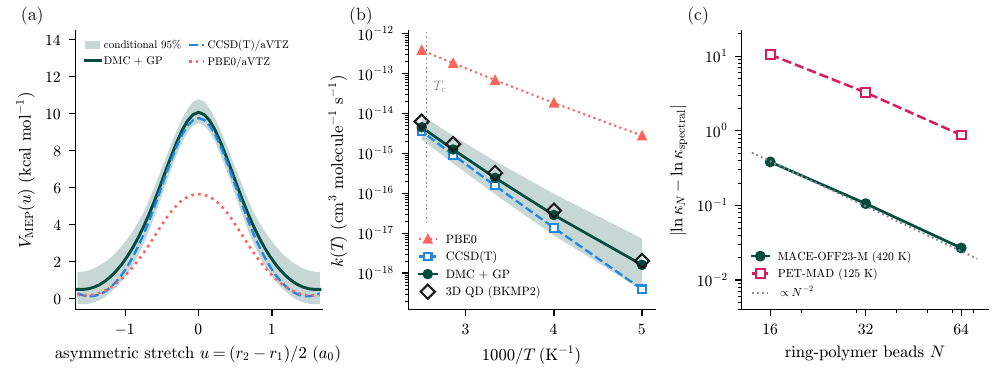}
\caption{Sensitivity to the potential and the kinetic approximation.
(a) Relaxed collinear energy profiles for H~+~H\(_2\), with \(u=(r_2-r_1)/2\).
A symmetric GP models the diffusion Monte Carlo (DMC) correction to PBE0.
(b) Rates from a one-dimensional transmission integral on these profiles. Diamonds are three-dimensional quantum dynamics on a different surface, BKMP2~\cite{boothroyd1996,vanicek2005}.
Shading in (a) and (b) marks pointwise central 95\% intervals from conditional draws.
(c) Absolute difference in \(\ln\kappa\) between finite rings and a fixed spectral calculation on each malonaldehyde potential. Temperatures differ between the two curves.}
\label{fig:qmc-mlip}
\end{figure*}

\subsection{Learned potentials and diffusion Monte Carlo}\label{sec:mlip-qmc}

The fluctuation determinant samples the curvature along the entire orbit.
Agreement on the barrier height alone therefore gives little assurance of an accurate prefactor.
For \texttt{MACE-\allowbreak OFF23-\allowbreak M}~\cite{kovacs2025} we used automatic differentiation.
For \texttt{PET-\allowbreak MAD}~\cite{mazitov2025} we differentiated the forces by central differences, using the \texttt{metatomic} interface and \texttt{metatensor} data format of Bigi \emph{et al.}~\cite{bigi2026metatensor}

For malonaldehyde the two models predict barriers of \V{mlip.mace.maloBar} and \V{mlip.pet.maloBar}~kcal\,mol\(^{-1}\), respectively, with crossover temperatures of \V{mlip.mace.maloTc} and \V{mlip.pet.maloTc}~K.
At 420~K on \texttt{MACE-\allowbreak OFF23-\allowbreak M}, extrapolation from 32 and 64 beads gives \(\ln\kappa=\V{mlip.mace.malo420Rich}\), compared with \V{mlip.mace.malo420Spec} for a 12-cosine expansion (Figure~\ref{fig:qmc-mlip}c).
At 125~K on \texttt{PET-\allowbreak MAD} the 64-bead and spectral values of \(\ln\kappa\) differ by \V{mlip.pet.malo125Diff}.
For H~+~CH\(_4\) the stationary point on \texttt{MACE-\allowbreak OFF23-\allowbreak M} has \V{mlip.mace.cbeNneg} negative modes and the \texttt{PET-\allowbreak MAD} barrier lies below the separated reactants.
Neither describes the first-order saddle with a positive barrier found on the CBE surface.

For H~+~H\(_2\), the statistical uncertainty in a second difference of diffusion Monte Carlo (DMC) energies at spacing \(0.01\,a_0\) exceeds the magnitude of the saddle curvature (supplementary material Figure~\SIref{fig:si-qmc-diagnostics}).
We therefore fitted a heteroscedastic GP to the DMC correction to PBE0 at \V{qmc.h3.nPoints} geometries.
At 300~K this correction lowers the ratio of the relaxed-path WKB rate to the three-dimensional quantum rate on BKMP2 from \V{qmc.h3.pbe0K300Ratio} to \V{qmc.h3.k300Ratio} (Figure~\ref{fig:qmc-mlip}b).
The two rates differ in both the potential and the treatment of the nuclear motion.
Even with the fitted potential held fixed at 200~K, the relaxed-path WKB calculation gives \(\kappa=\V{hfit.wkb200}\), compared with \(\V{hfit.spectral200}\) in a two-coordinate instanton calculation at fixed cutoffs (supplementary material Section~\SIref{sec:si-mlip-qmc}).

\section{Conclusions}\label{sec:conc}

Decoupling the periodic orbit from its fluctuation spectrum resolves the central numerical bottleneck of ring-polymer instanton theory.
Even on the symmetric Eckart barrier, the displacement contains only odd Fourier harmonics whereas the curvature repeats twice per period and contains only even harmonics (Figure~\ref{fig:orbit}), so its second harmonic couples fluctuation modes \(j\) and \(j+2\) for arbitrarily large \(j\).
Because the path bandwidth therefore does not determine where to truncate the determinant, summing the mean curvature by the exact Matsubara product and evaluating exterior coupling by traces improves convergence from \(J^{-1}\) to approximately \(J^{-5}\) and allows the Hill cutoff \(J\) to grow without repeating the saddle search.
Under one tolerance \(\varepsilon=\V{tol}\) in \(\ln\kappa\), both hydrogen transfers in Figure~\ref{fig:structures} require only \(\V{ml.K}\) cosines while their determinants converge on a single set of Hessians (at \(J=\V{cut150}\) for H~+~CH\(_4\) at 150~K and \(J=\V{ml.J}\) for malonaldehyde at 100~K).
On one core, this makes CBE H~+~CH\(_4\) \V{comp.cbe300.rustVsIpiSpd} and \V{comp.cbe150.rustVsIpiSpd} times as fast as three-ring i-PI extrapolation at 300 and 150~K, while cutting malonaldehyde Hessians from \V{ml.ladderHess} to \V{ml.hess}.

The same spectral structure clarifies how grid choice and linear algebra scale across potentials and system sizes.
Concentrating nodes near a sharp crossing with a hyperbolic chirp lowers gradient requests when curvature is strongly localized, but a uniform grid (\(\alpha=0\)) remains the safer default when curvature varies broadly: for hydrogen elimination from ammonia borane, the uniform grid converges at all \V{borane.cost.uniform.count} temperatures within \V{borane.cross.uniform}\% of 64-bead i-PI with fewer Hessians than chirping.
Across temperature scans, independent determinants parallelize cleanly across 192 CPU cores and GPU accelerators, and at a potential minimum Fourier transformation preserves molecular Hessian sparsity, reducing the 1000-molecule, 32-bead mW ice determinant from 80~s with dense block-Thomas factorization to 1.5~s with sparse Cholesky factorization.

Driving discretization error down to \(\V{tol}\) isolates the remaining physical limitations of the semiclassical rate and the underlying potential surface.
Near crossover, the difficulty shifts to the low-frequency end of the spectrum: as \(T\) approaches \(T_c\) from below, a single cosine along the unstable saddle mode describes the shrinking orbit while the second derivative of its action vanishes, so the Gaussian approximation to the rate fails just where the orbit is easiest to represent.
Incorporating the second-order WKB phase in the Goswami factor \(G(\beta)\) and reconstructing the barrier by Abel inversion restore uniform transmission across \(T_c\), cutting maximum one-dimensional errors from \V{gos.win.maxKemble}\% to \V{gos.win.maxG}\% and lowering the 300~K H~+~CH\(_4\) rate ratio relative to MCTDH from \V{lit.ratio300} to \V{mcbe.t300.ratio}; farther below crossover, the projected Hill Green function evaluates the first \(\hbar\) anharmonic correction in linear time at fixed rank.
Finally, because the fluctuation determinant integrates curvature along the entire orbit, barrier height alone does not validate an approximate surface: both tested machine-learned potentials fail qualitatively on the H~+~CH\(_4\) saddle, whereas a heteroscedastic GP fit to \V{qmc.h3.nPoints} DMC-minus-PBE0 energies yields a smooth barrier for H~+~H\(_2\).

\section*{Supplementary Material}

The supplementary material follows the Newton iterations and the successive Hill cutoffs for the paths in Figure~\ref{fig:structures}.
It gives the derivation of the exterior traces, the reference rates and timings, and the contributions of successive repetitions of the methane instanton to the thermal rate.

\section*{Acknowledgments}

Rohit Goswami acknowledges support from his family, particularly Ruhila Goswami, Prof.\ D.\ Goswami, S.\ Goswami, Dr.\ A.\ Goswami, and Dr.\ M.\ Sallermann; Ruhila Goswami also designed the figure color palette.
He thanks his pets Ar\'{\i} (Arii), Jude, and Yoda, with a special note to Salem, and his plants for their constant companionship and support throughout this work.
Computational resources on the Dutch national supercomputer Snellius (SURF) and the Elja cluster (University of Iceland) are gratefully acknowledged.

\section*{Author Declarations}

\subsection*{Conflict of Interest}

The author declares no competing financial interest.

\subsection*{Author Contributions}

\AUTHORCONTRIBUTIONS

\subsection*{Use of artificial intelligence}

The author used artificial intelligence tools while preparing this manuscript.

\section*{Data availability}

{\raggedright
The data and software are available from the author upon reasonable request during review.
The tagged solver sources, Snakemake workflow, input data and results will be released with the preprint (reserved DOI \texttt{10.5281/zenodo.25122920}).
Supplementary material Section~\SIref{sec:si-env} lists the repositories, releases and external inputs.\par}

\clearpage
\appendix
\counterwithout*{equation}{section}
\renewcommand{\thesubsubsection}{\arabic{subsubsection}}
\renewcommand{\thesection}{S\arabic{section}}
\renewcommand{\theequation}{S\arabic{equation}}
\renewcommand{\theHequation}{supp.\arabic{equation}}
\renewcommand{\theHfigure}{supp.\arabic{figure}}
\renewcommand{\theHtable}{supp.\arabic{table}}
\setcounter{section}{0}
\setcounter{equation}{0}
\renewcommand{\thefigure}{S\arabic{figure}}
\renewcommand{\thetable}{S\arabic{table}}
\setcounter{figure}{0}
\setcounter{table}{0}
\rgsupplementbanner[Supplementary Material]

\newcommand{\SIalt}[1]{%
  \par\smallskip\begingroup\linespread{1.1}\footnotesize\raggedright
  \noindent\textit{Alt text.} #1\par\endgroup}

\begingroup
\small\linespread{1.08}\selectfont
\newcommand{\SIentry}[2]{%
  \noindent\makebox[2.7em][l]{\ref{#1}}#2\dotfill\pageref{#1}\par}
\noindent\textbf{Contents}\hfill\textbf{Page}\par\smallskip
\SIentry{sec:si-ring}{The scalar ring, phase mode and exterior traces}
\SIentry{sec:si-worked}{Convergence on the Eckart barrier}
\SIentry{sec:si-settings}{Newton iteration and choice of Hill cutoff}
\SIentry{sec:si-env}{Computational details, timing and mW ice}
\SIentry{sec:si-h2h}{Reference factors and rates for H~+~CH\(_4\)}
\SIentry{sec:si-ladder}{Proton transfer in malonaldehyde}
\SIentry{sec:si-mid}{The Hessian at the midpoint bead}
\SIentry{sec:si-gp}{Gaussian-process interpolation of the orbit}
\SIentry{sec:si-matched}{Timings at matched accuracy}
\SIentry{sec:si-borane}{Hydrogen elimination from ammonia borane}
\SIentry{sec:si-chirped-benchmarks}{Chirped grids and thermal transmission}
\SIentry{sec:si-mlip-qmc}{Learned potentials and hydrogen exchange}
\SIentry{sec:si-doublet}{The soft doublet of H~+~CH\(_4\) at 150~K}
\SIentry{sec:si-response}{Methane rates and repeated orbits}
\SIentry{sec:si-transfers}{Anharmonic fluctuations and coupled channels}
\medskip
\noindent\textbf{Selected calculations}\par\smallskip
\noindent Parallel scaling on prescribed paths\dotfill\pageref{sec:si-parallel}\par
\noindent Thermal flux integral and Abel inversion\dotfill\pageref{sec:si-goswami-algebra}\par
\noindent Uniform expansion and complex orbits\dotfill\pageref{sec:si-lawrence}\par
\noindent Energy window and transverse resonance\dotfill\pageref{sec:si-resonance}\par
\noindent Coupled Eckart--Morse barrier\dotfill\pageref{sec:si-eckart-morse}\par
\endgroup

\medskip
\noindent Section, equation, figure and table numbers without an S prefix refer to the article.

\section{The scalar ring}\label{sec:si-ring}

A ring of one degree of freedom is small enough for a determinant in \V{sr.digits}-digit arithmetic, and we use it to test two statements of Section~\MSref{sec:theory}.
Its mass-weighted Hessian is
\begin{equation}
A=s\Lambda+\mathrm{diag}(w),\qquad s=(N/\beta)^{2},
\label{eq:si-ring}
\end{equation}
where \(\Lambda\) is the cyclic second difference, with 2 on the diagonal and \(-1\) on the two cyclic off-diagonals.
The curvature \(w\) is that of an Eckart barrier along its stationary ring of \V{sr.N} beads at \V{sr.T}.
At every other \(N\) the same curvature is prolonged onto \(N\) beads.
The reference is the pivoted elimination of the cyclic chain in \V{sr.digits}-digit arithmetic.
The monodromy determinant at the same precision agrees with it to double precision at every \(N\).
At \(N=\V{sr.selfN}\), where double precision suffices, every method below agrees with a dense LU determinant to roundoff.

\subsection{The phase mode}\label{sec:si-soft}

At \(N=\V{sr.N}\) the ring is stationary, and its phase mode is an eigenvector of \(A\) with eigenvalue \V{sr.lam}.
That is \V{sr.relLam} of the spring scale \(4s\), the largest eigenvalue of \(s\Lambda\), and it lies below the unit roundoff \(u=2^{-53}\).
No double-precision factorization of \(A\) resolves it (Table~\ref{tab:si-ring}).
The pivoted sparse LU of SuperLU misses the reference log-determinant by \V{sr.miss}, a double-precision transfer-matrix product misses it by \V{sr.missTransfer}, and a Hill window of \(J=\V{sr.hillJ}\) misses it by \V{sr.missHill}.
At the other bead numbers the prolonged curvature is not stationary, and the soft eigenvalue is resolved.
There the SuperLU error grows with \(N\), from \V{sr.luLo} at \(N=\V{sr.Nlo}\) to \V{sr.luHi} at \(N=\V{sr.Nhi}\), while the Hill window stays within \V{sr.hillMax}.
Every well-resolved stationary ring has such a mode.
That is why the zero modes are bordered out by eq~\MSref{eq:border} before any matrix is factored.

\begin{table}[htbp]\centering\footnotesize
\begin{tabular}{rrrrr}
\toprule
& & \multicolumn{3}{c}{log-determinant minus the reference} \\
\cmidrule(l){3-5}
\(N\) & \(\lambda_{\mathrm{soft}}/4s\) & SuperLU & transfer
& Hill, \(J=\V{sr.hillJ}\) \\
\midrule
\input{tables/si-ring.tex} 
\bottomrule
\end{tabular}
\caption{The scalar ring of eq~\eqref{eq:si-ring}: the soft eigenvalue relative to the spring scale, and three double-precision log-determinants against the \V{sr.digits}-digit reference.}
\label{tab:si-ring}
\SIalt{At 512 beads a nearly vanishing eigenvalue coincides with large errors in all three log determinants. At the finest spacing the Hill calculation has the smallest error.}
\end{table}

\subsection{The exterior tail}\label{sec:si-tail}

Eq~\MSref{eq:sext} rests on one sum.
For \(0<n\ll J\), write \(a=J-n+1\).
The summand is \(j^{-4}-2nj^{-5}+O(j^{-6})\), and the Euler and Maclaurin formula gives \(\sum_{j\ge a}j^{-4}=1/(3a^{3})+1/(2a^{4})+O(a^{-5})\) and \(\sum_{j\ge a}j^{-5}=1/(4a^{4})+O(a^{-5})\), so
\begin{equation}
\sum_{j\ge a}\frac{1}{j^{2}(j+n)^{2}}
=\frac{1}{3a^{3}}+\frac{1-n}{2a^{4}}+O(a^{-5}).
\label{eq:si-side}
\end{equation}
The exterior pairs of a fixed \(n>0\) are those with \(j+n>J\), which start at \(j=a\), and those with \(j<-J\).
The substitution \(j\mapsto -j-n\) carries the second set onto the first and leaves the summand unchanged, so \(T_n(J)\) is twice the sum in eq~\eqref{eq:si-side}.
Expanding \(a^{-3}\) and \(a^{-4}\) in powers of \(1/J\) gives eq~\MSref{eq:sext}, and negative \(n\) follow by symmetry.
The expansion is in powers of \(|n|/J\), so it applies when \(|n|\ll J\).
Relative to the leading term, the second term is \(3(|n|-1)/(2J)\).
Weighted by the Fourier power of \(\delta W\), the tail is therefore the leading term times \(1+3(\langle|n|\rangle-1)/(2J)+O(J^{-2})\), with \(\langle|n|\rangle\) the power-weighted mean of \(|n|\).
The excess over one halves each time \(J\) doubles.

The scalar ring with \(N=\V{tl.N}\) beads and the curvature above tests this, with \(\tilde U_n\) the discrete Fourier coefficients of \(w\) (Table~\ref{tab:si-tail}).
With the Matsubara product applied, the window misses the reference by an amount that falls as \(J^{\V{tl.exp}}\) over \(J=\V{tl.Jlo}\) to \(J=\V{tl.Jhi}\).
The leading term of eq~\MSref{eq:sext} accounts for it.
Their ratio falls from \V{tl.rLo} at \(J=\V{tl.Jlo}\) to \V{tl.rHi} at \(J=\V{tl.Jhi}\).
Up to \(J=\V{tl.resHi}\) its excess over one falls by a factor of \V{tl.halve} at each doubling, as the second term predicts.
The residual after the leading term falls as \(J^{\V{tl.expRes}}\) over \(J=\V{tl.resLo}\) to \(J=\V{tl.resHi}\), the \(J^{-4}\) of the second term, and changes sign at \(J=\V{tl.flipJ}\).

\begin{table}[htbp]\centering\footnotesize
\begin{tabular}{rrrrr}
\toprule
\(J\) & missing & leading term & ratio & residual \\
\midrule
\input{tables/si-tail.tex} 
\bottomrule
\end{tabular}
\caption{Exterior tail of the scalar ring with \(N=\V{tl.N}\).
The missing part is the reference log-determinant minus that of the window closed by the Matsubara product.
The leading term is eq~\MSref{eq:tail} with the first term of eq~\MSref{eq:sext}, the ratio is the missing part over the leading term, and the residual is their difference.}
\label{tab:si-tail}
\SIalt{Doubling the window reduces the missing contribution by about a factor of eight. At the widest window the correction leaves an error of about four parts in ten billion.}
\end{table}

\section{Convergence on the Eckart barrier}\label{sec:si-worked}

Tables~\ref{tab:si-worked-orbit} to~\ref{tab:si-worked-beads} list the values plotted in Figure~\MSref{fig:worked}.
We measure the error in \(\ln\kappa\) relative to \(\kappa=\V{wk.kappa}\) from Eq.~\MSref{eq:eckart-kappa}.
The modes in Figure~\MSref{fig:modes} are calculated with \(J=32\).
A linear extrapolation in \(N^{-2}\) of the finite-difference eigenvalues sampled on the exact orbit with \(N=512\) and 1024 reproduces all three eigenvalues to within \(10^{-8}\) in units of \(\omega_b^2\).
In Table~\ref{tab:si-worked-orbit} the residual is that of the Galerkin equations on \V{wk.fine} subintervals, the accurate quadrature of Section~\MSref{sec:worked}.
Both solves drive their own discrete residuals below \V{wk.gridRes}.
On the accurate quadrature the residual of a dealiased orbit falls to roundoff, while that of an aliased orbit falls only as fast as the omitted cosines.

\begin{table}[htbp]\centering\footnotesize
\begin{tabular}{rrrrr}
\toprule
& \multicolumn{2}{c}{\(M=2K\)} & \multicolumn{2}{c}{\(M=K\)} \\
\cmidrule(lr){2-3}\cmidrule(lr){4-5}
\(K\) & error & residual & error & residual \\
\midrule
\input{tables/si-worked-orbit.tex} 
\bottomrule
\end{tabular}
\caption{Cosine orbits of the worked example, with the Galerkin integrals on \(M=2K\) and on \(M=K\) subintervals.
The error is in \(\ln\kappa\), with the Hill determinant held at \(J=\V{wk.Mref}\) and the exact exterior sum.
The residual is the Galerkin residual on \V{wk.fine} subintervals.}
\label{tab:si-worked-orbit}
\SIalt{With twice as many quadrature intervals as cosine coefficients the logarithm of the factor first meets the target at twenty coefficients. Matching the two counts requires twenty-four coefficients.}
\end{table}

\begin{table*}[htbp]\centering\footnotesize
\begin{tabular}{rrrrrr}
\toprule
\(J\) & bare & Matsubara & leading tail & two-term tail & exact sum \\
\midrule
\input{tables/si-worked-hill.tex} 
\bottomrule
\end{tabular}
\caption{Error in \(\ln\kappa\) against the Hill window, with the orbit held at \(K=\V{wk.Kconv}\) on \(M=\V{wk.Mconv}\) subintervals.
The columns are the bare window, the window closed by the Matsubara product, that window with the leading and with the two-term tail of eq~\MSref{eq:sext}, and that window with the exact exterior sum.
The rates of Section~\MSref{sec:worked} are slopes between the two windows on either side of the tolerance, or between the last two windows for a column that never reaches it.}
\label{tab:si-worked-hill}
\SIalt{Reading across a row isolates the effect of closing the same Fourier window in different ways. At large windows the exterior correction reduces the residual error substantially.}
\end{table*}

\begin{table}[htbp]\centering\footnotesize
\begin{tabular}{rrr}
\toprule
\(N\) & ring & three-rung fit \\
\midrule
\input{tables/si-worked-beads.tex} 
\bottomrule
\end{tabular}
\caption{Error in \(\ln\kappa\) of the ring polymer of the worked example, and of the even-power fit through \(N/4\), \(N/2\), and \(N\).}
\label{tab:si-worked-beads}
\SIalt{Even at 2048 beads the uncorrected error exceeds the target. Extrapolation using successive bead counts brings the error below one part in a billion at that resolution.}
\end{table}

\section{Newton iteration and choice of Hill cutoff}\label{sec:si-settings}

\paragraph{Newton.}
The residual of Algorithm~\MSref{alg:kappa} is the Galerkin gradient with the three translations and three rotations projected out, divided by the square roots of the atomic masses, in the maximum norm.
The Jacobian is symmetrized and bordered by the orthonormalized generators of those motions.
Every step is taken in full and tested as in Section~\MSref{sec:alg}.
Table~\ref{tab:si-settings} lists every Newton solve of the two timed H~+~CH\(_4\) runs and of the malonaldehyde run, in the order the driver makes them.

\paragraph{Starts.}
At 300~K, \(\beta/\beta_c=\V{set.b300}\).
The start is \(x_\ddagger+c\,u\cos\theta\), with \(u\) the unit Cartesian unstable mode of the saddle.
The amplitude search starts at \(c=\V{set.ampStart}\), doubles \V{set.doublings} times to the first sign change of \(dS/dc\), and bisects \V{set.bisections} times, to \(c=\V{set.amp}\).
Newton then converges on \(K=\V{set.k300}\) cosines.
At 150~K, \(\beta/\beta_c=\V{set.b150}\), above the branch point of the two-bounce orbit.
The full step on \(K=\V{set.rejK150}\) cosines is rejected at the residual \V{set.rejRes150}.
Half of the 150~K \(\beta\) is the 300~K \(\beta\), so the orbit at \(\beta/2\) is the 300~K instanton, reached by the same search and the same stages.
The continuation then aims at \(\beta\).
Of its \V{set.contTried150} aims, \V{set.contRejected150} are rejected and halved, and the first accepted one lies at \(\V{set.contFirst150}\,\beta\).
From there the next aim is \(\beta\) itself, which converges on \(K=\V{set.kLast150}\).
For malonaldehyde at 100~K, \(\beta/\beta_c=\V{set.b100}\).
Its amplitude search starts at \(c=\V{set.ampStart100}\), doubles \V{set.doublings100} times, and bisects \V{set.bisections100} times, to \(c=\V{set.amp100}\).
Newton then converges on \(K=\V{set.k100}\) cosines, and no continuation is needed.

\paragraph{Fluctuation samples.}
The fluctuation Hessian \(W\) is sampled at \(n_q\) equispaced times over the period, and the reflection symmetry of the orbit leaves \(n_q/2+1\) distinct Hessians.
The H~+~CH\(_4\) runs used \(n_q=\V{set.nq300}\) at 300~K and \(n_q=\V{set.nq150}\) at 150~K, and the malonaldehyde run used \(n_q=\V{set.nq100}\), in each case the smallest power of two not below \(4M\).
The transform resolves \(\hat W_n\) for \(|n|\le n_q/2-1\).
The matrix element between \(+J\) and \(-J\) uses \(\hat W_{2J}\), so the search requires \(4J<n_q\).
If no such window passes, \(n_q\) is doubled and the search repeated.
No run needed a doubling.

\paragraph{Window search.}
The exterior pair sum uses the full resolvents up to \(j_{\rm cut}\), chosen so that the estimate \((\beta/2\pi)^4P/(3j_{\rm cut}^3)\) of the remaining sum falls below \(\varepsilon\), where \(P\) is the Fourier power of \(\delta W\).
Each trial window \(J\) is screened by two terms (Table~\ref{tab:si-cut}).
The first is the omitted-power term \(\tfrac12P_{\mathrm{omit}}(\beta/2\pi)^{4}\,2/(3J^{3})\).
The second is the third-order exterior diagram, summed over the Fourier vertices of \(\delta W\) up to a shell \(n_v\) and enlarged by the factor \(1+r_v\).
Here \(r_v\) is three times the summed norms of the vertices beyond \(n_v\) over the summed norms of all of them, and \(n_v\) is the smallest power of two with \(r_v\le 1\).
At 300~K \(n_v=\V{cut.vn300}\) and \(r_v=\V{cut.vrel300}\); at 150~K \(n_v=\V{cut.vn150}\) and \(r_v=\V{cut.vrel150}\); for malonaldehyde \(n_v=\V{cut.vn100}\) and \(r_v=\V{cut.vrel100}\).
A window that passes the screen is tested once more.
The diagram is recomputed with the shell doubled, the change is continued geometrically by the decay of the vertex norms, and a Frobenius bound covers the Matsubara indices from \(2J\) to \(4J\).
The window is accepted when the omitted-power term and the sum of the recomputed diagram and its two remainders are both below \(\varepsilon\).
The search tries \(J=2\) and \(J=4\) and predicts each later trial from the last two diagrams, aimed at \(\varepsilon/(1+r_v)\) to account for the omitted vertices.
For the accepted window the shift in the inverse iteration is \(\sqrt{\epsilon_{\mathrm{mach}}}\,\bar d\), where \(\bar d\) is the mean absolute value of the diagonal entries of the Hill matrix.

\begin{table}[htbp]\centering\footnotesize
\renewcommand{\arraystretch}{0.92}
\begin{tabular}{rrrrrrl}
\toprule
\(T\) (K) & \(\beta'/\beta\) & \(K\) & steps & residual & \(|\Delta S|\)
& note \\
\midrule
\input{tables/si-settings.tex} 
\bottomrule
\end{tabular}
\caption{Newton solves of the timed H~+~CH\(_4\) runs at 300~K and 150~K and of the malonaldehyde run at 100~K, in the order the driver makes them.
\(\beta'\) is the inverse temperature of the solve, the steps are full Newton steps, and the residual is the mass-weighted residual at the end of the solve.
\(|\Delta S|\) is the change of the action from the previous cosine count at the same \(\beta'\).
A rejected solve gives the residual at which its full step was rejected; the record of the rejected start at 150~K keeps only that solve.
Newton stops below \(\varepsilon/2=\V{tolHalf}\), and \(K\) stops doubling once \(|\Delta S|\le\varepsilon/2\).}
\label{tab:si-settings}
\SIalt{Each block follows the nonlinear solve from a coarse cosine basis to finer ones. The change in action requires two resolutions, so the first entry has no such value.}
\end{table}

\begin{table*}[htbp]\centering\footnotesize
\begin{tabular}{rrrrrl}
\toprule
\(T\) (K) & \(J\) & omitted power & screened diagram & final sum
& accepted \\
\midrule
\input{tables/si-cut.tex} 
\bottomrule
\end{tabular}
\caption{Hill windows tried for H~+~CH\(_4\) at 300~K and 150~K and for malonaldehyde at 100~K.
The omitted-power term and the screened diagram must both lie below \(\varepsilon=\V{tol}\).
The final sum is computed for the windows that pass that screen.}
\label{tab:si-cut}
\SIalt{The first accepted window has index 18 for methane at 300 K and 104 at 150 K. The malonaldehyde calculation at 100 K accepts index 86.}
\end{table*}

\section{Computational environment and software builds}\label{sec:si-env}

We provide open-source implementations of Algorithm~\MSref{alg:kappa} in Python and Rust.
The Rust solver \texttt{spectral-\allowbreak instanton} accepts potentials through \texttt{rgpot}~\cite{goswami2026rgpot}.
When we interpolate the curvature with \texttt{GPRidge}~\cite{goswami2026gpridge}, we retain the energies and forces of the underlying potential.
For the Python calculations on learned potentials, Section~\ref{sec:si-mlip-qmc} describes how we obtained the Hessians.

\subsection{Timing protocol}\label{sec:si-protocol}

The Python timings for H~+~CH\(_4\), malonaldehyde, the Eckart barrier and the double well used an eight-core x86-64 Intel Xeon virtual machine.
The serial processes ran on core \V{blk.core} with \texttt{OMP\_\allowbreak NUM\_\allowbreak THREADS}, \texttt{OPENBLAS\_\allowbreak NUM\_\allowbreak THREADS}, \texttt{MKL\_\allowbreak NUM\_\allowbreak THREADS} and \texttt{NUMEXPR\_\allowbreak NUM\_\allowbreak THREADS} set to one.
The first block comprised the spectral and bead calculations, the Eckart barrier and the double well.
We randomized the order within each of \V{nBlock} cycles (seed \V{timeSeed}), starting a new process for each calculation.
The temperature scan, malonaldehyde calculation and \(N=128\) block-Thomas factorization formed a second block of six cycles.
Malonaldehyde used \V{ml.workers} single-threaded workers per evaluation (\V{ml.wall} total time).
Its bead reference ran on a different machine, so we compare derivative counts.
The ice factorizations used \V{ice.threads} OpenBLAS threads.
The ice series contains eleven samples except at \(N=32\), where we retain the individual factorization measurements.

Times are medians with type-7 interquartile ranges, including the \V{nIpi} archived i-PI samples.
For six samples the median averages the third and fourth order statistics.
Times are rounded to the decade of the interquartile range and relative errors to two significant figures.
In a value such as \V{ref150}, the digits in parentheses denote the half-width in the last quoted places.
The exact two-sided Mann--Whitney comparisons are given in Table~\ref{tab:si-mw}.

The four-code comparison in Table~\MSref{tab:competitors-main} used the compiled solver at \texttt{v0.11.0}, the Python reference and the three comparison codes on one Intel Xeon Gold 6248R core on Elja.
The spectral and i-PI entries are medians of six runs.
The DL-FIND and LI-instanton entries are individual calculations.
The cluster scaling measurements used AMD EPYC 9654 nodes (up to \V{hpc.mpi.maxCores} cores on \V{hpc.mpi.maxNodes} nodes) and NVIDIA H100, A100 and RTX~5070 accelerators.
Table~\ref{tab:si-builds} lists the software versions.

\subsection{The mW ice determinant}\label{sec:si-ice-cost}

For 1000 mW molecules and \(N=32\) at 250~K, the timings of Figure~\MSref{fig:chol} are \V{ice.chol} for the sparse Fourier product and \V{ice.thomas} for the dense block-Thomas factorization.
The ratio is \V{ice.spd}.
The absolute errors in \(\ln|\det|\) are \V{ice.cholErr} and \V{ice.thomasErr}, respectively.
A separate comparison of dense and sparse factorizations of the shifted matrices gives \V{ice.hillDense} and \V{ice.hillChol}.
The block-Thomas calculation with \(N=128\) takes \V{ice.thomas128}.
For 1728 molecules and for 1000 molecules with \(N=512\), the estimated workspaces are \V{ice.ws1728} and \V{ice.ws1000}, both above the limit of \V{ice.wsLimit}.
These cases have no dense block-Thomas timing.

\begin{table*}[htbp]\centering\footnotesize
\begin{tabular}{lL{0.62\textwidth}}
\toprule
result & software \\
\midrule
\input{tables/si-builds.tex} 
\bottomrule
\end{tabular}
\caption{Interpreter, compilers, and libraries behind each benchmark suite.}
\label{tab:si-builds}
\SIalt{The rows identify the software used to obtain each set of timings. The interpreter, compiled libraries and linear algebra implementation distinguish the environments of the different suites.}
\end{table*}

The Snakemake workflow at \url{https://github.com/HaoZeke/spectral_instanton_repro} and the dataset at \url{https://huggingface.co/datasets/rgoswami/spectral-instanton-repro} share the tag \texttt{v1.0.2}.
The solver sources are at \url{https://github.com/lode-org/spectral-instanton}.
The ring calculations use \texttt{v0.7.0}, the single-core comparison \texttt{v0.11.0}, the soft-doublet calculation \texttt{v0.12.0}, and the derivative counts \texttt{jcp-\allowbreak 2026.1}, \texttt{jcp-\allowbreak 2026.2} and \texttt{jcp-\allowbreak 2026.3}.
The numerical records include portable JSON and CSV and packed Cap'n Proto messages.
The workflow checks the data and solver inventories against SHA-256 manifests and regenerates the table entries and illustrations.
For an unpacked deposit, run \texttt{pixi run {-\allowbreak }{-}locked snakemake {-}{-}cores 2 {-}{-}forceall full} to regenerate the one- and two-dimensional cutoff scans on the same processor.
The independent bead ladders in Section~\ref{sec:si-precision} used Rust 1.100.1 on an AMD EPYC 7713 node.
The \texttt{jcp-\allowbreak 2026.2} switch measurements used Rust 1.89.0 on one core of the same processor model.
The Eckart orbit, joint cutoff grid, ring sequence, CBE force-convention comparison and half-period determinants are calculated directly.
The CBE disk quadrature, complex-repeat sums, energy integral and resonance blocks are reconstructed from stored nodes, orbit data and matrix elements.
The hydrogen calculation refits the correction to the recorded Monte Carlo means and standard errors. Its electronic grid can also be regenerated.
The dataset includes the measured observables for the soft-doublet study, but omits six intermediate arrays used to train and replay its acquisition models.
Recorded cluster timings, DMC histories reduced to blocking estimates, and measurements on pretrained potentials are inputs to the analysis.
The ammonia-borane structural panels of Figure~\MSref{fig:borane-rates} use the optimized geometries, the ten LI images and 13 frames of the stored i-PI half-orbit.
One way to represent a reaction path is to plot the permutation-corrected root-mean-square deviations from the reactant and product structures against one another~\cite{goswami2026rmsd}.
For the two hydrogen transfers in Figure~\MSref{fig:structures}, we follow a particular H atom and plot its distances from the donor and acceptor as functions of imaginary time.
We evaluate both distances from the full Cartesian cosine expansion and keep the viewing direction fixed within each reaction.

\section{Reference factors and rates for hydrogen abstraction from methane}\label{sec:si-h2h}

We use the CBE surface~\cite{corchado2009} from i-PI~3.3.1~\cite{litman2024}, including the POTLIB~2001 interface and its corrected coordinate transformations~\cite{duchovic2002potlib,duchovic2004correction}.
The analytic CBE gradient differs slightly from the derivative of the fitted energy because the two routines use different unit conversions (Section~\ref{sec:si-response}).
This shifts the factor by more than \(\varepsilon\), so all calculations use the same gradient.
The reference for Section~\MSref{sec:h2h} at each temperature is a bead sequence on the analytic gradient, closed by the even-power tail of Section~\MSref{sec:cont}.
Its bead Hessians are forward-mode jets of the analytic gradient.
The rings span \V{ringFirst300} to \V{ringLast300} beads at 300~K and \V{ringFirst150} to \V{ringLast150} at 150~K.
The maximum gradient norm is \V{ringMaxGrad300}.
The largest 300~K ring takes \V{ringLastSec300}~s on \V{ringCpus} AMD EPYC Genoa cores.
The i-PI comparison uses half-polymers mirrored to rings of \V{ipiRings300} beads and fits \(\ln\kappa=L+c_2N^{-2}+c_4N^{-4}\).
We apply the same fit to Newton solves with and without a frozen physical Hessian, evaluating the fluctuation Hessian at every bead.
The single-ring Newton--Krylov calculation uses \V{nkBeads300} beads at 300~K and \V{nkBeads150} at 150~K.
We classify the error relative to the midpoint of the reference interval.
We add its relative half-width to the absolute error for a pass and subtract it for a failure.
An interval that straddles the target gives an indeterminate result.
The ring splits into the two sectors that are even and odd under the reflection of the orbit, each factored by bordered block \(LDL^{\mathsf T}\), with one negative eigenvalue in the even sector and none in the odd one on every ring.
A calculation with central-difference Hessians lies \V{fdShift300} and \V{fdShift150} from these midpoints at 300 and 150~K, \V{fdShiftOverHw300} and \V{fdShiftOverHw150} times its stated half-widths of \V{fdHw300} and \V{fdHw150}.
The reference values in Table~\ref{tab:h2h} are the midpoints of the intervals in Table~\ref{tab:si-ref}.
We chose \(\varepsilon=\V{tol}\) as the smallest power of ten above the relative half-widths of both intervals and that for malonaldehyde (Section~\ref{sec:si-ladder}).
It exceeds the half-width at 150~K by a factor of \V{tolOverHw150} and that at 300~K by \V{tolOverHw300}.
Table~\ref{tab:si-h2h} gives the unrounded factors and times.
An interleaved row gives the median and the type-7 quartiles of its \V{nBlock} times.
The i-PI row gives the median and the type-7 interquartile range of its \V{nIpi} stored times.

The i-PI to spectral time ratios are \V{spd300} at 300~K and \V{spd150} at 150~K, with ranges \V{spdr300} and \V{spdr150} across the quartile intervals.
The spectral run spends \V{det300} on factorization and \V{tail300} on the exterior tail at 300~K.
At both temperatures every spectral run is faster than every run of the two bead extrapolations and i-PI.
Table~\ref{tab:si-mw} compares each method with the spectral times at the same temperature.
\(U\) counts the pairs in which the method is the slower, and \(p\) is the exact two-sided value.
For the methods with \V{nBlock} runs the two timing distributions stay completely disjoint, so \(U\) is \(0\) or \(\V{nBlock}^{2}\) and \(p=2/\V{mw.pDen}=\V{mw.p}\).
For i-PI the same separation against \V{nBlock} spectral times gives \(p=2/\V{mw.pDenIpi}=\V{mw.pIpi}\).

\subsection{Cost of the reference implementation}\label{sec:si-reference-time}

\begin{figure*}[tbp]\centering\includegraphics[width=\textwidth]{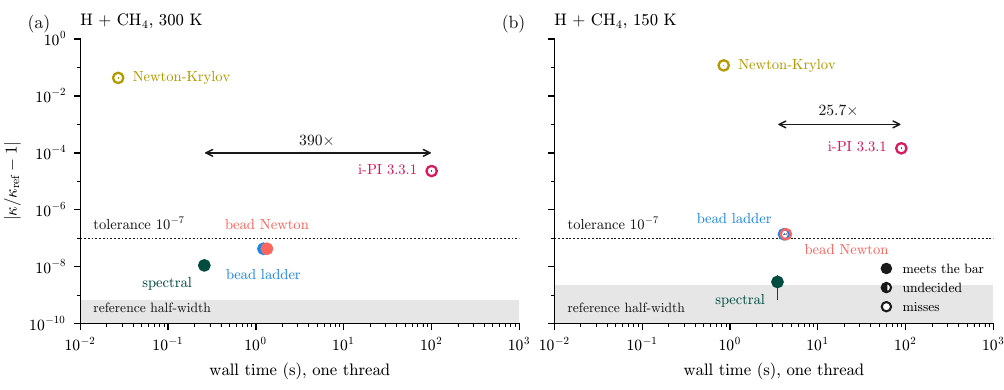}

\caption{Relative error in the H~+~CH\(_4\) tunneling factor versus wall time.
Filled and open markers denote calculations inside and outside the tolerance, respectively.
Half-filled markers indicate that the reference uncertainty straddles the tolerance.
Whiskers show the interquartile range in time and the half-width of the reference interval in error.
Arrows compare the median i-PI and spectral times.}
\label{fig:timing}
\SIalt{Each point compares elapsed time with the error in a methane tunneling factor. The spectral points sit below the target at both temperatures. Horizontal whiskers show the spread of measured times.}
\end{figure*}

Figure~\ref{fig:timing} and Table~\ref{tab:h2h} compare the Python implementation of Algorithm~\MSref{alg:kappa} with the extrapolations and the single-ring Newton--Krylov calculation described above.
For the latter, the error is predominantly that of the finite ring.
Of the two Newton extrapolations, one updates the physical Hessian at every step and the other holds it fixed during the optimization.
The frozen-Hessian calculation takes \V{beadOverSpec300} times as long as the spectral one at 300~K and \V{beadOverSpec150} times as long at 150~K.
The dense factorization in the latter spectral calculation accounts for \V{det150} of the \V{w.spec150} total.

\begin{table*}[t]\centering\footnotesize\setlength{\tabcolsep}{3.5pt}
\begin{tabular}{lrrrrrl}
\toprule
method & \(T\) (K) & time (s) & interval (s) & Hessians & rel.\ error
& target \\
\midrule
\input{tables/h2h.tex} 
\bottomrule
\end{tabular}
\caption{Tunneling factors for H~+~CH\(_4\) on the CBE surface.
The last column compares the relative error, including the reference uncertainty, with \(\varepsilon=\V{tol}\).
The intervals give the interquartile range of the wall time.
Hessian counts are unavailable for i-PI.}
\label{tab:h2h}
\SIalt{Methane calculations are grouped by temperature. The columns compare time, spread across runs, evaluation counts and signed error, followed by whether the calculation meets the stated accuracy target.}
\end{table*}

\begin{table}[htbp]\centering\footnotesize
\begin{tabular}{lrrrl}
\toprule
method & \(T\) (K) & \(U\) & \(p\) & faster \\
\midrule
\input{tables/si-mw.tex} 
\bottomrule
\end{tabular}
\caption{Exact two-sided Mann and Whitney tests of each method against the spectral calculation at the same temperature.
\(U\) counts the pairs in which the method is the slower.
For \V{nBlock} runs against \V{nBlock}, that total is \(\V{nBlock}^{2}\).
For i-PI it is \(\V{nBlock}\times\V{nIpi}\).}
\label{tab:si-mw}
\SIalt{Both temperatures give the same ordering. Newton--Krylov is faster than the spectral run, while the spectral run is faster than the other three calculations in this timing sample.}
\end{table}

\begin{table*}[htbp]\centering\footnotesize
\begin{tabular}{rrrrr}
\toprule
\(T\) (K) & \(\kappa_{\mathrm{low}}\) & \(\kappa_{\mathrm{high}}\)
& midpoint & half-width \\
\midrule
\input{tables/si-ref.tex} 
\bottomrule
\end{tabular}
\caption{Reference factors of H~+~CH\(_4\): the ends of the even-power bracket, its midpoint, and its half-width relative to the midpoint.}
\label{tab:si-ref}
\SIalt{The reference factor increases from about 9.71 to nearly 94,000 when the temperature falls from 300 K to 150 K. The intervals are narrow relative to their midpoints.}
\end{table*}

\begin{table*}[htbp]\centering\footnotesize\setlength{\tabcolsep}{3pt}
\begin{tabular}{lrrrrrr}
\toprule
method & \(T\) (K) & \(\kappa\) & rel.\ error & median (s)
& low (s) & high (s) \\
\midrule
\input{tables/si-h2h.tex} 
\bottomrule
\end{tabular}
\caption{The tunneling factors and times in Table~\ref{tab:h2h} at full precision.
The relative error is against the reference midpoint.
For an interleaved row, low and high are the type-7 quartiles.
For i-PI they are the type-7 quartiles of the stored times.}
\label{tab:si-h2h}
\SIalt{Each row links a numerical result to the work needed to obtain it. The error column measures agreement with the shared reference while the quartiles describe timing variation.}
\end{table*}

\subsection{Temperature dependence of the CBE rate}\label{sec:si-curve}

\begin{figure}[!htbp]\centering\includegraphics[width=\columnwidth]{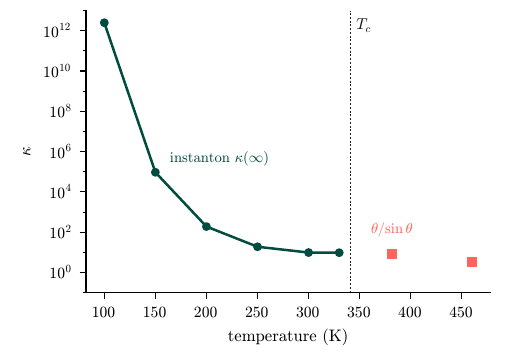}

\caption{The tunneling factor of H~+~CH\(_4\) on this analytic gradient, from \V{cv.Tlo} to \V{cv.Thi}, on a log scale, with \(\theta/\sin\theta\) above the crossover \(T_c=\V{cv.Tc}\) (dotted line).}
\label{fig:kappa}
\SIalt{The methane tunneling factor increases by many orders of magnitude as temperature falls. A vertical line separates the low temperature instanton calculation from the parabolic approximation above crossover.}
\end{figure}

Figure~\ref{fig:kappa} and Table~\ref{tab:curve} follow \(\kappa(\infty)\) from \V{cv.Tlo} to \V{cv.Thi}.
The continuation of Section~\MSref{sec:cont} runs on a ring of \V{cv.Npath} beads and resamples each temperature onto doubled bead numbers.
The whole curve takes \V{cv.wall}, \V{cv.hess} Hessians, and \V{cv.grad} gradients.
Every instanton entry has a relative half-width of at most \V{cv.maxRelHw}.
At 300 and 150~K the curve agrees with the references above to \V{cv.agree300} and \V{cv.agree150}, inside those widths.
The crossover on this surface is \(T_c=\V{cv.Tc}\).
Above it the curve continues as \(\theta/\sin\theta\) at \V{cv.T1} and \V{cv.T2}, where \(\pi-\theta\) is \V{cv.gap1} and \V{cv.gap2}.
The parabolic value at \V{cv.poleT}, where \(\pi-\theta=\V{cv.poleGap}\), is omitted, since eq~\MSref{eq:theta} fails near the crossover.

\begin{table}[!htbp]\centering\footnotesize
\begin{tabular}{rll}
\toprule
\(T\) (K) & branch & \(\kappa\) \\
\midrule
\input{tables/curve.tex} 
\bottomrule
\end{tabular}
\caption{The tunneling factor of H~+~CH\(_4\) on the analytic gradient.
Instanton entries are \(\kappa(\infty)\) from the continuation, with the half-width of the even-power bracket in parentheses.
Above \(T_c\) the entries are \(\theta/\sin\theta\).}
\label{tab:curve}
\SIalt{Each temperature has a tunneling factor and a method. Parenthetic digits report the uncertainty of the extrapolated value below crossover. The parabolic approximation supplies the entries above crossover.}
\end{table}

The rate constants in Section~\MSref{sec:h2h} use rotational symmetry numbers \V{lit.sigmaCH4} for methane and \V{lit.sigmaTS} for the saddle.
We use the spectral factor at 300~K and the extrapolated value from Table~\ref{tab:curve} at 250~K.
The 300~K rate is \V{lit.ratioFly} times the on-the-fly instanton result of Beyer \emph{et al.}~\cite{beyer2016}
The magnitude of the imaginary frequency from the CBE gradient is \V{lit.nuSaddle}.
Using their value of \V{lit.nuBeyer} for this surface gives \(T_c=\V{lit.TcScaled}\).

\subsection{Eckart transmission and double-well splittings}\label{sec:si-lit}

Table~\ref{tab:lit} compares the Eckart tunneling factors and isotope effects with the results of Karandashev \emph{et al.}~\cite{karandashev2017}
All values agree to the published precision and differ from the analytic results by at most \V{lit.relExactMax} in relative terms.
For the quartic double well the splittings agree to the precision quoted by Richardson and Althorpe~\cite{richardson2011,richardson2018} and differ from the instanton result with the analytic kink ratio by at most \V{lit.dwRelMax}.

\begin{table*}[t]\centering\scriptsize\setlength{\tabcolsep}{3pt}
\begin{tabular}{lrrrrl}
\toprule
system & published & ours & rel.\ to published & rel.\ to exact
& our time \\
\midrule
\input{tables/lit.tex} 
\bottomrule
\end{tabular}
\caption{Literature reproductions.
Eckart values are from Table~II of Karandashev et~al., with \(\beta_c=\beta_c(\mathrm{H})\), and double-well values from Table~IV of Richardson's review.
The exact Eckart factor is eq~\MSref{eq:eckart-kappa}, and the exact splitting is the instanton formula with the kink ratio \(\Phi^2=1/(12\omega^2)\) at the well frequency \(\omega\).
The Eckart time includes evaluation of the kinetic isotope effect.}
\label{tab:lit}
\SIalt{Rows compare calculated results with published values and analytic instanton expressions for an Eckart barrier and a double well. The timing column reports the cost of reproducing each comparison.}
\end{table*}

\subsection{Matched work and derivative conventions}\label{sec:si-work}

At fixed \(N=\V{ipiOffsetN300}\) the i-PI result differs from the independent ring by \V{ipiOffset300} at 300~K and \V{ipiOffset150} at 150~K.
The frozen-Hessian rings agree with their references at the same size to \V{beadLevelDev300} and \V{beadLevelDev150}, respectively.
Rebuilding the physical Hessian in Newton's method requires \V{newtonHessOverSpec300} and \V{newtonHessOverSpec150} times as many Hessians as the spectral solver.

The released crate forms \(\beta=1/(k_{\mathrm{B}}T)\) with the CODATA~2018 Boltzmann constant, whereas the reference uses the i-PI constant, a relative difference of \V{comp.kbShift}; the Rust arm of Table~\MSref{tab:competitors-main} is therefore run at the temperature that reproduces the reference \(\beta\).
At the nominal temperature the same release deviates by \V{comp.cbe300.rustNominalErr} at 300~K and \V{comp.cbe150.rustNominalErr} at 150~K, which is the effect of that difference in \(\beta\) alone (record \texttt{data/records/rust-\allowbreak cbe-\allowbreak matched-\allowbreak beta.json}).

Loosening the target of the compiled solver to the error the ladder reaches does not change this ordering (\texttt{benchmarks/\allowbreak elja/\allowbreak matched\_\allowbreak error\_\allowbreak profile.txt}): at 300~K a target of \V{comp.cbe300.matchedTarget} gives an error of \V{comp.cbe300.matchedErr} for \V{comp.cbe300.matchedGrads} gradient equivalents, and at 150~K a target of \V{comp.cbe150.matchedTarget} gives \V{comp.cbe150.matchedErr} for \V{comp.cbe150.matchedGrads}, or \V{comp.cbe150.matchedInterpGrads} with the Hill interpolation described below, \(\V{comp.cbe150.matchedOverLadder}\) times the calls of the ladder.
The 150~K count falls by only \V{comp.cbe150.matchedDropPct}\% between the default target and that one, so the extra calls are not the price of the tighter tolerance, and an error of \V{comp.cbe150.looseErr} still costs \V{comp.cbe150.looseInterpGrads}.

The same release can also measure the fluctuation Hessians on nested coarser grids and interpolate them in the cosine basis of the orbit, a switch that is off by default: the compiled counts then fall to \V{comp.cbe300.interpGrads} and \V{comp.cbe150.interpGrads} gradient equivalents (\V{comp.cbe300.interpSavedPct}\% and \V{comp.cbe150.interpSavedPct}\% fewer), below the band at both temperatures, with \(\ln\kappa\) unchanged to the digits recorded (errors \V{comp.cbe300.interpErr} and \V{comp.cbe150.interpErr}; \texttt{benchmarks/\allowbreak elja/\allowbreak hill\_\allowbreak interpolation\_\allowbreak profile.txt}).
On this analytic surface the extra determinant evaluations of the switch outweigh the calls saved at 150~K, where the solve takes \V{comp.cbe150.interpSec}~s instead of \V{comp.cbe150.interpBaseSec}~s.
In \texttt{jcp-\allowbreak 2026.3} we combine curvature interpolation with prediction in \(\sqrt{\beta-\beta_c}\), secant updates of the orbit Jacobian and reuse of the Newton Hessians on a common grid during refinement.
The convergence test still uses the residual on the current orbit.
We measured ten combinations of the four options at 100, 150, 200 and 300~K, with three repeats on one Intel Xeon Gold 6248R core using Rust 1.95.0.
At 150~K, enabling all four options in this release reduces the count from \V{comp.cbe150.carryDefaultGrads} to \V{comp.cbe150.carryGrads} gradient equivalents.
The latter is \V{comp.cbe150.carryBelowLadderPct}\% below three-ring i-PI extrapolation, with a relative error of \(\V{comp.cbe150.carryErr}\) in \(\kappa\).
The median time is \V{comp.cbe150.carrySec}~s (\texttt{benchmarks/\allowbreak elja/\allowbreak call\_\allowbreak carry\_\allowbreak profile.txt}).

\subsection{Sensitivity to the final orbit and to the bead reference}\label{sec:si-precision}

At a stationary path the first variation of the action vanishes.
The curvature matrix on that path generally has a nonzero first variation.
An orbit accurate enough for the action can therefore give a visible error in the fluctuation factor.
Table~\ref{tab:si-solver} separates that effect from a change of predictor.

The rate calculation in \texttt{jcp-\allowbreak 2026.2} allows ten times the action tolerance on intermediate continuation steps.
On the final retained basis it requires the projected Galerkin residual to fall below one hundredth of the residual target for the action.
The continued orbit first uses a Newton chord step with curvatures on \(K\) intervals.
The residual is always evaluated on \(2K\) intervals.
A singular coarse factor, rejection of the proposed step or a reduction by less than a factor of two returns the solve to the fine curvature grid.
An available residual is reused only at the same coefficients.
The tangent, index and Hessians used for the determinant refer to the refined orbit.
No Hessian interpolation is used in this table.

\begin{table*}[htbp]\centering\footnotesize\setlength{\tabcolsep}{3.5pt}
\begin{tabular}{crlrrrrrr}
\toprule
release & \(T\) (K) & predictor & \(G\) & \(P\) & \(G+2P\) & \(\delta\) & \(D\) & estimate \\
\midrule
\input{tables/si-solver.tex} 
\bottomrule
\end{tabular}
\caption{H~+~CH\(_4\) on the CBE surface. Releases 1 and 2 denote \texttt{jcp-\allowbreak 2026.1} and \texttt{jcp-\allowbreak 2026.2}.
The predictor advances odd cosine coefficients along a tangent in \(\beta\) (linear) or \(\sqrt{\beta-\beta_c}\) (root).
Each Hessian--vector product \(P\) costs two gradients \(G\).
The signed difference \(\delta=\kappa/\kappa_{\rm mid}-1\) uses the midpoint of Table~\ref{tab:si-ref} at 300 and 150~K and the matched, tighter calculation at 100~K.
\(D\) is the largest absolute relative difference over all tested reference endpoints.
The last column is the solver's estimate for the log factor.
The counts and factors at the printed precision agree in three runs of each configuration.}
\label{tab:si-solver}
\SIalt{At 150 K the square-root predictor reduces the work in both releases. Only the refined orbit keeps its error below the requested tolerance. At 100 K the refined calculation also uses fewer gradients with this predictor.}
\end{table*}

For each of 300, 150 and 100~K we double the bead count from 64, 128 and 256, respectively, through \num{16384}.
All rings use the reference inverse temperature.
Two ladders start with the spectral orbit computed at that same inverse temperature and request gradient thresholds of \(10^{-10}\) and \(10^{-12}\).
A third uses the tighter request with a seed obtained at the nominal Kelvin value, so only the initial orbit changes.
Finite precision in the spring forces can stall the iteration above the requested threshold.
Every measured residual is at most \(10^{-10}\).
The even and odd sectors retain one and zero negative eigenvalues throughout the nine ladders.

At 300~K the \num{8192}-bead seed needs \V{precision.loose300.steps} Newton steps under the looser request and \V{precision.matched300.steps} under the tighter one.
The relative shift of the extrapolated midpoint from Table~\ref{tab:si-ref} changes from \V{precision.loose300.shift} to \V{precision.matched300.shift}.
At 100~K the matched, tighter calculation gives \(\kappa_{\rm mid}=\V{precision.matched100.mid}\) with a relative half-width of \V{precision.matched100.width}.
Changing the seed shifts the midpoint by \V{precision.nominal100.shift}.
The half-width measures the tail of a single ladder under a contraction assumption.
Neither it nor \(D\) is a rigorous bound on the continuum limit.
The archived switch table also includes the runs with Hill interpolation.

\section{Malonaldehyde bead sequence}\label{sec:si-ladder}

The reference for Section~\MSref{sec:malo} uses analytic GFN2-xTB Hessians on rings from \(N=\V{ml.Nlo}\) to \V{ml.Nhi} at 100~K.
The ratio interval \([\V{ml.ratioLo},\V{ml.ratioHi}]\) of Section~\MSref{sec:cont} gives a relative half-width of \V{ml.relHw} in \(\kappa(\infty)\).
From \(N=\V{ml.phaseFrom}\) upward the magnitude of the phase eigenvalue is at most \V{ml.phaseMax}.
The rings and the spectral run share one surface: dxtb~0.4.0 with the full self-consistent field and the libcint integrals, simple mixing with damping 0.3, self-consistency stops of \(10^{-11}\) on the energy and on the density, and at most 300 cycles.
Each ring in Table~\ref{tab:si-ladder} has six independent Eckart vectors and one negative mode after projection.
We require the magnitude of the phase eigenvalue to be less than \(10^{-9}\) in atomic units and less than \(10^{-3}\) times the lowest positive vibrational eigenvalue.
The bounds on the projected zero-mode residual and the mass-weighted gradient are \(10^{-9}\) and \(\varepsilon/2\), respectively.
The columns are the mass-weighted gradient, the phase eigenvalue, its ratio to the next vibrational eigenvalue, the factor, and the number of negative modes outside the removed zero modes.
For four rings we also bound the phase eigenvalue by Temple's inequality~\cite{temple1928} (Table~\ref{tab:si-temple}).
Let \(\mu\) be the Rayleigh quotient of the normalized phase vector in 50-digit arithmetic and \(\sigma\) the norm of its residual.
When the window \((-\delta,\delta)\) contains \(\mu\) and exactly one eigenvalue \(\lambda\), that eigenvalue satisfies
\begin{equation}
\mu-\frac{\sigma^{2}}{\delta-\mu}\le\lambda\le
\mu+\frac{\sigma^{2}}{\delta+\mu}.
\label{eq:si-temple}
\end{equation}
A Sylvester inertia count at \(-\delta\) and at \(+\delta\) confirms that the window contains one eigenvalue.
Three identities behind the phase prefactor hold exactly in symbolic arithmetic: the total-derivative identity for the bond-tangent coefficient, the central second difference through order \(h^{4}\), and the discrete bond identity on a stationary ring.

The saddle enters every ring through the sinh sum of eq~\MSref{eq:kappa}.
An independent evaluation of the \(N=96\) ring with the stored saddle Hessian reproduces its factor to \V{ml.relClosed}.
The stored saddle Hessian differs from the analytic Hessian of its geometry on this surface.
The analytic Hessian rebuilt there differs from it by up to \V{ml.saddleDiff} of its largest element, while the stored minimum Hessian matches its rebuild to \V{ml.minDiff}.
The rebuilt saddle Hessian moves the sinh sum by \V{ml.sinhShift}, and with it \(\ln\kappa\) of every ring and of the spectral orbit alike.
The spectral run of Section~\MSref{sec:malo} therefore takes the stored saddle Hessian, so that the factor and the enclosure share the saddle.
With it the spectral factor is \(\kappa=\V{ml.kappaFull}\), and the midpoint of the enclosure is \V{ml.kinfMid}.

Table~\ref{tab:si-lu} compares two factorizations of the bordered ring Hessian on the rings that enter the enclosure, \(N=\V{ml.rungLo}\) to \V{ml.rungHi}: the block \(\mathrm{LDL}^{\mathsf T}\) of the bead code and symmetric-mode SuperLU.
Their log-determinants agree to \V{ml.luMax} in both sectors, and their signs agree.

\begin{table*}[htbp]\centering\footnotesize\setlength{\tabcolsep}{4pt}
\begin{tabular}{rrrrrrl}
\toprule
\(N\) & \(\|M^{-1/2}g\|_\infty\) & \(\lambda_{\mathrm{phase}}\)
& gap ratio & \(\kappa\) & \(n_{\mathrm{neg}}\) & certified \\
\midrule
\input{tables/si-ladder.tex} 
\bottomrule
\end{tabular}
\caption{GFN2-xTB rings of malonaldehyde at 100~K with analytic Hessians.
The gap ratio is the phase eigenvalue over the next vibrational eigenvalue, and \(n_{\mathrm{neg}}\) counts the negative modes outside the removed zero modes.}
\label{tab:si-ladder}
\SIalt{The factor falls from over 4000 at 64 beads toward 726 as the spacing shrinks. The negative direction count stays at one on the tabulated rings.}
\end{table*}

\begin{table}[htbp]\centering\footnotesize
\begin{tabular}{rrr}
\toprule
\(N\) & \(\delta\) & \(\lambda_{\mathrm{phase}}\) \\
\midrule
\input{tables/si-temple.tex} 
\bottomrule
\end{tabular}
\caption{Temple intervals of eq~\eqref{eq:si-temple} for the phase eigenvalue, as midpoint and half-width in the compact form, with the window half-width \(\delta\) of each ring.}
\label{tab:si-temple}
\SIalt{The interval locates the small eigenvalue associated with displacement along the orbit. On the finest ring its midpoint is about one part in a hundred quadrillion.}
\end{table}

\begin{table}[htbp]\centering\footnotesize
\begin{tabular}{rrrl}
\toprule
\(N\) & even sector & odd sector & signs agree \\
\midrule
\input{tables/si-lu.tex} 
\bottomrule
\end{tabular}
\caption{Bordered log-determinant of the rings in the enclosure, block \(\mathrm{LDL}^{\mathsf T}\) minus SuperLU, and whether the signs agree in the even and the odd sector.}
\label{tab:si-lu}
\SIalt{The two independent factorizations give closely spaced log determinants. The columns on the right test their signs separately, so a change of sign cannot hide in an absolute value.}
\end{table}

\section{Midpoint bead}\label{sec:si-mid}

Section~\MSref{sec:malo} traces the defect of a central-difference Hessian to one bead, and Table~\ref{tab:si-mid} isolates it.
Only the Hessian block of the bead at \(\theta=\pi/2\), the midpoint of the orbit, is replaced by the xtb central difference, at the steps \V{ml.midStep5} and \V{ml.midStep6}.
The phase vector places the weight \(w_{\mathrm{mid}}\) on that bead, and \(Nw_{\mathrm{mid}}\) approaches a constant as the mode spreads over all \(N\) beads.
The defect \(e_{\mathrm{mid}}\) is the Rayleigh quotient of the difference between the two blocks along the phase vector at that bead, remaining invariant with \(N\).
To first order the phase eigenvalue \(\lambda\) moves by \(w_{\mathrm{mid}}e_{\mathrm{mid}}\), and the second-order term falls as \(N^{-2}\), so \(N\lambda\) tends to \(Nw_{\mathrm{mid}}e_{\mathrm{mid}}\).
A defect in one bead therefore moves the phase eigenvalue at order \(1/N\), and through it adds a second series in \(1/N\) to \(\ln\kappa\).
At the step \V{ml.midStep6}, \(e_{\mathrm{mid}}=\V{ml.mid6e}\) at \(N=\V{ml.Nhi}\).

\begin{table}[htbp]\centering\footnotesize
\begin{tabular}{rrrrr}
\toprule
& & \multicolumn{2}{c}{\(h=\V{ml.midStep5}\)}
& \(h=\V{ml.midStep6}\) \\
\cmidrule(lr){3-4}\cmidrule(l){5-5}
\(N\) & \(Nw_{\mathrm{mid}}\) & \(e_{\mathrm{mid}}\) & \(N\lambda\)
& \(N\lambda\) \\
\midrule
\input{tables/si-mid.tex} 
\bottomrule
\end{tabular}
\caption{Analytic-Hessian rings with only the midpoint block replaced by the xtb central difference at the step \(h\).}
\label{tab:si-mid}
\SIalt{Changing the midpoint curvature alone displaces the result even at fine bead counts. The last column stays near ten parts per million in magnitude over the displayed range.}
\end{table}

\section{Surrogate orbit search}\label{sec:si-gp}

One deposited process searches the malonaldehyde orbit on GFN2-xTB at 100~K on one core.
Both searches climb the cosine ladder \(K=\V{gp.Klist}\).
The direct search builds every Newton Jacobian from central-difference Hessians of \V{gp.per} gradients each, two for each of the \V{gp.coords} Cartesian coordinates of the \V{gp.atoms} atoms.
In the surrogate search we differentiate a GP fitted to the gradient to obtain the Newton Jacobian~\cite{goswami2025,goswami2026pcau}.
We retain the true gradient on the right-hand side and accept a step only if it reduces the true residual.

Through \(K=\V{gp.Kfinal}\) the direct search used \V{gp.dirGrad} gradients and \V{gp.dirHess} Hessians, \V{gp.dirTotal} gradient evaluations in all.
The surrogate search used \V{gp.search} gradients and \V{gp.searchHess} Hessians.
The direct search thus required \V{gp.ratio} times as many gradient evaluations.
These counts exclude the subsequent evaluation of the fluctuation determinant.
At \(K=\V{gp.Kfinal}\) the true residuals are \V{gp.resGP} on the surrogate orbit and \V{gp.resDir} on the direct one.
Their phase integrals agree to \V{gp.bRel} and their factors on the same \(n_q=\V{gp.nqHi}\) grid agree to \V{gp.pathRel}.

The two searches can share a discretization error.
From \(K=\V{gp.Kprev}\) to \(K=\V{gp.Kfinal}\) the phase integral changes by \V{gp.bMove}, yet the direct factor changes by \V{gp.kappaChange}.
The sample count changes from \V{gp.nqLo} to \V{gp.nqHi} in the same step, so this comparison cannot separate orbit and determinant errors.
The search record contains no refinement in \(n_q\) at fixed \(K\).

The factor in Section~\MSref{sec:malo} comes from an independent calculation with the stored saddle Hessian, \(n_q=\V{set.nq100}\) and \(J=\V{ml.J}\), checked against the bead sequence.
The surrogate diagnostic is \V{gp.relativePct}\% larger.
Its log factor differs by \V{gp.logGap}.
Subtracting the recorded differences in the raw log determinant contribution, the phase term and the negative action leaves \V{gp.remainder} unaccounted for.
The search record does not resolve the rotational and saddle contributions separately.
We therefore use this comparison only to assess the orbit search and its cost.

A GFN2-xTB gradient is cheap.
The search spends its effort on the joint Gram matrix of the gradient model, of side \(n(1+\V{gp.coords})\) for \(n\) training geometries, and that matrix is factored at every trial length scale.
The last stage has \(n=\V{gp.nTrain}\) training geometries.

\section{Matched timings}\label{sec:si-matched}

\begin{figure*}[t]\centering\includegraphics[width=0.6\textwidth]{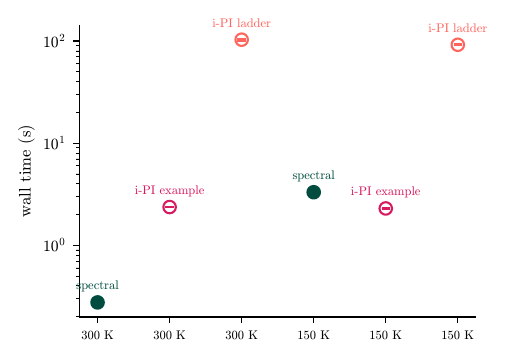}
\caption{Median wall time on H~+~CH\(_4\).
Whiskers are the type-7 quartiles.
Filled markers meet the \(10^{-7}\) bar.}
\label{fig:si-matched}
\SIalt{Time increases from 300 K to 150 K for the spectral calculation. Filled markers distinguish the runs that reach the accuracy target from other timed optimizations.}
\end{figure*}

Six fresh processes of each calculation ran serially on one thread, in one shuffled schedule, on the hardware line x86\_64, nproc 8, Intel(R) Xeon(R) Processor.
One threshold applies to every code and every system: a relative error of \(10^{-7}\) on the tunneling factor.
The reference is independent of the run being timed.
On H~+~CH\(_4\) it is the bead reference of Section~\MSref{sec:h2h}, the bracket of Table~\ref{tab:si-ref}: \V{mh.ref300.k} at 300~K and \V{mh.ref150.k} at 150~K, with relative half-widths \V{mh.ref300.hw} and \V{mh.ref150.hw}.
A calculation meets the threshold when its relative error against that midpoint plus that half-width is at most \(10^{-7}\), the rule of Section~\MSref{sec:h2h}.
The timing runs stored their factors together with an error against a second estimate, the even-power extrapolation, in \(1/N^{2}\) and \(1/N^{4}\), of the three finest levels of the frozen-Hessian bead ladder: full bead counts 256, 512, and 1024 at 300~K, and 512, 1024, and 2048 at 150~K.
That extrapolation is \V{mh.ext300.k} at 300~K and \V{mh.ext150.k} at 150~K, \V{mh.ext300.dev} and \V{mh.ext150.dev} from the reference midpoints, or \V{mh.ext300.hws} and \V{mh.ext150.hws} half-widths.
It uses the levels of a ladder that the comparison itself scores, and it has no bracket, so it is kept only as that check; every relative error in this section is recomputed from the stored factor against the bead reference.
On the Eckart barrier the reference is the closed form.
On the double well the reference is the instanton splitting of the exact kink.
Convergence of an optimizer is counted apart from that threshold, so a bead run can converge and still carry a discretization error.
Table~\ref{tab:si-matched} gives the converged count, the count inside the threshold, the median wall time, the PES energy count, the force count, the Hessian count, the factor, and the relative error.
Figure~\ref{fig:si-matched} shows the median wall times on H~+~CH\(_4\).

The spectral factor meets the threshold at 300~K and at 150~K.
The relative errors are \V{mh.s300.rel} and \V{mh.s150.rel}, and the median wall times are \V{mh.s300.t} and \V{mh.s150.t}.
At 300~K the spectral count is \V{mh.s300.e} energies, \V{mh.s300.g} gradients, and \V{mh.s300.h} Hessians.
The manuscript i-PI ladder converges at both temperatures.
Its discretization errors are \V{mh.m300.rel} at 300~K and \V{mh.m150.rel} at 150~K, outside \(10^{-7}\), and its median wall times are \V{mh.m300.t} and \V{mh.m150.t}.
At 300~K that ladder records \V{mh.m300.e} energies, \V{mh.m300.g} forces, and \V{mh.m300.h} final Hessians.
The documented i-PI example is the Vanilla optimization input of i-PI 3.3.1: a half polymer of 20 beads, nichols optimization, Powell Hessian updates, poly projection, delta 0.1, largest step 0.3, energy tolerance \(5\times 10^{-6}\), force tolerance \(5\times 10^{-6}\), position tolerance \(10^{-3}\), and at most 20 steps.
The six 300~K runs use that input from the saddle.
Each one converges.
The factor is \V{mh.d300.k}, and the discretization error against the bead reference is \V{mh.d300.rel}, outside \(10^{-7}\).
The six 150~K runs use the same input.
The log of the last step, step 19, records an energy difference \(4.94\times 10^{-3}\), a maximum force component \(9.21\times 10^{-2}\), and a maximum step component \(9.81\times 10^{-2}\).
Those three numbers miss the documented tolerances, the run then exits cleanly, and no factor is recorded.
The manuscript ladder is a second protocol: half polymers of 32, 64, and 128 beads, energy tolerance \(10^{-8}\), force tolerance \(10^{-6}\), position tolerance \(10^{-5}\), and at most 100 steps.
It is tighter than the documented example, and it does converge.

i-PI on the Eckart barrier uses the documented one-dimensional rate input: 32 beads, nichols optimization, Powell updates, energy tolerance \(5\times 10^{-6}\), force tolerance \(5\times 10^{-6}\), position tolerance \(10^{-3}\), delta 0.1, largest step 0.05, and at most 100 steps.
The potential and the mass are those of the spectral Eckart check.
i-PI on the double well uses the documented splitting input: 32 beads, nichols optimization, energy tolerance \(10^{-5}\), force tolerance \(10^{-4}\), position tolerance \(3\times 10^{-3}\), delta 0.5, largest step 0.3, and at most 200 steps.
Both sets of runs converge.
Their relative errors are the discretization errors of those bead counts, and the table records them.

The spectral Eckart check meets the threshold at \(\beta/\beta_c=2\), 4, and 8.
The spectral double-well check meets the threshold at each of the four well depths.
Malonaldehyde at 100~K uses the same spectral procedure on GFN2-xTB, six serial processes, with the bead reference of Section~\MSref{sec:malo} as the reference.
The median wall time is \V{mh.malo.t}, the relative error is \V{mh.malo.rel}, and one run records \V{mh.malo.e} energies and \V{mh.malo.h} Hessians.
All six runs give the factor \V{mh.malo.k}, which differs from the factor \V{ml.kappa} of Section~\MSref{sec:malo}, a separate run, by \V{mh.malo.vsMain}, inside the reference half-width \V{ml.relHw}.

The wall times of this section come from this one shuffled schedule.
The times in Section~\MSref{sec:h2h} come from the first block in Section~\ref{sec:si-protocol}, which is a separate set of runs, so the ratios of the medians of Table~\ref{tab:si-matched} need not fall inside the intervals printed in the manuscript.

\begin{table}[t]\centering\scriptsize\setlength{\tabcolsep}{2pt}
\resizebox{\linewidth}{!}{%
\begin{tabular}{llrrlrrrrl}
\toprule
system & code & converged & bar & wall (s) & energy & force & Hessian & factor & rel \\
\midrule
\input{tables/si-matched.tex} 
\bottomrule
\end{tabular}}
\caption{Head to head results.
Converged counts optimizations that met the tolerances of that code.
Bar counts runs inside the shared \(10^{-7}\) threshold.
Wall times are medians of six runs.
Type-7 quartiles and the action are in \texttt{data/csv/h2h-\allowbreak matched.csv}.
The absolute-rate column uses the bimolecular H~+~CH\(_4\)
transition-state prefactor. The malonaldehyde row reports its dimensionless
tunneling factor.
The Polyrate factor is the SCT transmission coefficient on H~+~CH\(_4\).}
\label{tab:si-matched}
\SIalt{Several paths meet their own optimization criteria yet miss the shared accuracy target. The two counts separate successful optimization from agreement with the reference tunneling factor.}
\end{table}

\section{Molecular hydrogen elimination from ammonia borane}\label{sec:si-borane}

The calculations in Section~\MSref{sec:borane} use a common surface for all four methods (Figure~\MSref{fig:borane-rates}).
The gas-phase reaction is \(\mathrm{H_3BNH_3}\rightarrow\mathrm{H_2BNH_2}+\mathrm{H_2}\), in which one hydrogen from a B--H bond and one from an N--H bond form the departing molecule.
We compared absolute rates on the reconstructed ammonia-borane surface with the markers in Fig.~4 of Ref.~\onlinecite{asgeirsson2018} (Figure~\MSref{fig:borane-rates}), interpolating \(\log_{10}(k/\mathrm{s}^{-1})\) linearly in inverse temperature within each reference curve.
On the common surface the largest multiplicative difference between the line-integral and i-PI rates was \V{borane.li.ipi.percent}\%.
Across the \V{borane.li.paper.count} temperatures bracketed by the published markers, the line-integral rates exceeded the published rates by factors of \V{borane.li.paper.low} to \V{borane.li.paper.high}.
Changing the prefactor and activation energy by constants adds a straight line to the log rate as a function of inverse temperature; half the largest deviation from the line joining the endpoint discrepancies gives a lower bound on the maximum residual for any such correction, corresponding here to a factor of \V{borane.li.paper.affineBound}.
As a check on the digitization, we read the \V{borane.thesis.markers} rate markers in Fig.~4.21 of Ref.~\onlinecite{asgeirsson2021thesis}; the largest difference between corresponding markers in the two readings was \V{borane.thesis.maxGap} decades.
Because the ten-image LI band and its interpolated ring satisfy different stationarity conditions, we evaluated the finite-bead force on each of the \V{borane.ring.count} interpolated rings directly from the stored Cartesian gradients and imaginary-time period without additional electronic calculations.
The largest absolute Cartesian force component on each ring ranged from \V{borane.ring.min} to \V{borane.ring.max}~eV/\AA{}, showing that rate agreement with i-PI coexists with a measurable force residual on the LI rings.

To check the standalone LI-NEB implementation, we restarted from the ten-image band at 0.10~eV below the saddle and reused the ten stored image Hessians.
Recomputing the imaginary-time period and evaluating gradients on the resulting 240-bead orbit gave \(\log_{10}(k/\mathrm{s}^{-1})=\V{borane.fixed.rate}\) at \V{borane.fixed.temperature}~K against the archived \V{borane.fixed.referenceRate} at \V{borane.fixed.referenceTemperature}~K, with one negative mode in each fluctuation operator.
The restart used \V{borane.fixed.electronic} fresh electronic calculations for \V{borane.fixed.requests} geometry requests, excluding path search and construction of the stored Hessians.

An independent calculation started from the minimum-energy path with an empty cache at 0.05~eV below the saddle, yielding \(\log_{10}(k/\mathrm{s}^{-1})=\V{borane.mep.logRate}\) at \V{borane.mep.temperature}~K (above the warmest published rate marker).
Optimization accounted for \V{borane.mep.optimization} of \V{borane.mep.requests} geometry requests including seed preparation and the rate calculation, requiring \V{borane.mep.fresh} fresh electronic gradients.
Table~\ref{tab:borane-continuation} gives the rate and cost of continuing this path to successively lower energies.
Across the ladder, \V{borane.continuation.requests} geometry requests required \V{borane.continuation.fresh} electronic energy and gradient evaluations (\V{borane.continuation.minFresh} to \V{borane.continuation.maxFresh} per energy, excluding shared reactant and saddle calculations).
At the initial band temperature (\V{borane.mep.temperature}~K), independent 32- and 64-bead i-PI paths differed from the LI rate by \V{borane.exact.iPI32}\% and \V{borane.exact.iPI64}\%, and extrapolating the i-PI log rate linearly in \(P^{-2}\) reduced the difference to \V{borane.exact.iPIextrapolated}\% with no temperature interpolation.
At the same temperature, DL-FIND~\cite{kaestner2009dlfind} optimized 16 half-path images (32 beads) and gave \(\V{borane.dlfind.rate}\times 10^{-11}\,\mathrm{s}^{-1}\) (\V{borane.dlfind.gap}\% above 32-bead i-PI); doubling to 32 half-path images (64 beads) gave \(\V{borane.dlfind.fineRate}\times 10^{-11}\,\mathrm{s}^{-1}\) (\V{borane.dlfind.fineGap}\% above 64-bead i-PI, with the 240-bead LI rate \V{borane.dlfind.liGap}\% higher).
Repeating the 64-bead i-PI search with identical starting path, initial Hessian, and tolerances showed that Lanczos and Newton--Raphson rates exceeded the Nichols rate by \V{borane.ipi.lanczosGap}\% and \V{borane.ipi.newtonGap}\%, with maximum independently measured force residual \V{borane.ipi.maxForce}~eV/\AA{}.

At the native restart temperature (\V{borane.restart.temperature}~K), the 240-bead LI rate exceeded independently optimized 64- and 128-bead i-PI rates by \V{borane.restart.gap64}\% and \V{borane.restart.gap128}\% (doubling i-PI beads raised its rate by \V{borane.restart.refinement}\%), while both i-PI orbits satisfied discrete-ring and Fourier force criteria.
The LI restart requested \V{borane.restart.requests} geometries (\V{borane.restart.computed} ORCA evaluations and \V{borane.restart.served} cache hits from \texttt{rgpot}): \V{borane.restart.seed} for the seed, \V{borane.restart.pathPrep} for path preparation, \V{borane.restart.optimization} for band optimization, \V{borane.restart.dynamics} for dynamics, \V{borane.restart.quadrature} for quadrature, \V{borane.restart.displacements} displaced-image gradients for Hessians, \V{borane.restart.orbit} bead gradients, and \V{borane.restart.output} for output.
The \V{borane.restart.calibration} calibration calls of the inherited cache are not counted.

At the cold endpoint (\V{borane.cold.temperature}~K), independent i-PI optimizations with 32, 64, and 128 beads gave relative differences \(100(k_{\mathrm{LI}}/k_{\mathrm{iPI}}-1)\) of \V{borane.cold.fine}\% (64 beads), \V{borane.cold.finest}\% (128 beads), and \V{borane.cold.limit}\% (\(P^{-2}\) extrapolant).
An independent 64-bead DL-FIND calculation (32 half-path images) gave \(\V{borane.cold.dlfindRate}\times 10^{-18}\,\mathrm{s}^{-1}\) (\V{borane.cold.dlfindGap}\% above 64-bead i-PI, with LI \V{borane.cold.liBelow}\% below DL-FIND), using \V{borane.cold.orbitGradients} electronic gradients for the orbit search and \V{borane.cold.rateGradients} for the rate evaluation (\V{borane.cold.dlfindTotal} total).

At \V{borane.surfaces.temperature}~K, evaluating the same \V{borane.surfaces.geometries} distinct i-PI geometries with PySCF~\cite{sun2020pyscf} and conventional-exchange ORCA~\cite{neese2020orca} yielded maximum discrete-ring residuals of \V{borane.surfaces.PySCF.ring_polymer}~eV/\AA{} (PySCF) and \V{borane.surfaces.ORCA.ring_polymer}~eV/\AA{} (ORCA), and Fourier differentiation residuals of \V{borane.surfaces.PySCF.spectral} and \V{borane.surfaces.ORCA.spectral}~eV/\AA{} (only the latter exceeding \V{borane.surfaces.tolerance}~eV/\AA{}).
Replaying the ORCA geometries through the \texttt{rgpot} interface~\cite{goswami2026rgpot} shifted energies by at most \V{borane.orcaReplay.energy}~eV and Cartesian gradient components by at most \V{borane.orcaReplay.gradient}~eV/\AA{}.
Across the \V{borane.cross.count} i-PI temperatures between \V{borane.cross.lowT} and \V{borane.cross.highT}~K, linear inverse-temperature interpolation of the native LI log rate stayed within \V{borane.cross.finite}\% of 64-bead i-PI and \V{borane.cross.limit}\% of the 32/64-bead \(P^{-2}\) extrapolant. Relative to the finite 64-bead i-PI rate at each temperature, the largest absolute percentage differences were \V{borane.cross.uniform}\% for the uniform grid (\V{borane.cross.uniformCount} rates) and \V{borane.cross.chirped}\% for the chirped grid (\V{borane.cross.chirpedCount} returned rates).
Across all \V{borane.continuation.checked} native LI energies, maximum discrete-ring force components ranged from \V{borane.continuation.minMaxForce} to \V{borane.continuation.maxMaxForce}~eV/\AA{}, peaking at the first turning bead on \V{borane.continuation.firstTurn} rings and at the opposite turning bead on \V{borane.continuation.secondTurn} rings.

\begin{table*}[htbp]\centering\scriptsize
\begin{tabular}{rrrrrrrrr}
\toprule
Depth (eV) & \(T\) (K) & \(\log_{10}(k/\mathrm{s}^{-1})\) & Opt. & Rate & Total & Cached & Coalesced & Fresh \\
\midrule
\input{tables/borane-continuation.tex} 
\bottomrule
\end{tabular}
\caption{Ammonia borane LI-NEB energy ladder.
The first band starts from the minimum-energy path, and each subsequent band starts from the preceding optimized path.
Depth is measured below the saddle.
Opt.\ counts band-optimization requests and Rate counts requests for the rate calculation; Total also includes seed preparation, path preparation, dynamics, and quadrature.
Each request is served from cache (Cached), combined with an identical pending evaluation (Coalesced), or evaluated freshly (Fresh).
Dashes mark the first band where the ledger does not separate cache hits from coalesced requests.}
\label{tab:borane-continuation}
\SIalt{Moving down the energy ladder gives a sequence of paths at different measured temperatures. The final row corresponds to about 209 K and a much smaller rate than the first.}
\end{table*}

For the LI-NEB comparison we started the direct and \texttt{GPRidge}-assisted searches~\cite{goswami2026gpridge,goswamiGPRidgeReproductionArchive} from the same path at the same target energy (Table~\ref{tab:si-borane-li-search}).
The GP-assisted search converged in fewer optimizer iterations, yet required slightly more path-preparation geometry requests, using \V{borane.search.extra} more electronic calculations overall (excluding \V{borane.search.predictions} surrogate predictions); both rings exceeded the \V{borane.search.tolerance}~eV/\AA{} discrete-ring force criterion.

\begin{table}[htbp]\centering\footnotesize
\begin{tabular}{lrr}
\toprule
Quantity & Direct & GP-assisted \\
\midrule
Optimizer iterations & \V{borane.search.direct.iterations} & \V{borane.search.gpridge.iterations} \\
Optimization requests & \V{borane.search.direct.optimization} & \V{borane.search.gpridge.optimization} \\
Path preparation requests & \V{borane.search.direct.pathpreparation} & \V{borane.search.gpridge.pathpreparation} \\
Total geometry requests & \V{borane.search.direct.total} & \V{borane.search.gpridge.total} \\
Fresh electronic calculations & \V{borane.search.direct.fresh} & \V{borane.search.gpridge.fresh} \\
Geometries served by native cache & \V{borane.search.direct.nativeHits} & \V{borane.search.gpridge.nativeHits} \\
Geometries served by archived ledger & \V{borane.search.direct.archiveHits} & \V{borane.search.gpridge.archiveHits} \\
Temperature (K) & \V{borane.search.direct.temperature} & \V{borane.search.gpridge.temperature} \\
\(\log_{10}(k/\mathrm{s}^{-1})\) & \V{borane.search.direct.rate} & \V{borane.search.gpridge.rate} \\
Maximum discrete bead residual (eV/\AA) & \V{borane.search.direct.force} & \V{borane.search.gpridge.force} \\
\bottomrule
\end{tabular}
\caption{Direct and GP-assisted LI-NEB path searches for ammonia borane from a common seed.
Each geometry request returns energy and gradient together, and rates use each path's measured temperature.}
\label{tab:si-borane-li-search}
\SIalt{The two searches yield close logarithmic rates. The assisted search uses 2407 fresh calculations compared with 2392 for the direct search, so it saves no electronic calculations here.}
\end{table}

\begin{figure}[tbp]\centering
\includegraphics[width=0.40\textwidth]{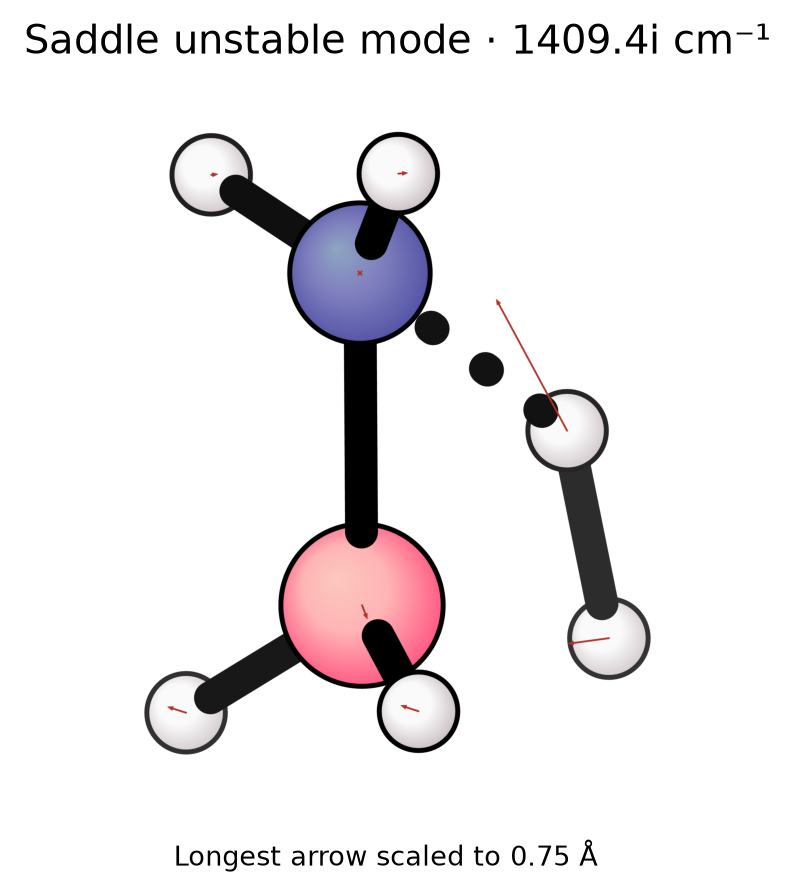}
\caption{Unstable normal mode of the ammonia-borane elimination saddle (\(\V{borane.saddle.imaginary}\,i\,\mathrm{cm}^{-1}\)).
Arrows show mass-weighted Hessian displacements after projecting out rigid translations and rotations (common scale; boron pink, nitrogen blue, hydrogen white).}
\label{fig:si-borane-mode}
\SIalt{Arrows on the two departing hydrogen atoms show how the boron and nitrogen bonds change as the hydrogen molecule forms. The remaining atoms move by smaller amounts.}

\end{figure}

The slope of the classical HTST line in Ref.~\onlinecite{asgeirsson2021thesis} gives an electronic barrier of \V{borane.thesis.barrier}~eV, close to the PySCF value of \V{borane.pyscf.electronic}~eV, while harmonic corrections differ slightly: PySCF yields a zero-point-corrected barrier of \V{borane.pyscf.zpe}~eV and crossover \V{borane.pyscf.crossover}~K, conventional ORCA gives \V{borane.conventional.zpe}~eV and \V{borane.conventional.crossover}~K, and the published barrier is \V{borane.paper.zpe}~eV with crossover \V{borane.paper.crossover.text}~K in the text and \V{borane.paper.crossover.caption}~K in the figure caption.
Repeating conventional-exchange ORCA energies and gradients at the archived reactant and saddle geometries matched at the precision of the archived output.
Varying only the boron mass in the conventional ORCA Hessian gives crossover temperatures of \V{borane.isotope.light}~K (\({}^{10}\mathrm{B}\)), \V{borane.isotope.natural}~K (natural B), and \V{borane.isotope.heavy}~K (\({}^{11}\mathrm{B}\)), all below the published crossover temperature.
Figure~\ref{fig:si-borane-mode} displays the unstable saddle normal mode (\(\V{borane.saddle.imaginary}\,i\,\mathrm{cm}^{-1}\)).

\subsection{Electronic-structure calculations per path}\label{sec:si-borane-cost}

We interpolated the ten-image LI band at each energy onto a 240-bead ring.
The largest absolute Cartesian force components at the turning beads of the \V{borane.continuation.checked} rings range from \V{borane.continuation.minMaxForce} to \V{borane.continuation.maxMaxForce}~eV/\AA{}, above the \V{borane.search.tolerance}~eV/\AA{} tolerance for the band.
Figure~\MSref{fig:borane-costs} counts the work required to obtain the rates.
For the same \V{borane.cost.uniform.count} temperatures the uniform spectral solver requested \V{borane.cost.uniform.total} gradients, of which \V{borane.cost.uniform.totalFresh} required fresh evaluations.
The 64-bead i-PI calculation used \V{borane.cost.ipi.total} accepted gradient evaluations, excluding checkpoint preparation.
The main expense in i-PI was constructing the Hessians by finite differences.
The uniform solver used \V{borane.cost.uniform.totalHess} analytic electronic Hessians in addition to its gradients.

For LI-NEB the search dominated. Reusing the band at successive energies reduced the \V{borane.cost.lineb.total} geometry requests for \V{borane.cost.lineb.count} independent starts to \V{borane.continuation.requests} requests (\V{borane.continuation.fresh} fresh evaluations).
An independent 64-bead DL-FIND check at \V{borane.cold.temperature}~K gave a rate within \V{borane.cold.dlfindGap}\% of i-PI, using \V{borane.cold.orbitGradients} gradients for the orbit and \V{borane.cold.rateGradients} for the rate.

The chirped solver used \V{borane.cost.chirped.totalAll} gradient requests in all, with \V{borane.cost.chirped.totalHess} Hessians for the \V{borane.spectral.count} successful calculations and another \V{borane.cost.chirped.refusedHess} for the \V{borane.spectral.refused} unsuccessful ones.

Across the \V{borane.spectral.count} paired temperatures where both uniform and chirped spectral solvers returned a rate, their largest difference in \(\log_{10}(k/\mathrm{s}^{-1})\) was \V{borane.spectral.gap}, and the chirped-to-64-bead-i-PI ratio ranged from \V{borane.spectral.ipi.low} to \V{borane.spectral.ipi.high}.
Over those \V{borane.spectral.count} paired temperatures (Figure~\MSref{fig:borane-costs}), chirping lowered requested callbacks from \V{borane.callbacks.uniform} to \V{borane.callbacks.chirped} (adding \V{borane.chirp.search.change} search calls while cutting \V{borane.chirp.rate.change} rate-stage calls), whereas lower cache reuse increased fresh callbacks from \V{borane.callbacks.computed.uniform} to \V{borane.callbacks.computed.chirped} and electronic Hessians from \V{borane.hessians.uniform} to \V{borane.hessians.chirped} (lower in \V{borane.chirp.lower.requested} requested, \V{borane.chirp.lower.computed} fresh, and \V{borane.chirp.lower.hessians} Hessian cases).
The \V{borane.spectral.refused} chirped temperatures refused by the strict determinant gate contributed no rate and used a further \V{borane.hessians.refused} Hessians.

\section{Chirped grids and thermal transmission}\label{sec:si-chirped-benchmarks}

\subsection{Tail enclosures, symbol sums, and implicit-adjoint sensitivities}\label{sec:si-chirped-algebra}

For a positive harmonic reference \(L_{\rm r}\) and an exact normalized time-translation mode \(v_0\), let
\[
 R=L_{\rm r}^{-1/2}(W-W_{\rm r}
      +c|v_0\rangle\langle v_0|)L_{\rm r}^{-1/2},\quad c>0 .
\]
The rank-one shift replaces the zero eigenvalue by \(c\), and subtracting \(\ln c\) from the log determinant removes this factor.
For a finite orthogonal projection \(P\) in the reference-normalized space, set \(G=PRP\), \(A=I+G\), and \(X=A^{-1}(R-G)\).
When \(A\) is invertible and
\[
 x=\|A^{-1}\|
 \bigl(\|R\|_{\mathrm{HS}}^2-\|G\|_{\rm F}^2\bigr)^{1/2}<1,
\]
the factorization \(I+R=A(I+X)\) and the identity \(P(R-G)P=0\) give
\begin{equation}
 \left|\ln|\det(I+R)|-
    \bigl(\ln|\det A|+\operatorname{tr}R-\operatorname{tr}G\bigr)\right|
 \leq \frac{x^2}{2(1-x)}.
 \label{eq:chirped-tail-bound}
\end{equation}
Orthogonality of \(P\) gives the Hilbert--Schmidt identity for \(\|R-G\|_{\mathrm{HS}}\), and the vanishing projected remainder gives \(\operatorname{tr}X=\operatorname{tr}(R-G)\).
Summing \(|\operatorname{tr}X^k|/k\le x^k/k\) from \(k=2\) proves eq~\eqref{eq:chirped-tail-bound}~\cite{simon2005,bornemann2010}.
Under the same condition, the homotopy \(A+t(R-G)\) (\(0\le t\le 1\)) remains invertible and preserves the negative-mode count.
Certifying the continuum determinant requires independent bounds on the continuum trace, the Hilbert--Schmidt norm, and \(\|A^{-1}\|\), beyond the interpolated nodal curvature alone.

Replacing the first-order Carleman--Fredholm subtraction \(\ln|\det_2(I+G)|=\ln|\det(I+G)|-\operatorname{tr}G\) by the second-order Hilbert--Schmidt regularization \(\ln|\det_3(I+G)|=\ln|\det(I+G)|-\operatorname{tr}G+\frac12\operatorname{tr}(G^2)\) changes the leading high-frequency summand from quadratic to cubic in a perturbation of order \(k^{-2}\), yielding tails scaling as \(N^{-3}\) and \(N^{-5}\) respectively (Figure~\MSref{fig:chirped-map}c)~\cite{simon2005}.
The accompanying continuum trace \(\operatorname{tr}R-\frac12\operatorname{tr}(R^2)\) is evaluated on the Lobatto grid with the interior Kapur--Rokhlin diagonal slope-jump correction~\cite{kapur1997} \(-\frac{h^2}{12}a(u_m)^3[G_{0,\alpha}(\tau_m,\tau_m)+G_{0,\beta}(\tau_m,\tau_m)]|\Delta\widetilde W_{\alpha\beta}(u_m)|^2\), paired with the exact high-frequency symbol tail.
At each collocation node write \(B=J^2\operatorname{diag}(\omega_\alpha^2)\), \(A=J^2\Delta\widetilde W\) and \(\sigma_k=(\pi^2k^2+B)^{-1}A\), where \(J\) denotes the time Jacobian.
In the tail of \(\det_2\), the leading term is \(-\tfrac12\sum_{k\ge N}\operatorname{tr}(\sigma_k^2)\).
For \(\det_3\) that full quadratic trace is added back, leaving a leading cubic term; keeping only \(A_{ii}\) in the added trace would leave uncancelled terms proportional to \(A_{ij}^2\) for \(i\ne j\).
With \(c_i\) the eigenvalues of \(B+A\), \(d_k=\pi^2k^2\), \(R(x)=\sum_{k\ge N}[\ln(1+x/d_k)-x/d_k]\), \(E_1(b)=\sum_{k\ge N}b/[d_k(d_k+b)]\) and \(E_2(b,b')=\sum_{k\ge N}1/[(d_k+b)(d_k+b')]\), the identity \(\sum_ic_i=\sum_ib_i+\operatorname{tr}A\) gives
\begin{equation}
\begin{split}
\Delta^{(2)}={}&\sum_i[R(c_i)-R(b_i)]+\sum_iA_{ii}E_1(b_i),\\
\Delta^{(3)}={}&\Delta^{(2)}+\tfrac12\sum_{ij}A_{ij}^2E_2(b_i,b_j),
\end{split}
\label{eq:symbol-tail}
\end{equation}
where \(E_2\) is the divided difference of \(\sum_k(d_k+b)^{-1}\) written as a product, avoiding division by zero at equal eigenvalues.
Each scalar sum runs directly from \(N\) to \(L-1\) and in closed form from \(L\), the least integer with \(3\max|x|\le\pi^2L^2/2\): every summand is then a geometric power series in \(1/d_k\) whose coefficients are the Hurwitz sums \(\zeta(2t,L)\), evaluated by Euler--Maclaurin with \(B_{2q}/(2q)!=(-1)^{q+1}2\zeta(2q)/(2\pi)^{2q}\).
No mode count, cutoff on \(\sigma\), or difference step is set; a nonpositive shifted symbol \(\pi^2N^2+c_i\) is refused.
For a single transverse mode the series is regrouped so that every term carries \(A^2\) and no digits are lost when \(A\) is small against \(B\).
Because the harmonic reference operator \(Q_0=K_{1\mathrm{D}}\otimes I_d+M_{1\mathrm{D}}\otimes H_{\mathrm{ref}}\) is a Kronecker sum on the chirped grid, diagonalizing the single \(N\times N\) whitened kinetic matrix \(\tilde K_{1\mathrm{D}}=M_{1\mathrm{D}}^{-1/2}K_{1\mathrm{D}}M_{1\mathrm{D}}^{-1/2}=U_{1\mathrm{D}}\operatorname{diag}(\mu_0,\dots,\mu_{N-1})U_{1\mathrm{D}}^{\mathsf T}\) supplies all \(Nd\) reference eigenvalues \(\mu_j+\omega_\alpha^2\) and the discrete Mercer Green's matrices \(G_{N,\alpha}(u_m,u_n)=\sum_{j=0}^{N-1}\hat\Phi_{jm}\hat\Phi_{jn}/(\mu_j+\omega_\alpha^2)\) in \(O(dNM^2)\) work.

Propagating univariate Taylor jets \(x(t)=x+tv\) through analytical gradients, or differentiating compiled potentials at the LLVM intermediate-representation level via Enzyme (\texttt{\_\allowbreak \_\allowbreak enzyme\_\allowbreak autodiff} and \texttt{\_\allowbreak \_\allowbreak enzyme\_\allowbreak fwddiff})~\cite{griewank2008,moses2021enzyme}, yields the exact directional tower \(\bigl(H(x)v,\,D^3V(x)[v,v],\,D^4V(x)[v,v,v]\bigr)\) in one pass without step-size error.
The third-order tower supplies implicit and adjoint sensitivities of the stationary chirped instanton \(c^*(m)\) and its fluctuation determinant without re-optimizing the orbit at perturbed masses.
Writing the unweighted chirped half-action \(S_{\mathrm{half}}(c;m)\) with stationarity residual \(R(c^*;m)=\nabla_c S_{\mathrm{half}}(c^*;m)=0\) and second-variation matrix \(H_S=\nabla_c^2 S_{\mathrm{half}}(c^*;m)\), the envelope and implicit function theorems give
\begin{equation}
\begin{split}
 \frac{dS_{\mathrm{half}}}{dm_a}&=\frac{\partial S_{\mathrm{half}}}{\partial m_a}\Big|_{c^*},\\
 \frac{d^2 S_{\mathrm{half}}}{dm_a\,dm_b}&=-\Bigl(\frac{\partial R}{\partial m_a}\Bigr)^{\!\mathsf T}H_S^{-1}\Bigl(\frac{\partial R}{\partial m_b}\Bigr),\\
 \frac{d}{dm_a}\ln\Bigl|\frac{\det H_S}{\det H_{S,0}}\Bigr|
  &=\operatorname{Tr}\!\Bigl(H_S^{-1}\frac{\partial H_S}{\partial m_a}-H_{S,0}^{-1}\frac{\partial H_{S,0}}{\partial m_a}\Bigr)\\
  &\quad -\mu_{\mathrm{adj}}^{\mathsf T}\frac{\partial R}{\partial m_a},
\end{split}
 \label{eq:chirped-implicit-adjoint}
\end{equation}
where \(\mu_{\mathrm{adj}}=H_S^{-1}\nabla_c\ln|\det H_S|\) follows from one linear solve against the third-order automatic-differentiation contraction
\begin{equation}
\begin{split}
 \bigl(\nabla_c\ln|\det H_S|\bigr)_{n,b}
  &=\sum_m w_m a(u_m)\phi_n(u_m)\sum_r\lambda_r^{-1}\\
  &\quad\times D^3V\bigl(x(u_m)\bigr)
   \bigl[\psi^{(r)}(u_m),\psi^{(r)}(u_m)\bigr]_b
\end{split}
\end{equation}
over the eigenmodes \((\lambda_r,\psi^{(r)})\) of \(H_S\).

\subsection{Time mapping and interpolation of the path Hessian}\label{sec:si-chirped-suites}

Four committed replay suites and the hybrid \texttt{MPI + OpenMP + Rayon} cluster records test the chirped imaginary-time formulation, chirped Gaussian-process kernels, and runtime GPU acceleration of Section~\MSref{sec:chirped} against independent initial-value integrations and serial references.

The tail-convergence and nodal-null control suite (\texttt{benchmarks/\allowbreak chirped\_\allowbreak hill\_\allowbreak tail/\allowbreak workprec-\allowbreak replay.txt}, \texttt{extra-\allowbreak replay.txt}, and \texttt{operator\_\allowbreak tail\_\allowbreak check-\allowbreak replay.txt}) tests the Hilbert--Schmidt \(\det_3\) determinant and Carleman--Fredholm tail indicator on deep-tunneling reflectionless kinks at \(\beta=40\) and \(\beta=160\) (Figure~\MSref{fig:chirped-map}c).
At \(\beta=160\) and \(N=64\), evaluating the Hessian at \(129\) distinct quadrature points (\(Q=256\)) achieves \(\det_3\) error \(\V{chirp.tail.q129Err}\) with Morse index \(n_-=1\).
On an indefinite finite operator, the actual error (\(\V{chirp.tail.indefErr}\)) sits well inside the certified tail formula (\(\V{chirp.tail.indefBound}\)); conversely, injecting an analytic nodal-null curvature bump whose maximum sampled amplitude is \(\V{chirp.tail.nullSampled}\) shifts the exact continuum log-determinant by at least \(\V{chirp.tail.nullShift}\), demonstrating why sample-only tail indicators cannot certify continuum convergence without an analytic curvature envelope.

The separation-mode and metric-orthogonal zero-mode suite (\texttt{benchmarks/\allowbreak chirped\_\allowbreak hill\_\allowbreak separation/\allowbreak study-\allowbreak replay.txt}) verifies the reparameterized Euclidean action eq~\MSref{eq:chirped-action}, the Christoffel drift term in eq~\MSref{eq:chirped-el}, and physical-metric deflation across periodic double-well and Eckart bounces up to \(\beta=55\).
The chirped Galerkin Neumann--Neumann separation eigenvalue tracks the exact Lam\'e reference to relative error \(\V{chirp.sep.b40RelErr}\) through \(\beta=40\), whereas forward \texttt{DOP853} shooting leaves the \(10^{-2}\) bar at \(\beta=40\) (relative error \(\V{chirp.sep.dop40Err}\)); where \texttt{DOP853} remains accurate, its log-ratio agrees with the extrapolated chirped Galerkin ratio within \(\V{chirp.sep.maxDiff}\), and the algebraic separation eigenvalue stays resolved down to \(\lambda=\V{chirp.sep.algLam}\) at \(\beta=\V{chirp.sep.algBeta}\).
Moreover, across \(\beta=9\) to \(30\), the ratio of the unweighted Euclidean smallest eigenvalue to the physical-metric translation Schur complement grows from \(\V{chirp.sep.euclSchurMin}\) to \(\V{chirp.sep.euclSchurMax}\), proving that dropping the smallest coefficient-space eigenvalue omits the metric factor along the removed zero mode.

\begin{figure*}[tbp]\centering
\includegraphics[width=\textwidth]{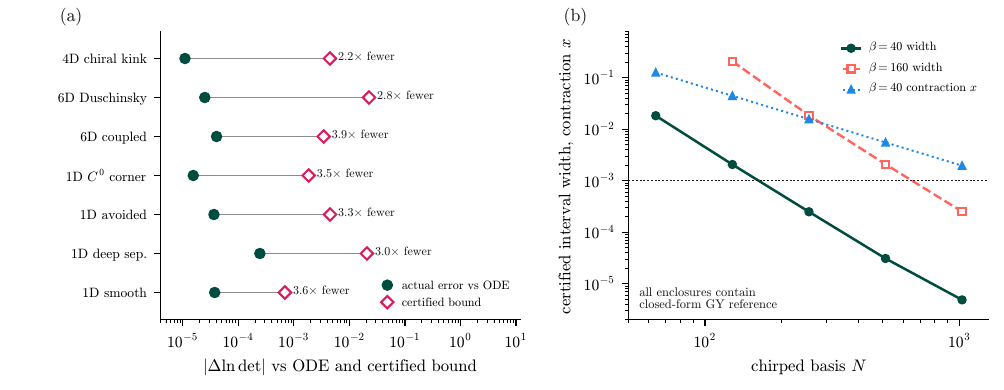}
\caption{\textbf{Adaptive curvature force savings and certified Carleman--Fredholm enclosures.}
(a)~Actual log-determinant error against reference ODE integration (filled circles) and certified upper bounds (open diamonds) across seven 1D to 6D benchmark problems from \texttt{benchmarks/\allowbreak chirped\_\allowbreak hill\_\allowbreak adaptive\_\allowbreak curvature/\allowbreak curvature-\allowbreak benchmark-\allowbreak replay.txt}, annotated with force-evaluation reductions relative to full \(2N\)-node grids.
(b)~Certified Carleman--Fredholm interval width and contraction parameter \(x\) from \texttt{benchmarks/\allowbreak chirped\_\allowbreak hill\_\allowbreak enclosure/\allowbreak benchmark-\allowbreak replay.txt} at \(\beta=40\) and \(\beta=160\), enclosing the closed-form Gel'fand--Yaglom reference at every basis size \(N\).}
\label{fig:si-chirped-controls}
\SIalt{Across the test problems, diamonds above the error markers indicate conservative bounds. In the enclosure plots the interval width and contraction parameter are shown separately for each inverse temperature.}

\end{figure*}

The adaptive-curvature and certified Carleman--Fredholm enclosure suites (\texttt{benchmarks/\allowbreak chirped\_\allowbreak hill\_\allowbreak adaptive\_\allowbreak curvature/} and \texttt{benchmarks/\allowbreak chirped\_\allowbreak hill\_\allowbreak enclosure/}) quantify force savings and continuum certification (Figure~\ref{fig:si-chirped-controls}).
Across all \V{chirp.adapt.nProbs} one- to six-dimensional adaptive curvature benchmarks (Figure~\ref{fig:si-chirped-controls}a), certified bounds enclose every ODE error while reducing force evaluations by \(\V{chirp.adapt.minSpd}\times\) to \(\V{chirp.adapt.maxSpd}\times\) relative to full \(2N\)-node grids, and all five adversarial refusal checks trigger their expected typed refusals.
Across \(N=64\) to \(1024\) at \(\beta=40\) and \(160\) (Figure~\ref{fig:si-chirped-controls}b), every certified Carleman--Fredholm interval encloses the closed-form Gel'fand--Yaglom reference while shrinking to width \(\V{chirp.enc.w40}\) (\(\beta=40\), contraction \(x=\V{chirp.enc.x40MaxN}\)) and \(\V{chirp.enc.w160}\) (\(\beta=160\)).

We test the chirped GP kernel for the Hessian along the path (\texttt{Chirped\allowbreak Path\allowbreak Hessian\allowbreak Kernel} in \texttt{spectral-\allowbreak instanton} and \texttt{Chirped\allowbreak Path\allowbreak Hessian\allowbreak GP} in \texttt{gpridge.\allowbreak instanton}) and the kink-anisotropic metric-warped phase-space cokriging kernel (\texttt{Chirped\allowbreak Phase\allowbreak Space\allowbreak Kernel}).
On the half-period bounce curvature kink \(W(\tau)=4-6\operatorname{sech}^2(\tau)\) at \(T_{\mathrm{half}}=\beta/2=18\) trained on \(N=11\) nodes with exact marginal-likelihood length-scale optimization, the uniform circle coordinate \(\cos(\pi\tau/T_{\mathrm{half}})\) under-samples the barrier crossing and incurs a maximum error of \V{chirp.gp.unifErr4}.
Using the chirped coordinate \(\xi(\tau)=\cos(\pi u(\tau))\) with \(\delta_1=0.25\) and \(\delta_2=0.05\) yields fitted length scale \(\ell=\V{chirp.gp.chirpEll}\) and reduces the maximum interpolation error to \(\V{chirp.gp.chirpErr}\), an \(\V{chirp.gp.gain}\)-fold reduction (Figure~\MSref{fig:chirped-map}b).

\subsection{Parallel calculations on prescribed paths}\label{sec:si-parallel}

To vary the matrix dimension independently of the cost of electronic structure, we use the coupled potential
\begin{equation}
V(q)=V_0\bigl[(q_0/b)^2-1\bigr]^2+
\frac12\sum_{a=1}^{d-1}\omega_a^2
\bigl(q_a-c_a q_0/\omega_a^2\bigr)^2 .
\label{eq:si-parallel-potential}
\end{equation}
Here \(b\) is the half-distance between the wells in the first coordinate, \(\omega_a=1.5+0.35(a\bmod 16)\) and \(c_a=0.08(-1)^a/(1+0.05a)\).
For each half-period the calculation projects \(q_0=-b\tanh(\bar\omega\tau/2)\) and \(q_a=c_a q_0/\omega_a^2\) onto the chirped cosine basis, with \(\bar\omega=\max(2\sqrt{V_0}/b,0.5)\).
The single-path timings use prescribed coefficients. For a set of temperatures the projection is included at each temperature.
The calculation evaluates the analytic derivatives of Eq.~\eqref{eq:si-parallel-potential} and also calls the GP predictor and its Hessian trace variance.
The analytic derivatives enter the Hill matrix.

\begin{figure*}[tbp]\centering
\includegraphics[width=\textwidth]{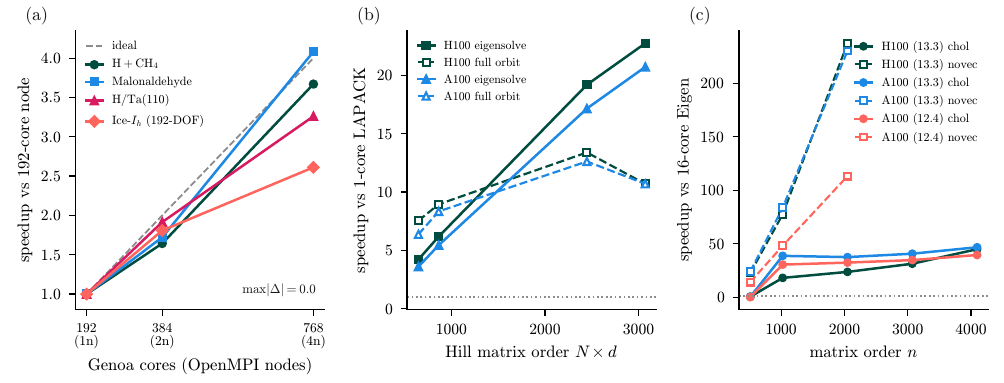}
\caption{Parallel evaluation of the chirped determinant for the model paths of Section~\ref{sec:si-parallel}.
(a)~Strong scaling for 384 half-periods on 1, 2 and 4 nodes for \(18\le d\le192\).
(b)~Speedup on the H100 and A100 for one path and for the eigensolve and exterior terms alone.
(c)~\texttt{GPRidge} \texttt{CusolverEigh} eigenvalues-only (\texttt{novec}) and Cholesky (\texttt{chol}) speedups over 16-thread CPU Eigen across H100 (CUDA~13.3), Snellius A100 (CUDA~13.3), and Elja A100 (CUDA~12.4).}
\label{fig:si-hpc-multinode-gpu}
\SIalt{The left panel shows how much faster a fixed ladder runs as nodes are added. The right panel separates acceleration of the matrix diagonalization from that of the whole orbit.}

\end{figure*}

The molecular names in Figure~\MSref{fig:hpc-scaling}, Tables~\ref{tab:si-hpc-real-systems}--\ref{tab:si-hpc-gpu} and Figure~\ref{fig:si-hpc-multinode-gpu} denote model dimensions.
H~+~CH\(_4\), malonaldehyde, H/Ta(110) and ice correspond to \(d=18,27,51,192\), respectively.
The first three use molecular displacements to set the scale \(b\).
For \(d=192\) we use \(V_0=0.515\) and \(b=1.35\).
These timings exclude optimization on the molecular potential.
The methane rate comparison in Table~\MSref{tab:competitors-main} uses the CBE surface directly.
The separate ice calculation in Section~\ref{sec:si-ice-cost} uses the mW Hessian.

The implementation (\texttt{si-\allowbreak hpc-\allowbreak scaling}) distributes temperatures over MPI ranks and threads. It uses DLPack for array exchange.
The reference operator \(Q_0\) is factorized by separation of variables.
We use \(\det_3\) regularization and Euler--Maclaurin summation of the high-frequency WKB terms.
The three eigensolvers are \texttt{tred1} and \texttt{tql1} in fixed arithmetic order, LAPACK \texttt{dsyevd} and \texttt{cusolverDnDsyevd} on the GPU.

The accompanying \texttt{enzyme\_\allowbreak ad} and \texttt{chirped\_\allowbreak hill} suites verify matrix-free Hill products, two-loop anharmonic action jets, forward-mode Goswami schedule sensitivities, and single-solve implicit-adjoint mass sensitivities (eq~\eqref{eq:chirped-implicit-adjoint}).
Matrix-free directional products match the dense quadratic form to \(<10^{-12}\), closed-form Euler--Maclaurin WKB tails agree with \(2\times 10^5\)-mode direct sums to \(<10^{-13}\), and \(\det_3\) reduces error by \(>5\times\) over \(\det_2\) at \(N=12\) and \(N=16\).
Analytical \(dS_{\mathrm{half}}/dm_a\), \(d^2S_{\mathrm{half}}/dm_a^2\), and \(d\ln\kappa_{\mathrm{sc}}/dm_a\) match full finite-difference instanton re-optimizations to \(<10^{-8}\) while removing the midpoint finite-difference Hessian defect (\(\Delta\ln|\det/\det_0|>10^{-5}\) at step \(h_{\mathrm{FD}}=2\times 10^{-2}\)).
Because node evaluations, Gram row blocks, and WKB tail sums reduce in canonical order across \texttt{MPI} ranks and \texttt{OpenMP}/\texttt{Rayon} threads, every single-node (up to 192 AMD EPYC Genoa cores, Tables~\ref{tab:si-hpc-scaling} and~\ref{tab:si-hpc-real-systems}) and multi-node \texttt{OpenMPI} run (up to \V{hpc.mpi.maxNodes} exclusive nodes, \V{hpc.mpi.maxCores} cores, Table~\ref{tab:si-hpc-multinode}) reproduces the serial baseline with zero IEEE-754 discrepancy (\(\max|\Delta|=0.0\)).
On a single 192-core node, 192 half-periods take \V{hpc.lap.cbe192Sec}, \V{hpc.lap.malo192Sec} and \V{hpc.lap.ta192Sec}~s with LAPACK at \(d=18,27,51\), respectively.
For \(d=51\) the computation with fixed summation order takes \V{hpc.can.ta192Sec}~s, a speedup of \V{hpc.can.ta192Speedup} relative to one core.
For 384 periods, increasing the number of nodes from one to \V{hpc.mpi.maxNodes} reduces the time by factors of \V{hpc.mpi4.cbeSpd}, \V{hpc.mpi4.maloSpd}, \V{hpc.mpi4.taSpd} and \V{hpc.mpi4.iceSpd} in order of increasing \(d\) (Table~\ref{tab:si-hpc-multinode}).

Runtime-loaded \texttt{CUDA/\allowbreak cuSOLVER/\allowbreak cuBLAS} acceleration (Table~\ref{tab:si-hpc-gpu} and Figure~\ref{fig:si-hpc-multinode-gpu}b) eliminates link-time GPU dependencies via \texttt{dlopen} across CUDA~13/12/11 sonames, caches persistent device handles with a grow-only device scratch pool (\(\V{hpc.h100.peakVramMib}\,\mathrm{MiB}\) peak VRAM residency under \texttt{nvidia-\allowbreak smi} on NVIDIA H100), and exports CUDA-resident \texttt{DLPack} tensors.
On an H100 the speedups over one LAPACK thread are \V{hpc.h100.taSpd} for a matrix of order 2448 (\(d=51\)) and \V{hpc.h100.iceSpd} for order 3072 (\(d=192\)).
For the eigensolve and tail calculation alone the respective speedups are \V{hpc.h100.taEigSpd} and \V{hpc.h100.iceEigSpd}.
On the A100 the total speedups are \V{hpc.a100.taSpd} and \V{hpc.a100.iceSpd}, and those for the eigensolve and tail are \V{hpc.a100.taEigSpd} and \V{hpc.a100.iceEigSpd}.
The maximum difference in log determinant is \(\V{hpc.gpu.maxDelta}\).
The companion \texttt{GPRidge} \texttt{CusolverEigh} backend (Table~\ref{tab:si-gpridge-gpu} and Figure~\ref{fig:si-hpc-multinode-gpu}c) adds CUDA~13 soname dispatch, cached \texttt{cusolverDnHandle\_\allowbreak t}, eigenvalues-only reduction (\texttt{CUSOLVER\_\allowbreak EIG\_\allowbreak MODE\_\allowbreak NOVECTOR}), GPU Cholesky (\texttt{cusolverDnDpotrf}), and OpenMP-parallel Hessian predictions.
Against 16-thread CPU Eigen, it achieves \(\V{gpr.h100.eigh2048Spd}\times\) full eigenpair and \(\V{gpr.h100.novec2048Spd}\times\) eigenvalues-only speedups at \(n=2048\) and \(\V{gpr.h100.chol4096Spd}\times\) Cholesky speedup at \(n=4096\) (\(\V{gpr.h100.scratch4096Mib}\,\mathrm{MiB}\) scratch) on H100 (CUDA~13.3), \(\V{gpr.a100.eigh2048Spd}\times\) / \(\V{gpr.a100.novec2048Spd}\times\) / \(\V{gpr.a100.chol4096Spd}\times\) (\(\V{gpr.a100.scratch4096Mib}\,\mathrm{MiB}\)) on Snellius A100 (CUDA~13.3), and \(\V{gpr.elja.eigh2048Spd}\times\) / \(\V{gpr.elja.novec2048Spd}\times\) / \(\V{gpr.elja.chol4096Spd}\times\) (\(\V{gpr.elja.scratch4096Mib}\,\mathrm{MiB}\)) on Elja A100 (CUDA~12.4), with Cholesky discrepancy \(\le \V{gpr.cholMaxDiff}\).

\begin{table*}[htbp]\centering\footnotesize
\resizebox{\textwidth}{!}{%
\begin{tabular}{rrrlrrrrrr}
\toprule
MPI & threads & workers & policy & strong (s) & speedup & \(\max|\Delta|\) & rungs & weak (s) & weak eff. \\
\midrule
\input{tables/si-hpc-scaling.tex} 
\bottomrule
\end{tabular}}
\caption{Single-node strong and weak scaling of the hybrid \texttt{MPI + OpenMP + Rayon} chirped Hill and GP cokriging solver (\texttt{si-\allowbreak hpc-\allowbreak scaling}, bit-exact canonical backend on an AMD EPYC 9654 Genoa node, record \texttt{benchmarks/snellius/genoa\_\allowbreak 192c\_\allowbreak canonical.capnp}) on the coupled six-dimensional curvilinear bounce (\(d=6\), \(N_{\mathrm{modes}}=36\), \(216\times 216\) Hill matrix, \(M=73\) Lobatto nodes, with Kronecker--Mercer \(\det_3\) regularization and \(O(K^{-9})\) Euler--Maclaurin WKB tail).
Here \(\max|\Delta|\) is the maximum absolute difference in \(S_{\mathrm{half}}\), \(\ln|\det/\det_0|\), and \(\ln|\det_3(I+G)|\) from the single-rank single-thread serial run.}
\label{tab:si-hpc-scaling}
\SIalt{With 192 workers the fixed calculation runs only about a quarter faster than the serial case. When the problem grows with the worker count the recorded efficiency is about forty-two percent.}
\end{table*}

\begin{table*}[htbp]\centering\scriptsize\renewcommand{\arraystretch}{0.74}\setlength{\tabcolsep}{3.5pt}
\begin{tabular}{lrrrrrrrrr}
\toprule
system & \(d\) & \(N\) & \(\dim\tilde H\) & workers & 1-orbit (s) & speedup & 192-rung (s) & speedup & \(\max|\Delta|\) \\
\midrule
\input{tables/si-hpc-real-systems.tex} 
\bottomrule
\end{tabular}
\caption{Time for a single path and for 192 half-periods of the coupled model in Eq.~\eqref{eq:si-parallel-potential}, using LAPACK \texttt{dsyevd} on one AMD EPYC 9654 node (\texttt{benchmarks/snellius/genoa\_\allowbreak 192c\_\allowbreak lapack.capnp}).
The labels give the molecular dimensions chosen for each model.}
\label{tab:si-hpc-real-systems}
\SIalt{Independent temperatures offer more parallel work than one orbit. For the 51-dimensional model 192 workers reduce the time for the ladder by a factor of about 107.}
\end{table*}

\begin{table*}[htbp]\centering\scriptsize\renewcommand{\arraystretch}{0.74}\setlength{\tabcolsep}{3.5pt}
\begin{tabular}{lrrrrrrrrr}
\toprule
system & \(d\) & \(N\) & \(\dim\tilde H\) & workers & 1-orbit (s) & speedup & 192-rung (s) & speedup & \(\max|\Delta|\) \\
\midrule
\input{tables/si-hpc-real-systems-ldlt.tex} 
\bottomrule
\end{tabular}
\caption{As Table~\ref{tab:si-hpc-real-systems} with the in-place Bunch--Kaufman \(LDL^{\mathsf T}\) backend, which reads \(\ln|\det\tilde H|\) from the pivot blocks and the negative count from their inertia (record \texttt{benchmarks/snellius/genoa\_\allowbreak 192c\_\allowbreak ldlt.capnp}, the \(d=51\) model at 36 modes per degree of freedom).
Each worker count lists the fastest split into MPI ranks and threads.
The v0.4.4 eigensolver backend from the same job is in record \texttt{benchmarks/snellius/genoa\_\allowbreak 192c\_\allowbreak v044\_\allowbreak matched.capnp}.}
\label{tab:si-hpc-real-systems-ldlt}
\SIalt{With pivoted symmetric factorization the 51-dimensional model takes about 0.17 seconds for one orbit on 192 workers. Its temperature ladder takes a little over two seconds.}
\end{table*}

\begin{table*}[htbp]\centering\footnotesize
\begin{tabular}{lrrrrrrrrr}
\toprule
system & \(\dim\tilde H\) & nodes & MPI ranks & cores & rungs & ladder (s) & speedup & eff. & \(\max|\Delta|\) \\
\midrule
\input{tables/si-hpc-multinode.tex} 
\bottomrule
\end{tabular}
\caption{Multi-node \texttt{OpenMPI} strong scaling across \(1\), \(2\), and \V{hpc.mpi.maxNodes} exclusive AMD EPYC 9654 Genoa nodes (\(192\) to \V{hpc.mpi.maxCores} cores; 16 ranks/node \(\times\) 12 threads/rank; records \texttt{benchmarks/snellius/genoa\_\allowbreak mpi\_\allowbreak \{1,2,4\}n.capnp}) for 384-rung temperature ladders across four coupled models with \(d=18\) to 192.
Speedup and efficiency are measured relative to the full 1-node (192-core) run; every multi-node result matches the serial baseline with \(\max|\Delta|=0.0\).}
\label{tab:si-hpc-multinode}
\SIalt{Each group keeps the number of temperatures fixed as the node count grows. The 192-dimensional model runs about 2.6 times as fast on four nodes as on one.}
\end{table*}

\begin{table*}[htbp]\centering\footnotesize
\resizebox{\textwidth}{!}{%
\begin{tabular}{llrrrrrrrr}
\toprule
GPU & system & \(\dim\tilde H\) & CPU 1t (s) & CPU 16t (s) & GPU (s) & vs 1t & eig spd & GP spd & \(\max|\Delta|\) \\
\midrule
\input{tables/si-hpc-gpu.tex} 
\bottomrule
\end{tabular}}
\caption{Runtime-loaded \texttt{CUDA/cuSOLVER/cuBLAS} GPU acceleration for the model in Eq.~\eqref{eq:si-parallel-potential} (\texttt{si-\allowbreak hpc-\allowbreak scaling}) on NVIDIA H100 (95~GiB, cc~9.0, CUDA~13.3, \texttt{gpu\_\allowbreak h100\_\allowbreak scaling.capnp}) and NVIDIA A100-SXM4 (40~GiB, cc~8.0, CUDA~13.3, \texttt{gpu\_\allowbreak a100\_\allowbreak scaling.capnp}) against 1-core and 16-core LAPACK on the same host nodes.
Columns report full single-orbit wall times, total GPU speedup vs 1-core CPU, eigensolve-plus-tail speedup (\texttt{cusolverDnDsyevd}), GP Cholesky conditioning speedup (\texttt{cusolverDnDpotrf}), and maximum absolute determinant discrepancy \(\max|\Delta|\).}
\label{tab:si-hpc-gpu}
\SIalt{Each accelerator row separates total elapsed time from the matrix operation. The final column measures numerical agreement with the processor calculation for that matrix size.}
\end{table*}

\begin{table*}[htbp]\centering\scriptsize\setlength{\tabcolsep}{4pt}
\resizebox{\textwidth}{!}{%
\begin{tabular}{lrrrrrrrrrr}
\toprule
device & \(n\) & CPU eigh (s) & GPU eigh (s) & GPU novec (s) & eigh spd & CPU chol (s) & GPU chol (s) & chol spd & chol diff & VRAM (MiB) \\
\midrule
\input{tables/si-gpridge-gpu.tex} 
\bottomrule
\end{tabular}}
\caption{Cross-cluster \texttt{GPRidge} \texttt{CusolverEigh} runtime CUDA acceleration on Snellius NVIDIA H100 (CUDA~13.3, \texttt{benchmarks/snellius/gpridge\_\allowbreak h100\_\allowbreak cusolver.txt}), Snellius NVIDIA A100-SXM4 (CUDA~13.3, \texttt{benchmarks/snellius/gpridge\_\allowbreak a100\_\allowbreak cusolver.txt}), and Elja NVIDIA A100-PCIE (CUDA~12.4, \texttt{benchmarks/elja/gpridge\_\allowbreak elja\_\allowbreak a100.txt}) against 16-thread CPU Eigen.
Entries report full symmetric eigenpair (\texttt{eigh}), eigenvalues-only (\texttt{novec}), and Cholesky (\texttt{chol}) wall times, maximum Frobenius-norm discrepancy vs CPU Cholesky, and pooled device scratch footprint.}
\label{tab:si-gpridge-gpu}
\SIalt{At small matrix sizes the accelerator can take longer than the processor. Larger matrices show larger gains, while the comparison of the numerical outputs stays close to roundoff.}
\end{table*}

\subsection{Comparison of four instanton methods}\label{sec:si-four}

Table~\ref{tab:si-competitors-snellius} gives the individual timings on one Intel Xeon Gold 6248R core on Elja for Table~\MSref{tab:competitors-main} and Figure~\MSref{fig:competitors-pareto} of the main text.
We ran the spectral solver in Rust and Python, i-PI~3.3.1~\cite{litman2024} with its example input and with 64, 128 and 256 beads for extrapolation, and DL-FIND~\cite{kaestner2009dlfind} with 32 and 64 beads.
For the line-integral calculation~\cite{asgeirsson2018} we used \texttt{rginstanton}~0.3.2~\cite{goswami2026rginstanton}.
The file \texttt{benchmarks/\allowbreak elja/\allowbreak competitors\_\allowbreak h2h.capnp} records all \V{comp.snellius.count} cases. We store the orbit coordinates in \AA{} in CON format 4.0.4 as specified by \texttt{readcon-\allowbreak core}~\cite{goswami2026readcon}.
On \(\mathrm{H+CH_4}\) at 300~K, the Rust spectral solver finishes in \V{comp.cbe300.rustSec}~s (\(\V{comp.cbe300.rustVsIpiSpd}\times\) faster than the \V{comp.cbe300.ipiLadderSec}~s extrapolated i-PI~3.3.1 ladder).
The documented i-PI~3.3.1 example retains a \V{comp.cbe300.ipiExErrPct}\% finite-bead error at 300~K and fails to converge at 150~K.
Similarly, 64-bead DL-FIND retains \V{comp.cbe300.dlf64ErrPct}\% error at 300~K (\V{comp.cbe300.dlf64Sec}~s) and \V{comp.cbe150.dlf64ErrPct}\% at 150~K (\V{comp.cbe150.dlf64Sec}~s), while \texttt{rginstanton} retains \V{comp.cbe300.liErrPct}\% at 300~K (\V{comp.cbe300.liSec}~s) and \V{comp.cbe150.liErrPct}\% at 150~K (\V{comp.cbe150.liSec}~s) and exhausts its evaluation budget on the coupled asymmetric double well.

In the coupled well at a nominal temperature of 150~K the LI calculation exhausted its budget of \V{comp.coupled150.liGrads} gradients.
The chirped solver used \V{comp.coupled150.specGrads} gradient equivalents in \V{comp.coupled150.specSec}~s, with an apparent discrepancy of \V{comp.coupled150.specErrPct}\%.
This well illustrates the temperature sensitivity of deep tunneling.
The timing driver supplied the nominal temperature to the solver.
Its Boltzmann constant and that of the reference differ by about one part per million, enough to affect the comparison at 150 and 100~K.
For a common inverse temperature we multiply the temperature supplied to the solver by the ratio of the reference constant to the solver constant.
The relative differences from the numerical values in \texttt{cold.rs} of \texttt{v0.11.0} then fall from \(\V{coupled.150.nominal.rel}\) and \(\V{coupled.100.nominal.rel}\) to about \(10^{-7}\) or less.
The paired calculations are recorded in \texttt{results/csv/coupled-\allowbreak beta.csv}.
Table~\ref{tab:si-competitors-snellius} retains the original timings and counts.

\begin{table*}[htbp]\centering\scriptsize\setlength{\tabcolsep}{2.5pt}
\resizebox{\textwidth}{!}{%
\renewcommand{\arraystretch}{0.90}
\begin{tabular}{lllrlrrrr}
\toprule
system & code & variant & \(N\)/modes & status & wall (s) & gradient equiv. & \(\ln\kappa\) & rel.\ err. \\
\midrule
\input{tables/si-competitors-snellius.tex} 
\bottomrule
\end{tabular}}
\caption{Comparison of four instanton methods on one core of an Elja Intel Xeon Gold 6248R node (record \texttt{benchmarks/elja/competitors\_\allowbreak h2h.capnp}). The coupled well entry uses nominal temperature and includes the difference in \(k_{\mathrm B}\).
Six-run medians are reported for Spectral and i-PI~3.3.1; single deterministic solves are reported for \texttt{libdlfind} (with \texttt{readcon} CON~v4 orbit exports) and \texttt{rginstanton}.
Gradient equivalents count each gradient once, each Hessian as \(2d\) gradients and each Hessian--vector product as two; the i-PI entries count the calls received by its force driver, finite-difference Hessians included.}
\label{tab:si-competitors-snellius}
\SIalt{The rows distinguish the methane calculations from the model barriers. A failed optimizer has no accuracy estimate. The fastest entry for a model can still have a large error.}
\end{table*}

\subsection{Bunch--Kaufman LDLT acceleration on Genoa}\label{sec:si-ldlt}

The comparison uses identical model paths in the two calculations, with both programs running on the same node (\texttt{genoa\_\allowbreak 192c\_\allowbreak ldlt} and \texttt{genoa\_\allowbreak 192c\_\allowbreak v044\_\allowbreak matched}).
In addition to the \(LDL^{\mathsf T}\) factorization we assemble the cosine Jacobian from a single transform through order \(2K-2\) and contract the third trace by one block product.
For \(d=51\) the time for one path falls from \V{hpc.old.ta1OrbitSec} to \V{hpc.new.ta1OrbitSec}~s on one core and from \V{hpc.old.taBestOrbitSec} to \V{hpc.new.taBestOrbitSec}~s at the optimal thread count.
For \(d=27\) one path on one core takes \V{hpc.new.malo1OrbitSec}~s compared with \V{hpc.old.malo1OrbitSec}~s for the eigensolver.
For 192 temperatures the shortest times change from \V{hpc.old.cbeBestLadderSec} to \V{hpc.new.cbeBestLadderSec}~s at \(d=18\), from \V{hpc.old.maloBestLadderSec} to \V{hpc.new.maloBestLadderSec}~s at \(d=27\) and from \V{hpc.old.taBestLadderSec} to \V{hpc.new.taBestLadderSec}~s at \(d=51\).
Against the faster serial baseline, the 192-core ladders reach \(\V{hpc.ldlt.cbe192Speedup}\times\), \(\V{hpc.ldlt.malo192Speedup}\times\), and \(\V{hpc.ldlt.ta192Speedup}\times\) (Table~\ref{tab:si-hpc-real-systems-ldlt}).

\subsection{Fixed-energy Goswami factor, Abel inversion, and dynamic quadrature}\label{sec:si-goswami-algebra}

Let \(s\) be mass-weighted arc length, \(\sigma(s)=\sqrt{2[V(s)-E]}\), \(\Delta E_\ddagger=V_\ddagger-E\), and \(\Delta V_\ddagger=V_\ddagger-V_{\rm R}\), with reactant asymptote \(V_{\rm R}\).
Writing \(s(\vartheta)=\bar s-\frac12\Delta s\cos\vartheta\), with \(\bar s=(s_{\rm L}+s_{\rm R})/2\) and \(\Delta s=s_{\rm R}-s_{\rm L}\), cancels the inverse square-root singularity at simple turning points and yields the higher-order Abel--WKB action moments \(W(E)=\int\sigma(s)\,ds\), \(\tau_{\mathrm{half}}(E)=-\partial W/\partial E\), and \(I_3(E)=\int\sigma(s)^3\,ds\) (\(\partial I_3/\partial E=-3W(E)\)) at zero extra potential evaluations~\cite{dunham1932,miller1968}.
The dimensionless moment deviations \(d_1(E)=1-W/(\Delta E_\ddagger\tau_{\mathrm{half}})\) and \(d_2(E)=1-2I_3/(3\Delta E_\ddagger W)\) satisfy an exact Abel--Dunham separation on the symmetric model \(V=V_\ddagger-\Delta V_\ddagger(y^2-a_4y^4-a_6y^6+\cdots)\) with \(y=\omega_b(s-s_\ddagger)/\sqrt{2\Delta V_\ddagger}\) at reduced depth \(\varepsilon=\Delta E_\ddagger/\Delta V_\ddagger=1-r^2\): \(4d_2-d_1=\frac18a_4\varepsilon+\frac{3}{32}a_4^2\varepsilon^2+O(\varepsilon^3)\) cancels \(a_6\) identically, while \(d_1-3d_2=\frac{17a_4^2+20a_6}{128}\varepsilon^2+O(\varepsilon^3)\) isolates the Eckart-null curvature invariant \(17a_4^2+20a_6\).
On the same sextic model, \(W_2(E)=-(\pi\hbar\omega_b/2\Delta V_\ddagger)\bigl[\frac38a_4+\frac{5(17a_4^2+20a_6)}{64}\varepsilon+O(\varepsilon^2)\bigr]\), so the Eckart-null invariant equals the energy slope of the second period.

At a single energy, with \(r^2=(E-V_{\mathrm{R}})/\Delta V_\ddagger\), reactant-referenced period phase \(\alpha_E=2(E-V_{\mathrm{R}})\tau_{\mathrm{half}}/\hbar\), and \(B_0=W/\hbar+\alpha_E\), the same moments admit the closed form
\begin{equation}
\begin{split}
 G(E)&=\frac{e^{2W(E)/\hbar}}{1+\exp\!\bigl(2W(E)/\hbar+\Delta\sigma_{\mathrm{G}}(E)\bigr)},\\
 \Delta\sigma_{\mathrm{G}}&=w_{\mathrm{anh}}\Bigl[\sqrt{4B_0^2-\pi^2}-2B_0+2\ln\bigl(1+e^{-\sqrt{4B_0^2-\pi^2}}\bigr)\\
 &\qquad\quad-2\ln\bigl(1-e^{-2\alpha_E}\bigr)\Bigr],
\end{split}
 \label{eq:goswami-fixed-energy}
\end{equation}
where \(G(E)\) multiplies the primitive transmission.
The probability \(e^{-2W(E)/\hbar}G(E)\) gives Kemble's result at \(w_{\mathrm{anh}}=0\) and the symmetric Eckart result at \(w_{\mathrm{anh}}=1\) with the corresponding Eckart moments, assuming \(2B_0\ge\pi\) and exact turning points.
The weight interpolates between the two from the moment deviations, \(w_{\mathrm{anh}}=x/z+40(d_1-3d_2)/\varepsilon\) limited to \([0,4]\), where \(x\) and \(z\) are the roots continuous from zero of \(x+2x^2=3(4d_2-d_1)\) and \(z+2z^2=(1-r)/(1+r)\); it equals 0 on a parabolic barrier and 1 on a symmetric Eckart barrier.
The released crate implements and unit-tests eq~\eqref{eq:goswami-fixed-energy}, whereas all thermal benchmarks use the thermal integral \(G(\beta)\) of eq~\MSref{eq:goswami-factor}.

The two functions supplied by an orbit family, the period \(\tau(E)=-\hbar W_0'(E)\) and the curvature integral \(H(E)=\oint V_{ss}\,d\tau\), are Abel transforms of a one-dimensional barrier \(V(s)\) in mass-weighted arc length.
With branches \(s_-(V)<s_+(V)\), width \(w(V)=s_+-s_-\), and slope sum \(S(V)=|V'(s_+)|+|V'(s_-)|\) at height \(V\),
\begin{equation}
\begin{split}
 \tau(E)&=\sqrt2\int_E^{V_\ddagger}\frac{-w'(V)}{\sqrt{V-E}}\,dV,\\
 H(E)&=\sqrt2\int_E^{V_\ddagger}\frac{S'(V)}{\sqrt{V-E}}\,dV,
\end{split}
 \label{eq:abel-forward}
\end{equation}
because \(V_{ss}\,ds=dV'\) along each branch.
Both invert in closed form using \(S(V_\ddagger)=0\),
\begin{equation}
\begin{split}
 w(V)&=\frac{1}{\sqrt2\,\pi}\int_V^{V_\ddagger}\frac{\tau(E)}{\sqrt{E-V}}\,dE,\\
 S(V)&=-\frac{1}{\sqrt2\,\pi}\int_V^{V_\ddagger}\frac{H(E)}{\sqrt{E-V}}\,dE.
\end{split}
 \label{eq:abel-inverse}
\end{equation}
The classical action inversion fixes the width~\cite{cole1978inversion,balantekin1983inversion}, while the curvature integral constrains the branch slopes \(g_\pm=|ds_\pm/dV|\) via \(g_++g_-=-w'\) and \(1/g_++1/g_-=S\), giving the quadratic \(g^2+w'g-w'/S=0\).
Local two-branch reconstruction requires \(-w'>0\), \(S>0\), and \((-w')S\ge4\), with branch tracking through any coincidence of roots; for distinct continuous roots the remaining freedoms are a common translation and a reflection.
Computing quantum scattering on the reconstructed barrier yields \(N_{\mathrm{inv}}(E)\) without WKB truncation and defines \(G_{\mathrm{inv}}(\beta)\) in eq~\MSref{eq:goswami-factor}.
Because the bounce family ends at the higher asymptote, on an exoergic barrier the product wing below the reactant threshold is continued either by an exponential approach matched in value, slope, and curvature, or along a downhill profile from the saddle.

For the dynamic variant \(G_{\mathrm{dyn}}(\beta)\), whose Pad\'e-[1/1] phase is \(W_2^{\mathrm{dyn}}(E)=W_2(E)/[1+\max(0,W_{2,\ddagger}-W_2(E))]\), the energy integral is evaluated about the mode \((E_{\mathrm{MAP}}(\beta),H_{\mathrm{MAP}}(\beta))\) of \(\ell(E;\beta)=-\beta(E-V_\ddagger)-\operatorname{softplus}(W_0+W_2^{\mathrm{dyn}})\) by split-Laplace core--tail quadrature, monitored by Pareto-smoothed importance sampling (PSIS)~\cite{vehtari2024} and the Zhang--Stephens tail diagnostic \(\hat{k}(\beta)\)~\cite{zhang2009}, escalating to Neal doubling slice sampling~\cite{neal2003} with Meng--Wong bridge sampling~\cite{meng1996} when needed.
This multidimensional Laplace--PSIS--bridge quadrature extends to \(d\ge 1\) via Rue central-composite designs~\cite{rue2009} and resides in \texttt{rgmin::laplace\_\allowbreak quad}.
Independent CmdStan~2.40.0 NUTS plus Meng--Wong bridge sampling across \V{gos.stan.count} Eckart temperatures (\(\rho\in[0.6,3.0]\)) reproduces \(G_{\mathrm{dyn}}(\beta)\) within \(\V{gos.stan.maxDiffPct}\%\) (bridge RRMSE \(\le \V{gos.stan.maxRrmse}\%\); Table~\ref{tab:si-goswami-stan}).
On the \V{inv.sym.rows} Gaussian, Lorentz\(^{-2}\), and broad-sech rows with \(0.6\le\rho\le 3\) (record \texttt{benchmarks/family\_\allowbreak inversion\_\allowbreak multisystem.txt}), \(G_{\mathrm{inv}}\) stays within \V{inv.sym.maxInvTwo}\% of the exact factor for \(\rho\le 2\) and within \V{inv.sym.maxInv}\% at \(\rho=3\) (where \(G\) errs by up to \V{inv.sym.maxG}\%), cutting the \(\rho=3\) Gaussian errors from \V{inv.gau6.r3.G}\% to \V{inv.gau6.r3.inv}\% (\(\alpha=6\)) and from \V{inv.gau12.r3.G}\% to \V{inv.gau12.r3.inv}\% (\(\alpha=12\)).
On asymmetric Eckart barriers, exponential continuation below threshold gives maximum errors of \V{inv.asym.minInv}\% to \V{inv.asym.maxInv}\% (comparable to \(G\) at \V{inv.asym.minG}\% to \V{inv.asym.maxG}\%), whereas continuing along the downhill barrier profile lowers every barrier error to at most \V{inv.asym.maxPath}\%.

\begin{figure*}[tbp]\centering
\includegraphics[width=\textwidth]{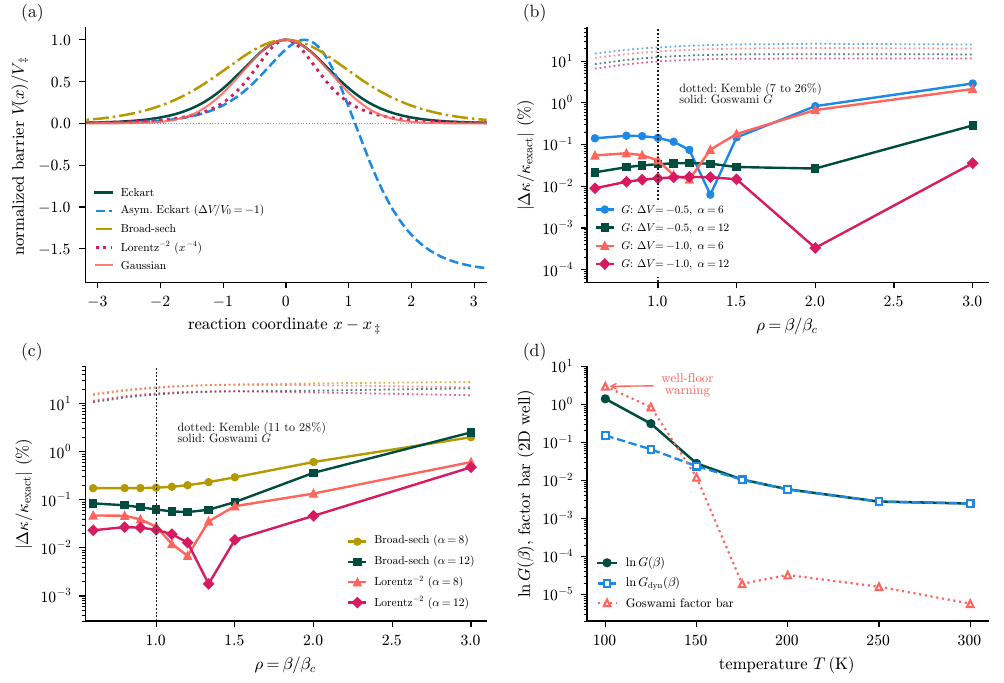}
\caption{\textbf{Multi-system Goswami factor verification across barrier shapes, asymmetry, algebraic wings, and the 2D proton double well.}
(a)~Normalized barrier profiles \(V(x)/V_\ddagger\) of the five one-dimensional test classes spanning exponential, strongly exothermic asymmetric, flat-top, entire Gaussian, and algebraic \(x^{-4}\) tails.
(b)~Relative tunneling error on asymmetric Eckart barriers (\(\Delta V/V_0=-0.5,-1.0\); \(\alpha=6,12\)) for Goswami \(G(\beta)\) (solid) vs uncorrected Kemble transmission (dotted).
(c)~Relative tunneling error on non-Eckart flat-top broad-sech and algebraic Lorentz\(^{-2}\) barriers (\(\alpha=8,12\)).
(d)~Multiplicative Goswami factor \(\ln G(\beta)\), dynamic \(\ln G_{\mathrm{dyn}}(\beta)\), and total Goswami factor error bar on the coupled two-dimensional proton-transfer double well (\(100\) to \(300\,\mathrm{K}\)), illustrating automatic detection of well-floor proximity below \(150\,\mathrm{K}\).}
\label{fig:si-goswami-barriers}
\SIalt{The curves separate barriers with similar heights by their widths, shoulders and tails. A second panel compares errors with and without the correction for two different downhill energy changes.}

\end{figure*}

The seventh benchmark (\texttt{si-\allowbreak goswami-\allowbreak factor}, Tables~\ref{tab:si-goswami-factor} to \ref{tab:si-goswami-cbe} and Figure~\ref{fig:si-goswami-barriers}) evaluates the Goswami factor \(G(\beta)\) of eq~\MSref{eq:goswami-factor} and its dynamic variant \(G_{\mathrm{dyn}}(\beta)\) across \V{goswami.multi.rows} verified rows in \texttt{benchmarks/\allowbreak goswami\_\allowbreak factor\_\allowbreak multisystem.capnp} (alongside the \V{goswami.genoa.rows}-row Genoa cross-check in \texttt{benchmarks/\allowbreak snellius/\allowbreak goswami\_\allowbreak factor\_\allowbreak genoa.capnp}).
Eight physical families are tested: symmetric Eckart (\(\alpha=6,12\)), asymmetric Eckart (\(\Delta V/V_0=-0.5,-1.0\); \(\alpha=6,12\)), non-Eckart Gaussian (\(\alpha=6,12\)), flat-top broad-sech (\(V=(1+\tfrac12 x^2)\operatorname{sech}^2 x\); \(\alpha=8,12\)), algebraic-wing Lorentz\(^{-2}\) (\(V=(1+x^2)^{-2}\); \(\alpha=8,12\)), dual-crossover H/D kinetic isotope effects across three barriers, the coupled two-dimensional proton-transfer double well (\(100\) to \(300\,\mathrm{K}\)), and full 18-DOF \(\mathrm{H+CH_4}\) across \(T_c=\V{cv.Tc}\) (\(200\) to \(460\,\mathrm{K}\)).
Exact one-dimensional rates come from closed-form Eckart transmission for symmetric and asymmetric Eckart profiles and from converged Riccati log-derivative quantum scattering for general non-Eckart barriers; on all four asymmetric Eckart parameterizations, analytical and Riccati oracles agree within \V{gos.xcheck.minDiff} to \V{gos.xcheck.maxDiff}.
Across all five barrier classes at \(\alpha=12\) and \(\rho=1.0\), \(G(\beta)\) cuts transmission errors by \(\V{gos.a12.r1.gainMin}\times\) to \(\V{gos.a12.r1.gainMax}\times\) relative to uncorrected Kemble transmission (Table~\ref{tab:si-goswami-factor}).
Across the dual-crossover H/D KIE gap \(T_c(\mathrm{D})<T<T_c(\mathrm{H})\), \(G(\beta)\) holds errors within \(\V{gos.kieEck.gap.maxG}\%\) on Eckart, \(\V{gos.kieAsym.gap.maxG}\%\) on asymmetric Eckart, and \(\V{gos.kieGau.gap.maxG}\%\) on Gaussian (Table~\ref{tab:si-goswami-kie}).
On 18-DOF \(\mathrm{H+CH_4}\), multiplying \(\kappa_{\mathrm{inst}}\) by \(G(\beta)\) removes the 320 to 330~K caustic upturn and lowers the 300~K instanton/MCTDH ratio from \V{lit.ratio300} to \V{gos.cbe.t300.mctdhRatio} (Table~\ref{tab:si-goswami-cbe}).
The 250~K ratio is unchanged at \V{gos.cbe.t250.mctdhRatio}.
The factor is truncated at the second period \(W_2\) and loses accuracy in deep tunneling: on symmetric Eckart at \(\rho=6\) its error is \V{gos.eck12.r6.G}\% (\(\alpha=12\)) and \V{gos.eck6.r6.G}\% (\(\alpha=6\)).
On Gaussian barriers \(G_{\mathrm{dyn}}(\beta)\) improves the \(\rho=3\) rows and is less accurate than static \(G(\beta)\) for \(\rho\le 1.5\) and at \(\rho=2\) for \(\alpha=12\); at \(\rho=2\) for \(\alpha=6\) it errs by \V{gos.gau6.r2.Gdyn1}\% against \V{gos.gau6.r2.G1}\% (Table~\ref{tab:si-goswami-factor}).
Rows computed on the \texttt{slice-\allowbreak bridge} tier carry Monte Carlo error at the percent level, which is why \(G\) and \(G_{\mathrm{dyn}}\) differ there on Eckart barriers, where the two phases are identical.

\paragraph{Comparison of uniform approximations.}
On the symmetric Eckart barrier the analytic uniform connection and its implementation agree to \V{gos.h2h.uniCheck} in \(\ln\kappa\) at seven temperatures (\path{data/records/goswami-eckart-headtohead.json} and \path{data/records/uniform-crossover-driver-v0.4.4.json}).
The leading-order uniform connection of Lawrence~\cite{lawrence2024uniform} errs by \V{gos.h2h.uniWinMin}\% to \V{gos.h2h.uniWinMax}\% over \(0.6\le\rho\le 1.5\) (\V{gos.h2h.eck12.r1.uni}\% at \(\rho=1\), \(\alpha=12\), against \V{gos.eck12.r1.G3}\% for \(G(\beta)\)).
Second-order vibrational perturbation theory (SCTST) at the saddle point with its constant term~\cite{miller1990sctst,hernandez1993} matches the same order on Eckart (\V{gos.h2h.eck12.r1.sctst}\% at \(\alpha=12\) and \V{gos.h2h.eck6.r1.sctst}\% at \(\alpha=6\) at \(\rho=1\), against \V{gos.h2h.eck12.r1.flux}\% and \V{gos.h2h.eck6.r1.flux}\% for the constant-\(W_2\) flux; both grow to \V{gos.h2h.eck6.r6.sctst}\% and \V{gos.eck6.r6.G}\% at \(\rho=6\), \(\alpha=6\), while constant-\(W_2\) flux gives \V{gos.h2h.eck6.r6.flux}\%).
On the \V{gos.h2h.nonEck.rows} non-Eckart Gaussian, Lorentz\(^{-2}\), and broad-sech rows over \(0.6\le\rho\le 1.5\), saddle-point SCTST errs by up to \V{gos.h2h.nonEck.sctstMax}\% (\V{gos.h2h.gau12.r1.sctst}\%, \V{gos.h2h.lor12.r1.sctst}\%, and \V{gos.h2h.broad12.r1.sctst}\% at \(\rho=1\), \(\alpha=12\)), whereas \(G(\beta)\) stays within \V{gos.h2h.nonEck.gMax}\% and gives smaller absolute errors in \V{gos.h2h.nonEck.gWins} cases.
Against the fourth-order and modified-potential SCTST tabulations at \(\alpha=12\)~\cite{pollak2024hbar4} (reproducing the exact column to \V{gos.h2h.svpt.exactGap}) at \(u=\hbar\beta\omega^\ddagger=6\), 12, and 20, fourth-order SCTST errs by \V{gos.h2h.svpt.u6.s4}\%, \V{gos.h2h.svpt.u12.s4}\%, and \V{gos.h2h.svpt.u20.s4}\%, modified fourth-order by \V{gos.h2h.svpt.u6.m4}\%, \V{gos.h2h.svpt.u12.m4}\%, and \V{gos.h2h.svpt.u20.m4}\%, and modified second-order by \V{gos.h2h.svpt.u6.m2}\%, \V{gos.h2h.svpt.u12.m2}\%, and \V{gos.h2h.svpt.u20.m2}\%, compared with \V{gos.h2h.svpt.u6.G}\%, \V{gos.h2h.svpt.u12.G}\%, and \V{gos.h2h.svpt.u20.G}\% for the constant-\(W_2\) flux.
Perturbatively corrected instanton theory~\cite{lawrence2023pc,dusek2026} errs near crossover by \V{gos.h2h.eck12.r12.pcLin}\% (\(\alpha=12\)) and \V{gos.h2h.eck6.r12.pcLin}\% (\(\alpha=6\)) at \(\rho=1.2\), while outperforming \(G(\beta)\) in deep tunneling at \(\rho=6\) (\V{gos.h2h.eck12.r6.pcLin}\% and \V{gos.h2h.eck6.r6.pcLin}\% against \V{gos.eck12.r6.inst}\% and \V{gos.eck6.r6.inst}\% for bare instantons and \V{gos.eck12.r6.G}\% and \V{gos.eck6.r6.G}\% for \(G\)).

\paragraph{Transverse anharmonicity.}
The CBE family in Figure~\MSref{fig:goswami}c comprises \V{gos.cbe.family.nodes} orbits and required \V{gos.cbe.family.forces} gradients and \V{gos.cbe.family.hvps} Hessian--vector products.
Scattering on the reconstructed barrier changes the longitudinal flux by at most \V{inv.cbe.maxGap}\% from 200 to 460~K.

Let \(\Delta S\) be the displaced potential action with its expansion through quadratic order subtracted.
We evaluate \(\langle\exp(-\Delta S)\rangle\) for Gaussian displacements in the plane perpendicular to the orbit at each imaginary time.
The potential contribution requires energies only.
The Pareto diagnostic for direct importance sampling revealed a heavy tail, so we annealed a population of paths from the Gaussian to the full weight (\path{benchmarks/fluctuation_factor.txt}).
On the coupled Eckart--Morse benchmark at coupling widths 0.5, 1, and 2, the sampled shift in \(\ln\kappa\) is \V{fluct.em.half.sampled}, \V{fluct.em.one.sampled}, and \V{fluct.em.two.sampled} against exact coupled-channel shifts \V{fluct.em.half.exact}, \V{fluct.em.one.exact}, and \V{fluct.em.two.exact} (seed spread \(\approx 0.02\)).
On \(\mathrm{H+CH_4}\) at 300~K, the log factor equals \(\V{fluct.cbe.t300.orbit}\pm\V{fluct.cbe.t300.orbitBar}\) on the orbit and \(\V{fluct.cbe.t300.reactant}\pm\V{fluct.cbe.t300.reactantBar}\) on the separated reactants, cancelling to \(\V{fluct.cbe.t300.ratio}\pm\V{fluct.cbe.t300.ratioBar}\) in \(\ln k\) (\(\V{fluct.cbe.t300.ratioFine}\pm\V{fluct.cbe.t300.ratioFineBar}\) on a doubled grid); at 250~K the net shift is \(\V{fluct.cbe.t250.ratio}\pm\V{fluct.cbe.t250.ratioBar}\) (a factor of \V{fluct.cbe.t250.factor}).

\begin{table*}[htbp]\centering\scriptsize\renewcommand{\arraystretch}{0.70}\setlength{\tabcolsep}{3.0pt}
\resizebox{\textwidth}{!}{%
\begin{tabular}{llrrrrrl}
\toprule
barrier & \(\rho=\beta/\beta_c\) & \(\ln\kappa_{\mathrm{exact}}\) & inst.\ err. & Kemble err. & Goswami \(G\) err. & \(G_{\mathrm{dyn}}\) err. & tier \\
\midrule
\input{tables/si-goswami-factor.tex} 
\bottomrule
\end{tabular}}
\caption{Relative errors in \(\kappa\) across the crossover for five barrier families. We compare steepest descent, Kemble transmission with \(W_2=0\), the static factor \(G\) and its dynamic form \(G_{\mathrm{dyn}}\). The last column identifies the quadrature used for \(G_{\mathrm{dyn}}\).}
\label{tab:si-goswami-factor}
\SIalt{Several entries near crossover are refused. Finite estimates can fall on either side of the reference.}
\end{table*}

\begin{table*}[htbp]\centering\scriptsize\setlength{\tabcolsep}{3.2pt}
\resizebox{\textwidth}{!}{%
\begin{tabular}{lrrrrrrrl}
\toprule
barrier & \(\rho\) & \(\ln\kappa_{\mathrm{exact}}\) & Rust \(\ln\kappa_{\mathrm{dyn}}\) & Stan+Bridge \(\ln\kappa\) & Stan vs Rust & Bridge RRMSE & PSIS \(\hat{k}\) & Rust tier \\
\midrule
\input{tables/si-goswami-stan.tex} 
\bottomrule
\end{tabular}}
\caption{Independent CmdStan~2.40.0 (NUTS, 2 chains \(\times\) 1000 post-warmup draws) plus Meng--Wong optimal bridge sampling cross-validation of the pure-Rust dynamic Goswami factor \(G_{\mathrm{dyn}}(\beta)\) across above-crossover, crossover, and deep-tunneling regimes (\texttt{workflow/stan/goswami\_\allowbreak flux.stan}, record \texttt{benchmarks/dynamic\_\allowbreak goswami\_\allowbreak stan\_\allowbreak validation.json}).}
\label{tab:si-goswami-stan}
\SIalt{Two ways of estimating the same integral are compared for each barrier. The last numerical column expresses the disagreement on the scale of the sampling uncertainty.}
\end{table*}

\begin{table*}[htbp]\centering\scriptsize\setlength{\tabcolsep}{3.5pt}
\begin{tabular}{lrrrrrrr}
\toprule
barrier (\(\alpha_{\mathrm{H}}=8\)) & \(T/T_c(\mathrm{H})\) & \(\mathrm{KIE}_{\mathrm{exact}}\) & Bell err. & inst.\ err. & Kemble err. & Goswami \(G\) err. & \(G_{\mathrm{dyn}}\) err. \\
\midrule
\input{tables/si-goswami-kie.tex} 
\bottomrule
\end{tabular}
\caption{Dual-crossover H/D tunneling kinetic isotope effects (\(\mathrm{KIE}_{\mathrm{exact}}\equiv\kappa_{\mathrm{H}}/\kappa_{\mathrm{D}}\)) across \(T_c(\mathrm{D})=0.707\,T_c(\mathrm{H})<T<T_c(\mathrm{H})\) on symmetric Eckart, asymmetric Eckart (\(\Delta V/V_0=-0.5\)), and non-Eckart Gaussian barriers (\texttt{benchmarks/goswami\_\allowbreak factor\_\allowbreak multisystem.capnp}).}
\label{tab:si-goswami-kie}
\SIalt{The ratio of the two isotope factors changes as the heavier and lighter isotopes cross over at different temperatures. Divergent and unavailable estimates have separate entries.}
\end{table*}

\begin{table*}[htbp]\centering\scriptsize\setlength{\tabcolsep}{3.5pt}
\begin{tabular}{lrrrrrrr}
\toprule
system & \(T\) (K) & \(\rho=\beta/\beta_c\) & \(\ln\kappa_{\mathrm{inst}}\) & \(\ln\kappa_{\mathrm{Bell}}\) & \(\ln G(\beta)\) & \(\ln(\kappa_{\mathrm{inst}}G)\) & factor bar \\
\midrule
\input{tables/si-goswami-cbe.tex} 
\bottomrule
\end{tabular}
\caption{Multi-dimensional Goswami factor validation on 18-DOF \(\mathrm{H+CH_4}\) (CBE surface, \(T_c=\V{cv.Tc}\)) and the coupled 2D proton-transfer double well (\texttt{benchmarks/goswami\_\allowbreak factor\_\allowbreak multisystem.capnp}).
\textsuperscript{a}At and above \(T_c\) on \(\mathrm{H+CH_4}\), where no steepest-descent bounce exists, the column reports the dimensionless uniform Goswami flux \(\ln I_G(\beta)\); on the coupled 2D well at \(200\,\mathrm{K}\), where the 2D instanton search did not converge, the combined 2D entry is omitted.}
\label{tab:si-goswami-cbe}
\SIalt{Each row adds a correction to the logarithm of the factor. For methane at 200 K the correction adds about 0.13, compared with about 0.0025 for the well at 300 K.}
\end{table*}

\clearpage
\section{Learned potentials and the hydrogen exchange calculation}\label{sec:si-mlip-qmc}

We obtained energies and forces for \texttt{MACE-\allowbreak OFF23-\allowbreak M}~\cite{kovacs2025} and \texttt{PET-\allowbreak MAD}~\cite{mazitov2025,bigi2026metatensor} through the Atomic Simulation Environment~\cite{larsen2017ase}.
For \texttt{PET-\allowbreak MAD} we displaced each Cartesian coordinate by \(\pm10^{-3}\,a_0\) to form the Hessian by central differences of the gradient.
We used the same displacement to check the first column of the automatically differentiated \texttt{MACE-\allowbreak OFF23-\allowbreak M} Hessian.
We symmetrized both Hessians.
The malonaldehyde calculations in Table~\ref{tab:si-mlip-instanton} use \(K=12\) and \(J=10\) and rings with \(N=16,32,64\) at the lowest sampled temperature for each potential.
The H~+~H\(_2\) barrier check compares a fixed collinear geometry (\(r_1=r_2=0.9297\)~\AA) with the optimized reactants.
We use the recorded values in \texttt{qmc\_\allowbreak mlip\_\allowbreak benchmarks.capnp}. The record does not uniquely identify the downloaded potential weights. The timing rows therefore describe those runs only.

\subsection{Conditional energy correction}
\begin{figure*}[tbp]\centering
\includegraphics[width=\textwidth]{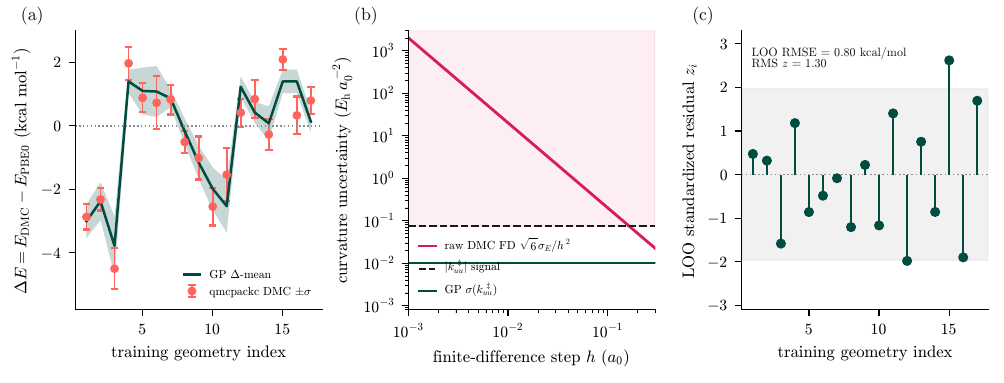}
\caption{Diagnostics for the conditional correction on H~+~H\(_2\).
(a)~Difference between DMC and PBE0 energies, with estimated blocking errors and the symmetric GP fit.
(b)~Noise \(\sqrt{6}\,\sigma_E/h^2\) in a second difference for equal independent energy errors. The two horizontal lines give the absolute saddle curvature and its conditional standard deviation.
(c)~Standardized leave-one-out residuals at fixed fit parameters. Their root mean square is \V{qmc.h3.looRmsZ}.}
\label{fig:si-qmc-diagnostics}
\SIalt{Energy points with vertical uncertainty bars constrain a smooth symmetric fit. As the displacement shrinks, the uncertainty in a curvature obtained by differencing grows as the inverse square of that displacement.}

\end{figure*}

We computed the all-electron DMC energies in Table~\ref{tab:si-qmc-dmc-points} with QMCPACK~\cite{kent2020} through the \texttt{qmcpackc}~0.2.1 interface~\cite{goswami2026qmcpackc}.
At \V{qmc.h3.nPlateau} of \V{qmc.h3.nPoints} geometries the blocking estimate reached its plateau criterion.
We retain all geometries and treat the estimated standard errors as given.
Near the saddle the standard error of one energy is \(\V{qmc.h3.sigSaddleHa}\,E_h\).
For three independent energies with this uncertainty, a centered second difference at spacing \(0.01\,a_0\) would have a standard error of \(\V{qmc.h3.fdNoise001}\,E_h/a_0^2\) (Figure~\ref{fig:si-qmc-diagnostics}b).
The input features are the three inverse internuclear distances. A squared-exponential kernel uses a shared length scale for the two adjacent bonds, and a second one for the end-to-end distance.
We average the kernel over exchange of the end atoms.
Subtracting the energy correction of the first reactant geometry defines the constant mean.
The covariance \(C\) is the symmetrized kernel plus the diagonal DMC variances and a numerical diagonal of \(10^{-12}\,E_h^2\).
A quadratic penalty on the log signal scale and log length scales has coefficient 0.05 and centers \((-4.5,-0.3,-0.3)\) in atomic units.
For centered observations \(y\), the conditional leave-one-out residual is \((C^{-1}y)_i/(C^{-1})_{ii}\) with observation variance \(1/(C^{-1})_{ii}\).
Holding the mean and fitted hyperparameters fixed gives a leave-one-out root-mean-square error of \V{qmc.h3.looRmse}~kcal\,mol\(^{-1}\) (Figure~\ref{fig:si-qmc-diagnostics}c).
The fitted barrier is \(\V{qmc.h3.gpBarrier}\pm\V{qmc.h3.gpBarrierErr}\)~kcal\,mol\(^{-1}\).
The conditional intervals use 200 draws of the latent correction at the measured geometries, interpolated with the same kernel.
They omit conditional variation between those geometries, hyperparameter uncertainty, fixed-node bias and kinetic-model error.
Centering the penalty and its search bounds on empirical signal and distance scales changes the 300~K fitted-surface rate by \(\V{hfit.priorPct}\%\).

\subsection{Electronic grid and rate calculation}
The collinear PBE0 and unrestricted CCSD(T) energies use the aug-cc-pVTZ basis on ten bond lengths per axis with exchange symmetry.
For the three independent pairs with both lengths exceeding \(4.2\,a_0\), the spline boundary uses fixed values of \(-1.5015\) and \(-1.4999\,E_h\), respectively.
The remaining 52 pairs were recalculated with explicit convergence checks. Two stretched geometries required a second-order self-consistent-field iteration.
The largest unrestricted Hartree--Fock \(\langle S^2\rangle\) is \V{hfit.spin}, compared with 0.75 for a pure doublet.
We keep these calculations as sensitivity tests.
Using the checked electronic grid changes the 15 archived rates by at most \V{hfit.gridPct}\% at fixed fitting protocol.
The transverse bend uses a displacement of 0.05~rad at \(r_1=r_2=1.757\,a_0\).

For \(u=(r_2-r_1)/2\) we relax \(s=(r_1+r_2)/2\) at 41 points from 0 to \(3\,a_0\).
The kinetic mass is \(m_{\mathrm H}[2/3+2(ds/du)^2]\).
We interpolate the transverse zero-point energy between reactant and saddle values using the fraction of the electronic barrier height, clipped to \([0,1]\).
With the resulting path energy \(V_a\), the sub-barrier action in atomic units is
\begin{equation}
W(E)=4\int_0^{u_{\rm turn}}\!\sqrt{2m_{\rm eff}(u)[V_a(u)-E]}\,du .
\end{equation}
The action uses 64 sine-transformed midpoint samples, with the turning point capped at the grid edge.
Above the barrier we take \(W=-2\pi(E-V_a^\ddagger)/\omega_b\).
We multiply the harmonic transition-state rate by
\begin{equation}
\kappa_{\rm WKB}=\beta\int_{V_{a,\rm r}}^{V_a^\ddagger+14/\beta}
\frac{\exp[-\beta(E-V_a^\ddagger)]}{1+\exp W(E)}\,dE ,
\end{equation}
using 48 Gauss--Legendre nodes on each side of the barrier (Table~\ref{tab:si-qmc-rates}).
The separate two-coordinate diagnostic uses \(K=16\), \(J=10\) for \(T<0.92T_c\), with one negative mode and a projected residual check.
On the fitted surface the WKB and two-coordinate factors are respectively \V{hfit.wkb200} and \V{hfit.spectral200} at 200~K and \V{hfit.wkb300} and \V{hfit.spectral300} at 300~K.
The two-coordinate factors have no adaptive cutoff check. Neither the tabulated rates nor their intervals use those factors.

\begin{table*}[htbp]\centering\scriptsize\setlength{\tabcolsep}{3.0pt}
\resizebox{\textwidth}{!}{%
\begin{tabular}{lllrrrrrrrr}
\toprule
model & system & method & \(T\) (K) & \(V_\ddagger\) (kcal/mol) & \(\nu_b\) (cm\(^{-1}\)) & \(T_c\) (K) & \(\ln\kappa\) & Hess.\ calls & grad.\ calls & wall (s) \\
\midrule
\input{tables/si-mlip-instanton.tex} 
\bottomrule
\end{tabular}}
\caption{Barrier and fluctuation diagnostics for the two learned potentials. The MACE calculation uses automatic differentiation for the Hessian and the PET calculation uses finite differences of forces. Times are recorded wall seconds.}
\label{tab:si-mlip-instanton}
\SIalt{Negative barrier estimates identify cases where the learned surface cannot reproduce the expected barrier. Blank diagnostics indicate that the corresponding calculation did not establish the quantity.}
\end{table*}

\begin{table*}[htbp]\centering\scriptsize\setlength{\tabcolsep}{2.5pt}
\resizebox{\textwidth}{!}{%
\begin{tabular}{rllrrrrrr}
\toprule
\# & label & \(r_1, r_2, \theta\) (\(a_0, ^\circ\)) & \(E_{\mathrm{PBE0}}\) (\(E_{\mathrm{h}}\)) & \(E_{\mathrm{CCSD(T)}}\) (\(E_{\mathrm{h}}\)) & \(E_{\mathrm{DMC}}\pm\sigma\) (\(E_{\mathrm{h}}\)) & sec/blk/MSER (plat.) & \(\Delta E_{\mathrm{DMC}}\) (kcal/mol) & \(\Delta E_{\mathrm{GP}}\) (kcal/mol) \\
\midrule
\input{tables/si-qmc-dmc-points.tex} 
\bottomrule
\end{tabular}}
\caption{All-electron DMC with aug-cc-pVTZ Slater--Jastrow trials for H~+~H\(_2\). The blocking estimates and plateau indicators refer to sampling uncertainty. The predicted correction is relative to PBE0.}
\label{tab:si-qmc-dmc-points}
\SIalt{The geometries sample separated reactants, exchange configurations and bent structures. Each energy estimate is accompanied by its sampling uncertainty, allowing the variation across geometries to be compared with noise.}
\end{table*}

\begin{table*}[htbp]\centering\scriptsize\setlength{\tabcolsep}{3.5pt}
\resizebox{\textwidth}{!}{%
\begin{tabular}{rrrrrrr}
\toprule
\(T\) (K) & PBE0 & CCSD(T) & DMC + GP & Central 95\% & QD (BKMP2) & GP / QD \\
\midrule
\input{tables/si-qmc-rates.tex} 
\bottomrule
\end{tabular}}
\caption{H~+~H\(_2\) bimolecular rates in \(\mathrm{cm^3\,molecule^{-1}\,s^{-1}}\). The first three predictions use the same relaxed-path WKB calculation. The interval applies to the GP prediction. The quantum dynamics (QD) calculation uses the BKMP2 potential~\cite{boothroyd1996,vanicek2005}.}
\label{tab:si-qmc-rates}
\SIalt{Rates rise with temperature. At 200 K the median corrected estimate is about four fifths of the quantum reference and the conditional interval extends to both sides of that reference.}
\end{table*}

\section{The symmetry-protected soft doublet in hydrogen abstraction from methane at 150~K}\label{sec:si-doublet}

The records under \texttt{data/\allowbreak records/\allowbreak cbe-\allowbreak doublet/} examine the fluctuation spectrum of the 64-bead H~+~CH\(_4\) ring at 150~K on the surface of Corchado, Bravo and Espinosa-Garc\'{\i}a~\cite{corchado2009}.
The ring is held on a fixed slice that removes its seven collective directions, three translations, three rotations and the time origin.
Every number in this section is a local fluctuation factor of that finite ring in units of the harmonic value.
None is extrapolated in the number of beads, normalized by the reactant, or a rate, and the factor \(\kappa\) of Section~\MSref{sec:h2h} is the harmonic instanton factor and does not include them.
Lengths are mass-weighted atomic units and actions are in units of \(\hbar\).

\subsection{Stabilizer and representation content}\label{sec:si-doublet-symmetry}

A cyclic permutation of the three spectator hydrogens followed by one proper rotation, found by orthogonal Procrustes alignment over all mass-centred beads, maps the ring onto itself to \V{dbl.cycleErr} of its norm.
The exchange of two of them followed by an improper rotation does so to \V{dbl.mirrorErr}.
Both operations commute with the projected ring Hessian, to \V{dbl.commRot} and \V{dbl.commMir} in the relative Frobenius norm, so the ring has the point group \(C_{3v}\) and its fluctuation modes carry the representations \(A_1\), \(A_2\) and \(E\).
The unstable mode, with eigenvalue \V{dbl.lamNeg}, has characters \V{dbl.chiRotA} and \V{dbl.chiMirA} under the rotation and the mirror and is \(A_1\).
The two lowest positive eigenvalues, \V{dbl.lamEa} and \V{dbl.lamEb}, differ by \V{dbl.lamSplit} of their value and have joint characters \V{dbl.chiRotE} and \V{dbl.chiMirE}: they are one copy of \(E\).
Both are even under reversal of the bead index, and the next positive eigenvalue is \V{dbl.hardMinPos}.
The largest matrix element of either operation between the unstable mode and the doublet is \V{dbl.mixAE}.

By Schur's lemma an invariant quadratic form is \(\lambda I_2\) on one copy of \(E\) and has no block between \(E\) and \(A_1\).
No harmonic treatment therefore lifts the doublet or mixes it with the unstable mode, and a surrogate that splits the doublet or couples it to \(A_1\) describes a channel the symmetry forbids.
The harmonic factor of the doublet is \(1/\lambda\), so a Gaussian uncertainty in \(\lambda\) with nonzero density at \(\lambda=0\) gives that factor a divergent mean and variance.

\subsection{Reduced action and the quartic carrier}\label{sec:si-doublet-carrier}

Write \(q=q_0+v(z)+y\) on the slice, with \(z\in\mathbb R^2\) in the doublet and \(y\) in its orthogonal complement, which contains the unstable mode and has the signed invertible Hessian \(D\).
With \(T\) and \(Q_4\) the third and fourth derivatives of the ring action at \(q_0\), hard stationarity gives \(y(z)=-\tfrac12 D^{-1}T[v,v]+O(|z|^3)\) and
\begin{equation}
\Delta S=\tfrac12\lambda r^2+\tfrac16 T[v,v,v]
+\tfrac1{24}\bigl(Q_4[v,v,v,v]-3\,\langle T[v,v],D^{-1}T[v,v]\rangle\bigr)+O(r^5),
\label{eq:si-doublet-reduced}
\end{equation}
the form of eq~\eqref{eq:ls-quartic} with the signed solve \(D^{-1}\) in place of a positive one.
The absence of a quadratic block between \(A_1\) and \(E\) does not remove the relaxation term, because \(\operatorname{Sym}^2E\) contains \(A_1\) and \(E\).
The \(C_{3v}\) invariants through fourth degree are \(r^2\), \(r^3\cos3\theta\) and \(r^4\), with \(\theta\) measured from the mirror axis, so
\begin{equation}
U(r,\theta)=\tfrac12\lambda r^2+\gamma r^3\cos3\theta+\kappa_4 r^4,
\qquad
\int_{\mathbb R^2}\!e^{-U/\hbar}\,\mathrm d^2z
=2\pi\!\int_0^\infty\! r\,e^{-(\lambda r^2/2+\kappa_4 r^4)/\hbar}\,
I_0\!\left(\frac{|\gamma|r^3}{\hbar}\right)\mathrm dr .
\label{eq:si-doublet-carrier}
\end{equation}
For \(\kappa_4>0\) the integral is finite at \(\lambda=0\) with no floor on the curvature, and for \(\gamma=0\) it is eq~\eqref{eq:erfcx-crossover} with \(a=\lambda\) and \(b=4\kappa_4\).
Stationary points at positive radius need \(9\gamma^2\ge16\kappa_4\lambda\).

Differences of the analytic ring gradient at \V{dbl.jetAngles} angles and \V{dbl.jetSteps} step sizes give \(|\gamma|=\V{dbl.gamma}\) and \(\kappa_4=\V{dbl.kappa}\).
The bare fourth derivative \V{dbl.dFourBare} and the signed hard response \V{dbl.dFourRelax} cancel to \V{dbl.cancelPct}\%, so the bare quartic would overstate \(\kappa_4\) almost a hundredfold.
At the thermal radius \(r_{\mathrm{th}}=\lambda^{-1/2}=\V{dbl.rth}\) the scaled coefficients are \(|\gamma|r_{\mathrm{th}}^3=\V{dbl.gammaScaled}\) and \(\kappa_4r_{\mathrm{th}}^4=\V{dbl.kappaScaled}\), and \(9\gamma^2/(16\kappa_4\lambda)=\V{dbl.critRatio}\).
The integral of eq~\eqref{eq:si-doublet-carrier} is \V{dbl.quarticRatio} of the harmonic value \(2\pi\hbar/\lambda\), with the tail beyond the quadrature radius bounded by \V{dbl.quarticTail}.
That bound holds for the polynomial and says nothing about the surface outside the chart.

\subsection{Continuation of the hard-stationary chart}\label{sec:si-doublet-disk}

The polynomial of eq~\eqref{eq:si-doublet-carrier} is checked against the surface itself.
At \V{dbl.diskNodes} nodes, \V{dbl.diskRadial} radii \(s=r/r_{\mathrm{th}}\le\V{dbl.diskRadius}\) on each of \V{dbl.diskAngular} angles of the wedge \(0\le\theta\le\pi/3\), Newton's method with the signed hard Hessian solves hard stationarity on the true potential.
Every node has one negative hard eigenvalue, a residual of at most \V{dbl.diskResidual}, and the sign of the gauge determinant of the centre.
Table~\ref{tab:si-doublet-disk} integrates three weights over the disk by Simpson's rule: the relaxed action alone, the action with the ratio of hard determinants \(|\det D(z)/\det D(0)|^{-1/2}\), and that product with the ratio of the determinants of the seven gauge generators on the slice.
On the finest grid the local fluctuation factor is \V{dbl.diskFull} of the harmonic one, \V{dbl.diskCorrPct}\% below it, and it moves by \V{dbl.diskChange} from the next coarser grid.
The determinant and gauge ratios offset part of the reduction that the action alone gives, so the quartic carrier is a diagnostic of the reduction and the table is its measurement.
At the edge of the disk the relaxed action is \V{dbl.outerLo} to \V{dbl.outerHi}; the contribution from beyond it is not bounded, and the table is a convergence study rather than an enclosure.

The driver \texttt{si-\allowbreak cbe-\allowbreak doublet} of the crate repeats the calculation without the stored ring.
It solves the 64-bead ring from the saddle, builds the slice from the seven generators at the centre, finds the stabilizer (a cyclic-permutation residual of \V{dbl.nat.cycleErr}), and continues the same \V{dbl.diskNodes} nodes to a residual of \V{dbl.nat.residual}.
Its \(\lambda\), \(|\gamma|\) and \(\kappa_4\) agree with the values above to \V{dbl.nat.lamRel}, \V{dbl.nat.gammaRel} and \V{dbl.nat.kappaRel} in relative terms, and its quartic carrier is \V{dbl.nat.quarticRatio}.
On the finest grid it gives \V{dbl.nat.diskAction} for the action integral and \V{dbl.nat.diskFull} for the full factor, within \V{dbl.nat.actionRel} and \V{dbl.nat.fullRel} of the last row of Table~\ref{tab:si-doublet-disk}.
Its middle column is \V{dbl.nat.diskHard}, which differs by \V{dbl.nat.hardRel}: the stored slice is not spanned by the generators exactly, the hard and gauge determinants each depend on the slice, and only their product is compared (record \texttt{native-\allowbreak 150k.json}).

\begin{table}[htbp]\centering\small
\begin{tabular}{lrrr}
\toprule
radial \(\times\) angular & action & with hard determinant & with hard determinant and gauge \\
\midrule
\input{tables/si-doublet-disk.tex} 
\bottomrule
\end{tabular}
\caption{Integral over the disk \(s\le\V{dbl.diskRadius}\) of the hard-stationary chart of the soft doublet of H~+~CH\(_4\) at 150~K, relative to the harmonic doublet integral (records \texttt{continue-\allowbreak fine.json} and \texttt{disk-\allowbreak integrals.json} under \texttt{data/records/cbe-\allowbreak doublet/}).}
\label{tab:si-doublet-disk}
\SIalt{Refining the integration grid changes the last column from about 0.8661 to 0.8647. The three columns compare different weights on the same restricted disk.}
\end{table}

\subsection{Moments under an uncertain curvature}\label{sec:si-doublet-moments}

Let \(\gamma\) and \(\kappa_4\) be fixed and \(\lambda\sim N(\mu,\sigma^2)\).
The \(p\)th moment of the carrier is an integral over \(p\) radii in which the Gaussian average adds \(\sigma^2(\sum_ir_i^2)^2/(8\hbar^2)\) to the exponent.
Since \((\sum_ir_i^2)^2\le p\sum_ir_i^4\), with equality on the diagonal,
\begin{equation}
\sigma^2<\frac{8\kappa_4\hbar}{p}
\label{eq:si-doublet-coercive}
\end{equation}
makes the moment finite, and the reversed inequality makes it diverge on an open cone about the diagonal.
The second moment needs \(\sigma<2\sqrt{\kappa_4\hbar}=\V{dbl.sigmaCrit}\) here.
An uncertain cubic coefficient is worse.
A Gaussian \(\gamma\) of any nonzero variance adds \(\sigma_\gamma^2(\sum_ir_i^3\cos3\theta_i)^2/(2\hbar^2)\), which grows as \(r^6\) against the confining \(r^4\), so every moment of the globally extrapolated polynomial is infinite.
A posterior over the carrier is therefore defined on a bounded chart or not at all.

Table~\ref{tab:si-doublet-moments} evaluates the moments at the stages of the replay of Section~\ref{sec:si-doublet-acquisition}.
At \V{dbl.momA.calls} gradients \(\sigma=\V{dbl.momA.sigma}\) is far above the threshold, \V{dbl.momA.badPct}\% of the posterior lies at \(\lambda\le0\), and the carrier conditioned on \(\lambda>0\) is \(\V{dbl.momA.mean}\pm\V{dbl.momA.sd}\) of the harmonic value.
At \V{dbl.momB.calls} gradients the condition holds and the carrier is \(\V{dbl.momB.mean}\pm\V{dbl.momB.sd}\); at \V{dbl.momC.calls} it is \(\V{dbl.momC.mean}\pm\V{dbl.momC.sd}\).
Two Gauss rules agree to \V{dbl.momQuad} and the analytic tail is below \V{dbl.momTail}.
These are moments of a model with one uncertain coefficient, and the probabilities are surrogate probabilities.
The polynomial inequality behind eq~\eqref{eq:si-doublet-coercive} and its equality on the diagonal are checked in Lean (\texttt{lean/\allowbreak InstantonAction/\allowbreak DoubletMoment.lean}).

\begin{table}[htbp]\centering\small\setlength{\tabcolsep}{7pt}
\begin{tabular}{rrrcrrrr}
\toprule
gradients & \(\sigma\) & \(P(\lambda\le0)\) & eq~\eqref{eq:si-doublet-coercive}, \(p=2\) & \multicolumn{2}{c}{given \(\lambda>0\)} & \multicolumn{2}{c}{unconditioned} \\
 & & & & mean & s.d. & mean & s.d. \\
\midrule
\input{tables/si-doublet-moments.tex} 
\bottomrule
\end{tabular}
\caption{Mean and standard deviation of the quartic carrier of eq~\eqref{eq:si-doublet-carrier}, relative to the harmonic value at the reference curvature, under the Gaussian curvature posterior at each stage of the replay (record \texttt{doublet-\allowbreak moments.json}). A dash marks a moment that eq~\eqref{eq:si-doublet-coercive} does not make finite.}
\label{tab:si-doublet-moments}
\SIalt{With nine observations the inferred carrier is broad. At 73 observations the reported mean is near 0.839 with a standard deviation below 0.008, and the two estimates agree.}
\end{table}

\subsection{Paired-gradient acquisition on the frozen orbit}\label{sec:si-doublet-acquisition}

With the ring held fixed, we compare rules for selecting energies and gradients to determine the signed fluctuation block.
We use \texttt{GPRidge}~\cite{goswami2026gpridge,goswamiGPRidgeReproductionArchive} to fit the residual about a quadratic saddle.
Starting with \V{dbl.acq.seed} gradients on the half ring, we add \V{dbl.acq.batch} gradients per fit in four pairs \(x\pm hv\).
The withheld ring Hessian scores each stage and takes no part in any selection.
The score is the logarithm of the fixed-orbit action times the signed Gaussian fluctuation factor of the finite ring.

The predicted Hessian is first projected onto the Hessians that obey the Ward identity of the rigid motions.
With \(Q\) an orthonormal basis of the local rigid directions, \(P=I-QQ^{\mathsf T}\), and \(Y=HQ\) the columns the identity fixes (zero for a translation and the rotated gradient for a rotation), the nearest symmetric matrix in the Frobenius norm is
\begin{equation}
H_W=PHP+YQ^{\mathsf T}+QY^{\mathsf T}-Q(Q^{\mathsf T}Y)Q^{\mathsf T}.
\label{eq:si-doublet-ward}
\end{equation}
On the seed model it removes six of the \V{dbl.acq.seedNeg} spurious negative modes, leaving \V{dbl.acq.seedWardNeg}, at no surface evaluation.
While the projected block still has excess negative modes, pairs are ranked by the reduction of the posterior error of its offending Rayleigh block.
At index one they are ranked by a score that adds the leading quadratic term of the two softest modes to the linear derivative of the logarithm, and the score is used only when the second moment of the exponential is finite.

Table~\ref{tab:si-doublet-acquisition} gives the outcome.
Ranking on-orbit points by gradient variance leaves \V{dbl.acq.forceNeg} negative modes at \V{dbl.acq.forceCalls} gradients, \V{dbl.acq.forceWardNeg} after eq~\eqref{eq:si-doublet-ward}.
The block policy with the moment gate first reaches one negative mode at \V{dbl.acq.gateFirst} gradients, with overlap \V{dbl.acq.gateFirstOverlap} on the withheld unstable mode, loses it at \V{dbl.acq.gateLost}, and holds it from the next refit to \V{dbl.acq.last}, where the logarithmic error is \V{dbl.acq.gateErr}.
The same policy with the kernel length refitted ends at \V{dbl.acq.refitErr}.
The linear score ends at \V{dbl.acq.linErr} but is ahead at 65 gradients, \V{dbl.acq.linErrMid} against \V{dbl.acq.gateErrMid}, so one endpoint does not order the two, and more data did not improve the estimate monotonically.
Ranking the same local pairs by variance leaves \V{dbl.acq.varNeg} negative modes and an overlap of \V{dbl.acq.varOverlap}.
A policy that targets only the trace of the symmetry-averaged doublet block learns that curvature fastest, with a posterior standard deviation of \V{dbl.acq.traceStd} against \V{dbl.acq.spreadStd} at 25 gradients and a subspace overlap of \V{dbl.acq.traceOverlap} at 49, while the logarithmic error of the whole factor is still \V{dbl.acq.traceErr}: a controller for the doublet alone is not a solver for the factor.
The replays do not reoptimize the orbit, repeat seeds, or test a second molecule, and they support no claim about an end-to-end search.

\begin{table*}[htbp]\centering\small
\begin{tabular}{l*{4}{>{\raggedleft\arraybackslash}p{2.2em}}rrr}
\toprule
 & \multicolumn{4}{c}{negative modes at} & \multicolumn{3}{c}{last stage} \\
\cmidrule(lr){2-5}\cmidrule(lr){6-8}
policy & 25 & 33 & 49 & 73 & gradients & overlap & \(|\Delta\ln|\) \\
\midrule
\input{tables/si-doublet-acquisition.tex} 
\bottomrule
\end{tabular}
\caption{Paired-gradient acquisition on the frozen 64-bead ring of H~+~CH\(_4\) at 150~K (records \texttt{gatecurv-\allowbreak guarded.json} and \texttt{gatecurv-\allowbreak ablations.json}). The negative modes are counted after the projection of eq~\eqref{eq:si-doublet-ward} at 25, 33, 49 and 73 gradients, and the ring has one on the slice. The overlap is with the withheld unstable mode, and \(|\Delta\ln|\) is the error of the logarithm of the action times the signed fluctuation factor.}
\label{tab:si-doublet-acquisition}
\SIalt{The rows vary which uncertainty determines the next gradient pair. Small variance on the orbit can coexist with poor information about the soft directions displaced from it.}
\end{table*}

\subsection{Posterior over the disk integral}\label{sec:si-doublet-posterior}

A second replay, from \V{dbl.post.start} to \V{dbl.post.end} gradients, treats the disk integral of Section~\ref{sec:si-doublet-disk} with one hard amplitude at the centre as the goal.
For a bounded feature map on the disk the explained variance of the integral under a Gaussian posterior is exact, so the policies differ only in the representation of the action and in the loss.
With the action as a polynomial fitted at four nodes, the point estimate at 73 gradients errs by \V{dbl.post.polyPoint} in the logarithm while the posterior mean errs by \V{dbl.post.polyMean}: the extrapolated outer disk carries the mean.
With the logarithm of the action interpolated between nodes by non-negative weights, which cannot amplify the uncertainty between nodes, the point error is \V{dbl.post.pwlPoint} and the mean error \V{dbl.post.pwlMean}, with \V{dbl.post.pwlOutsidePct}\% of the posterior mean and \V{dbl.post.pwlSecondPct}\% of the second moment beyond \(s=2\), and a nominal 95\% interval of \(\V{dbl.post.pwlLo}\) to \(\V{dbl.post.pwlHi}\).
At \V{dbl.post.end} gradients its point error has grown to \V{dbl.post.pwlPointEnd}.
A policy that minimizes the squared error of the logarithm lowers the early mean error, \V{dbl.post.logMeanMid} against \V{dbl.post.pwlMeanMid} at 65 gradients, and ends with a point error of \V{dbl.post.logPointLo} to \V{dbl.post.logPointHi}, the worse of the two.
No policy is better at every budget.
Finite moments do not make an estimate usable, and the mass a posterior places on the unsupported part of a chart is the quantity to report with it.
The gradient components that \(C_{3v}\) forbids on the ring have rank \V{dbl.post.forbiddenRank} and a root-mean-square of \V{dbl.post.forbiddenRms}, \V{dbl.post.forbiddenRel} of the gradient, which is rounding and gives no measure of noise in the surface.

\subsection{Signed hard chart from sparse anchors}\label{sec:si-doublet-chart}

The chart of Section~\ref{sec:si-doublet-disk} solves hard stationarity with a Hessian at every node.
Three bounds let most nodes be reached with one gradient.
Split \(y=(x,u)\) by the stable and unstable subspaces of an anchor, and let \(F_{xx}\ge M_+>0\) and \(-F_{uu}\ge M_->0\) on a ball in the norm of \(M=\operatorname{diag}(M_+,M_-)\) that contains the saddle \(y^*\) of the action \(F\) over \(\hbar\).
The residual \((F_x,-F_u)\) is strongly monotone in that norm whatever the mixed block, and convexity in \(x\) and concavity in \(u\) at the mixed points give
\begin{equation}
F(y)-\tfrac12g_x^{\mathsf T}M_+^{-1}g_x\le F(y^*)\le F(y)+\tfrac12g_u^{\mathsf T}M_-^{-1}g_u .
\label{eq:si-doublet-bracket}
\end{equation}
With a frozen signed Hessian \(D_0\), \(A=|D_0|\), \(J=A^{-1/2}D_0A^{-1/2}\), \(b=A^{-1/2}g\), and a normalized Hessian within \(\eta<1\) of \(J\) on the ball, the root lies within \(\rho=\|b\|/(1-\eta)\) and
\begin{equation}
\bigl|F(y^*)-\bigl[F(y)-\tfrac12b^{\mathsf T}Jb\bigr]\bigr|\le\tfrac12(\eta+\eta^2)\rho^2 .
\label{eq:si-doublet-completion}
\end{equation}
Along the chart, with \(B=A^{-1/2}DA^{-1/2}\), \(\|B^{-1}\|\le1/g\), \(\|B'\|_F\le m_1\) and \(\|B''\|_*\le m_2\) on a cell of length \(h\), linear interpolation of \(\ln|\det D|\) errs by at most \(h^2[m_2/g+(m_1/g)^2]/8\).
The scalar algebra of eqs~\eqref{eq:si-doublet-bracket} and \eqref{eq:si-doublet-completion} is checked in Lean (\texttt{lean/\allowbreak InstantonAction/\allowbreak SignedValue.lean}); the curvature bounds are premises that the records sample and do not prove.

Table~\ref{tab:si-doublet-signed-chart} replays the disk from anchors spaced along each ray, with a cubic Hermite predictor and one gradient at every other node.
With anchors at \(s=0,1,2,3,4\), \V{dbl.sc.anchorCount} distinct ones, the action integral is reproduced to \V{dbl.sc.actionErr} from \V{dbl.sc.trials} single-gradient nodes.
Linear interpolation of \(\ln|\det D|\) between anchors then errs by \V{dbl.sc.linPct}\% in the full factor, and a cubic spline clamped to zero slope at the centre, where an invariant scalar has no linear term on \(E\), errs by \V{dbl.sc.clampPct}\% at no further determinant.
Building those anchors by continuation from the centre took \V{dbl.sc.anchorGrad} gradients and \V{dbl.sc.anchorHess} Hessians, with \V{dbl.sc.fallbacks} fallback solves at midpoints where the undamped step failed.
Two negative results bound the claim.
Brackets from the unscaled curvatures of the centre miss the root value \V{dbl.sc.misses} times at this spacing, because the unstable direction of the centre turns positive on the outer shells.
Blending the Hessians of the two neighbouring anchors gives positive stable and negative unstable curvatures and covering brackets at all \V{dbl.sc.midpoints} sampled midpoints, which samples the premises of eq~\eqref{eq:si-doublet-bracket} and does not bound them on a ball.

\begin{table*}[htbp]\centering\small\setlength{\tabcolsep}{4pt}
\begin{tabular}{rrrrrrrrr}
\toprule
spacing & anchors & nodes & action & misses & gauge & linear & spline & amplitude \\
\midrule
\input{tables/si-doublet-signed-chart.tex} 
\bottomrule
\end{tabular}
\caption{Replay of the disk of Table~\ref{tab:si-doublet-disk} from anchors spaced in \(s\) along each ray (records \texttt{signed-\allowbreak replay.json} and \texttt{signed-\allowbreak logdet.json}). The anchors are counted on each of the five rays, centre included, and the nodes are those reached with one gradient. The action column is the relative error of the action integral against the dense chart, and misses counts the nodes whose bracket from the centre curvatures excludes the root value. The gauge column is the largest error of the logarithm of the gauge determinant at a predicted geometry. The linear and spline columns are the relative errors of the full factor with \(\ln|\det D|\) interpolated linearly and by the clamped cubic spline, and the amplitude column is the largest pointwise error of the logarithm of the hard amplitude under that spline.}
\label{tab:si-doublet-signed-chart}
\SIalt{Wider anchor spacing reduces the number of direct evaluations. The rightmost discrepancy grows from about five parts in one hundred thousand at the smallest spacing to 0.16 at the widest.}
\end{table*}

The crate module \texttt{soft\_\allowbreak doublet} implements eqs~\eqref{eq:si-doublet-carrier} to \eqref{eq:si-doublet-completion} and the interpolation bound, with unit tests that pin the carrier and the moments of Table~\ref{tab:si-doublet-moments} at \V{dbl.momB.calls} gradients.

\input{methane}

\section{Anharmonic fluctuations and coupled channels}\label{sec:si-transfers}

\subsection{Covariance-gauge cyclic transfers and structural NLO identities}\label{sec:si-transfers-theory}

The semiseparable split \(G=LR^{\mathsf T}\) of eq~\MSref{eq:prefix} is exact along a pinned arc but grows and decays as \(e^{\pm\omega t}\) for stiff transverse modes.
For a closed orbit whose discretized Hessian \(H\) is block cyclic tridiagonal with \(d\times d\) diagonal blocks \(A_i\) and couplings \(K_i\) from node \(i\) to \(i+1\), removing node \(0\) leaves an open chain with forward Schur pivots \(D_{i+1}=A_{i+1}-K_i^{\mathsf T}D_i^{-1}K_i\) and \(C_i=-D_i^{-1}K_i\); its inverse has diagonal blocks \(g_i=D_i^{-1}+C_ig_{i+1}C_i^{\mathsf T}\) and off-diagonal blocks \(G^\circ_{ij}=C_i\cdots C_{j-1}g_j\) for \(i<j\).
Factoring \(g_i=L_iL_i^{\mathsf T}\) yields the contractive transfer \(\Theta_i=L_i^{-1}C_iL_{i+1}\), which satisfies
\begin{equation}
\Theta_i\Theta_i^{\mathsf T}=I-L_i^{-1}D_i^{-1}L_i^{-\mathsf T}\preceq I,
\label{eq:gauge}
\end{equation}
so \(\|\Theta_i\|_2\le 1\) follows directly from the Schur pivots.
Restoring node \(0\) as a rank-\(d\) border, \(G=\operatorname{diag}(0,H^{\circ-1})+WS^{-1}W^{\mathsf T}\), alongside collective coordinates eliminated jointly as border columns with signs \(J\), assigns each node a factor \(F_i\) of \(r=2d+\operatorname{rank}J\) columns such that \(G_{ij}=F_i\widehat\Theta_i\cdots\widehat\Theta_{j-1}\Pi F_j^{\mathsf T}\) for \(i<j\), with \(\widehat\Theta_i=\operatorname{diag}(\Theta_i,I)\) and \(\Pi=\operatorname{diag}(I,J)\).
With site features \(Z_i=T_i\times_1F_i\times_2F_i\times_3F_i\), the sunset contraction reduces to one chronological pass,
\begin{equation}
\begin{aligned}
\Sigma_{\mathrm{sun}}&=\sum_j\bigl[\langle Z_j,\Pi^{\otimes3}Z_j\rangle+2\langle B_j,\Pi^{\otimes3}Z_j\rangle\bigr],\\
B_{j+1}&=(\widehat\Theta_j^{\mathsf T})^{\otimes3}(B_j+Z_j),
\end{aligned}
\label{eq:transfer-prefix}
\end{equation}
in \(O(Nr^4)\) work and \(O(r^3)\) state, with rounding bounded by the sum of per-step errors because \(\|\widehat\Theta_j\|_2\le 1\).
The pass is associative: partitioning the chain into pieces \([s,e)\) lets each piece compute its local sums, outgoing prefix, composed transfer \(\mathcal T=\widehat\Theta_s\cdots\widehat\Theta_{e-1}\), and suffix \(Y=\sum_j(\widehat\Theta_s\cdots\widehat\Theta_{j-1})^{\otimes3}\Pi^{\otimes3}Z_j\), after which a sequential sweep over \(P\) pieces adds \(2\langle B_s,Y\rangle\) and updates \(B_e=(\mathcal T^{\mathsf T})^{\otimes3}B_s+B_e^{\mathrm{loc}}\) to restore the single-pass sums.

Three further identities close the spectral-tail, block-elimination, and crossover gaps of eq~\MSref{eq:nlo-gamma}.
First, high Fourier harmonics of the Hill operator couple back into the retained low-mode block \(A\) through its Schur complement \(S=A-CD^{-1}C^{\mathsf T}\), where \(D=K+V\) splits into its positive Matsubara diagonal \(K_k=\nu_k^2+\bar\omega^2\) and off-diagonal Fourier shifts \(V\).
Applying the Feshbach--Schur resolvent expansion~\cite{dusson2023feshbach} whenever \(\eta=\|K^{-1/2}VK^{-1/2}\|_2<1\), retaining \(p\) Neumann terms approximates \(D^{-1}\) within spectral-norm error \(\eta^{p+1}/[\lambda_{\min}(K)(1-\eta)]\), so the reduced operator \(\widetilde S_p\) satisfies
\begin{equation}
\|S-\widetilde S_p\|_2\le\delta_p
=\frac{\|C\|_2^2\,\eta^{p+1}}{\lambda_{\min}(K)(1-\eta)}.
\label{eq:feshbach-bound}
\end{equation}
When \(\delta_p\) falls below the smallest nonzero absolute eigenvalue \(g\) of \(\widetilde S_p\), Weyl's inequality certifies the Morse inertia of \(S\) and bounds its projected NLO propagator by \(\|S_{\mathrm{proj}}^{-1}-\widetilde S_{p,\mathrm{proj}}^{-1}\|_2\le\delta_p/[g(g-\delta_p)]\).

Second, integrating out any positive Gaussian block \(y\) with covariance \(D\) from an NLO action closes inside cubic and quartic effective jets.
After the Schur shift \(y\mapsto y-D\,C^{\mathsf T}l\) decouples retained variables \(l\) from \(y\), expanding \(P_3(l,y)=p(l)+a(l)\cdot y+\tfrac12 y^{\mathsf T}B(l)y+\tfrac16 C[y^3]\) and invoking Kubo's cumulant theorem~\cite{kubo1962cumulant} and Wiener-chaos orthogonality~\cite{ito1951wiener} cancels the degree-six cumulant and gives
\begin{equation}
\begin{aligned}
\bar P_3(l)&=p(l)+\tfrac12\operatorname{tr}(B(l)D),\\
\bar P_4(l)&=\mathbb E_y P_4(l,y)-\tfrac12\operatorname{Var}_y(P_3(l,y)),\\
\operatorname{Var}_y(P_3)&=\tilde a^{\mathsf T}D\tilde a+\tfrac12\operatorname{tr}(BDBD)+\tfrac16\langle C,D^{\otimes3}C\rangle,
\end{aligned}
\label{eq:wiener-elim}
\end{equation}
with \(\tilde a=a+\tfrac12 C:D\).
Associativity allows elimination along a logarithmic-depth factor-graph tree~\cite{kschischang2001factor} using local \(3d\)-variable jets while retaining all mixed high--low diagrams, extending Fourier-path cumulants~\cite{kunikeev2010cumulant} to signed instanton contours.
In the covariance-weighted Hermite chaos norm \(\|p\|_2^2=\sum_k k!\|f_k\|_F^2\), exact conditional elimination leaves \(\mathcal J(P,Q)=\mathbb E Q+\tfrac12\operatorname{Var}(P)\) invariant; replacing \((P,Q)\) by compressed jets \((\widetilde P,\widetilde Q)\) with errors \((e_{1,i},e_{2,i})\) satisfies the depth-free telescoping certificate
\begin{equation}
|\Gamma_{\mathrm{exact}}-\Gamma_{\mathrm{comp}}|
\le\sum_i\bigl[e_{2,i}+\tfrac12 e_{1,i}(\|P_i\|_2+\|\widetilde P_i\|_2)\bigr],
\label{eq:telescoping-bound}
\end{equation}
while Nelson's hypercontractivity~\cite{nelson1973markoff} (\(\|p\|_4\le 3^{3/2}\|p\|_2\) for degree \(\le 3\)) certifies the retained quartic via \(\|Q'-\widetilde Q'\|_2\le e_2+27\,e_1(\|P\|_2+\|\widetilde P\|_2)\).
Within the same jet carrier: (i) factoring a signed Schur approximation as \(\widetilde S^{-1}=LJL^{\mathsf T}\) (\(J=\operatorname{diag}(\pm 1)\)) and \(T=LJ^{1/2}\) gives \(T^{\mathsf T}ST=I+F\) (\(\|F\|_2\le\delta_S/g<1\)), bounding \(\|T(I+F)^{-1/2}-T\|_2\le\|T\|_2[(1-\delta_S/g)^{-1/2}-1]\) without eigenvector tracking, while the radii-polynomial contraction~\cite{vandenberg2021validated} and dual-weighted residual (DWR) output corrections~\cite{becker2001dwr} \(S_{\mathrm{corr}}=S-\tfrac12 r^{\mathsf T}H^{-1}r\) and \(A_{\mathrm{corr}}=A+\nabla A^{\mathsf T}d\) tighten action and log-prefactor bounds; (ii) appending the period \(\tau\) to the joint action \(\mathcal S(q,\tau;d)=S(q,\tau)+\tau d\) computes \(F''''=S^{(4)}[u^4]-3w^{\mathsf T}Gw\) and \(\Gamma_{\mathrm{time}}\) from two spatial solves without period finite differences; and (iii) augmenting the action with source moments \(O_k=\oint x(\tau)^k\,\mathrm d\tau\) recovers both turning branches of an asymmetric barrier via the moment-Abel transform \(B_k(v)=(2^{-1/2}\pi^{-1})\int_v^{V^\ddagger}J_k(E)/\sqrt{E-v}\,\mathrm dE\) and \(x_\pm=B_1/B_0\pm B_0/2\).

Third, near crossover \(T_c=\hbar\omega_b/(2\pi)\), the lowest cosine--sine Matsubara pair softens (\(a=\omega_1^2-\omega_b^2\to 0\)), and uniform nonquadratic saddle theory~\cite{chester1957steepest,berglund2010nonquadratic,schomerus1997uniform} separates that soft eigenspace \(u\) from positive hard coordinates \(y\).
Lyapunov--Schmidt relaxation \(y^*(u)=-\tfrac12 H_h^{-1}C_h[u,u]+O(u^3)\) produces the effective quartic
\begin{equation}
Q_{\mathrm{eff}}[u^4]=Q[u^4]-3\,C_h[u,u]^{\mathsf T}H_h^{-1}C_h[u,u],
\label{eq:ls-quartic}
\end{equation}
matching tree-level Gaussian elimination in eq~\eqref{eq:wiener-elim}.
For a rotationally invariant crossover pair with reduced action \(S_{\mathrm{red}}(r)=\tfrac12 ar^2+\tfrac14 br^4\) (\(b=Q_{\mathrm{eff}}/6>0\)), the exact plane integral is
\begin{equation}
\int_{\mathbb R^2}\!e^{-S_{\mathrm{red}}(r)/\hbar}\,\mathrm d^2r
=\pi\sqrt{\frac{\pi\hbar}{b}}\,\operatorname{erfcx}\!\left(\frac{a}{2\sqrt{b\hbar}}\right),
\label{eq:erfcx-crossover}
\end{equation}
fixing the crossover scale \(|a|\sim 2\sqrt{b\hbar}\) from derived derivatives.
Because \(r\sim\hbar^{1/4}\) near \(a=0\), sextic and octic terms enter at relative orders \(\hbar^{1/2}\) and \(\hbar\); integrating the Newton-relaxed reduced action \(S_{\mathrm{red}}(r)=S(r,y^*(r))\) nonperturbatively avoids sixth and eighth derivatives while retaining hard-mode NLO jets along the relaxed path.

\subsection{Reaction measure, channel composition, and matched transforms}\label{sec:si-measure-theory}

Because the cumulative reaction probability \(N(E)=\operatorname{tr}t^\dagger t\ge 0\) defines a positive measure \(d\mu(E)=N(E)\,dE\), its Laplace transform \(Z(\beta)=\int e^{-\beta E}d\mu(E)\) is bounded for all \(\beta>0\) by \(m\)-point Gauss and Radau rules anchored at \(a\le\inf\operatorname{supp}\mu\),
\begin{equation}
Z_{\mathrm{Gauss},m}(\beta)\le Z(\beta)\le Z_{\mathrm{Radau},m}(\beta)\qquad\text{for every }\beta>0,
\label{eq:gauss-radau}
\end{equation}
constructed simultaneously from one Lanczos tridiagonalization.
Likewise, if the cumulative measure \(C(E)\) satisfies \((1-\varepsilon)C\le\hat C\le(1+\varepsilon)C\), then \(|\hat Z/Z-1|\le\varepsilon\) for all \(\beta\).

Sequential flux-normalized scattering blocks compose via the Redheffer star product \(t=t_at_b/(1-r'_ar_b)\).
Two identical barriers of local transmission \(T_1\) yield total transmission anywhere between \(T_1^2/(1+R_1)^2\) and \(1\) depending on interference phase; uniform phase averaging yields additive series resistances,
\begin{equation}
\frac1{\langle T\rangle}-1=\Bigl(\frac1{T_1}-1\Bigr)+\Bigl(\frac1{T_2}-1\Bigr).
\label{eq:resistance}
\end{equation}

Near a saddle with unstable frequency \(\lambda\), transverse states sharing harmonic energy \(s\) form a degenerate block of dimension \(d_s\).
At scaled energy \(e=(E-V^\ddagger)/\hbar\) with \(i_0=(e-s)/\lambda\), adding a resonant quartic normal-form Hermitian block \(Q_s(i)\) and expanding eigenvalue branches of \(e=s+\lambda i+\hbar Q_s(i)\) yields the rotationally invariant block trace
\begin{equation}
N_s(e)=d_s f(i_0)-\frac{\hbar}{\lambda}f'(i_0)\operatorname{tr}Q_s(i_0)+O(\hbar^2),
\label{eq:block-trace}
\end{equation}
where \(f(i)=1/(1+e^{-2\pi i})\).
For \(Q_s=A_si^2+B_si+D_s\), \(c=2\pi/\lambda\), and \(M(\tau)=\pi/[c\sin(\pi\tau/c)]\), the thermal transform \(K(\tau)=\tau\int e^{-\tau e}\sum_s N_s\,de=K_0+\hbar K_1\) is analytic on \(0<\tau<c\),
\begin{equation}
\begin{aligned}
K_0&=\tau M\sum_sd_se^{-\tau s},\\
K_1&=-\tau\sum_se^{-\tau s}\Bigl[\frac{\operatorname{tr}A_s}{\lambda^2}(\tau M''+2M')\\
&\qquad-\frac{\operatorname{tr}B_s}{\lambda}(\tau M'+M)+\operatorname{tr}D_s\,\tau M\Bigr].
\end{aligned}
\label{eq:block-thermal}
\end{equation}
In mass-weighted normal coordinates \(u,v=(p_x\pm\lambda x)/\sqrt{2\lambda}\) and \(a_k=(\omega_ky_k+ip_k)/\sqrt{2\omega_k}\), cubic monomials containing \(u\) or \(v\) are nonresonant and removed by \(G_3\), while transverse cubic terms \(V_3^\perp=\frac16\sum c_{klm}y_ky_ly_m\) (which can resonate near \(2\omega_1=\omega_2\)) remain in the Hamiltonian and enter the transverse partition function at second order through the imaginary-time Duhamel integral
\begin{equation}
\begin{split}
\frac{Z_{33}}{Z_0}={}&\frac{\tau}{2}\Bigl[\tfrac16\sum_{klm}c_{klm}^2\int_0^\tau g_kg_lg_m\,dt+\tfrac14\sum_m\frac{v_m^2}{\omega_m^2}\Bigr],\\
\int_0^\tau g_kg_lg_m\,dt={}&\sum_{\Omega}\frac{\tau\operatorname{sinhc}(\Omega\tau/2)}{32\,\omega_k\omega_l\omega_m\,s_ks_ls_m},
\end{split}
\label{eq:duhamel}
\end{equation}
with \(g_k(t)=\cosh(\omega_k(\tau/2-t))/(2\omega_ks_k)\), \(s_k=\sinh(\omega_k\tau/2)\), \(v_m=\sum_kc_{kkm}g_k(0)\), \(\operatorname{sinhc}(x)=(\sinh x)/x\), and \(\Omega\) running over \(\omega_k+\omega_l+\omega_m\) and the three single-minus combinations.
This term adds directly to \(K_1/K_0\) in eq~\eqref{eq:block-thermal} and remains finite as \(\Omega\to 0\).
At weighted degree four, the transformed Weyl symbol \(H_4+\tfrac12\{G_3,H_3\}_{\mathrm M}\) has resonant part \(AI^2+\sum_kB_kIJ_k+\sum_{k\le l}C_{kl}J_kJ_l+\hbar^2D_{\mathrm W}\), whose Weyl ordering gives \(D=D_{\mathrm W}-A/4+\sum_kC_{kk}/4\).

To remove the poles of eq~\eqref{eq:block-thermal} at \(\tau=c\) while matching the deep-tunneling expansion \(e^{-W(d)/\hbar}[A_0(d)+\hbar A_1(d)]\) in depth \(d=V^\ddagger-E\), we integrate the deep expansion and add the regular part of the block transform,
\begin{equation}
\begin{split}
K_{\mathrm U}(\tau)={}&\frac{\tau}{\hbar}\int_0^{d_{\max}}e^{(\tau d-W(d))/\hbar}\bigl[A_0(d)+\hbar A_1(d)\bigr]\,dd\\
&+\tau\bigl[F(\tau)-\operatorname{PP}_{\tau=c}F\bigr],\qquad F=K/\tau,
\end{split}
\label{eq:matched}
\end{equation}
where \(\operatorname{PP}\) is the Laurent principal part in \(u=c-\tau\), subtracted analytically so \(K_{\mathrm U}\) is analytic on \(0<\tau<2c\).
On a molecule with harmonic saddle transverse partition function \(Z(\tau)=\prod_k[2\sinh(\tau\omega_k/2)]^{-1}\), dividing \(Z(\tau)\) out at the canonical temperature gives (for \(\hbar=1\))
\begin{equation}
\begin{split}
\kappa_{\mathrm U}(\tau)={}&\frac{K_{\mathrm U}}{Z(\tau)}
=\tau\int_0^{d_{\max}}e^{\tau d-W(d)}a(d)\,dd\\
&+\tau\Bigl[M(\tau)-\frac1u\Bigr],
\end{split}
\label{eq:matched-molecule}
\end{equation}
where each bounce orbit supplies \(a(d_i)\) by inverting its instanton factor \(\kappa_i\) through the stationary point of eq~\eqref{eq:matched-molecule},
\begin{equation}
\ln a(d_i)=\ln\kappa_i-\ln\tau_i-[\tau_id_i-W(d_i)]-\tfrac12\ln\bigl[2\pi/\tau'(d_i)\bigr],
\label{eq:amplitude-inversion}
\end{equation}
with \(W=\int_0^d\tau\) from a clamped spline of the periods, checked by \(\tau'(0)=2cA/\lambda^2\) and \(\ln a(0)=0\).

Further operator-measure identities support dividing-surface response, noncommutative composition, dissipation, and sampling:
(i) For an optimized hyperplanar transition state (OH-TST)~\cite{johannesson2001ohtst,richardson2009} with plane log partition function \(L(\beta,\theta)=\ln Z_{\mathrm{plane}}(\beta,\theta)\), stationarity \(\nabla_\theta L(\beta,\theta(\beta))=0\) with \(H=\nabla_\theta^2 L\succ 0\) and \(c=\partial_\beta\nabla_\theta L=\beta\operatorname{Cov}(V,\nabla_\theta V)\) yields
\begin{equation}
\theta'(\beta)=-H^{-1}c,\qquad
L_{\mathrm{opt}}''(\beta)=\operatorname{Var}(V)-c^{\mathsf T}H^{-1}c.
\label{eq:ohtst-relax}
\end{equation}
(ii) For positive eigenchannels~\cite{manthe1993eigenchannels,lawrence2022microcanonical} written as \(K(\lambda,E)=K_0(E)+\sum_i\lambda_i A_i(E)\) with \(L(\lambda)=\ln\int e^{-\beta E}\allowbreak\operatorname{Tr}\exp[K(\lambda,E)]\,\mathrm dE\), Duhamel differentiation gives the positive-semidefinite Kubo--Mori covariance Hessian \(L_{ij}=\partial_i\partial_j L\)~\cite{crooks2007thermodynamic} and the exact interaction error of multiplying two independent Goswami factors,
\begin{equation}
\begin{aligned}
L(1,1)&-L(1,0)-L(0,1)+L(0,0) \\
&=\int_{[0,1]^2}\!L_{12}(\lambda_1,\lambda_2)\,\mathrm d\lambda_1\,\mathrm d\lambda_2,
\end{aligned}
\label{eq:kubo-mori-inter}
\end{equation}
with diagonal attribution \(a_i=\int_0^1\partial_i L(t,\dots,t)\,\mathrm dt\) and four-moment Gauss--Lobatto thermal enclosures reusable across all \(\beta\).
(iii) Closed-sector partitioning \(D(E)=H_{QQ}-EI\succeq g(E)I\) via an energy-independent block-Krylov basis gives Loewner brackets \(0\preceq K(E)-K_{\mathrm{lo}}(E)\preceq R^{\mathsf T}R/g(E)\) paired with zero-interference Hutch++ trace splitting~\cite{meyer2021hutchpp}; for Ohmic friction~\cite{litman2022rpief}, Poisson-summation rational approximation \(\sqrt s\approx\sum_j w_j s/(s+\omega_j^2)\) combines with a continuum dissipative Hill Fredholm determinant whose high-mode trace evaluates via digamma functions with an \(O(K^{-3})\) tail.
(iv) Entrywise-positive Volterra propagation over linear chords yields monotone \(O(n^{-2})\) forbidden-core transmission enclosures (complementing Boonserm--Visser bounds~\cite{boonserm2009bounds}), while a two-pass selected-covariance scalar-terminal contraction eliminates upward quartic message passing on chain and ring NLO jets.
(v) For positive equilibrium isotope ratios \(Z_B/Z_A\), replacing linear coordinate scaling~\cite{ceriotti2013isotope} by an equal-action quartic ray map \(a_B v^4+b_B v^2=a_A u^2+b_A u\) with harmonic whitening, Rao--Blackwell radial elimination via \(\operatorname{erfcx}\), and defensive mixtures~\cite{jarzynski2002targeted,hesterberg1995defensive} ensures finite variance in every finite dimension.
(vi) For coherent scattering where unresummed microcanonical NLO yields negative rates (as on collinear \(\mathrm{H_3}\) CCI~\cite{mielke2002,dusek2026} at \(180\)--\(260\,\mathrm{K}\)), exact optical Schur elimination of complex absorbing leads \(A_c=H_c-EI-\Sigma_L-\Sigma_R\) preserves unitarity and gives \(P(E)=\|F_R^{1/2}A_c^{-1}F_L^{1/2}\|_F^2\) (\(F_\alpha=2\operatorname{Im}\Sigma_\alpha\succeq 0\)) with an observable-specific positive-semidefinite tail certificate.
(vii) For surrogate-driven acquisition on a fixed affine transverse gauge slice (\(G=BH^{-1}B^{\mathsf T}\), adjoint \(z=Gb\)), the on-shell directional log-rate functional \(\ell(W)=-\sum_i w_i[W(q_i)/\hbar+\tfrac12 G_{ii}:W''(q_i)+z_i\cdot\nabla W(q_i)]\) supports one-step variance reduction paired with the signed indefinite remainder bound \(|\ln|\det(I+H^{-1}\Delta)|-\operatorname{tr}(H^{-1}\Delta)|\le\|H^{-1}\Delta\|_F^2[-\ln(1-r)-r]/r^2\) (\(r=\|H^{-1}\Delta\|_2<1\)); furthermore, \(\Delta L=-\tfrac12\ln\det(I+\alpha FGF^{\mathsf T})\) for smooth perturbations vanishing with their gradient on a stationary orbit shows that on-orbit energies and forces alone do not determine Hill determinants without transverse curvature probes.

\subsection{Anharmonic contractions and quadrature}\label{sec:si-contractions}

For the polynomial action
\begin{equation}
S=\tfrac12(x^2+1.7y^2)+0.1(x^3+3xy^2)+0.05(x^2+y^2)^2
\end{equation}
and amplitude \(A=1+0.4x+0.15x^2\), Eq.~\MSref{eq:nlo-gamma} gives \(\Gamma=\V{nlo.gamma}\) from \V{nlo.calls} directional evaluations.
We compare \(\hbar\Gamma\) with the logarithm of the ratio of \(\int A\,e^{-S/\hbar}\,dx\,dy\) to its Gaussian approximation.
The largest log ratio in magnitude is \V{nlo.lnMax}.
Subtracting \(\hbar\Gamma\) leaves a residual of \V{nlo.resMax} at \(\hbar=\V{nlo.hbarMax}\) and \V{nlo.resMin} at \(\hbar=\V{nlo.hbarMin}\).
Successive halvings of \(\hbar\) reduce this residual by factors of \V{nlo.ratioMin} to \V{nlo.ratioMax}, consistent with an \(O(\hbar^2)\) remainder.
We also compare each term with explicit enumeration of Wick pairings, both with and without a negative mode, and with direct tensor contraction on two pinned arcs.
The time-ordered test in Section~\MSref{sec:nlo-results} uses a varying cubic vertex and a Green function of rank \V{loops.rank} on each ordered triangle.
The speedup at \V{loops.denseN} points is a factor of \V{loops.speedup}.

\subsection{The coupled Eckart--Morse barrier}\label{sec:si-eckart-morse}

We use the potential of Eqs.~(34)--(36) of Du\v{s}ek, Lawrence and Richardson~\cite{dusek2026} at \(\beta=2\beta_c\).
The Eckart function has \(m=1836\), \(a=0.6604\) and \(\alpha=12\) in atomic units.
The transverse oscillator has frequency \(\omega_e=0.0032\) and anharmonicity
\begin{equation}
\chi(x)=\chi_\infty+(\chi_0-\chi_\infty)
e^{-x^2/(2\sigma_e^2)},\qquad \chi_0=0.1,\quad \chi_\infty=0.01.
\end{equation}
We integrate the coupled-channel log-derivative equation and thermally average the transmission (\path{data/records/eckart-morse}).
For a constant \(\chi=\chi_\infty\), the rate factorizes and the log tunneling factor differs from the one-dimensional Eckart result by \V{em.uncGap}.
The estimated numerical uncertainty in this case is \V{em.uncBar}.
We sum the changes on refining the propagation step, range, thermal quadrature, channel count and transverse grid, and include the ground-state energy discrepancy multiplied by \(\beta\).
The largest such estimate in \(\ln\kappa\) is \V{em.maxBar}.

In the wide-coupling limit the transverse motion becomes adiabatic.
A reactant in channel \(n\) can reach the barrier only for total energy above its asymptotic threshold \(\epsilon_n(\chi_\infty)\), where
\(\epsilon_n(\chi)=\omega_e[n+\tfrac12-\chi(n+\tfrac12)^2]\).
The energy available for transmission is measured from the lower level \(\epsilon_n(\chi_0)\) at the barrier.
Let \(\Delta_n=\epsilon_n(\chi_\infty)-\epsilon_n(\chi_0)\) and let \(P(E)\) be the one-dimensional Eckart transmission.
The corresponding ratio is
\begin{equation}
\frac{\kappa(\sigma_e\to\infty)}{\kappa_{\rm unc}}=
\frac{\displaystyle\sum_n e^{-\beta\epsilon_n(\chi_0)}
\int_{\Delta_n}^\infty P(E)e^{-\beta E}\,dE}
{\displaystyle Q(\chi_\infty)\int_0^\infty P(E)e^{-\beta E}\,dE},
\label{eq:si-adiabatic-eckart}
\end{equation}
where the sum includes the bound levels common to the two Morse oscillators and \(Q\) is the reactant vibrational partition function.
The log ratio is \V{em.limit}.
Setting the lower limits to zero would give \V{em.naive}, overestimating the shift by \V{em.closedGap}.
The successive differences decrease by a factor of \V{em.sigmaRatio} when \(\sigma_e\) doubles.
Extrapolating in \(\sigma_e^{-2}\) from \V{em.sigA} and \V{em.sigB} gives \V{em.limitShift}, within \V{em.limitGap} of Eq.~\eqref{eq:si-adiabatic-eckart} in logarithmic units.

For \(\sigma_e\le2\) our results agree with the quantum rates in Table~II of Ref.~\onlinecite{dusek2026} to within \V{em.agreeMax} in \(\ln\kappa\).
From \(\sigma_e=4\) onward the differences in \(\ln\kappa\) range from \V{em.departMin} to \V{em.departMax}, with the largest difference (\V{em.four.lnGap}) at \(\sigma_e=4\).
At \(\sigma_e=\V{em.sigB}\) the tabulated rate is \(\V{em.wide.published}\times10^{-11}\)~a.u., compared with \(\V{em.wide.ours}\times10^{-11}\)~a.u.\ here.
The tabulated rate implies a log shift of \V{em.pubShift} from its uncoupled value, \V{em.pubExcess} above the wide-coupling limit.

\subsection{Coupled channels and elimination of fluctuation modes}\label{sec:si-transfers-results}

Record \texttt{data/records/nlo-\allowbreak evidence.json} (from \texttt{si-\allowbreak nlo-\allowbreak evidence}) verifies the reaction-measure, resonant-block, normal-form, and matched-transform identities:
\begin{itemize}
\item \emph{Reaction measure and resistance law.} On two delta barriers of strengths \(3\) and \(7\) separated by \(16\) (\(\hbar^2/2m=1\)) sampled at \V{meas.masses} energies, \V{meas.lanczos} Lanczos steps bracket the sampled partition function at \V{meas.allHold} tested ranks and temperatures via eq~\eqref{eq:gauss-radau}; reaching \(10^{-3}\) relative width requires \V{meas.rank.a}, \V{meas.rank.b}, \V{meas.rank.c}, and \V{meas.rank.d} atoms at \(\beta=0.2\), \(0.5\), \(1\), and \(2\) (at \(\beta=1\) with 16 atoms, lower and upper rules sit within \V{meas.r16b1Lo} and \V{meas.r16b1Hi}). Two barriers of local transmission \V{comp1d.t1} swing between resonant \V{comp1d.resonant} and antiresonant \V{comp1d.antiresonant} (ratio \V{comp1d.swing}), with phase average \V{comp1d.mean} matching eq~\eqref{eq:resistance} (\V{comp1d.series}).
\item \emph{Resonant blocks and derivative normal forms.} For a singlet and two noncommuting \(2\times2\) blocks at \(\lambda=1.1\), eq~\eqref{eq:block-trace} cuts worst relative error from \V{res.loMax}\% to \V{res.nloMax}\% at \(\hbar=\V{res.hbarMax}\) and from \V{res.loMin}\% to \V{res.nloMin}\% at \(\hbar=\V{res.hbarMin}\) (factor \V{res.ratioMin} to \V{res.ratioMax} per halving). On \(V=e^{-x^2}+\tfrac12\omega^2y^2+(gx+kx^2)e^{-x^2}y^2\) (\(\omega=0.9\), \(g=0.12\), \(k=0.08\)), the crate reproduces the exact rationals \(A=3/8\), \(B=-244\sqrt2/5895\), \(C=52/9825\), \(D_{\mathrm W}=-9/13100\), and \(D=-1171/12576\) to \V{qnf.coefGap} in \V{qnf.buildUs}~\(\mu\)s. On \(V=e^{-x^2}+\tfrac12\omega^2(y^2+w^2)+e^{-x^2}(kx^2yw+qy^4)\) (\(\omega=0.9\), \(k=0.08\), \(q=0.04\), resonant strength \V{qnf.coupling}), against full 3D open-system scattering (\texttt{data/records/resonant-\allowbreak scattering}) at \(e=0, 0.75, 1.5\), worst error falls from \V{qnf.resLoMax}\% to \V{qnf.resNloMax}\% (\(\hbar=\V{qnf.hMax}\)) and from \V{qnf.resLoMin}\% to \V{qnf.resNloMin}\% (\(\hbar=\V{qnf.hMin}\)), by \V{qnf.resRatioMin} to \V{qnf.resRatioMax} per halving. On the Eckart barrier the 1D normal form reaches \V{qnf.eckNloMax} (\(\hbar=\V{qnf.eckHMax}\)) and \V{qnf.eckNloMin} (\(\hbar=\V{qnf.eckHMin}\)), shrinking by \V{qnf.eckRatioMin} to \V{qnf.eckRatioMax} per halving.
\item \emph{Matched transform on Eckart and \(\mathrm{H+CH_4}\).} On the Eckart barrier with \(A_0=1\) and \(A_1=\pi/(4\sqrt2)\) (matching normal-form residues to \(10^{-13}\)), over ten ratios \(\tau/c=\V{mt.rMin}\) to \V{mt.rMax} including \(\tau=c\), eq~\eqref{eq:matched} reduces worst relative error from \V{mt.loMax}\% to \V{mt.nloMax}\% (\(\hbar=\V{mt.hMax}\)) and from \V{mt.loMin}\% to \V{mt.nloMin}\% (\(\hbar=\V{mt.hMin}\)), by \V{mt.ratioMin} to \V{mt.ratioMax} per halving (\V{mt.crossNlo}\% at \(\tau=c\)), whereas the block transform alone errs by \V{mt.qnfAt95}\% at \(\tau/c=0.95\) and by a factor of \V{mt.qnfAt99} at \(0.99\). On \(\mathrm{H+CH_4}\), central differences of exact Hessian--vector products (\V{mcbe.products} products, step levels agreeing to \V{mcbe.cubicGap} and \V{mcbe.quarticGap}) paired with \V{mcbe.nodes} converged bounce orbits (of \V{mcbe.orbits} requested; \V{mcbe.refused} failed) satisfy the spline action check to \V{mcbe.actionGap}, match \(\tau'(0)\) to \(2cA/\lambda^2\) within \V{mcbe.slopeGap}\%, and extrapolate \(\ln a(0)=\V{mcbe.lnA0}\). The matched prediction gives \(\ln\kappa=\V{mcbe.tc.lnU}\) at \V{mcbe.tc.T}~K, \V{mcbe.t200.lnU} vs \V{mcbe.t200.lnInst} (isolated orbit) at 200~K (quadrature sensitivity \(\le\V{mcbe.quadGap}\)), and at 460~K eq~\eqref{eq:block-thermal} gives leading \(\ln\kappa=\V{mcbe.t460.blockLo}\) with \(K_1/K_0=\V{mcbe.t460.blockRatio}\).
\item \emph{Covariance-gauge cyclic transfer scaling.} Equation~\eqref{eq:transfer-prefix} on a block cyclic tridiagonal Hill operator (\(d=\V{gt.d}\) transverse modes, rank-\V{gt.r} anchor border) matches the dense inverse to \V{gt.denseGap} relative through \(N=\V{gt.checkN}\). Serial cost per node stays within a factor \V{gt.perNodeSpread} from \(N=\V{gt.nMin}\) to \(N=\V{gt.nMax}\) (\V{gt.wallMax}~s total, \V{gt.perNodeUs}~\textmu s/node, replacing a \V{gt.denseSize} dense inverse), with \(\|\Theta_i\|^2\le\V{gt.normMax}\). Associative chunking of \(N=\V{gt.strongN}\) nodes achieves \(\V{gt.speedupMax}\times\) strong speedup on \V{gt.threadsMax} cores (\V{gt.efficiencyMax}\% efficiency, chunk agreement \V{gt.chunkGap}), and holding \V{gt.weakPer} nodes per thread preserves \V{gt.weakSocketEfficiency}\% weak efficiency through \(N=\V{gt.weakSocketN}\) on \V{gt.weakSocketThreads} single-socket threads and \V{gt.weakEfficiency}\% at \(N=\V{gt.weakNMax}\) across both sockets. For a radial pair potential \(f(|x_i-x_j|^2)\), the cubic vertex \(8f'''(r\cdot v)^3+12f''(r\cdot v)|v|^2\) decomposes into five signed cubes along \(n\), \(n\pm e\), \(n\pm h\) about \(n=r/|r|\), matching dense \(d^3\) and \(d^4\) vertices to \(10^{-12}\).
\end{itemize}

Record \texttt{data/records/disciplinary-\allowbreak transfers.json}, generated by the \texttt{si\_\allowbreak transfers} binary of the crate, archives the remaining numerical checks summarized in Tables~\ref{tab:si-feshbach}--\ref{tab:si-composition-hpc-parity}:
\begin{itemize}
\item \emph{Feshbach--Schur elimination (Table~\ref{tab:si-feshbach}).} On a coupled \V{fs.d}D periodic Hill operator at \(\beta=\V{fs.beta}\) (\(J_{\mathrm{low}}=\V{fs.jLow}\), \V{fs.nLow} retained modes; \(J_{\mathrm{high}}=\V{fs.jHigh}\), \V{fs.nHigh} eliminated modes; \(\eta=\V{fs.eta}\)), high--low coupling shifts \(\ln|\det'S|\) by \V{fs.shift}. Retaining \(p=1, 4, 8\) Neumann terms tightens \(\delta_p\) of eq~\eqref{eq:feshbach-bound} from \V{fs.p1.schurBound} to \V{fs.p4.schurBound} and \V{fs.p8.schurBound} (actual Frobenius error \V{fs.p8.schurActual}), certifies the Morse inertia (\V{fs.neg} negative modes) at every order, and tightens the projected NLO inverse bound from \V{fs.p1.invBound} to \V{fs.p4.invBound} and \V{fs.p8.invBound}.
\item \emph{Wiener-chaos elimination trees (Table~\ref{tab:si-wiener-tree}).} On periodic rings with \(d=\V{wc.d}\) and \(m=\V{wc.mMin}\) to \V{wc.mMax} sites (up to \V{wc.nMax} variables, avoiding \V{wc.mMax.denseEntries} dense quartic entries), balanced binary tree elimination via eq~\eqref{eq:wiener-elim} uses \V{wc.localVars}-variable local jets, matches dense NLO to \V{wc.m4.denseDiff} at \(m=\V{wc.mMin}\), and matches sequential elimination to \V{wc.m32.treeSeqDiff} in \(\Gamma\) (\V{wc.m32.logDetDiff} in \(\ln|\det H|\)) at \(m=\V{wc.mMax}\), whereas naive partial averaging errs by \V{wc.naiveMinPct}\% to \V{wc.naiveMaxPct}\%.
\item \emph{Soft-mode crossover reduction (Table~\ref{tab:si-soft-mode}).} The Lyapunov--Schmidt effective quartic agrees with tree-level Gaussian elimination to \V{sm.lsIdentityDiff}. On symmetric Eckart (\(\alpha=12\), \(0.6\le\beta/\beta_c\le 1.4\)), eq~\eqref{eq:erfcx-crossover} errs by \V{sm.sym.tcErrPct}\% at \(T_c\) and at most \V{sm.sym.maxErfcxPct}\% overall, while nonperturbative relaxed-action quadrature cuts the \(\beta/\beta_c=1.4\) error to \V{sm.sym.b14RelaxLoPct}\% (max \V{sm.sym.maxRelaxLoPct}\% LO, \V{sm.sym.maxRelaxNloPct}\% with hard NLO). On asymmetric Eckart (\(A=0.5\), \(\alpha=12\)), bare-quartic \(\operatorname{erfcx}\) errs by \V{sm.asym.tcBarePct}\% at \(T_c\) and up to \V{sm.asym.maxBarePct}\% at \(\beta/\beta_c=1.4\); substituting \(Q_{\mathrm{eff}}\) reduces these to \V{sm.asym.tcLsPct}\% and \V{sm.asym.maxLsPct}\%, and relaxed-action integration gives \V{sm.asym.tcRelaxLoPct}\% at \(T_c\) (\V{sm.asym.tcRelaxNloPct}\% with hard NLO, \V{sm.asym.b11RelaxNloPct}\% at \(1.1\), \V{sm.asym.b12RelaxLoPct}\% at \(1.2\), max \V{sm.asym.maxRelaxLoPct}\% across the window). On a coupled 2D saddle with perpendicular anharmonicity, the Lyapunov--Schmidt term shifts \(Q_{\mathrm{eff}}\) by \V{sm.coupled.perpShift} (\V{sm.coupled.perpPct}\%).
\item \emph{Unified log-jet certificates (Table~\ref{tab:si-unified-calculus}).} Across two-stage elimination with local truncations, actual error \V{tc.actualErr} sits within telescoping bound \V{tc.bound} of eq~\eqref{eq:telescoping-bound}, and intermediate quartic error \V{tc.qActual} obeys Nelson's bound \V{tc.nelsonBound}. On an indefinite Schur block with a \(10^{-6}\) near-degeneracy (\(\|\Delta S\|_2=\V{sd.deltaNorm}\)), signed-factor coupling certifies the complex-symmetric factor to \V{sd.factorBound} (\(\|F\|_2\le\V{sd.fBound}\)). On a perturbed 2D saddle, radii-polynomial contraction certifies the orbit inside \(\rho_{\min}=\V{sd.rhoMin}\) (uniqueness \(\V{sd.rhoMax}\), contraction \(\V{sd.contraction}\)), while DWR corrections cut action error \(\V{sd.gainS}\times\) (\V{sd.rawS} to \V{sd.dwrS}, bound \V{sd.boundS}) and log-prefactor error \(\V{sd.gainA}\times\) (\V{sd.rawA} to \V{sd.dwrA}, bound \V{sd.boundA}). For a space--time saddle (\(F''=\V{ti.f2}\)), two-solve temporal elimination (\(\Gamma_c=\V{ti.gammaCanon}\), \(\Gamma_{\mathrm{time}}=\V{ti.gammaTime}\)) matches joint elimination to \V{ti.absDiff}. Moment-Abel tomography over \V{mt2.orbits} orbits reconstructs an asymmetric barrier (asymmetry \V{mt2.asym}) to potential error \V{mt2.potErr} (curvature residual \V{mt2.curvRes}).
\item \emph{Dividing-surface, composition, dissipation, and sampling parity (Table~\ref{tab:si-composition-hpc-parity}).} On the skewed 2D double well at \(\beta=2\), OH-TST cuts fixed-saddle flux by \V{oh.b2.redPct}\%, and eq~\eqref{eq:ohtst-relax} removes \V{oh.b2.relaxPct}\% of frozen-plane curvature (\V{oh.b2.frozen}), predicting \(L_{\mathrm{opt}}''(2)=\V{oh.b2.opt}\) vs finite-difference \V{oh.b2.fd} (gap \V{oh.b2.diff}; \V{oh.b10.diff} at \(\beta=10\)). On a noncommuting two-channel Pauli operator, naive product \V{km.naive} differs from joint \V{km.joint} by \V{km.errPct}\%, and eq~\eqref{eq:kubo-mori-inter} matches exact interaction \V{km.inter} to \V{km.interDiff} (attributions \V{km.attrA}, \V{km.attrB}); four-moment Gauss--Lobatto brackets shrink from \V{km.gl16Pct}\% (16 panels) to \V{km.gl256Pct}\% (256 panels). A rank-\V{hp.schurRank} block-Krylov basis certifies Loewner widths \V{hp.schurW8} (\(E=0.8\)) and \V{hp.schurW95} (\(E=0.95\)) with Hutch++ residual \V{hp.hutchRes}; positive rational Ohmic approximation needs \V{hp.ohmicPoles8} (\(10^{-8}\)) or \V{hp.ohmicPoles12} (\(10^{-12}\), max error \V{hp.ohmicMaxRel} inside \V{hp.ohmicBound}) poles, and continuum dissipative Hill determinants converge between \(M=48\) and \(96\) to \V{hp.dissDiff} (tail radius \V{hp.dissRad}); Volterra propagation encloses Gaussian transmission to width \V{hp.forbRel}; and two-pass scalar-terminal contraction on the 32-site ring matches balanced-tree NLO to \V{hp.scalarDiff}. Positive equal-action ray transport on a 3D quartic path (\(Z_B/Z_A=\V{icg.iso.z3}\)) cuts \(\mathrm{CV}^2\) by \(\V{icg.iso.rayGain}\times\) (\(\V{icg.iso.rbGain}\times\) with Rao--Blackwell), and in \V{icg.iso.dimHd} modes harmonic whitening cuts \(\mathrm{CV}^2\) from \V{icg.iso.cvDirHd} (direct) and \V{icg.iso.cvRayHd} (unwhitened) to \V{icg.iso.cvWhHd} (\(\V{icg.iso.whGainHd}\times\)). Optical Schur CAP elimination on a 2D scattering grid matches full-domain transmission to \V{icg.ch.relDiff} (\(\sigma_{\max}=\V{icg.ch.maxSv}\le 1\)), compressing \V{icg.ch.cdim} to \V{icg.ch.rank} modes with tail error \V{icg.ch.tailErr} inside \V{icg.ch.tailBound}. For observable-directed GP acquisition, signed remainder \V{icg.ga.remActual} (\(r=\V{icg.ga.remR}\)) obeys bound \V{icg.ga.remBound}, variance drops from \V{icg.ga.initVar} to \V{icg.ga.bestVar} (vs \V{icg.ga.margVar} for marginal variance), and the transverse-curvature witness confirms \(\Delta L=\V{icg.ga.idDeltaL}\) to \V{icg.ga.idDiff}.
\end{itemize}

\begin{table*}[htbp]\centering\scriptsize\setlength{\tabcolsep}{4.0pt}
\begin{tabular}{rrrrrrr}
\toprule
\(p\) & resolvent bound & Schur bound \(\delta_p\) & actual \(\|S-\widetilde S_p\|_F\) & projected inv.\ bound & \(\ln|\det'S|\) bound & cert.\ neg. \\
\midrule
\input{tables/si-feshbach.tex} 
\bottomrule
\end{tabular}
\caption{Feshbach--Schur resolvent elimination of \V{fs.nHigh} high Fourier modes (\(J_{\mathrm{low}}=\V{fs.jLow}\), \(J_{\mathrm{high}}=\V{fs.jHigh}\), \(\eta=\V{fs.eta}\)) on a coupled \V{fs.d}D periodic Hill operator at \(\beta=\V{fs.beta}\) (record \texttt{data/records/disciplinary-\allowbreak transfers.json}). High--low Schur coupling shifts \(\ln|\det'S|\) by \V{fs.shift} relative to the uncoupled low block \(A\).}
\label{tab:si-feshbach}
\SIalt{As the expansion order rises from one to eight, errors in the retained calculation fall toward roundoff. The final column keeps the same count throughout.}
\end{table*}

\begin{table*}[htbp]\centering\scriptsize\setlength{\tabcolsep}{3.5pt}
\resizebox{\textwidth}{!}{%
\begin{tabular}{rrrrrrrr}
\toprule
sites \(m\) & vars \(md\) & tree local vars & avoided dense \(Q\) entries & \(\Gamma_{\mathrm{tree}}\) & \(|\Gamma_{\mathrm{tree}}-\Gamma_{\mathrm{seq}}|\) & \(|\Gamma_{\mathrm{tree}}-\Gamma_{\mathrm{dense}}|\) & naive partial avg.\ err. \\
\midrule
\input{tables/si-wiener-tree.tex} 
\bottomrule
\end{tabular}}
\caption{Balanced binary Wiener-chaos cumulant elimination tree versus sequential elimination, dense tensor NLO, and naive partial averaging on coupled periodic rings with site dimension \(d=\V{wc.d}\) (record \texttt{data/records/disciplinary-\allowbreak transfers.json}).}
\label{tab:si-wiener-tree}
\SIalt{The balanced calculation agrees with sequential elimination to rounding precision on the largest example. The entries also show how quickly the size of the full joint calculation would grow.}
\end{table*}

\begin{table*}[htbp]\centering\scriptsize\setlength{\tabcolsep}{3.5pt}
\resizebox{\textwidth}{!}{%
\begin{tabular}{lrrrrrr}
\toprule
barrier (\(\alpha=12\)) & \(\beta/\beta_c\) & \(\kappa_{\mathrm{exact}}\) & bare \(\operatorname{erfcx}\) err. & LS \(Q_{\mathrm{eff}}\) \(\operatorname{erfcx}\) err. & relaxed action LO err. & relaxed + hard NLO err. \\
\midrule
\input{tables/si-soft-mode.tex} 
\bottomrule
\end{tabular}}
\caption{Soft-mode crossover comparison on symmetric and asymmetric (\(A=0.5\)) Eckart barriers at \(\alpha=12\), contrasting bare-quartic \(\operatorname{erfcx}\), Lyapunov--Schmidt \(Q_{\mathrm{eff}}\) \(\operatorname{erfcx}\), and Newton-relaxed reduced-action quadrature with and without hard-mode NLO jets against exact closed-form Eckart quantum transmission (record \texttt{data/records/disciplinary-\allowbreak transfers.json}).}
\label{tab:si-soft-mode}
\SIalt{Different treatments of the soft mode give different errors on the two barriers. On the asymmetric barrier at the largest displayed ratio these errors range from about eight to sixty-three percent.}
\end{table*}

\begin{table*}[htbp]\centering\scriptsize\setlength{\tabcolsep}{3.5pt}
\resizebox{\textwidth}{!}{%
\begin{tabular}{lllll}
\toprule
component & quantity & measured error & certified bound / diagnostic & notes \\
\midrule
\input{tables/si-unified-calculus.tex} 
\bottomrule
\end{tabular}}
\caption{Verification summary for the unified compositional logarithmic Gaussian jet calculus: depth-free telescoping compression ledger, Nelson \(3^3=27\) hypercontractivity intermediate bound~\cite{nelson1973markoff}, eigenvector-free signed-factor coupling, radii-polynomial orbit certification~\cite{vandenberg2021validated} with DWR output-specific action and log-prefactor corrections~\cite{becker2001dwr}, two-solve on-shell temporal elimination, and cutoff-free moment-Abel tomography (record \texttt{data/records/disciplinary-\allowbreak transfers.json}).}
\label{tab:si-unified-calculus}
\SIalt{One example bounds the error from two compression steps using local contributions. Another reconstructs an asymmetric barrier from orbit data and checks both its height and its curvature.}
\end{table*}

\begin{table*}[htbp]\centering\scriptsize\setlength{\tabcolsep}{3.5pt}
\resizebox{\textwidth}{!}{%
\begin{tabular}{lllll}
\toprule
component & quantity & measured / error & bound / baseline & notes \\
\midrule
\input{tables/si-composition-hpc-parity.tex} 
\bottomrule
\end{tabular}}
\caption{Verification summary for OH-TST finite-temperature geometric relaxation~\cite{johannesson2001ohtst,richardson2009}, noncommutative Kubo--Mori Goswami-factor composition~\cite{manthe1993eigenchannels,crooks2007thermodynamic,lawrence2022microcanonical}, fourth-order positive Gauss--Lobatto spectrum compression, variational closed-sector Schur brackets with Hutch++ trace splitting~\cite{meyer2021hutchpp}, exact-bound positive rational Ohmic approximation and bead-free continuum dissipative Hill determinants~\cite{litman2022rpief}, monotone forbidden-core Volterra transmission enclosures~\cite{boonserm2009bounds}, two-pass scalar-terminal ring contraction, finite-variance positive isotope ray transport~\cite{jarzynski2002targeted,hesterberg1995defensive,ceriotti2013isotope}, optical Schur CAP channel compression~\cite{mielke2002}, and observable-directed on-shell GP rate acquisition with signed indefinite remainder bounds (record \texttt{data/records/disciplinary-\allowbreak transfers.json}).}
\label{tab:si-composition-hpc-parity}
\SIalt{The rows compare observables, derivatives and error estimates against independent calculations. The signed determinant example gives a remainder smaller than its stated bound while the fitted variance shrinks.}
\end{table*}

\FloatBarrier

\clearpage
\bibliographystyle{unsrtnat}

\end{document}

%% file: numbers.tex
\defV{beadHessOverSpec150}{\num{1.6}}
\defV{beadHessOverSpec300}{\num{5.0}}
\defV{beadLevelDev150}{\num{5e-8}}
\defV{beadLevelDev300}{\num{9e-9}}
\defV{beadOverSpec150}{\num{1.19}}
\defV{beadOverSpec300}{\num{4.7}}
\defV{blk.core}{\num{7}}
\defV{borane.callbacks.chirped}{10346}
\defV{borane.callbacks.computed.chirped}{8893}
\defV{borane.callbacks.computed.uniform}{7450}
\defV{borane.callbacks.uniform}{11226}
\defV{borane.chirp.lower.computed}{4}
\defV{borane.chirp.lower.hessians}{2}
\defV{borane.chirp.lower.requested}{12}
\defV{borane.chirp.rate.change}{3712}
\defV{borane.chirp.search.change}{2832}
\defV{borane.cold.dlfindGap}{0.44}
\defV{borane.cold.dlfindRate}{1.1447}
\defV{borane.cold.dlfindTotal}{3,648}
\defV{borane.cold.fine}{-0.86}
\defV{borane.cold.finest}{-0.41}
\defV{borane.cold.liBelow}{1.30}
\defV{borane.cold.limit}{-0.26}
\defV{borane.cold.orbitGradients}{2,080}
\defV{borane.cold.rateGradients}{1,568}
\defV{borane.cold.temperature}{208.918}
\defV{borane.continuation.checked}{20}
\defV{borane.continuation.firstTurn}{17}
\defV{borane.continuation.fresh}{40,145}
\defV{borane.continuation.maxFresh}{2,098}
\defV{borane.continuation.maxMaxForce}{0.20101}
\defV{borane.continuation.minFresh}{1,565}
\defV{borane.continuation.minMaxForce}{0.03785}
\defV{borane.continuation.requests}{43,755}
\defV{borane.continuation.secondTurn}{3}
\defV{borane.conventional.crossover}{322.6}
\defV{borane.conventional.zpe}{1.5207}
\defV{borane.cost.chirped.refusedHess}{6,689}
\defV{borane.cost.chirped.totalAll}{16,406}
\defV{borane.cost.chirped.totalHess}{10,558}
\defV{borane.cost.ipi.total}{38,560}
\defV{borane.cost.lineb.count}{20}
\defV{borane.cost.lineb.total}{84,923}
\defV{borane.cost.uniform.count}{22}
\defV{borane.cost.uniform.total}{16,951}
\defV{borane.cost.uniform.totalFresh}{11,423}
\defV{borane.cost.uniform.totalHess}{11,163}
\defV{borane.cross.chirped}{1.50}
\defV{borane.cross.chirpedCount}{15}
\defV{borane.cross.count}{20}
\defV{borane.cross.finite}{1.95}
\defV{borane.cross.highT}{315.96}
\defV{borane.cross.limit}{1.06}
\defV{borane.cross.lowT}{213.13}
\defV{borane.cross.uniform}{1.55}
\defV{borane.cross.uniformCount}{20}
\defV{borane.dlfind.fineGap}{0.61}
\defV{borane.dlfind.fineRate}{8.2349}
\defV{borane.dlfind.gap}{0.15}
\defV{borane.dlfind.liGap}{1.37}
\defV{borane.dlfind.rate}{7.8537}
\defV{borane.exact.iPI32}{6.44}
\defV{borane.exact.iPI64}{1.99}
\defV{borane.exact.iPIextrapolated}{0.54}
\defV{borane.fixed.electronic}{386}
\defV{borane.fixed.rate}{-10.50526}
\defV{borane.fixed.referenceRate}{-10.50484}
\defV{borane.fixed.referenceTemperature}{310.949}
\defV{borane.fixed.requests}{543}
\defV{borane.fixed.temperature}{310.943}
\defV{borane.hessians.chirped}{10558}
\defV{borane.hessians.refused}{6689}
\defV{borane.hessians.uniform}{7212}
\defV{borane.ipi.lanczosGap}{0.076}
\defV{borane.ipi.maxForce}{0.000303}
\defV{borane.ipi.newtonGap}{0.224}
\defV{borane.isotope.heavy}{322.36}
\defV{borane.isotope.light}{323.71}
\defV{borane.isotope.natural}{322.61}
\defV{borane.li.ipi.percent}{1.95}
\defV{borane.li.paper.affineBound}{1.290}
\defV{borane.li.paper.count}{19}
\defV{borane.li.paper.high}{2.40}
\defV{borane.li.paper.low}{1.44}
\defV{borane.mep.fresh}{1565}
\defV{borane.mep.logRate}{-10.07845}
\defV{borane.mep.optimization}{790}
\defV{borane.mep.requests}{1747}
\defV{borane.mep.temperature}{316.616}
\defV{borane.orcaReplay.energy}{\num{2.7e-10}}
\defV{borane.orcaReplay.gradient}{\num{4.8e-8}}
\defV{borane.paper.crossover.caption}{333}
\defV{borane.paper.crossover.text}{330}
\defV{borane.paper.zpe}{1.50}
\defV{borane.pyscf.crossover}{322.7}
\defV{borane.pyscf.electronic}{1.6942}
\defV{borane.pyscf.zpe}{1.5206}
\defV{borane.restart.calibration}{12}
\defV{borane.restart.computed}{869}
\defV{borane.restart.displacements}{480}
\defV{borane.restart.dynamics}{11}
\defV{borane.restart.gap128}{1.88}
\defV{borane.restart.gap64}{2.96}
\defV{borane.restart.optimization}{30}
\defV{borane.restart.orbit}{240}
\defV{borane.restart.output}{10}
\defV{borane.restart.pathPrep}{121}
\defV{borane.restart.quadrature}{81}
\defV{borane.restart.refinement}{1.06}
\defV{borane.restart.requests}{1086}
\defV{borane.restart.seed}{113}
\defV{borane.restart.served}{217}
\defV{borane.restart.temperature}{288.847}
\defV{borane.ring.count}{20}
\defV{borane.ring.max}{0.201}
\defV{borane.ring.min}{0.035}
\defV{borane.saddle.imaginary}{1409.4}
\defV{borane.search.direct.archiveHits}{6}
\defV{borane.search.direct.force}{0.04345}
\defV{borane.search.direct.fresh}{2392}
\defV{borane.search.direct.iterations}{120}
\defV{borane.search.direct.nativeHits}{21}
\defV{borane.search.direct.optimization}{1220}
\defV{borane.search.direct.pathpreparation}{80}
\defV{borane.search.direct.rate}{-10.50481}
\defV{borane.search.direct.temperature}{310.949}
\defV{borane.search.direct.total}{2419}
\defV{borane.search.extra}{15}
\defV{borane.search.gpridge.archiveHits}{4}
\defV{borane.search.gpridge.force}{0.04321}
\defV{borane.search.gpridge.fresh}{2407}
\defV{borane.search.gpridge.iterations}{118}
\defV{borane.search.gpridge.nativeHits}{24}
\defV{borane.search.gpridge.optimization}{1210}
\defV{borane.search.gpridge.pathpreparation}{106}
\defV{borane.search.gpridge.rate}{-10.50424}
\defV{borane.search.gpridge.temperature}{310.957}
\defV{borane.search.gpridge.total}{2435}
\defV{borane.search.predictions}{90}
\defV{borane.search.tolerance}{0.00514}
\defV{borane.spectral.count}{15}
\defV{borane.spectral.gap}{\num{7.9e-6}}
\defV{borane.spectral.ipi.high}{1.01502}
\defV{borane.spectral.ipi.low}{0.99657}
\defV{borane.spectral.refused}{7}
\defV{borane.surfaces.ORCA.ring_polymer}{0.001605}
\defV{borane.surfaces.ORCA.spectral}{0.005490}
\defV{borane.surfaces.PySCF.ring_polymer}{0.000011}
\defV{borane.surfaces.PySCF.spectral}{0.005122}
\defV{borane.surfaces.geometries}{64}
\defV{borane.surfaces.temperature}{201.61}
\defV{borane.surfaces.tolerance}{0.00514}
\defV{borane.thesis.barrier}{1.6938}
\defV{borane.thesis.markers}{22}
\defV{borane.thesis.maxGap}{0.027}
\defV{comp.cbe150.carryBelowLadderPct}{8}
\defV{comp.cbe150.carryDefaultGrads}{39,710}
\defV{comp.cbe150.carryErr}{\num{-1.3e-8}}
\defV{comp.cbe150.carryGrads}{21,122}
\defV{comp.cbe150.carrySec}{7.91}
\defV{comp.cbe150.interpBaseSec}{2.38}
\defV{comp.cbe150.interpErr}{\num{+6.9e-9}}
\defV{comp.cbe150.interpGrads}{37,955}
\defV{comp.cbe150.interpSavedPct}{11}
\defV{comp.cbe150.interpSec}{3.81}
\defV{comp.cbe150.looseErr}{\num{+1.1e-3}}
\defV{comp.cbe150.looseInterpGrads}{22,494}
\defV{comp.cbe150.matchedDropPct}{1.7}
\defV{comp.cbe150.matchedErr}{\num{+1.5e-5}}
\defV{comp.cbe150.matchedGrads}{41,825}
\defV{comp.cbe150.matchedInterpGrads}{34,913}
\defV{comp.cbe150.matchedOverLadder}{1.52}
\defV{comp.cbe150.matchedTarget}{\num{2.3e-5}}
\defV{comp.cbe150.rustNominalErr}{\num{+3.3e-5}}
\defV{comp.cbe300.interpErr}{\num{-1.3e-8}}
\defV{comp.cbe300.interpGrads}{7,001}
\defV{comp.cbe300.interpSavedPct}{14}
\defV{comp.cbe300.matchedErr}{\num{-2.2e-5}}
\defV{comp.cbe300.matchedGrads}{7,990}
\defV{comp.cbe300.matchedTarget}{\num{1.0e-4}}
\defV{comp.cbe300.rustNominalErr}{\num{+1.3e-6}}
\defV{comp.kbShift}{\num{1.1e-6}}
\defV{comp1d.antiresonant}{\num{2.77e-3}}
\defV{comp1d.mean}{0.052632}
\defV{comp1d.resonant}{1.000000}
\defV{comp1d.series}{0.052632}
\defV{comp1d.swing}{361}
\defV{comp1d.t1}{0.10}
\defV{cos150}{\num{64}}
\defV{cos300}{\num{16}}
\defV{cut.vn100}{\num{2}}
\defV{cut.vn150}{\num{4}}
\defV{cut.vn300}{\num{2}}
\defV{cut.vrel100}{\num{0.82}}
\defV{cut.vrel150}{\num{0.79}}
\defV{cut.vrel300}{\num{0.37}}
\defV{cut150}{\num{104}}
\defV{cut300}{\num{18}}
\defV{cv.Npath}{\num{22}}
\defV{cv.T1}{\qty{382}{\kelvin}}
\defV{cv.T2}{\qty{460}{\kelvin}}
\defV{cv.Tc}{\qty{340.7}{\kelvin}}
\defV{cv.Thi}{\qty{330}{\kelvin}}
\defV{cv.Tlo}{\qty{100}{\kelvin}}
\defV{cv.agree150}{\num{1.7e-7}}
\defV{cv.agree300}{\num{5.3e-7}}
\defV{cv.gap1}{\num{0.34}}
\defV{cv.gap2}{\num{0.81}}
\defV{cv.grad}{\num{744550}}
\defV{cv.hess}{\num{19339}}
\defV{cv.maxRelHw}{\num{8.4e-7}}
\defV{cv.poleGap}{\num{0.092}}
\defV{cv.poleT}{\qty{351}{\kelvin}}
\defV{cv.wall}{\qty{2170}{\second} (\qtyrange{2160}{2180}{\second})}
\defV{dbl.acq.batch}{8}
\defV{dbl.acq.forceCalls}{33}
\defV{dbl.acq.forceNeg}{21}
\defV{dbl.acq.forceWardNeg}{9}
\defV{dbl.acq.gateErr}{0.051}
\defV{dbl.acq.gateErrMid}{0.642}
\defV{dbl.acq.gateFirst}{25}
\defV{dbl.acq.gateFirstOverlap}{0.9999}
\defV{dbl.acq.gateLost}{33}
\defV{dbl.acq.last}{73}
\defV{dbl.acq.linErr}{0.555}
\defV{dbl.acq.linErrMid}{0.160}
\defV{dbl.acq.refitErr}{1.375}
\defV{dbl.acq.seed}{9}
\defV{dbl.acq.seedNeg}{10}
\defV{dbl.acq.seedWardNeg}{4}
\defV{dbl.acq.spreadStd}{\num{7.61e-5}}
\defV{dbl.acq.traceErr}{7.49}
\defV{dbl.acq.traceOverlap}{0.99979}
\defV{dbl.acq.traceStd}{\num{1.27e-5}}
\defV{dbl.acq.varNeg}{3}
\defV{dbl.acq.varOverlap}{0.263}
\defV{dbl.cancelPct}{98.88}
\defV{dbl.chiMirA}{\num{+1.000}}
\defV{dbl.chiMirE}{\num{0.000}}
\defV{dbl.chiRotA}{\num{+1.000}}
\defV{dbl.chiRotE}{\num{-1.000}}
\defV{dbl.commMir}{\num{1.31e-12}}
\defV{dbl.commRot}{\num{1.66e-12}}
\defV{dbl.critRatio}{\num{7.9e-6}}
\defV{dbl.cycleErr}{\num{4.12e-15}}
\defV{dbl.dFourBare}{\num{2.43830e-7}}
\defV{dbl.dFourRelax}{\num{-2.41132e-7}}
\defV{dbl.diskAngular}{5}
\defV{dbl.diskChange}{\num{5.34e-5}}
\defV{dbl.diskCorrPct}{13.5}
\defV{dbl.diskFull}{0.8647383}
\defV{dbl.diskNodes}{165}
\defV{dbl.diskRadial}{33}
\defV{dbl.diskRadius}{4}
\defV{dbl.diskResidual}{\num{5.88e-11}}
\defV{dbl.gamma}{\num{3.13366e-10}}
\defV{dbl.gammaScaled}{\num{6.4765e-4}}
\defV{dbl.hardMinPos}{\num{1.904e-4}}
\defV{dbl.jetAngles}{12}
\defV{dbl.jetSteps}{5}
\defV{dbl.kappa}{\num{1.13351e-10}}
\defV{dbl.kappaScaled}{\num{0.0298404}}
\defV{dbl.lamEa}{\num{6.1632490561e-5}}
\defV{dbl.lamEb}{\num{6.1632490670e-5}}
\defV{dbl.lamNeg}{\num{-3.920e-4}}
\defV{dbl.lamSplit}{\num{1.8e-9}}
\defV{dbl.mirrorErr}{\num{4.43e-15}}
\defV{dbl.mixAE}{\num{5e-12}}
\defV{dbl.momA.badPct}{33.14}
\defV{dbl.momA.calls}{25}
\defV{dbl.momA.mean}{0.6440}
\defV{dbl.momA.sd}{0.5174}
\defV{dbl.momA.sigma}{\num{1.51e-4}}
\defV{dbl.momB.calls}{57}
\defV{dbl.momB.mean}{0.8854}
\defV{dbl.momB.sd}{0.1195}
\defV{dbl.momC.calls}{73}
\defV{dbl.momC.mean}{0.8389}
\defV{dbl.momC.sd}{0.0078}
\defV{dbl.momQuad}{\num{8.4e-15}}
\defV{dbl.momTail}{\num{2.6e-14}}
\defV{dbl.nat.actionRel}{\num{1.9e-6}}
\defV{dbl.nat.cycleErr}{\num{1.27e-13}}
\defV{dbl.nat.diskAction}{0.8335679}
\defV{dbl.nat.diskFull}{0.8647362}
\defV{dbl.nat.diskHard}{0.8507989}
\defV{dbl.nat.fullRel}{\num{2.4e-6}}
\defV{dbl.nat.gammaRel}{\num{6.5e-8}}
\defV{dbl.nat.hardRel}{\num{2.1e-4}}
\defV{dbl.nat.kappaRel}{\num{8.6e-6}}
\defV{dbl.nat.lamRel}{\num{7.3e-9}}
\defV{dbl.nat.quarticRatio}{\num{0.8476217}}
\defV{dbl.nat.residual}{\num{5.88e-11}}
\defV{dbl.outerHi}{16.88}
\defV{dbl.outerLo}{16.76}
\defV{dbl.post.end}{81}
\defV{dbl.post.forbiddenRank}{13}
\defV{dbl.post.forbiddenRel}{\num{8.65e-15}}
\defV{dbl.post.forbiddenRms}{\num{6.61e-17}}
\defV{dbl.post.logMeanMid}{19.73}
\defV{dbl.post.logPointHi}{1.26}
\defV{dbl.post.logPointLo}{1.06}
\defV{dbl.post.polyMean}{\num{+43.1}}
\defV{dbl.post.polyPoint}{\num{-0.0235}}
\defV{dbl.post.pwlHi}{\num{+17.12}}
\defV{dbl.post.pwlLo}{\num{-16.46}}
\defV{dbl.post.pwlMean}{\num{+5.19}}
\defV{dbl.post.pwlMeanMid}{101.62}
\defV{dbl.post.pwlOutsidePct}{35.3}
\defV{dbl.post.pwlPoint}{\num{+0.061}}
\defV{dbl.post.pwlPointEnd}{\num{+0.546}}
\defV{dbl.post.pwlSecondPct}{87.0}
\defV{dbl.post.start}{57}
\defV{dbl.quarticRatio}{\num{0.8476208}}
\defV{dbl.quarticTail}{\num{3.8e-13}}
\defV{dbl.rth}{\num{127.378}}
\defV{dbl.sc.actionErr}{\num{1.61e-5}}
\defV{dbl.sc.anchorCount}{21}
\defV{dbl.sc.anchorGrad}{278}
\defV{dbl.sc.anchorHess}{170}
\defV{dbl.sc.clampPct}{0.0782}
\defV{dbl.sc.fallbacks}{5}
\defV{dbl.sc.linPct}{0.865}
\defV{dbl.sc.midpoints}{20}
\defV{dbl.sc.misses}{5}
\defV{dbl.sc.trials}{140}
\defV{dbl.sigmaCrit}{\num{2.13e-5}}
\defV{det150}{\qty{2.26}{\second}}
\defV{det300}{\qty{36.2}{\milli\second}}
\defV{e.spec150}{\num{-2.9e-9}}
\defV{e.spec300}{\num{-1.1e-8}}
\defV{em.agreeMax}{\num{9e-4}}
\defV{em.closedGap}{\num{1.7e-4}}
\defV{em.departMax}{0.037}
\defV{em.departMin}{0.004}
\defV{em.four.lnGap}{0.037}
\defV{em.four.ours}{3.5480}
\defV{em.four.published}{3.68}
\defV{em.limit}{0.1904299}
\defV{em.limitGap}{\num{9e-8}}
\defV{em.limitShift}{0.1904298}
\defV{em.maxBar}{\num{9e-5}}
\defV{em.naive}{0.1905965}
\defV{em.pubExcess}{0.023}
\defV{em.pubShift}{0.214}
\defV{em.sigA}{128}
\defV{em.sigB}{256}
\defV{em.sigmaRatio}{4.00}
\defV{em.uncBar}{\num{1e-7}}
\defV{em.uncGap}{\num{9e-9}}
\defV{em.wide.ours}{3.5567}
\defV{em.wide.published}{3.64}
\defV{fdHw150}{\num{1.4e-8}}
\defV{fdHw300}{\num{7.3e-9}}
\defV{fdShift150}{\num{-3.9e-8}}
\defV{fdShift300}{\num{+6.3e-8}}
\defV{fdShiftOverHw150}{\num{3}}
\defV{fdShiftOverHw300}{\num{9}}
\defV{fluct.cbe.t250.factor}{0.86}
\defV{fluct.cbe.t250.ratio}{-0.15}
\defV{fluct.cbe.t250.ratioBar}{0.05}
\defV{fluct.cbe.t300.orbit}{+0.72}
\defV{fluct.cbe.t300.orbitBar}{0.02}
\defV{fluct.cbe.t300.ratio}{-0.02}
\defV{fluct.cbe.t300.ratioBar}{0.03}
\defV{fluct.cbe.t300.ratioFine}{-0.01}
\defV{fluct.cbe.t300.ratioFineBar}{0.11}
\defV{fluct.cbe.t300.reactant}{+0.74}
\defV{fluct.cbe.t300.reactantBar}{0.02}
\defV{fluct.em.half.exact}{+0.078}
\defV{fluct.em.half.sampled}{+0.088}
\defV{fluct.em.one.exact}{+0.152}
\defV{fluct.em.one.sampled}{+0.141}
\defV{fluct.em.two.exact}{+0.181}
\defV{fluct.em.two.sampled}{+0.158}
\defV{fs.beta}{9}
\defV{fs.d}{2}
\defV{fs.eta}{0.0291}
\defV{fs.jHigh}{12}
\defV{fs.jLow}{4}
\defV{fs.nHigh}{32}
\defV{fs.nLow}{18}
\defV{fs.neg}{2}
\defV{fs.p1.invBound}{\num{5.9e-4}}
\defV{fs.p1.schurBound}{\num{1.2e-5}}
\defV{fs.p4.invBound}{\num{1.5e-8}}
\defV{fs.p4.schurBound}{\num{3.0e-10}}
\defV{fs.p8.invBound}{\num{1.0e-14}}
\defV{fs.p8.schurActual}{\num{5.7e-17}}
\defV{fs.p8.schurBound}{\num{2.1e-16}}
\defV{fs.shift}{\num{9.1e-3}}
\defV{gos.h2h.broad12.r1.sctst}{+4.1}
\defV{gos.h2h.eck12.r1.flux}{-0.07}
\defV{gos.h2h.eck12.r1.sctst}{+0.00}
\defV{gos.h2h.eck12.r1.uni}{-15.5}
\defV{gos.h2h.eck12.r12.pcLin}{+35.5}
\defV{gos.h2h.eck12.r6.pcLin}{+2.7}
\defV{gos.h2h.eck6.r1.flux}{-0.37}
\defV{gos.h2h.eck6.r1.sctst}{+0.15}
\defV{gos.h2h.eck6.r12.pcLin}{+63.7}
\defV{gos.h2h.eck6.r6.flux}{+20.8}
\defV{gos.h2h.eck6.r6.pcLin}{+10.2}
\defV{gos.h2h.eck6.r6.sctst}{+21.7}
\defV{gos.h2h.gau12.r1.sctst}{+3.4}
\defV{gos.h2h.lor12.r1.sctst}{+4.3}
\defV{gos.h2h.nonEck.gMax}{3.3}
\defV{gos.h2h.nonEck.gWins}{45}
\defV{gos.h2h.nonEck.rows}{48}
\defV{gos.h2h.nonEck.sctstMax}{27}
\defV{gos.h2h.svpt.exactGap}{\num{3e-6}}
\defV{gos.h2h.svpt.u12.G}{-0.05}
\defV{gos.h2h.svpt.u12.m2}{+20.59}
\defV{gos.h2h.svpt.u12.m4}{+1.54}
\defV{gos.h2h.svpt.u12.s4}{+0.12}
\defV{gos.h2h.svpt.u20.G}{+0.55}
\defV{gos.h2h.svpt.u20.m2}{+55.21}
\defV{gos.h2h.svpt.u20.m4}{+9.15}
\defV{gos.h2h.svpt.u20.s4}{+0.80}
\defV{gos.h2h.svpt.u6.G}{-0.07}
\defV{gos.h2h.svpt.u6.m2}{+3.34}
\defV{gos.h2h.svpt.u6.m4}{+0.05}
\defV{gos.h2h.svpt.u6.s4}{+0.01}
\defV{gos.h2h.uniCheck}{\num{2e-14}}
\defV{gos.h2h.uniWinMax}{31}
\defV{gos.h2h.uniWinMin}{10}
\defV{gp.Kfinal}{\num{224}}
\defV{gp.Klist}{2, 4, 8, 14, 28, 56, 112, 224}
\defV{gp.Kprev}{\num{112}}
\defV{gp.atoms}{\num{9}}
\defV{gp.bMove}{\num{9.4e-8}}
\defV{gp.bRel}{\num{2.8e-9}}
\defV{gp.coords}{\num{27}}
\defV{gp.dirGrad}{\num{3834}}
\defV{gp.dirHess}{\num{1917}}
\defV{gp.dirTotal}{\num{107352}}
\defV{gp.kappaChange}{\num{4.0e-2}}
\defV{gp.logGap}{\num{0.3988}}
\defV{gp.nTrain}{\num{557}}
\defV{gp.nqHi}{\num{450}}
\defV{gp.nqLo}{\num{256}}
\defV{gp.pathRel}{\num{8.7e-9}}
\defV{gp.per}{\num{54}}
\defV{gp.ratio}{\num{42}}
\defV{gp.relativePct}{\num{49.0}}
\defV{gp.remainder}{\num{0.3946}}
\defV{gp.resDir}{\num{1.7e-11}}
\defV{gp.resGP}{\num{1.4e-8}}
\defV{gp.search}{\num{2557}}
\defV{gp.searchHess}{\num{0}}
\defV{gt.checkN}{64}
\defV{gt.chunkGap}{\num{2e-14}}
\defV{gt.d}{12}
\defV{gt.denseGap}{\num{4e-13}}
\defV{gt.denseSize}{18~TiB}
\defV{gt.efficiencyMax}{46}
\defV{gt.nMax}{131{,}072}
\defV{gt.nMin}{512}
\defV{gt.normMax}{0.999773}
\defV{gt.perNodeSpread}{1.01}
\defV{gt.perNodeUs}{194.3}
\defV{gt.r}{24}
\defV{gt.speedupMax}{87.5}
\defV{gt.strongN}{131{,}072}
\defV{gt.threadsMax}{192}
\defV{gt.wallMax}{25.46}
\defV{gt.weakEfficiency}{28}
\defV{gt.weakNMax}{196{,}608}
\defV{gt.weakPer}{1{,}024}
\defV{gt.weakSocketEfficiency}{72}
\defV{gt.weakSocketN}{65{,}536}
\defV{gt.weakSocketThreads}{64}
\defV{hessStep}{\qty{1e-5}{\Bohr}}
\defV{hp.dissDiff}{\num{1.5e-8}}
\defV{hp.dissRad}{\num{1.2e-9}}
\defV{hp.forbRel}{\num{2.3e-5}}
\defV{hp.hutchRes}{\num{0}}
\defV{hp.ohmicBound}{\num{9.6e-13}}
\defV{hp.ohmicMaxRel}{\num{5.9e-13}}
\defV{hp.ohmicPoles12}{194}
\defV{hp.ohmicPoles8}{96}
\defV{hp.scalarDiff}{\num{4.4e-16}}
\defV{hp.schurRank}{18}
\defV{hp.schurW8}{\num{4.8e-9}}
\defV{hp.schurW95}{\num{3.6e-5}}
\defV{ice.chol}{\qty{1.42}{\second} (\qtyrange{1.40}{1.45}{\second})}
\defV{ice.cholErr}{\num{2.6e-9}}
\defV{ice.hillChol}{\qty{1.51}{\second} (\qtyrange{1.49}{1.57}{\second})}
\defV{ice.hillDense}{\qty{3.5}{\second} (\qtyrange{3.4}{3.5}{\second})}
\defV{ice.spd}{\num{56} (\numrange{55}{57})}
\defV{ice.thomas}{\qty{80}{\second} (\qtyrange{79}{80}{\second})}
\defV{ice.thomas128}{\qty{670}{\second} (\qtyrange{650}{690}{\second})}
\defV{ice.thomasErr}{\num{9.7e-8}}
\defV{ice.threads}{\num{8}}
\defV{ice.ws1000}{\qty{221}{\GB}}
\defV{ice.ws1728}{\qty{41.3}{\GB}}
\defV{ice.wsLimit}{\qty{30}{\GB}}
\defV{icg.ch.cdim}{5}
\defV{icg.ch.maxSv}{0.7101}
\defV{icg.ch.rank}{2}
\defV{icg.ch.relDiff}{\num{3.1e-15}}
\defV{icg.ch.tailBound}{\num{5.1e-5}}
\defV{icg.ch.tailErr}{\num{3.9e-10}}
\defV{icg.ga.bestVar}{\num{1.1e-12}}
\defV{icg.ga.idDeltaL}{-0.6858}
\defV{icg.ga.idDiff}{\num{1.1e-15}}
\defV{icg.ga.initVar}{1.010}
\defV{icg.ga.margVar}{1.010}
\defV{icg.ga.remActual}{\num{9.3e-3}}
\defV{icg.ga.remBound}{\num{1.3e-2}}
\defV{icg.ga.remR}{0.127}
\defV{icg.iso.cvDirHd}{7.62}
\defV{icg.iso.cvRayHd}{0.0547}
\defV{icg.iso.cvWhHd}{0.0127}
\defV{icg.iso.dimHd}{16}
\defV{icg.iso.rayGain}{56.0}
\defV{icg.iso.rbGain}{74.5}
\defV{icg.iso.whGainHd}{599}
\defV{icg.iso.z3}{0.617244}
\defV{inv.asym.maxG}{2.92}
\defV{inv.asym.maxInv}{1.33}
\defV{inv.asym.maxPath}{0.079}
\defV{inv.asym.minG}{0.036}
\defV{inv.asym.minInv}{0.62}
\defV{inv.cbe.maxGap}{1.3}
\defV{inv.cbe.t300.gap}{-0.46}
\defV{inv.gau12.r3.G}{+11.7}
\defV{inv.gau12.r3.inv}{-0.24}
\defV{inv.gau6.r3.G}{+50.0}
\defV{inv.gau6.r3.inv}{-0.11}
\defV{inv.sym.maxG}{50}
\defV{inv.sym.maxInv}{0.25}
\defV{inv.sym.maxInvTwo}{0.044}
\defV{inv.sym.rows}{60}
\defV{ipiOffset150}{\num{+1.3e-4}}
\defV{ipiOffset300}{\num{+2.3e-5}}
\defV{ipiOffsetN300}{\num{256}}
\defV{ipiRings300}{64, 128, 256}
\defV{km.attrA}{0.301782}
\defV{km.attrB}{-0.082504}
\defV{km.errPct}{18.66}
\defV{km.gl16Pct}{35.39}
\defV{km.gl256Pct}{0.00114}
\defV{km.inter}{-0.17111507}
\defV{km.interDiff}{\num{8.9e-16}}
\defV{km.joint}{1.245178}
\defV{km.naive}{1.477562}
\defV{lit.TcScaled}{\qty{338.9}{\kelvin}}
\defV{lit.dwRelMax}{\num{5.2e-8}}
\defV{lit.k250}{\num{4.22e-21}}
\defV{lit.k300}{\num{1.84e-19}}
\defV{lit.nuBeyer}{\qty{1480}{\per\centi\metre}}
\defV{lit.nuSaddle}{\qty{1487.9}{\per\centi\metre}}
\defV{lit.ratio250}{\num{1.36}}
\defV{lit.ratio300}{\num{2.20}}
\defV{lit.ratioFly}{\num{1.08}}
\defV{lit.relExactMax}{\num{4.5e-9}}
\defV{lit.sigmaCH4}{\num{12}}
\defV{lit.sigmaTS}{\num{3}}
\defV{loops.denseMs}{33.9}
\defV{loops.denseN}{1,024}
\defV{loops.maxGap}{\num{2e-14}}
\defV{loops.prefixMs}{0.179}
\defV{loops.rank}{2}
\defV{loops.speedup}{190}
\defV{loops.topGiB}{128}
\defV{loops.topMs}{12.6}
\defV{loops.topN}{65,536}
\defV{mcbe.actionGap}{\num{2e-4}}
\defV{mcbe.cubicGap}{\num{5e-11}}
\defV{mcbe.lnA0}{\num{2e-3}}
\defV{mcbe.nodes}{20}
\defV{mcbe.orbits}{22}
\defV{mcbe.products}{6,948}
\defV{mcbe.quadGap}{\num{1e-14}}
\defV{mcbe.quarticGap}{\num{4e-12}}
\defV{mcbe.refused}{2}
\defV{mcbe.slopeGap}{0.05}
\defV{mcbe.t200.lnInst}{5.24}
\defV{mcbe.t200.lnU}{5.43}
\defV{mcbe.t250.ratio}{1.30}
\defV{mcbe.t300.ratio}{1.33}
\defV{mcbe.t460.blockLo}{1.163}
\defV{mcbe.t460.blockRatio}{-0.745}
\defV{mcbe.tc.T}{340.7}
\defV{mcbe.tc.lnU}{1.281}
\defV{meas.allHold}{all}
\defV{meas.lanczos}{64}
\defV{meas.masses}{5,344}
\defV{meas.r16b1Hi}{\num{2e-5}}
\defV{meas.r16b1Lo}{\num{6e-6}}
\defV{meas.rank.a}{7}
\defV{meas.rank.b}{10}
\defV{meas.rank.c}{14}
\defV{meas.rank.d}{20}
\defV{ml.J}{\num{86}}
\defV{ml.K}{\num{64}}
\defV{ml.Nhi}{\num{16384}}
\defV{ml.Nlo}{\num{64}}
\defV{ml.Tc}{\qty{281.5}{\kelvin}}
\defV{ml.barrier}{\qty{3.758}{\kcal\per\mole}}
\defV{ml.barrierGap}{\qty{0.34}{\kcal\per\mole}}
\defV{ml.fdRatio}{\num{2.66}}
\defV{ml.fdStep}{\qty{1e-5}{\Bohr}}
\defV{ml.grad}{\num{1532}}
\defV{ml.hess}{\num{757}}
\defV{ml.kappa}{\num{726.298974}}
\defV{ml.kappaFull}{\num{726.2989735100039}}
\defV{ml.kinf}{\num{726.298993(8)}}
\defV{ml.kinfMid}{\num{726.298992530546332735}}
\defV{ml.ladderGrad}{\num{91753}}
\defV{ml.ladderHess}{\num{20822}}
\defV{ml.luMax}{\num{1.05e-8}}
\defV{ml.mid6e}{\num{-1.0055e-6}}
\defV{ml.midStep5}{\qty{1e-5}{\Bohr}}
\defV{ml.midStep6}{\qty{1e-6}{\Bohr}}
\defV{ml.minDiff}{\num{1.1e-12}}
\defV{ml.phaseFrom}{\num{192}}
\defV{ml.phaseMax}{\num{1.8e-16}}
\defV{ml.ratioHi}{\num{0.25003}}
\defV{ml.ratioLo}{\num{0.24998}}
\defV{ml.relClosed}{\num{3.4e-11}}
\defV{ml.relHw}{\num{1.1e-8}}
\defV{ml.relWorst}{\num{3.8e-8}}
\defV{ml.rungHi}{\num{16384}}
\defV{ml.rungLo}{\num{1024}}
\defV{ml.saddleDiff}{\num{5.2e-7}}
\defV{ml.sinhShift}{\num{-1.14e-5}}
\defV{ml.wall}{\qty{1500}{\second} (\qtyrange{1470}{1540}{\second})}
\defV{ml.workers}{\num{8}}
\defV{mt.crossNlo}{0.0059}
\defV{mt.hMax}{0.16}
\defV{mt.hMin}{0.02}
\defV{mt.loMax}{8.5}
\defV{mt.loMin}{1.10}
\defV{mt.nloMax}{0.37}
\defV{mt.nloMin}{0.0061}
\defV{mt.qnfAt95}{83}
\defV{mt.qnfAt99}{98}
\defV{mt.rMax}{1.3}
\defV{mt.rMin}{0.8}
\defV{mt.ratioMax}{3.98}
\defV{mt.ratioMin}{3.85}
\defV{mt2.asym}{0.347}
\defV{mt2.curvRes}{\num{1.2e-10}}
\defV{mt2.orbits}{25}
\defV{mt2.potErr}{\num{1.3e-12}}
\defV{mw.p}{\num{2.2e-3}}
\defV{mw.pDen}{\num{924}}
\defV{mw.pDenIpi}{\num{12376}}
\defV{mw.pIpi}{\num{1.6e-4}}
\defV{nBlock}{\num{6}}
\defV{nIpi}{\num{11}}
\defV{newtonHessOverSpec150}{\num{3.2}}
\defV{newtonHessOverSpec300}{\num{10}}
\defV{nkBeads150}{\num{160}}
\defV{nkBeads300}{\num{80}}
\defV{nlo.calls}{6}
\defV{nlo.gamma}{-0.1267}
\defV{nlo.hbarMax}{0.04}
\defV{nlo.hbarMin}{0.005}
\defV{nlo.lnMax}{\num{5.0e-3}}
\defV{nlo.ratioMax}{4.18}
\defV{nlo.ratioMin}{4.06}
\defV{nlo.resMax}{\num{5.4e-5}}
\defV{nlo.resMin}{\num{7.7e-7}}
\defV{oh.b10.diff}{\num{5.5e-8}}
\defV{oh.b2.diff}{\num{4.0e-8}}
\defV{oh.b2.fd}{0.1230349600}
\defV{oh.b2.frozen}{0.170485}
\defV{oh.b2.opt}{0.1230350004}
\defV{oh.b2.redPct}{17.44}
\defV{oh.b2.relaxPct}{27.83}
\defV{qnf.buildUs}{35}
\defV{qnf.coefGap}{\num{8e-16}}
\defV{qnf.coupling}{0.031}
\defV{qnf.eckHMax}{0.16}
\defV{qnf.eckHMin}{0.01}
\defV{qnf.eckNloMax}{\num{3e-3}}
\defV{qnf.eckNloMin}{\num{1e-5}}
\defV{qnf.eckRatioMax}{4.10}
\defV{qnf.eckRatioMin}{4.01}
\defV{qnf.hMax}{0.24}
\defV{qnf.hMin}{0.03}
\defV{qnf.resLoMax}{13.23}
\defV{qnf.resLoMin}{1.53}
\defV{qnf.resNloMax}{0.532}
\defV{qnf.resNloMin}{0.0092}
\defV{qnf.resRatioMax}{3.93}
\defV{qnf.resRatioMin}{3.80}
\defV{ref150}{\num{93922.58910(21)}}
\defV{res.hbarMax}{0.12}
\defV{res.hbarMin}{0.015}
\defV{res.loMax}{3.52}
\defV{res.loMin}{0.427}
\defV{res.nloMax}{0.242}
\defV{res.nloMin}{\num{3.8e-3}}
\defV{res.ratioMax}{4.00}
\defV{res.ratioMin}{4.00}
\defV{ringCpus}{\num{16}}
\defV{ringFirst150}{\num{128}}
\defV{ringFirst300}{\num{64}}
\defV{ringLast150}{\num{16384}}
\defV{ringLast300}{\num{16384}}
\defV{ringLastSec300}{\num{116}}
\defV{ringMaxGrad300}{\num{4e-11}}
\defV{ringTop150}{\num{7.1e-4}}
\defV{ringTop300}{\num{2.6e-4}}
\defV{sd.boundA}{\num{6.2e-5}}
\defV{sd.boundS}{\num{1.9e-7}}
\defV{sd.contraction}{\num{8.7e-3}}
\defV{sd.deltaNorm}{\num{1.3e-2}}
\defV{sd.dwrA}{\num{1.5e-5}}
\defV{sd.dwrS}{\num{1.5e-7}}
\defV{sd.fBound}{\num{1.7e-2}}
\defV{sd.factorBound}{\num{9.4e-3}}
\defV{sd.gainA}{139}
\defV{sd.gainS}{68}
\defV{sd.rawA}{\num{2.1e-3}}
\defV{sd.rawS}{\num{1.0e-5}}
\defV{sd.rhoMax}{2.32}
\defV{sd.rhoMin}{\num{1.0e-2}}
\defV{set.amp}{\qty{0.167}{\Bohr}}
\defV{set.amp100}{\qty{0.442}{\Bohr}}
\defV{set.ampStart}{\qty{9.6e-5}{\Bohr}}
\defV{set.ampStart100}{\qty{3.3e-5}{\Bohr}}
\defV{set.b100}{\num{2.81}}
\defV{set.b150}{\num{2.27}}
\defV{set.b300}{\num{1.14}}
\defV{set.bisections}{\num{11}}
\defV{set.bisections100}{\num{14}}
\defV{set.contFirst150}{5/8}
\defV{set.contRejected150}{\num{2}}
\defV{set.contTried150}{\num{4}}
\defV{set.doublings}{\num{11}}
\defV{set.doublings100}{\num{14}}
\defV{set.k100}{2, 4, 8, 16, 32, 64}
\defV{set.k300}{2, 4, 8, 16}
\defV{set.kLast150}{32, 64}
\defV{set.nq100}{\num{512}}
\defV{set.nq150}{\num{512}}
\defV{set.nq300}{\num{128}}
\defV{set.rejK150}{\num{4}}
\defV{set.rejRes150}{\num{4e-1}}
\defV{sm.asym.b11RelaxNloPct}{0.20}
\defV{sm.asym.b12RelaxLoPct}{0.20}
\defV{sm.asym.maxBarePct}{63.1}
\defV{sm.asym.maxLsPct}{33.3}
\defV{sm.asym.maxRelaxLoPct}{7.57}
\defV{sm.asym.tcBarePct}{15.6}
\defV{sm.asym.tcLsPct}{3.23}
\defV{sm.asym.tcRelaxLoPct}{4.31}
\defV{sm.asym.tcRelaxNloPct}{3.00}
\defV{sm.coupled.perpPct}{15.8}
\defV{sm.coupled.perpShift}{\num{-7.0e-3}}
\defV{sm.lsIdentityDiff}{0.0}
\defV{sm.sym.b14RelaxLoPct}{0.26}
\defV{sm.sym.maxErfcxPct}{8.15}
\defV{sm.sym.maxRelaxLoPct}{6.93}
\defV{sm.sym.maxRelaxNloPct}{6.61}
\defV{sm.sym.tcErrPct}{0.25}
\defV{spd150}{\num{25.7}}
\defV{spd300}{\num{390}}
\defV{spdr150}{\numrange{25.6}{26.4}}
\defV{spdr300}{\numrange{380}{390}}
\defV{sr.N}{\num{512}}
\defV{sr.Nhi}{\num{131072}}
\defV{sr.Nlo}{\num{128}}
\defV{sr.T}{\qty{120}{\kelvin}}
\defV{sr.digits}{\num{50}}
\defV{sr.hillJ}{\num{64}}
\defV{sr.hillMax}{\num{4.7e-8}}
\defV{sr.lam}{\num{5.2e-19}}
\defV{sr.luHi}{\num{2.2e-4}}
\defV{sr.luLo}{\num{8.5e-12}}
\defV{sr.miss}{\num{6.74}}
\defV{sr.missHill}{\num{7.83}}
\defV{sr.missTransfer}{\num{6.85}}
\defV{sr.relLam}{\num{3.4e-18}}
\defV{sr.selfN}{\num{48}}
\defV{st.cbeK}{\num{64}}
\defV{st.maloK}{\num{64}}
\defV{tail300}{\qty{2.53}{\milli\second}}
\defV{tc.actualErr}{\num{1.7e-3}}
\defV{tc.bound}{\num{6.8e-2}}
\defV{tc.nelsonBound}{\num{8.3e-1}}
\defV{tc.qActual}{\num{2.1e-2}}
\defV{ti.absDiff}{\num{5.6e-17}}
\defV{ti.f2}{-2.569}
\defV{ti.gammaCanon}{0.5207}
\defV{ti.gammaTime}{-0.0429}
\defV{timeSeed}{\num{20261103}}
\defV{tl.Jhi}{\num{256}}
\defV{tl.Jlo}{\num{32}}
\defV{tl.N}{\num{8192}}
\defV{tl.exp}{\num{-3.05}}
\defV{tl.expRes}{\num{-4.1}}
\defV{tl.flipJ}{\num{256}}
\defV{tl.halve}{\num{2.1}}
\defV{tl.rHi}{\num{0.9924}}
\defV{tl.rLo}{\num{1.110}}
\defV{tl.resHi}{\num{128}}
\defV{tl.resLo}{\num{32}}
\defV{tol}{\num{1e-7}}
\defV{tolHalf}{\num{5e-8}}
\defV{tolOverHw150}{\num{44}}
\defV{tolOverHw300}{\num{150}}
\defV{w.spec150}{\qty{3.47}{\second}}
\defV{wc.d}{2}
\defV{wc.localVars}{6}
\defV{wc.m32.logDetDiff}{\num{7e-15}}
\defV{wc.m32.treeSeqDiff}{\num{4e-16}}
\defV{wc.m4.denseDiff}{0.0}
\defV{wc.mMax}{32}
\defV{wc.mMax.denseEntries}{16{,}777{,}216}
\defV{wc.mMin}{4}
\defV{wc.nMax}{64}
\defV{wc.naiveMaxPct}{116}
\defV{wc.naiveMinPct}{5.0}
\defV{wk.B}{\num{12}}
\defV{wk.Kbelow}{\num{16}}
\defV{wk.Kconv}{\num{33}}
\defV{wk.Kmeet}{\num{20}}
\defV{wk.KmeetAl}{\num{24}}
\defV{wk.Mconv}{\num{66}}
\defV{wk.Mref}{\num{128}}
\defV{wk.S}{\num{-6}}
\defV{wk.alpha}{\num{12}}
\defV{wk.b}{\num{2}}
\defV{wk.beadLast}{\num{5.5e-6}}
\defV{wk.beadLastN}{\num{2048}}
\defV{wk.beadSlope}{\num{-2.00}}
\defV{wk.eBelow}{\num{4.8e-7}}
\defV{wk.eMeet}{\num{7.3e-9}}
\defV{wk.fine}{\num{66}}
\defV{wk.gridRes}{\num{7e-16}}
\defV{wk.hillExp.closure}{\num{-3.0}}
\defV{wk.hillExp.exact}{\num{-5.6}}
\defV{wk.hillExp.lead}{\num{-4.1}}
\defV{wk.hillExp.trunc}{\num{-1.0}}
\defV{wk.hillExp.two}{\num{-5.2}}
\defV{wk.hillMeet.exact}{\num{24}}
\defV{wk.kappa}{\num{3503.06}}
\defV{wk.rateLogk}{\num{1.05}}
\defV{wk.ratioHi}{\num{20}}
\defV{wk.ratioLo}{\num{16}}
\defV{wk.resAl}{\num{6.0e-4}}
\defV{wk.resDe}{\num{1.6e-13}}
\defV{wk.richErr}{\num{9.7e-10}}
\defV{wk.richRungs}{64, 128, 256}
\defV{wk.twoEta}{\num{1.10}}

%% file: snellius-nums.tex
\defV{chirp.adapt.maxSpd}{3.9}
\defV{chirp.adapt.minSpd}{2.2}
\defV{chirp.adapt.nProbs}{7}
\defV{chirp.enc.w160}{\num{2.52e-04}}
\defV{chirp.enc.w40}{\num{4.87e-06}}
\defV{chirp.enc.x40MaxN}{\num{1.96e-03}}
\defV{chirp.gp.chirpEll}{0.5646}
\defV{chirp.gp.chirpErr}{\num{3.46e-04}}
\defV{chirp.gp.gain}{\num{8.10e3}}
\defV{chirp.gp.unifErr}{2.80}
\defV{chirp.gp.unifErr4}{2.8017}
\defV{chirp.sep.algBeta}{109.8}
\defV{chirp.sep.algLam}{\num{-1.85e-32}}
\defV{chirp.sep.b40RelErr}{\num{2.50e-04}}
\defV{chirp.sep.dop40Err}{\num{4.77e-02}}
\defV{chirp.sep.euclSchurMax}{2.877}
\defV{chirp.sep.euclSchurMin}{1.083}
\defV{chirp.sep.maxDiff}{\num{8.07e-04}}
\defV{chirp.tail.indefBound}{\num{8.04e-03}}
\defV{chirp.tail.indefErr}{\num{1.13e-03}}
\defV{chirp.tail.nullSampled}{\num{7.44e-27}}
\defV{chirp.tail.nullShift}{3.71}
\defV{chirp.tail.q129Err}{\num{8.64e-09}}
\defV{comp.cbe150.dlf64ErrPct}{+101.7}
\defV{comp.cbe150.dlf64Sec}{16.32}
\defV{comp.cbe150.ipiLadderErr}{\num{+1.44e-04}}
\defV{comp.cbe150.ipiLadderGrads}{23,008}
\defV{comp.cbe150.ipiLadderSec}{120.7}
\defV{comp.cbe150.liErrPct}{+47.2}
\defV{comp.cbe150.liSec}{0.418}
\defV{comp.cbe150.rustErr}{\num{+6.85e-09}}
\defV{comp.cbe150.rustGrads}{42,563}
\defV{comp.cbe150.rustSec}{2.41}
\defV{comp.cbe150.rustVsIpiSpd}{50.1}
\defV{comp.cbe300.dlf64ErrPct}{+6.55}
\defV{comp.cbe300.dlf64Sec}{3.29}
\defV{comp.cbe300.ipiExErrPct}{+18.19}
\defV{comp.cbe300.ipiLadderErr}{\num{+2.31e-05}}
\defV{comp.cbe300.ipiLadderSec}{131.7}
\defV{comp.cbe300.liErrPct}{+4.96}
\defV{comp.cbe300.liSec}{0.252}
\defV{comp.cbe300.rustErr}{\num{-1.26e-08}}
\defV{comp.cbe300.rustSec}{0.329}
\defV{comp.cbe300.rustVsIpiSpd}{400}
\defV{comp.coupled150.liGrads}{200,000}
\defV{comp.coupled150.specErrPct}{+0.24}
\defV{comp.coupled150.specGrads}{18,648}
\defV{comp.coupled150.specSec}{0.0222}
\defV{comp.eck8.dlfErrPct}{-94.7}
\defV{comp.eck8.ipiErrPct}{-85.6}
\defV{comp.eck8.specErr}{\num{+3.95e-09}}
\defV{comp.snellius.count}{34}
\defV{gos.a12.r1.gainMax}{685}
\defV{gos.a12.r1.gainMin}{70}
\defV{gos.cbe.family.forces}{55{,}041}
\defV{gos.cbe.family.hvps}{302{,}005}
\defV{gos.cbe.family.nodes}{23}
\defV{gos.cbe.t250.G}{0.996}
\defV{gos.cbe.t250.mctdhRatio}{1.36}
\defV{gos.cbe.t300.G}{0.744}
\defV{gos.cbe.t300.mctdhRatio}{1.63}
\defV{gos.cbe.t320.base}{2.243}
\defV{gos.cbe.t320.up}{1.797}
\defV{gos.cbe.t330.base}{2.258}
\defV{gos.cbe.t330.up}{1.733}
\defV{gos.eck12.r1.G3}{-0.071}
\defV{gos.eck12.r6.G}{+4.5}
\defV{gos.eck12.r6.inst}{-14.8}
\defV{gos.eck6.r6.G}{+19.7}
\defV{gos.eck6.r6.inst}{-21.9}
\defV{gos.gau12.r3.G}{+11.72}
\defV{gos.gau12.r3.Gdyn}{-0.58}
\defV{gos.gau6.r2.G1}{+14.2}
\defV{gos.gau6.r2.Gdyn1}{-5.3}
\defV{gos.kieAsym.gap.maxG}{0.06}
\defV{gos.kieEck.gap.maxG}{0.15}
\defV{gos.kieGau.gap.maxG}{0.81}
\defV{gos.stan.count}{10}
\defV{gos.stan.maxDiffPct}{1.56}
\defV{gos.stan.maxRrmse}{1.05}
\defV{gos.win.maxG}{3.3}
\defV{gos.win.maxGrest}{0.50}
\defV{gos.win.maxKemble}{36}
\defV{gos.win.minKemble}{7}
\defV{gos.win.rows}{96}
\defV{gos.xcheck.maxDiff}{\num{1.1e-05}}
\defV{gos.xcheck.minDiff}{\num{7.3e-06}}
\defV{goswami.genoa.rows}{49}
\defV{goswami.multi.rows}{179}
\defV{gpr.a100.chol4096Spd}{46.8}
\defV{gpr.a100.eigh2048Spd}{163.0}
\defV{gpr.a100.novec2048Spd}{230.0}
\defV{gpr.a100.scratch4096Mib}{644.3}
\defV{gpr.cholMaxDiff}{\num{2.7e-15}}
\defV{gpr.elja.chol4096Spd}{39.5}
\defV{gpr.elja.eigh2048Spd}{78.8}
\defV{gpr.elja.novec2048Spd}{113.2}
\defV{gpr.elja.scratch4096Mib}{512.3}
\defV{gpr.h100.chol4096Spd}{45.0}
\defV{gpr.h100.eigh2048Spd}{185.1}
\defV{gpr.h100.novec2048Spd}{237.2}
\defV{gpr.h100.scratch4096Mib}{644.3}
\defV{hpc.a100.iceEigSpd}{20.7}
\defV{hpc.a100.iceSpd}{10.71}
\defV{hpc.a100.taEigSpd}{17.2}
\defV{hpc.a100.taSpd}{12.62}
\defV{hpc.can.ta192Sec}{2.50}
\defV{hpc.can.ta192Speedup}{119.11}
\defV{hpc.gpu.maxDelta}{\num{3.64e-12}}
\defV{hpc.h100.iceEigSpd}{22.7}
\defV{hpc.h100.iceSpd}{10.70}
\defV{hpc.h100.peakVramMib}{984}
\defV{hpc.h100.taEigSpd}{19.2}
\defV{hpc.h100.taSpd}{13.40}
\defV{hpc.lap.cbe192Sec}{0.567}
\defV{hpc.lap.cbe192Speedup}{48.68}
\defV{hpc.lap.malo192Sec}{0.658}
\defV{hpc.lap.malo192Speedup}{86.92}
\defV{hpc.lap.ta192Sec}{2.72}
\defV{hpc.lap.ta192Speedup}{106.94}
\defV{hpc.ldlt.cbe192Speedup}{78.79}
\defV{hpc.ldlt.malo192Speedup}{113.63}
\defV{hpc.ldlt.ta192Speedup}{127.00}
\defV{hpc.mpi.maxCores}{768}
\defV{hpc.mpi.maxNodes}{4}
\defV{hpc.mpi4.cbeSpd}{3.67}
\defV{hpc.mpi4.iceSpd}{2.61}
\defV{hpc.mpi4.maloSpd}{4.08}
\defV{hpc.mpi4.taSpd}{3.26}
\defV{hpc.new.cbeBestLadderSec}{0.289}
\defV{hpc.new.malo1OrbitSec}{0.167}
\defV{hpc.new.maloBestLadderSec}{0.439}
\defV{hpc.new.ta1OrbitSec}{1.374}
\defV{hpc.new.taBestLadderSec}{2.138}
\defV{hpc.new.taBestOrbitSec}{0.166}
\defV{hpc.old.cbeBestLadderSec}{0.316}
\defV{hpc.old.malo1OrbitSec}{0.304}
\defV{hpc.old.maloBestLadderSec}{0.599}
\defV{hpc.old.ta1OrbitSec}{2.148}
\defV{hpc.old.taBestLadderSec}{2.008}
\defV{hpc.old.taBestOrbitSec}{0.504}
\defV{mlip.mace.cbeNneg}{3}
\defV{mlip.mace.malo420Rich}{1.9388}
\defV{mlip.mace.malo420Spec}{1.9381}
\defV{mlip.mace.maloBar}{5.34}
\defV{mlip.mace.maloTc}{760.7}
\defV{mlip.pet.malo125Diff}{0.88}
\defV{mlip.pet.maloBar}{0.67}
\defV{mlip.pet.maloTc}{222.1}
\defV{qmc.h3.fdNoise001}{20.1}
\defV{qmc.h3.gpBarrier}{10.08}
\defV{qmc.h3.gpBarrierErr}{0.33}
\defV{qmc.h3.k300Ratio}{0.75}
\defV{qmc.h3.looRmsZ}{1.30}
\defV{qmc.h3.looRmse}{0.80}
\defV{qmc.h3.nPlateau}{14}
\defV{qmc.h3.nPoints}{17}
\defV{qmc.h3.pbe0K300Ratio}{212.9}
\defV{qmc.h3.sigSaddleHa}{\num{8.2e-04}}

%% file: joint.tex
\defV{joint.K20J128}{7.296\times 10^{-9}}
\defV{joint.K33J24}{9.902\times 10^{-8}}
\defV{joint.K20J24}{1.063\times 10^{-7}}
\defV{joint.K20J32}{2.717\times 10^{-8}}

%% file: response.tex
\defV{response.anchor1}{0.864738}
\defV{response.anchor16}{0.866104}
\defV{response.anchor4}{0.864749}
\defV{response.anchor8}{0.864866}
\defV{response.coarseGrowth}{0.698}
\defV{response.conventional250}{1.3627}
\defV{response.conventional300}{2.1952}
\defV{response.cost1}{23014}
\defV{response.cost16}{3259}
\defV{response.cost4}{8649}
\defV{response.cost8}{7158}
\defV{response.coupling}{\num{3.2509e-05}}
\defV{response.cubic0}{\num{2.088e-05}}
\defV{response.cubic1}{\num{3.212e-05}}
\defV{response.detuning}{\num{1.5267e-06}}
\defV{response.disk250.128.4}{0.93025}
\defV{response.disk250.64.4}{0.93136}
\defV{response.disk250.64.6}{0.93143}
\defV{response.disk300.128.4}{0.92093}
\defV{response.disk300.64.4}{0.92174}
\defV{response.energy250}{1.2707}
\defV{response.energy300}{1.3613}
\defV{response.first250}{1.0617}
\defV{response.first300}{1.0312}
\defV{response.fivePPM}{2.64}
\defV{response.force150}{\num{+3.908e-06}}
\defV{response.force300}{\num{-6.441e-07}}
\defV{response.gradientRatio}{1.0000020622}
\defV{response.n2250}{1.1305}
\defV{response.n2300}{1.1074}
\defV{response.n3250}{1.1228}
\defV{response.n3300}{1.0951}
\defV{response.n4250}{1.1253}
\defV{response.n4300}{1.1009}
\defV{response.odd330.64}{5.876}
\defV{response.odd338.128}{1.406}
\defV{response.odd338.64}{1.475}
\defV{response.odd340.128}{0.378}
\defV{response.overlap150}{0.932}
\defV{response.overlap250}{0.974}
\defV{response.overlap300}{0.991}
\defV{response.refinedGrowth}{\num{3.873e-04}}
\defV{response.root128.0}{256.41}
\defV{response.root128.1}{338.00}
\defV{response.root256.0}{256.71}
\defV{response.root256.1}{337.65}
\defV{response.shift16}{+0.1580}
\defV{response.shift4}{+0.0012}
\defV{response.shift8}{+0.0148}
\defV{response.signed}{\num{6.3049e-08}}
\defV{response.threePct}{0.738}
\defV{response.unsigned}{\num{-2.1912e-07}}

%% file: hydrogen.tex
\defV{hfit.gridPct}{0.00884}
\defV{hfit.priorPct}{+5.43}
\defV{hfit.spin}{1.228}
\defV{hfit.wkb200}{50.220}
\defV{hfit.spectral200}{6.056}
\defV{hfit.wkb300}{5.083}
\defV{hfit.spectral300}{5.619}

%% file: coupled.tex
\defV{coupled.150.nominal.rel}{\num{+2.357e-03}}
\defV{coupled.100.nominal.rel}{\num{+3.592e-03}}

%% file: precision.tex
\defV{precision.loose300.shift}{\num{-4.023e-08}}
\defV{precision.loose300.steps}{\num{0}}
\defV{precision.matched300.shift}{\num{-2.815e-09}}
\defV{precision.matched300.steps}{\num{4}}
\defV{precision.matched100.width}{\num{5.788e-09}}
\defV{precision.matched100.mid}{\num{2.4914947106e+12}}
\defV{precision.nominal100.shift}{\num{+1.092e-08}}

%% file: matched-nums.tex
\defV{mh.s300.t}{\qty{0.2756}{\second}}
\defV{mh.s150.t}{\qty{3.308}{\second}}
\defV{mh.m300.t}{\qty{103.3}{\second}}
\defV{mh.m150.t}{\qty{92.06}{\second}}
\defV{mh.d300.k}{\num{11.479301}}
\defV{mh.d300.rel}{\num{1.819e-01}}
\defV{mh.m300.rel}{\num{2.306e-05}}
\defV{mh.m150.rel}{\num{1.450e-04}}
\defV{mh.s300.rel}{\num{-1.116e-08}}
\defV{mh.s150.rel}{\num{-2.928e-09}}
\defV{mh.s300.e}{\num{724}}
\defV{mh.s300.g}{\num{532}}
\defV{mh.s300.h}{\num{226}}
\defV{mh.m300.e}{\num{872608}}
\defV{mh.m300.g}{\num{23476}}
\defV{mh.m300.h}{\num{3}}
\defV{mh.ref300.k}{\num{9.712425916}}
\defV{mh.ref300.hw}{\num{6.69e-10}}
\defV{mh.ext300.k}{\num{9.71242583}}
\defV{mh.ext300.dev}{\num{-8.85e-09}}
\defV{mh.ext300.hws}{\num{13}}
\defV{mh.ref150.k}{\num{93922.5891}}
\defV{mh.ref150.hw}{\num{2.27e-09}}
\defV{mh.ext150.k}{\num{93922.58774}}
\defV{mh.ext150.dev}{\num{-1.45e-08}}
\defV{mh.ext150.hws}{\num{6.4}}
\defV{mh.malo.t}{\qty{1449}{\second}}
\defV{mh.malo.rel}{\num{-2.228e-08}}
\defV{mh.malo.e}{\num{2302}}
\defV{mh.malo.h}{\num{757}}
\defV{mh.malo.k}{\num{726.29898}}
\defV{mh.malo.vsMain}{\num{3.91e-09}}

%% file: tables/competitors-main.tex
\(\mathrm{H+CH_4}\), 300 K & Spectral (Rust) & 0.329 & 8,153 & \num{-1.26e-08} \\
 & Spectral (Python) & 0.356 & 8,701 & \num{-1.18e-08} \\
 & i-PI 3.3.1 (example) & 5.521 & 1,780 & \(+18.2\%\) \\
 & i-PI 3.3.1 (ladder) & 131.7 & 23,584 & \num{+2.31e-05} \\
 & DL-FIND (64 beads) & 3.287 & 608 & \(+6.55\%\) \\
 & DL-FIND (32 beads) & 0.538 & 320 & \(+29.6\%\) \\
 & LI-instanton (\texttt{rginstanton}) & 0.252 & 9,439 & \(+4.96\%\) \\
\midrule
\(\mathrm{H+CH_4}\), 150 K & Spectral (Rust) & 2.411 & 42,563 & \num{+6.85e-09} \\
 & Spectral (Python) & 5.640 & 55,994 & \num{-3.12e-09} \\
 & i-PI 3.3.1 (example) & 4.999 & -- & failed \\
 & i-PI 3.3.1 (ladder) & 120.7 & 23,008 & \num{+1.44e-04} \\
 & DL-FIND (64 beads) & 16.3 & 3,200 & \(+101.7\%\) \\
 & DL-FIND (32 beads) & 2.411 & 1,552 & \(+1289.9\%\) \\
 & LI-instanton (\texttt{rginstanton}) & 0.418 & 40,459 & \(+47.2\%\) \\
\midrule
Eckart, \(\beta/\beta_c = 8\) & Spectral (Python) & 0.852 & 8,127 & \num{+3.95e-09} \\
 & i-PI 3.3.1 (32 beads) & 8.085 & 2,914 & \(-85.6\%\) \\
 & DL-FIND (32 beads) & 0.042 & 400 & \(-94.7\%\) \\
\midrule
Coupled well, 150 K & Spectral (chirped Rust) & 0.022 & 18,648 & \(+0.24\%\) \\
 & LI-instanton (\texttt{rginstanton}) & 0.233 & 200,000 & failed \\

%% file: tables/si-ring.tex
128 & \num{-6.0e-7} & \num{+8.5e-12} & \num{+1.2e-11} &
  \num{+2.2e-10} \\
256 & \num{-3.0e-8} & \num{+3.7e-10} & \num{+3.1e-10} & \num{+6.0e-9} \\
512 & \num{+3.4e-18} & \num{+6.7e0} & \num{+6.9e0} & \num{+7.8e0} \\
2048 & \num{+1.5e-10} & \num{-5.2e-8} & \num{-5.8e-8} & \num{+8.3e-9} \\
8192 & \num{+9.8e-12} & \num{-9.2e-7} & \num{-9.8e-7} & \num{+5.4e-9} \\
32768 & \num{+6.1e-13} & \num{-1.3e-5} & \num{-1.5e-5} &
  \num{+1.3e-8} \\
131072 & \num{+3.8e-14} & \num{-2.2e-4} & \num{-2.4e-4} &
  \num{+4.7e-8} \\

%% file: tables/si-tail.tex
32 & \num{-3.1e-5} & \num{-2.8e-5} & \num{1.110} & \num{-3.1e-6} \\
64 & \num{-3.7e-6} & \num{-3.5e-6} & \num{1.051} & \num{-1.8e-7} \\
128 & \num{-4.5e-7} & \num{-4.4e-7} & \num{1.024} & \num{-1.1e-8} \\
256 & \num{-5.4e-8} & \num{-5.5e-8} & \num{0.9924} & \num{+4.1e-10} \\

%% file: tables/si-worked-orbit.tex
2 & \num{-5.5e-1} & \num{3e-1} & \num{-2.4e0} & \num{3e0} \\
4 & \num{-8.2e-2} & \num{2e-2} & \num{-4.0e-1} & \num{2e0} \\
6 & \num{-1.2e-2} & \num{9e-4} & \num{-8.0e-2} & \num{7e-1} \\
8 & \num{-1.7e-3} & \num{4e-5} & \num{-1.4e-2} & \num{3e-1} \\
10 & \num{-2.3e-4} & \num{2e-6} & \num{-2.4e-3} & \num{1e-1} \\
12 & \num{-3.0e-5} & \num{7e-8} & \num{-3.6e-4} & \num{4e-2} \\
14 & \num{-3.8e-6} & \num{3e-9} & \num{-5.3e-5} & \num{1e-2} \\
16 & \num{-4.8e-7} & \num{1e-10} & \num{-7.6e-6} & \num{5e-3} \\
20 & \num{-7.3e-9} & \num{2e-13} & \num{-1.4e-7} & \num{6e-4} \\
24 & \num{-1.2e-10} & \num{8e-15} & \num{-2.5e-9} & \num{7e-5} \\
28 & \num{-1.8e-11} & \num{8e-15} & \num{-5.8e-11} & \num{9e-6} \\
32 & \num{-1.5e-11} & \num{1e-14} & \num{-2.0e-11} & \num{1e-6} \\

%% file: tables/si-worked-hill.tex
2 & \num{+5.6e-2} & \num{-4.2e-2} & \num{+1.4e-2} & \num{+9.5e-2} &
  \num{+2.2e-1} \\
4 & \num{+7.7e-2} & \num{+2.1e-2} & \num{+2.8e-2} & \num{+3.4e-2} &
  \num{+6.5e-2} \\
6 & \num{+3.8e-2} & \num{+1.3e-4} & \num{+2.3e-3} & \num{+3.3e-3} &
  \num{+8.3e-3} \\
8 & \num{+2.8e-2} & \num{-1.1e-3} & \num{-1.8e-4} & \num{+1.6e-4} &
  \num{+9.9e-4} \\
12 & \num{+2.0e-2} & \num{-3.7e-4} & \num{-1.1e-4} & \num{-4.0e-5} &
  \num{+7.7e-6} \\
16 & \num{+1.5e-2} & \num{-1.4e-4} & \num{-3.0e-5} & \num{-9.0e-6} &
  \num{-9.5e-7} \\
24 & \num{+1.0e-2} & \num{-3.8e-5} & \num{-5.2e-6} & \num{-9.8e-7} &
  \num{-9.9e-8} \\
32 & \num{+7.7e-3} & \num{-1.6e-5} & \num{-1.5e-6} & \num{-2.1e-7} &
  \num{-2.0e-8} \\
48 & \num{+5.1e-3} & \num{-4.4e-6} & \num{-2.9e-7} & \num{-2.6e-8} &
  \num{-2.3e-9} \\
64 & \num{+3.9e-3} & \num{-1.8e-6} & \num{-8.9e-8} & \num{-6.0e-9} &
  \num{-5.0e-10} \\
96 & \num{+2.6e-3} & \num{-5.4e-7} & \num{-1.7e-8} & \num{-7.7e-10} &
  \num{-6.0e-11} \\
128 & \num{+1.9e-3} & \num{-2.2e-7} & \num{-5.4e-9} & \num{-1.8e-10} &
  \num{-1.3e-11} \\

%% file: tables/si-worked-beads.tex
16 & \num{-2.9e-2} & none \\
32 & \num{+2.3e-2} & none \\
64 & \num{+5.7e-3} & \num{-2.7e-3} \\
128 & \num{+1.4e-3} & \num{-1.8e-6} \\
256 & \num{+3.5e-4} & \num{+9.7e-10} \\
512 & \num{+8.8e-5} & \num{+4.2e-12} \\
1024 & \num{+2.2e-5} & \num{+1.1e-11} \\
2048 & \num{+5.5e-6} & \num{-4.4e-10} \\

%% file: tables/si-settings.tex
300 & 1 & 2 & 3 & \num{5e-9} & none &  \\
 & 1 & 4 & 5 & \num{6e-14} & \num{6e-2} &  \\
 & 1 & 8 & 2 & \num{2e-12} & \num{1e-4} &  \\
 & 1 & 16 & 1 & \num{4e-11} & \num{1e-8} &  \\
\addlinespace
150 & 1 & 4 & none & \num{4e-1} & none & step rejected \\
 & \(1/2\) & 2 & 3 & \num{5e-9} & none &  \\
 & \(1/2\) & 4 & 5 & \num{6e-14} & \num{6e-2} &  \\
 & \(1/2\) & 8 & 2 & \num{2e-12} & \num{1e-4} &  \\
 & \(1/2\) & 16 & 1 & \num{4e-11} & \num{1e-8} &  \\
 & 1 & 16 & none & \num{2e-1} & none & step rejected \\
 & \(3/4\) & 16 & none & \num{5e-1} & none & step rejected \\
 & \(5/8\) & 16 & 4 & \num{7e-12} & none &  \\
 & \(5/8\) & 32 & 1 & \num{8e-14} & \num{9e-11} &  \\
 & 1 & 32 & 5 & \num{4e-11} & none &  \\
 & 1 & 64 & 1 & \num{3e-13} & \num{5e-10} &  \\
\addlinespace
100 & 1 & 2 & 3 & \num{5e-9} & none &  \\
 & 1 & 4 & 5 & \num{6e-10} & \num{2e0} &  \\
 & 1 & 8 & 3 & \num{8e-9} & \num{2e-1} &  \\
 & 1 & 16 & 2 & \num{5e-10} & \num{2e-3} &  \\
 & 1 & 32 & 1 & \num{3e-10} & \num{3e-7} &  \\
 & 1 & 64 & 1 & \num{2e-10} & \num{4e-9} &  \\

%% file: tables/si-cut.tex
300 & 2 & \num{3e-3} & \num{5.5e-2} & none & no \\
300 & 4 & \num{4e-7} & \num{2.6e-4} & none & no \\
300 & 7 & \num{3e-10} & \num{1.2e-5} & none & no \\
300 & 12 & \num{4e-15} & \num{7.1e-7} & none & no \\
300 & 16 & \num{4e-19} & \num{1.6e-7} & none & no \\
300 & 18 & \num{5e-22} & \num{8.8e-8} & \num{4.0e-8} & yes \\
\addlinespace
150 & 2 & \num{9e-1} & \num{7.6e-1} & none & no \\
150 & 4 & \num{7e-2} & \num{1.1e-1} & none & no \\
150 & 19 & \num{9e-8} & \num{4.6e-4} & none & no \\
150 & 43 & \num{1e-14} & \num{8.2e-6} & none & no \\
150 & 70 & \num{1e-21} & \num{7.1e-7} & none & no \\
150 & 92 & \num{2e-25} & \num{1.8e-7} & none & no \\
150 & 102 & \num{1e-25} & \num{1.1e-7} & none & no \\
150 & 104 & \num{1e-25} & \num{9.7e-8} & \num{9.4e-8} & yes \\
\addlinespace
100 & 2 & \num{6e-1} & \num{7.2e-1} & none & no \\
100 & 4 & \num{1e-2} & \num{1.2e-1} & none & no \\
100 & 20 & \num{3e-9} & \num{1.3e-4} & none & no \\
100 & 38 & \num{5e-12} & \num{5.6e-6} & none & no \\
100 & 61 & \num{5e-15} & \num{5.3e-7} & none & no \\
100 & 78 & \num{7e-17} & \num{1.5e-7} & none & no \\
100 & 85 & \num{1e-17} & \num{1.0e-7} & none & no \\
100 & 86 & \num{8e-18} & \num{9.5e-8} & \num{4.4e-8} & yes \\

%% file: tables/si-builds.tex
worked example & Python 3.12.3, NumPy 2.1.3, SciPy 1.14.1 \\
blocks A and B &
  Python 3.12.3, NumPy 2.1.3, SciPy 1.14.1, Numba 0.68.1, gfortran
  13.3.0, i-PI 3.3.1 \\
block C &
  Python 3.12.3, NumPy 1.26.4, SciPy 1.17.1, Numba 0.68.1, dxtb 0.4.0,
  PyTorch 2.15.0, tad-libcint 0.3.0 \\
malonaldehyde rings &
  Python 3.12.3, dxtb 0.4.0, tblite 0.8.0, PyTorch 2.15.0, NumPy 2.5.4,
  SciPy 1.17.1 \\
surrogate search & Python 3.12.3, NumPy 2.5.4 \\
mW ice & g++ 13.3.0, OpenBLAS 0.3.26, SuiteSparse 7.6.1 \\

%% file: tables/h2h.tex
spectral & 300 & \num{0.259} & \numrange{0.257}{0.266} & \num{226} &
  \num{-1.1e-8} & meets \\
i-PI 3.3.1 & 300 & \num{100.4} & \numrange{99.8}{100.5} & none &
  \num{+2.3e-5} & misses \\
bead ladder & 300 & \num{1.218} & \numrange{1.218}{1.227} & \num{1129} &
  \num{-4.3e-8} & meets \\
bead Newton & 300 & \num{1.34} & \numrange{1.33}{1.34} & \num{2287} &
  \num{-4.3e-8} & meets \\
Newton--Krylov, \(N=80\) & 300 & \num{0.0270} &
  \numrange{0.0269}{0.0274} & \num{40} & \num{+4.3e-2} & misses \\
\addlinespace
spectral & 150 & \num{3.47} & \numrange{3.42}{3.48} & \num{1462} &
  \num{-2.9e-9} & meets \\
i-PI 3.3.1 & 150 & \num{89} & \numrange{89}{90} & none & \num{+1.5e-4} &
  misses \\
bead ladder & 150 & \num{4.12} & \numrange{4.09}{4.14} & \num{2314} &
  \num{-1.4e-7} & misses \\
bead Newton & 150 & \num{4.32} & \numrange{4.29}{4.34} & \num{4624} &
  \num{-1.4e-7} & misses \\
Newton--Krylov, \(N=160\) & 150 & \num{0.85} & \numrange{0.83}{0.86} &
  \num{80} & \num{+1.2e-1} & misses \\

%% file: tables/si-mw.tex
i-PI 3.3.1 & 300 & \num{66} & \num{1.6e-4} & spectral \\
bead ladder & 300 & \num{36} & \num{2.2e-3} & spectral \\
bead Newton & 300 & \num{36} & \num{2.2e-3} & spectral \\
Newton--Krylov & 300 & \num{0} & \num{2.2e-3} & Newton--Krylov \\
\addlinespace
i-PI 3.3.1 & 150 & \num{66} & \num{1.6e-4} & spectral \\
bead ladder & 150 & \num{36} & \num{2.2e-3} & spectral \\
bead Newton & 150 & \num{36} & \num{2.2e-3} & spectral \\
Newton--Krylov & 150 & \num{0} & \num{2.2e-3} & Newton--Krylov \\

%% file: tables/si-ref.tex
300 & \num{9.712425909625008} & \num{9.712425922611866} &
  \num{9.712425916118438} & \num{6.686e-10} \\
150 & \num{93922.58888898806} & \num{93922.58931593437} &
  \num{93922.5891024612} & \num{2.273e-9} \\

%% file: tables/si-h2h.tex
spectral & 300 & \num{9.712425807727639} & \num{-1.1160e-8} &
  \num{0.25869} & \num{0.25686} & \num{0.26557} \\
i-PI 3.3.1 & 300 & \num{9.712649811108326} & \num{+2.3052e-5} &
  \num{100.36} & \num{99.818} & \num{100.46} \\
bead ladder & 300 & \num{9.71242549946521} & \num{-4.2899e-8} &
  \num{1.2184} & \num{1.2182} & \num{1.2270} \\
bead Newton & 300 & \num{9.71242549970023} & \num{-4.2875e-8} &
  \num{1.3363} & \num{1.3270} & \num{1.3397} \\
Newton--Krylov & 300 & \num{10.130684026390492} & \num{+4.3064e-2} &
  \num{0.027028} & \num{0.026860} & \num{0.027414} \\
\addlinespace
spectral & 150 & \num{93922.58882748731} & \num{-2.9277e-9} &
  \num{3.4695} & \num{3.4156} & \num{3.4834} \\
i-PI 3.3.1 & 150 & \num{93936.21231898577} & \num{+1.4505e-4} &
  \num{89.293} & \num{89.168} & \num{90.243} \\
bead ladder & 150 & \num{93922.57606327174} & \num{-1.3883e-7} &
  \num{4.1155} & \num{4.0916} & \num{4.1377} \\
bead Newton & 150 & \num{93922.57606694198} & \num{-1.3879e-7} &
  \num{4.3238} & \num{4.2874} & \num{4.3392} \\
Newton--Krylov & 150 & \num{105011.02503951086} & \num{+1.1806e-1} &
  \num{0.84732} & \num{0.82892} & \num{0.85520} \\

%% file: tables/curve.tex
100 & instanton & \num{2.49149440(27)e12} \\
150 & instanton & \num{93922.573(19)} \\
200 & instanton & \num{189.43984(12)} \\
250 & instanton & \num{18.786219(3)} \\
300 & instanton & \num{9.712421(8)} \\
330 & instanton & \num{9.562582(5)} \\
382 & \(\theta/\sin\theta\) & \num{8.493} \\
460 & \(\theta/\sin\theta\) & \num{3.199} \\

%% file: tables/lit.tex
Eckart, \(\beta/\beta_c=2\) & \num{3.50e3} & \num{3.50306e3} &
  \num{+8.7e-4} & \num{-3.7e-9} & \qty{164}{\milli\second} \\
Eckart, \(\beta/\beta_c=4\) & \num{3.27e12} & \num{3.26676e12} &
  \num{-9.9e-4} & \num{+5.4e-10} & \qty{266}{\milli\second} \\
Eckart, \(\beta/\beta_c=8\) & \num{3.62e32} & \num{3.61655e32} &
  \num{-9.5e-4} & \num{+4.2e-9} & \qty{680}{\milli\second} \\
Eckart KIE, \(\beta/\beta_c=2\) & \num{5.15e1} & \num{5.14765e1} &
  \num{-4.6e-4} & \num{+4.5e-9} &  \\
Eckart KIE, \(\beta/\beta_c=4\) & \num{1.03e3} & \num{1.03393e3} &
  \num{+3.8e-3} & \num{+1.9e-9} &  \\
Eckart KIE, \(\beta/\beta_c=8\) & \num{4.63e3} & \num{4.63377e3} &
  \num{+8.1e-4} & \num{+3.9e-9} &  \\
double well, \(V_0=2\) & \num{4.39e-8} & \num{4.39235e-8} &
  \num{+5.4e-4} & \num{-5.2e-8} & \qty{270}{\milli\second} \\
double well, \(V_0=1\) & \num{3.86e-4} & \num{3.86145e-4} &
  \num{+3.7e-4} & \num{-5.2e-8} & \qty{272}{\milli\second} \\
double well, \(V_0=0.50\) & \num{3.04e-2} & \num{3.04452e-2} &
  \num{+1.5e-3} & \num{-5.2e-8} & \qty{268}{\milli\second} \\
double well, \(V_0=0.25\) & \num{2.27e-1} & \num{2.27324e-1} &
  \num{+1.4e-3} & \num{-5.2e-8} & \qty{272}{\milli\second} \\

%% file: tables/si-solver.tex
1 & 300 & linear & \num{2295} & \num{2929} & \num{8153} & \num{-1.26e-08} & \num{4.58e-08} & \num{5.10e-08} \\
1 & 300 & root & \num{2295} & \num{2929} & \num{8153} & \num{-1.26e-08} & \num{4.58e-08} & \num{5.10e-08} \\
1 & 150 & linear & \num{13341} & \num{12289} & \num{37919} & \num{+6.85e-09} & \num{1.58e-08} & \num{1.24e-07} \\
1 & 150 & root & \num{8854} & \num{9319} & \num{27492} & \num{-1.33e-07} & \num{1.35e-07} & \num{1.24e-07} \\
2 & 300 & linear & \num{2262} & \num{2335} & \num{6932} & \num{-1.25e-08} & \num{4.58e-08} & \num{5.10e-08} \\
2 & 300 & root & \num{2262} & \num{2335} & \num{6932} & \num{-1.25e-08} & \num{4.58e-08} & \num{5.10e-08} \\
2 & 150 & linear & \num{14607} & \num{13459} & \num{41525} & \num{-1.28e-08} & \num{1.50e-08} & \num{1.24e-07} \\
2 & 150 & root & \num{10120} & \num{10489} & \num{31098} & \num{-1.28e-08} & \num{1.50e-08} & \num{1.24e-07} \\
2 & 100 & linear & \num{43274} & \num{32683} & \num{108640} & \num{-1.75e-08} & \num{3.14e-08} & \num{1.23e-07} \\
2 & 100 & root & \num{20979} & \num{21037} & \num{63053} & \num{-1.75e-08} & \num{3.14e-08} & \num{1.23e-07} \\

%% file: tables/si-ladder.tex
64 & \num{1.72e-16} & \num{-3.573e-10} & \num{7.50e-4} &
  \num{4075.779254956} & 1 & true \\
80 & \num{1.69e-16} & \num{-2.091e-10} & \num{4.38e-4} &
  \num{2224.753036681} & 1 & true \\
96 & \num{1.80e-16} & \num{-3.332e-11} & \num{6.97e-5} &
  \num{1590.024210934} & 1 & true \\
112 & \num{3.14e-16} & \num{-2.867e-12} & \num{6.00e-6} &
  \num{1295.147049714} & 1 & true \\
128 & \num{3.20e-16} & \num{-4.500e-14} & \num{9.41e-8} &
  \num{1132.508210564} & 1 & true \\
160 & \num{5.78e-16} & \num{+5.179e-15} & \num{1.08e-8} &
  \num{966.1450573752} & 1 & true \\
192 & \num{8.75e-16} & \num{+3.197e-17} & \num{6.68e-11} &
  \num{885.8265161793} & 1 & true \\
256 & \num{1.34e-15} & \num{+1.299e-17} & \num{2.71e-11} &
  \num{812.3046528579} & 1 & true \\
512 & \num{5.65e-15} & \num{+1.164e-17} & \num{2.43e-11} &
  \num{746.9472260738} & 1 & true \\
1024 & \num{2.52e-14} & \num{+1.161e-17} & \num{2.42e-11} &
  \num{731.4094077513} & 1 & true \\
2048 & \num{1.01e-13} & \num{+1.028e-17} & \num{2.15e-11} &
  \num{727.5733949748} & 1 & true \\
4096 & \num{4.12e-13} & \num{+1.820e-16} & \num{3.80e-10} &
  \num{726.6173942812} & 1 & true \\
8192 & \num{1.67e-12} & \num{+1.133e-17} & \num{2.36e-11} &
  \num{726.3785812041} & 1 & true \\
16384 & \num{6.66e-12} & \num{+1.060e-17} & \num{2.21e-11} &
  \num{726.3188892111} & 1 & true \\

%% file: tables/si-temple.tex
128 & \num{4.8e-10} & \num{-4.50016020558504(4)e-14} \\
256 & \num{4.8e-10} & \num{1.299176100(1)e-17} \\
2048 & \num{4.8e-10} & \num{1.028165(3)e-17} \\
16384 & \num{4.8e-10} & \num{1.059(15)e-17} \\

%% file: tables/si-lu.tex
1024 & \num{-1.418812e-10} & \num{-2.546585e-11} & true, true \\
2048 & \num{-1.455192e-10} & \num{-9.822543e-11} & true, true \\
4096 & \num{-5.020411e-10} & \num{-5.238689e-10} & true, true \\
8192 & \num{-2.299203e-9} & \num{-1.717126e-9} & true, true \\
16384 & \num{-8.032657e-9} & \num{-1.047738e-8} & true, true \\

%% file: tables/si-mid.tex
256 & \num{9.29902} & \num{-3.9147e-7} & \num{-4.6252e-6} &
  \num{-1.0326e-5} \\
512 & \num{9.29433} & \num{-3.9210e-7} & \num{-4.1387e-6} &
  \num{-9.8373e-6} \\
1024 & \num{9.29315} & \num{-3.9226e-7} & \num{-3.8930e-6} &
  \num{-9.5912e-6} \\
2048 & \num{9.29286} & \num{-3.9230e-7} & \num{-3.7695e-6} &
  \num{-9.4677e-6} \\
4096 & \num{9.29279} & \num{-3.9231e-7} & \num{-3.7076e-6} &
  \num{-9.4058e-6} \\
8192 & \num{9.29277} & \num{-3.9231e-7} & \num{-3.6766e-6} &
  \num{-9.3749e-6} \\
16384 & \num{9.29276} & \num{-3.9231e-7} & \num{-3.6611e-6} &
  \num{-9.3593e-6} \\

%% file: tables/si-matched.tex
H + CH4, 300 K & spectral & 6/6 & 6/6 & 0.2756 & 724 & 532 & 226 & 9.71243 & -1.116e-08 \\
H + CH4, 300 K & i-PI example & 6/6 & 0/6 & 2.368 & 65860 & 1744 & 1 & 11.4793 & 1.819e-01 \\
H + CH4, 300 K & i-PI ladder & 6/6 & 0/6 & 103.3 & 872608 & 23476 & 3 & 9.71265 & 2.306e-05 \\
H + CH4, 150 K & spectral & 6/6 & 6/6 & 3.308 & 4008 & 3135 & 1462 & 93922.6 & -2.928e-09 \\
H + CH4, 150 K & i-PI example & 0/6 & 0/6 & 2.295 & 43660 & 1180 & 0 & none & none \\
H + CH4, 150 K & i-PI ladder & 6/6 & 0/6 & 92.06 & 851296 & 22900 & 3 & 93936.2 & 1.450e-04 \\
Eckart, beta/beta\_c=2 & spectral & 6/6 & 6/6 & 0.176 & 1189 & 995 & 519 & 3503.06 & -3.713e-09 \\
Eckart, beta/beta\_c=4 & spectral & 6/6 & 6/6 & 0.2765 & 2263 & 1876 & 1050 & 3.26676e+12 & 5.411e-10 \\
Eckart, beta/beta\_c=8 & spectral & 6/6 & 6/6 & 0.6946 & 4406 & 3634 & 2118 & 3.61655e+32 & 4.191e-09 \\
double well, V0=2.0 & spectral & 6/6 & 6/6 & 0.2784 & 0 & 0 & 0 & 4.39235e-08 & -5.229e-08 \\
double well, V0=1.0 & spectral & 6/6 & 6/6 & 0.2829 & 0 & 0 & 0 & 0.000386145 & -5.229e-08 \\
double well, V0=0.5 & spectral & 6/6 & 6/6 & 0.2825 & 0 & 0 & 0 & 0.0304452 & -5.229e-08 \\
double well, V0=0.25 & spectral & 6/6 & 6/6 & 0.2783 & 0 & 0 & 0 & 0.227324 & -5.229e-08 \\
Eckart, beta/beta\_c=2 & i-PI & 6/6 & 0/6 & 2.298 & 1600 & 1600 & 1 & 3253.93 & -7.112e-02 \\
Eckart, beta/beta\_c=4 & i-PI & 6/6 & 0/6 & 2.297 & 2080 & 2080 & 1 & 2.08448e+12 & -3.619e-01 \\
Eckart, beta/beta\_c=8 & i-PI & 6/6 & 0/6 & 3.299 & 2912 & 2912 & 1 & 5.19546e+31 & -8.563e-01 \\
double well, V0=2.0 & i-PI & 6/6 & 0/6 & 2.294 & 1664 & 1664 & 1 & 6.34412e-08 & 4.444e-01 \\
double well, V0=1.0 & i-PI & 6/6 & 0/6 & 2.298 & 1408 & 1408 & 1 & 0.00055773 & 4.444e-01 \\
double well, V0=0.5 & i-PI & 6/6 & 0/6 & 2.299 & 1216 & 1216 & 1 & 0.0439737 & 4.444e-01 \\
double well, V0=0.25 & i-PI & 6/6 & 0/6 & 2.297 & 1120 & 1120 & 1 & 0.328337 & 4.444e-01 \\
H + CH4, CBE & Polyrate 2023 & 6/6 & 0/6 & 0.1096 & 2591 & 2591 & 62 & 21.428 & 1.206e+00 \\
malonaldehyde, 100 K & spectral & 6/6 & 6/6 & 1449 & 2302 & 1532 & 757 & 726.299 & -2.228e-08 \\

%% file: tables/borane-continuation.tex
0.05 & 316.616 & -10.07845 & 790 & 720 & 1747 & -- & -- & 1565 \\
0.10 & 310.942 & -10.50539 & 1160 & 720 & 2118 & 41 & 119 & 1958 \\
0.15 & 305.316 & -10.92967 & 1200 & 720 & 2185 & 67 & 119 & 1999 \\
0.20 & 299.721 & -11.35155 & 1240 & 720 & 2268 & 91 & 119 & 2058 \\
0.25 & 294.155 & -11.77107 & 1240 & 720 & 2194 & 36 & 119 & 2039 \\
0.30 & 288.616 & -12.18804 & 1260 & 720 & 2247 & 64 & 119 & 2064 \\
0.35 & 283.077 & -12.60439 & 1230 & 720 & 2231 & 64 & 119 & 2048 \\
0.40 & 277.549 & -13.01911 & 1250 & 720 & 2270 & 93 & 119 & 2058 \\
0.45 & 272.014 & -13.43331 & 1260 & 720 & 2238 & 37 & 119 & 2082 \\
0.50 & 266.469 & -13.84692 & 1300 & 720 & 2253 & 36 & 119 & 2098 \\
0.55 & 260.910 & -14.25998 & 1240 & 720 & 2270 & 91 & 119 & 2060 \\
0.60 & 255.334 & -14.67222 & 1240 & 720 & 2265 & 89 & 119 & 2057 \\
0.65 & 249.725 & -15.08438 & 1260 & 720 & 2216 & 36 & 119 & 2061 \\
0.70 & 244.081 & -15.49610 & 1210 & 720 & 2227 & 90 & 119 & 2018 \\
0.75 & 238.399 & -15.90682 & 1210 & 720 & 2204 & 61 & 119 & 2024 \\
0.80 & 232.665 & -16.31684 & 1200 & 720 & 2159 & 38 & 119 & 2002 \\
0.85 & 226.867 & -16.72592 & 1210 & 720 & 2152 & 36 & 119 & 1997 \\
0.90 & 220.985 & -17.13435 & 1150 & 720 & 2186 & 91 & 119 & 1976 \\
0.95 & 215.009 & -17.54146 & 1180 & 720 & 2173 & 68 & 119 & 1986 \\
1.00 & 208.918 & -17.94698 & 1180 & 720 & 2152 & 38 & 119 & 1995 \\

%% file: tables/si-hpc-scaling.tex
1 & 1 & 1 & \texttt{serial} & 0.0228 & \(1.00\times\) & \(0.0\) & 2 & 0.0204 & \(100.0\%\) \\
2 & 2 & 4 & \texttt{mpi+omp+rayon(2,2)} & 0.0161 & \(1.41\times\) & \(0.0\) & 8 & 0.0201 & \(101.8\%\) \\
4 & 4 & 16 & \texttt{mpi+omp+rayon(4,4)} & 0.0138 & \(1.65\times\) & \(0.0\) & 32 & 0.0204 & \(100.2\%\) \\
8 & 8 & 64 & \texttt{mpi+omp+rayon(8,8)} & 0.0153 & \(1.49\times\) & \(0.0\) & 128 & 0.0303 & \(67.5\%\) \\
12 & 16 & 192 & \texttt{mpi+omp+rayon(12,16)} & 0.0182 & \(1.25\times\) & \(0.0\) & 384 & 0.0484 & \(42.3\%\) \\

%% file: tables/si-hpc-real-systems.tex
\(\mathrm{H+CH_4}\) (CBE) & 18 & 36 & 648 & 1 & 0.1489 & \(1.00\times\) & 27.6046 & \(1.00\times\) & \(0.0\) \\
\(\mathrm{H+CH_4}\) (CBE) & 18 & 36 & 648 & 2 & 0.0907 & \(1.64\times\) & 13.8458 & \(1.99\times\) & \(0.0\) \\
\(\mathrm{H+CH_4}\) (CBE) & 18 & 36 & 648 & 4 & 0.0746 & \(2.00\times\) & 6.9274 & \(3.98\times\) & \(0.0\) \\
\(\mathrm{H+CH_4}\) (CBE) & 18 & 36 & 648 & 8 & 0.0531 & \(2.80\times\) & 3.4742 & \(7.95\times\) & \(0.0\) \\
\(\mathrm{H+CH_4}\) (CBE) & 18 & 36 & 648 & 16 & 0.0479 & \(3.11\times\) & 1.7465 & \(15.81\times\) & \(0.0\) \\
\(\mathrm{H+CH_4}\) (CBE) & 18 & 36 & 648 & 32 & 0.0455 & \(3.28\times\) & 1.0325 & \(26.74\times\) & \(0.0\) \\
\(\mathrm{H+CH_4}\) (CBE) & 18 & 36 & 648 & 64 & 0.0549 & \(2.71\times\) & 0.7581 & \(36.41\times\) & \(0.0\) \\
\(\mathrm{H+CH_4}\) (CBE) & 18 & 36 & 648 & 96 & 0.0590 & \(2.52\times\) & 0.6885 & \(40.10\times\) & \(0.0\) \\
\(\mathrm{H+CH_4}\) (CBE) & 18 & 36 & 648 & 192 & 0.0701 & \(2.12\times\) & 0.5671 & \(48.68\times\) & \(0.0\) \\
\midrule
Malonaldehyde & 27 & 32 & 864 & 1 & 0.3039 & \(1.00\times\) & 57.2149 & \(1.00\times\) & \(0.0\) \\
Malonaldehyde & 27 & 32 & 864 & 2 & 0.1841 & \(1.65\times\) & 28.6612 & \(2.00\times\) & \(0.0\) \\
Malonaldehyde & 27 & 32 & 864 & 4 & 0.1501 & \(2.02\times\) & 14.3764 & \(3.98\times\) & \(0.0\) \\
Malonaldehyde & 27 & 32 & 864 & 8 & 0.1074 & \(2.83\times\) & 7.2021 & \(7.94\times\) & \(0.0\) \\
Malonaldehyde & 27 & 32 & 864 & 16 & 0.0954 & \(3.19\times\) & 3.6142 & \(15.83\times\) & \(0.0\) \\
Malonaldehyde & 27 & 32 & 864 & 32 & 0.0892 & \(3.41\times\) & 1.8385 & \(31.12\times\) & \(0.0\) \\
Malonaldehyde & 27 & 32 & 864 & 64 & 0.1158 & \(2.62\times\) & 1.3757 & \(41.59\times\) & \(0.0\) \\
Malonaldehyde & 27 & 32 & 864 & 96 & 0.1147 & \(2.65\times\) & 1.0276 & \(55.68\times\) & \(0.0\) \\
Malonaldehyde & 27 & 32 & 864 & 192 & 0.1484 & \(2.05\times\) & 0.6582 & \(86.92\times\) & \(0.0\) \\
\midrule
\(\mathrm{H/Ta(110)}\) & 51 & 36 & 1836 & 1 & 2.1422 & \(1.00\times\) & 290.7054 & \(1.00\times\) & \(0.0\) \\
\(\mathrm{H/Ta(110)}\) & 51 & 36 & 1836 & 2 & 1.3118 & \(1.63\times\) & 145.6371 & \(2.00\times\) & \(0.0\) \\
\(\mathrm{H/Ta(110)}\) & 51 & 36 & 1836 & 4 & 1.0021 & \(2.14\times\) & 72.8563 & \(3.99\times\) & \(0.0\) \\
\(\mathrm{H/Ta(110)}\) & 51 & 36 & 1836 & 8 & 0.7272 & \(2.95\times\) & 36.4308 & \(7.98\times\) & \(0.0\) \\
\(\mathrm{H/Ta(110)}\) & 51 & 36 & 1836 & 16 & 0.6429 & \(3.33\times\) & 18.2343 & \(15.94\times\) & \(0.0\) \\
\(\mathrm{H/Ta(110)}\) & 51 & 36 & 1836 & 32 & 0.5789 & \(3.70\times\) & 9.2330 & \(31.49\times\) & \(0.0\) \\
\(\mathrm{H/Ta(110)}\) & 51 & 36 & 1836 & 64 & 0.6761 & \(3.17\times\) & 4.8259 & \(60.24\times\) & \(0.0\) \\
\(\mathrm{H/Ta(110)}\) & 51 & 36 & 1836 & 96 & 0.6461 & \(3.32\times\) & 3.3336 & \(87.21\times\) & \(0.0\) \\
\(\mathrm{H/Ta(110)}\) & 51 & 36 & 1836 & 192 & 0.7993 & \(2.68\times\) & 2.7184 & \(106.94\times\) & \(0.0\) \\

%% file: tables/si-hpc-real-systems-ldlt.tex
\(\mathrm{H+CH_4}\) (CBE) & 18 & 36 & 648 & 1 & 0.0724 & \(1.00\times\) & 22.7491 & \(1.00\times\) & \(0.0\) \\
\(\mathrm{H+CH_4}\) (CBE) & 18 & 36 & 648 & 2 & 0.0411 & \(1.76\times\) & 11.3965 & \(2.00\times\) & \(0.0\) \\
\(\mathrm{H+CH_4}\) (CBE) & 18 & 36 & 648 & 4 & 0.0294 & \(2.46\times\) & 5.6964 & \(3.99\times\) & \(0.0\) \\
\(\mathrm{H+CH_4}\) (CBE) & 18 & 36 & 648 & 8 & 0.0254 & \(2.85\times\) & 2.8529 & \(7.97\times\) & \(0.0\) \\
\(\mathrm{H+CH_4}\) (CBE) & 18 & 36 & 648 & 16 & 0.0248 & \(2.92\times\) & 1.4271 & \(15.94\times\) & \(0.0\) \\
\(\mathrm{H+CH_4}\) (CBE) & 18 & 36 & 648 & 32 & 0.0241 & \(3.01\times\) & 0.7635 & \(29.79\times\) & \(0.0\) \\
\(\mathrm{H+CH_4}\) (CBE) & 18 & 36 & 648 & 64 & 0.0386 & \(1.87\times\) & 0.5972 & \(38.10\times\) & \(0.0\) \\
\(\mathrm{H+CH_4}\) (CBE) & 18 & 36 & 648 & 96 & 0.0293 & \(2.47\times\) & 0.5147 & \(44.20\times\) & \(0.0\) \\
\(\mathrm{H+CH_4}\) (CBE) & 18 & 36 & 648 & 192 & 0.0260 & \(2.79\times\) & 0.2887 & \(78.79\times\) & \(0.0\) \\
\midrule
Malonaldehyde & 27 & 32 & 864 & 1 & 0.1670 & \(1.00\times\) & 49.8647 & \(1.00\times\) & \(0.0\) \\
Malonaldehyde & 27 & 32 & 864 & 2 & 0.0949 & \(1.76\times\) & 25.0228 & \(1.99\times\) & \(0.0\) \\
Malonaldehyde & 27 & 32 & 864 & 4 & 0.0670 & \(2.49\times\) & 12.5089 & \(3.99\times\) & \(0.0\) \\
Malonaldehyde & 27 & 32 & 864 & 8 & 0.0471 & \(3.54\times\) & 6.2603 & \(7.97\times\) & \(0.0\) \\
Malonaldehyde & 27 & 32 & 864 & 16 & 0.0472 & \(3.54\times\) & 3.1297 & \(15.93\times\) & \(0.0\) \\
Malonaldehyde & 27 & 32 & 864 & 32 & 0.0452 & \(3.69\times\) & 1.8124 & \(27.51\times\) & \(0.0\) \\
Malonaldehyde & 27 & 32 & 864 & 64 & 0.0723 & \(2.31\times\) & 0.8368 & \(59.59\times\) & \(0.0\) \\
Malonaldehyde & 27 & 32 & 864 & 96 & 0.0361 & \(4.63\times\) & 0.5627 & \(88.61\times\) & \(0.0\) \\
Malonaldehyde & 27 & 32 & 864 & 192 & 0.0731 & \(2.28\times\) & 0.4388 & \(113.63\times\) & \(0.0\) \\
\midrule
\(\mathrm{H/Ta(110)}\) & 51 & 36 & 1836 & 1 & 1.3737 & \(1.00\times\) & 271.5245 & \(1.00\times\) & \(0.0\) \\
\(\mathrm{H/Ta(110)}\) & 51 & 36 & 1836 & 2 & 0.7614 & \(1.80\times\) & 135.9504 & \(2.00\times\) & \(0.0\) \\
\(\mathrm{H/Ta(110)}\) & 51 & 36 & 1836 & 4 & 0.4842 & \(2.84\times\) & 68.0434 & \(3.99\times\) & \(0.0\) \\
\(\mathrm{H/Ta(110)}\) & 51 & 36 & 1836 & 8 & 0.3239 & \(4.24\times\) & 34.0738 & \(7.97\times\) & \(0.0\) \\
\(\mathrm{H/Ta(110)}\) & 51 & 36 & 1836 & 16 & 0.2658 & \(5.17\times\) & 17.0390 & \(15.94\times\) & \(0.0\) \\
\(\mathrm{H/Ta(110)}\) & 51 & 36 & 1836 & 32 & 0.2354 & \(5.83\times\) & 8.5494 & \(31.76\times\) & \(0.0\) \\
\(\mathrm{H/Ta(110)}\) & 51 & 36 & 1836 & 64 & 0.3463 & \(3.97\times\) & 4.5026 & \(60.30\times\) & \(0.0\) \\
\(\mathrm{H/Ta(110)}\) & 51 & 36 & 1836 & 96 & 0.1667 & \(8.24\times\) & 3.0301 & \(89.61\times\) & \(0.0\) \\
\(\mathrm{H/Ta(110)}\) & 51 & 36 & 1836 & 192 & 0.1660 & \(8.28\times\) & 2.1380 & \(127.00\times\) & \(0.0\) \\

%% file: tables/si-hpc-multinode.tex
\(\mathrm{H+CH_4}\) (CBE) & 648 & 1 & 16 & 192 & 384 & 1.0689 & \(1.00\times\) & \(100.0\%\) & \(0.0\) \\
\(\mathrm{H+CH_4}\) (CBE) & 648 & 2 & 32 & 384 & 384 & 0.6505 & \(1.64\times\) & \(82.2\%\) & \(0.0\) \\
\(\mathrm{H+CH_4}\) (CBE) & 648 & 4 & 64 & 768 & 384 & 0.2913 & \(3.67\times\) & \(91.8\%\) & \(0.0\) \\
\midrule
Malonaldehyde & 864 & 1 & 16 & 192 & 384 & 1.8815 & \(1.00\times\) & \(100.0\%\) & \(0.0\) \\
Malonaldehyde & 864 & 2 & 32 & 384 & 384 & 1.0928 & \(1.72\times\) & \(86.1\%\) & \(0.0\) \\
Malonaldehyde & 864 & 4 & 64 & 768 & 384 & 0.4609 & \(4.08\times\) & \(102.0\%\) & \(0.0\) \\
\midrule
\(\mathrm{H/Ta(110)}\) & 1836 & 1 & 16 & 192 & 384 & 6.2657 & \(1.00\times\) & \(100.0\%\) & \(0.0\) \\
\(\mathrm{H/Ta(110)}\) & 1836 & 2 & 32 & 384 & 384 & 3.2717 & \(1.92\times\) & \(95.8\%\) & \(0.0\) \\
\(\mathrm{H/Ta(110)}\) & 1836 & 4 & 64 & 768 & 384 & 1.9217 & \(3.26\times\) & \(81.5\%\) & \(0.0\) \\
\midrule
Ice-\(I_h\) (64-atom) & 2304 & 1 & 16 & 192 & 384 & 94.4349 & \(1.00\times\) & \(100.0\%\) & \(0.0\) \\
Ice-\(I_h\) (64-atom) & 2304 & 2 & 32 & 384 & 384 & 52.2244 & \(1.81\times\) & \(90.4\%\) & \(0.0\) \\
Ice-\(I_h\) (64-atom) & 2304 & 4 & 64 & 768 & 384 & 36.1603 & \(2.61\times\) & \(65.3\%\) & \(0.0\) \\

%% file: tables/si-hpc-gpu.tex
Snellius H100 & \(\mathrm{H+CH_4}\) (CBE) & 648 & 0.1318 & 0.0371 & 0.0175 & \(7.55\times\) & \(4.2\times\) & \(1.80\times\) & \(0.0\) \\
Snellius H100 & Malonaldehyde & 864 & 0.2708 & 0.0725 & 0.0302 & \(8.95\times\) & \(6.2\times\) & \(1.27\times\) & \num{9.1e-13} \\
Snellius H100 & \(\mathrm{H/Ta(110)}\) & 2448 & 3.9038 & 1.1059 & 0.2914 & \(13.40\times\) & \(19.2\times\) & \(2.29\times\) & \(0.0\) \\
Snellius H100 & Ice-\(I_h\) (64-atom) & 3072 & 18.3300 & 3.4131 & 1.7126 & \(10.70\times\) & \(22.7\times\) & \(1.39\times\) & \num{3.6e-12} \\
\midrule
Snellius A100 & \(\mathrm{H+CH_4}\) (CBE) & 648 & 0.1925 & 0.0524 & 0.0302 & \(6.38\times\) & \(3.6\times\) & \(1.46\times\) & \num{4.5e-13} \\
Snellius A100 & Malonaldehyde & 864 & 0.3880 & 0.1059 & 0.0465 & \(8.34\times\) & \(5.4\times\) & \(1.33\times\) & \num{9.1e-13} \\
Snellius A100 & \(\mathrm{H/Ta(110)}\) & 2448 & 5.9320 & 1.6603 & 0.4700 & \(12.62\times\) & \(17.2\times\) & \(1.88\times\) & \(0.0\) \\
Snellius A100 & Ice-\(I_h\) (64-atom) & 3072 & 27.4795 & 5.0118 & 2.5662 & \(10.71\times\) & \(20.7\times\) & \(1.30\times\) & \num{3.6e-12} \\

%% file: tables/si-gpridge-gpu.tex
Snellius H100 (CUDA 13.3) & 512 & 0.1072 & 0.0062 & 0.0047 & \(17.3\times\) & 0.0051 & 0.0080 & \(0.6\times\) & \num{1.3e-15} & 11.5 \\
Snellius H100 (CUDA 13.3) & 1024 & 0.8284 & 0.0120 & 0.0107 & \(69.0\times\) & 0.0418 & 0.0023 & \(18.2\times\) & \num{1.3e-15} & 41.3 \\
Snellius H100 (CUDA 13.3) & 2048 & 6.4051 & 0.0346 & 0.0270 & \(185.1\times\) & 0.2710 & 0.0114 & \(23.8\times\) & \num{1.3e-15} & 162.3 \\
Snellius H100 (CUDA 13.3) & 3072 & -- & 0.0835 & 0.0650 & -- & 0.8005 & 0.0255 & \(31.4\times\) & \num{2.7e-15} & 363.3 \\
Snellius H100 (CUDA 13.3) & 4096 & -- & 0.1655 & 0.1325 & -- & 2.0019 & 0.0445 & \(45.0\times\) & \num{2.7e-15} & 644.3 \\
\midrule
Snellius A100 (CUDA 13.3) & 512 & 0.1443 & 0.0078 & 0.0060 & \(18.5\times\) & 0.0098 & 0.0196 & \(0.5\times\) & \num{1.3e-15} & 11.5 \\
Snellius A100 (CUDA 13.3) & 1024 & 1.1476 & 0.0179 & 0.0137 & \(64.1\times\) & 0.1589 & 0.0041 & \(38.8\times\) & \num{1.3e-15} & 41.3 \\
Snellius A100 (CUDA 13.3) & 2048 & 9.1097 & 0.0559 & 0.0396 & \(163.0\times\) & 0.6992 & 0.0186 & \(37.6\times\) & \num{1.3e-15} & 162.3 \\
Snellius A100 (CUDA 13.3) & 3072 & -- & 0.1447 & 0.1077 & -- & 1.7041 & 0.0418 & \(40.8\times\) & \num{2.2e-15} & 363.3 \\
Snellius A100 (CUDA 13.3) & 4096 & -- & 0.2900 & 0.2226 & -- & 3.4385 & 0.0735 & \(46.8\times\) & \num{2.2e-15} & 644.3 \\
\midrule
Elja A100 (CUDA 12.4) & 512 & 0.1237 & 0.0113 & 0.0087 & \(10.9\times\) & 0.0073 & 0.0347 & \(0.2\times\) & \num{8.9e-16} & 8.0 \\
Elja A100 (CUDA 12.4) & 1024 & 0.9632 & 0.0254 & 0.0200 & \(37.9\times\) & 0.1162 & 0.0038 & \(30.6\times\) & \num{1.3e-15} & 32.1 \\
Elja A100 (CUDA 12.4) & 2048 & 7.2328 & 0.0918 & 0.0639 & \(78.8\times\) & 0.5160 & 0.0159 & \(32.5\times\) & \num{1.3e-15} & 128.2 \\
Elja A100 (CUDA 12.4) & 3072 & -- & 0.1477 & 0.1092 & -- & 1.2626 & 0.0363 & \(34.8\times\) & \num{2.2e-15} & 288.2 \\
Elja A100 (CUDA 12.4) & 4096 & -- & 0.2899 & 0.2195 & -- & 2.5540 & 0.0646 & \(39.5\times\) & \num{2.2e-15} & 512.3 \\

%% file: tables/si-competitors-snellius.tex
\(\mathrm{H+CH_4}\), 300 K & spectral & \texttt{rust-cbe} & -- & 6/6 & 0.3290 & 8,153 & 2.273406 & \num{-1.26e-08} \\
\(\mathrm{H+CH_4}\), 300 K & dl-find & \texttt{libdlfind-32b} & 32 & ok & 0.5384 & 320 & 2.532437 & \num{+2.96e-01} \\
\(\mathrm{H+CH_4}\), 300 K & dl-find & \texttt{libdlfind-64b} & 64 & ok & 3.2870 & 608 & 2.336890 & \num{+6.55e-02} \\
\(\mathrm{H+CH_4}\), 300 K & li-instanton & \texttt{rginstanton/si-lineb-2018} & 10 & ok & 0.2523 & 9,439 & 2.321853 & \num{+4.96e-02} \\
\(\mathrm{H+CH_4}\), 300 K & i-pi & \texttt{i-PI-3.3.1-example} & -- & 6/6 & 5.5215 & 1,780 & 2.440546 & \num{+1.82e-01} \\
\(\mathrm{H+CH_4}\), 300 K & i-pi & \texttt{i-PI-3.3.1-ladder} & -- & 6/6 & 131.7257 & 23,584 & 2.273429 & \num{+2.31e-05} \\
\(\mathrm{H+CH_4}\), 300 K & spectral & \texttt{cosine-galerkin-py} & 16 & 6/6 & 0.3555 & 8,701 & 2.273406 & \num{-1.18e-08} \\
\midrule
\(\mathrm{H+CH_4}\), 150 K & spectral & \texttt{rust-cbe} & -- & 6/6 & 2.4106 & 42,563 & 11.450226 & \num{+6.85e-09} \\
\(\mathrm{H+CH_4}\), 150 K & dl-find & \texttt{libdlfind-32b} & 32 & ok & 2.4110 & 1,552 & 14.082015 & \num{+1.29e+01} \\
\(\mathrm{H+CH_4}\), 150 K & dl-find & \texttt{libdlfind-64b} & 64 & ok & 16.3209 & 3,200 & 12.152079 & \num{+1.02e+00} \\
\(\mathrm{H+CH_4}\), 150 K & li-instanton & \texttt{rginstanton/si-lineb-2018} & 10 & ok & 0.4176 & 40,459 & 11.836588 & \num{+4.72e-01} \\
\(\mathrm{H+CH_4}\), 150 K & i-pi & \texttt{i-PI-3.3.1-example} & -- & 0/6 & 4.9986 & -- & -- & -- \\
\(\mathrm{H+CH_4}\), 150 K & i-pi & \texttt{i-PI-3.3.1-ladder} & -- & 6/6 & 120.7341 & 23,008 & 11.450371 & \num{+1.44e-04} \\
\(\mathrm{H+CH_4}\), 150 K & spectral & \texttt{cosine-galerkin-py} & 64 & 6/6 & 5.6401 & 55,994 & 11.450226 & \num{-3.12e-09} \\
\midrule
Eckart, \(\beta/\beta_c = 2\) & dl-find & \texttt{libdlfind-32b} & 32 & ok & 0.0570 & 144 & 8.184218 & \num{+2.31e-02} \\
Eckart, \(\beta/\beta_c = 2\) & spectral & \texttt{cosine-galerkin} & 32 & 6/6 & 0.0290 & 2,098 & 8.161392 & \num{-4.60e-09} \\
Eckart, \(\beta/\beta_c = 2\) & i-pi & \texttt{i-PI-3.3.1-32b} & -- & 6/6 & 6.6808 & 1,602 & 8.087617 & \num{-7.11e-02} \\
\midrule
Eckart, \(\beta/\beta_c = 4\) & dl-find & \texttt{libdlfind-32b} & 32 & ok & 0.0306 & 240 & 28.204716 & \num{-4.57e-01} \\
Eckart, \(\beta/\beta_c = 4\) & spectral & \texttt{cosine-galerkin} & 64 & 6/6 & 0.1905 & 4,105 & 28.814818 & \num{+7.17e-11} \\
Eckart, \(\beta/\beta_c = 4\) & i-pi & \texttt{i-PI-3.3.1-32b} & -- & 6/6 & 7.2110 & 2,082 & 28.365541 & \num{-3.62e-01} \\
\midrule
Eckart, \(\beta/\beta_c = 8\) & dl-find & \texttt{libdlfind-32b} & 32 & ok & 0.0418 & 400 & 72.024989 & \num{-9.47e-01} \\
Eckart, \(\beta/\beta_c = 8\) & spectral & \texttt{cosine-galerkin} & 128 & 6/6 & 0.8523 & 8,127 & 74.968245 & \num{+3.95e-09} \\
Eckart, \(\beta/\beta_c = 8\) & i-pi & \texttt{i-PI-3.3.1-32b} & -- & 6/6 & 8.0846 & 2,914 & 73.027925 & \num{-8.56e-01} \\
\midrule
double well, \(V_0 = 2.0\) & spectral & \texttt{cosine-galerkin} & -- & 6/6 & 0.1922 & -- & -16.940816 & \num{-5.25e-08} \\
double well, \(V_0 = 2.0\) & i-pi & \texttt{i-PI-3.3.1-32b} & -- & 6/6 & 7.3634 & 1,666 & -16.568064 & \num{+4.52e-01} \\
\midrule
double well, \(V_0 = 1.0\) & spectral & \texttt{cosine-galerkin} & -- & 6/6 & 0.1917 & -- & -7.859299 & \num{-5.25e-08} \\
double well, \(V_0 = 1.0\) & i-pi & \texttt{i-PI-3.3.1-32b} & -- & 6/6 & 6.7730 & 1,410 & -7.486547 & \num{+4.52e-01} \\
\midrule
double well, \(V_0 = 0.5\) & spectral & \texttt{cosine-galerkin} & -- & 6/6 & 0.1913 & -- & -3.491827 & \num{-5.25e-08} \\
double well, \(V_0 = 0.5\) & i-pi & \texttt{i-PI-3.3.1-32b} & -- & 6/6 & 6.8489 & 1,218 & -3.119075 & \num{+4.52e-01} \\
\midrule
double well, \(V_0 = 0.25\) & spectral & \texttt{cosine-galerkin} & -- & 6/6 & 0.1911 & -- & -1.481378 & \num{-5.25e-08} \\
double well, \(V_0 = 0.25\) & i-pi & \texttt{i-PI-3.3.1-32b} & -- & 6/6 & 6.1819 & 1,122 & -1.108626 & \num{+4.52e-01} \\
\midrule
Coupled well, 150 K & spectral & \texttt{rust-coupled-cold} & -- & 6/6 & 0.0222 & 18,648 & 1114.399449 & \num{+2.36e-03} \\
Coupled well, 150 K & li-instanton & \texttt{rginstanton/si-lineb-2018} & 10 & failed & 0.2329 & 200,000 & -- & -- \\
\midrule
Coupled well, 100 K & spectral & \texttt{rust-coupled-cold} & -- & 6/6 & 0.1123 & 48,971 & 2150.625429 & \num{+3.59e-03} \\

%% file: tables/si-goswami-factor.tex
Eckart (\(\alpha=6\)) & \(0.80\) & \(1.0494\) & refused & \(-23.02\%\) & \(-0.37\%\) & \(+0.11\%\) & \texttt{slice-bridge} \\
Eckart (\(\alpha=6\)) & \(1.00\) & \(1.5430\) & refused & \(-26.25\%\) & \(-0.37\%\) & \(-0.37\%\) & \texttt{split-laplace} \\
Eckart (\(\alpha=6\)) & \(1.20\) & \(2.1219\) & \(+15.99\%\) & \(-28.63\%\) & \(-0.30\%\) & \(-0.30\%\) & \texttt{split-laplace} \\
Eckart (\(\alpha=6\)) & \(2.00\) & \(5.1591\) & \(-29.12\%\) & \(-32.13\%\) & \(+0.91\%\) & \(+0.91\%\) & \texttt{split-laplace} \\
Eckart (\(\alpha=6\)) & \(3.00\) & \(9.9771\) & \(-30.58\%\) & \(-30.68\%\) & \(+4.36\%\) & \(+4.36\%\) & \texttt{split-laplace} \\
Eckart (\(\alpha=6\)) & \(6.00\) & \(26.5125\) & \(-21.88\%\) & \(-20.63\%\) & \(+19.73\%\) & \(+19.73\%\) & \texttt{split-laplace} \\
\midrule
Eckart (\(\alpha=12\)) & \(0.80\) & \(1.1442\) & refused & \(-13.36\%\) & \(-0.06\%\) & \(-0.06\%\) & \texttt{split-laplace} \\
Eckart (\(\alpha=12\)) & \(1.00\) & \(1.8174\) & refused & \(-15.52\%\) & \(-0.07\%\) & \(-0.07\%\) & \texttt{split-laplace} \\
Eckart (\(\alpha=12\)) & \(1.20\) & \(2.7002\) & \(+12.37\%\) & \(-17.04\%\) & \(-0.08\%\) & \(-0.08\%\) & \texttt{split-laplace} \\
Eckart (\(\alpha=12\)) & \(2.00\) & \(8.3648\) & \(-18.40\%\) & \(-18.58\%\) & \(-0.03\%\) & \(-0.03\%\) & \texttt{split-laplace} \\
Eckart (\(\alpha=12\)) & \(3.00\) & \(18.1605\) & \(-18.27\%\) & \(-18.28\%\) & \(+0.38\%\) & \(+0.38\%\) & \texttt{split-laplace} \\
Eckart (\(\alpha=12\)) & \(6.00\) & \(51.7720\) & \(-14.78\%\) & \(-14.95\%\) & \(+4.46\%\) & \(+4.46\%\) & \texttt{split-laplace} \\
\midrule
Asym.\ Eckart (\(\Delta V=-0.5,\;\alpha=12\)) & \(0.80\) & \(1.1584\) & refused & \(-10.71\%\) & \(-0.03\%\) & \(-0.03\%\) & \texttt{split-laplace} \\
Asym.\ Eckart (\(\Delta V=-0.5,\;\alpha=12\)) & \(1.00\) & \(1.8756\) & refused & \(-12.49\%\) & \(-0.03\%\) & \(-0.03\%\) & \texttt{split-laplace} \\
Asym.\ Eckart (\(\Delta V=-0.5,\;\alpha=12\)) & \(1.20\) & \(2.8404\) & \(+13.71\%\) & \(-13.71\%\) & \(-0.04\%\) & \(-0.04\%\) & \texttt{split-laplace} \\
Asym.\ Eckart (\(\Delta V=-0.5,\;\alpha=12\)) & \(2.00\) & \(9.1215\) & \(-13.44\%\) & \(-14.74\%\) & \(+0.03\%\) & \(+0.03\%\) & \texttt{split-laplace} \\
Asym.\ Eckart (\(\Delta V=-0.5,\;\alpha=12\)) & \(3.00\) & \(19.5893\) & \(-13.97\%\) & \(-14.53\%\) & \(+0.29\%\) & \(+0.29\%\) & \texttt{split-laplace} \\
\midrule
Asym.\ Eckart (\(\Delta V=-1.0,\;\alpha=12\)) & \(0.80\) & \(1.1468\) & refused & \(-8.40\%\) & \(-0.01\%\) & \(-0.01\%\) & \texttt{split-laplace} \\
Asym.\ Eckart (\(\Delta V=-1.0,\;\alpha=12\)) & \(1.00\) & \(1.8731\) & refused & \(-9.82\%\) & \(-0.02\%\) & \(-0.02\%\) & \texttt{split-laplace} \\
Asym.\ Eckart (\(\Delta V=-1.0,\;\alpha=12\)) & \(1.20\) & \(2.8556\) & \(+16.84\%\) & \(-10.78\%\) & \(-0.02\%\) & \(-0.02\%\) & \texttt{split-laplace} \\
Asym.\ Eckart (\(\Delta V=-1.0,\;\alpha=12\)) & \(2.00\) & \(9.2181\) & \(-11.02\%\) & \(-11.60\%\) & \(+0.00\%\) & \(+0.00\%\) & \texttt{split-laplace} \\
Asym.\ Eckart (\(\Delta V=-1.0,\;\alpha=12\)) & \(3.00\) & \(19.7057\) & \(-11.38\%\) & \(-11.57\%\) & \(+0.04\%\) & \(+0.04\%\) & \texttt{split-laplace} \\
\midrule
Gaussian (\(\alpha=6\)) & \(0.80\) & \(1.1171\) & refused & \(-23.30\%\) & \(-1.27\%\) & \(-3.57\%\) & \texttt{split-laplace} \\
Gaussian (\(\alpha=6\)) & \(1.00\) & \(1.6727\) & refused & \(-27.93\%\) & \(-1.06\%\) & \(-4.87\%\) & \texttt{split-laplace} \\
Gaussian (\(\alpha=6\)) & \(1.20\) & \(2.3291\) & \(+8.85\%\) & \(-31.76\%\) & \(-0.08\%\) & \(-5.97\%\) & \texttt{split-laplace} \\
Gaussian (\(\alpha=6\)) & \(1.50\) & \(3.4784\) & \(-23.76\%\) & \(-35.85\%\) & \(+3.31\%\) & \(-6.77\%\) & \texttt{split-laplace} \\
Gaussian (\(\alpha=6\)) & \(2.00\) & \(5.7207\) & \(-35.97\%\) & \(-38.88\%\) & \(+14.23\%\) & \(-5.34\%\) & \texttt{split-laplace} \\
Gaussian (\(\alpha=6\)) & \(3.00\) & \(10.8560\) & \(-37.61\%\) & \(-37.28\%\) & \(+50.00\%\) & \(+4.57\%\) & \texttt{split-laplace} \\
\midrule
Gaussian (\(\alpha=12\)) & \(0.80\) & \(1.1863\) & refused & \(-11.76\%\) & \(-0.11\%\) & \(-0.39\%\) & \texttt{split-laplace} \\
Gaussian (\(\alpha=12\)) & \(1.00\) & \(1.9320\) & refused & \(-14.56\%\) & \(-0.21\%\) & \(-0.75\%\) & \texttt{split-laplace} \\
Gaussian (\(\alpha=12\)) & \(1.20\) & \(2.9421\) & \(+7.86\%\) & \(-17.34\%\) & \(-0.36\%\) & \(-1.36\%\) & \texttt{split-laplace} \\
Gaussian (\(\alpha=12\)) & \(1.50\) & \(4.9867\) & \(-17.83\%\) & \(-21.27\%\) & \(-0.50\%\) & \(-2.63\%\) & \texttt{split-laplace} \\
Gaussian (\(\alpha=12\)) & \(2.00\) & \(9.4586\) & \(-24.94\%\) & \(-26.02\%\) & \(+0.96\%\) & \(-3.98\%\) & \texttt{split-laplace} \\
Gaussian (\(\alpha=12\)) & \(3.00\) & \(20.0611\) & \(-27.40\%\) & \(-28.44\%\) & \(+11.72\%\) & \(-0.58\%\) & \texttt{split-laplace} \\
\midrule
Broad-sech (\(\alpha=12\)) & \(0.80\) & \(1.1432\) & refused & \(-13.40\%\) & \(-0.08\%\) & \(-0.09\%\) & \texttt{split-laplace} \\
Broad-sech (\(\alpha=12\)) & \(1.00\) & \(1.8140\) & refused & \(-15.51\%\) & \(-0.06\%\) & \(-0.08\%\) & \texttt{split-laplace} \\
Broad-sech (\(\alpha=12\)) & \(1.20\) & \(2.6932\) & \(+12.40\%\) & \(-16.96\%\) & \(-0.06\%\) & \(-0.07\%\) & \texttt{split-laplace} \\
Broad-sech (\(\alpha=12\)) & \(2.00\) & \(8.3440\) & \(-18.13\%\) & \(-18.61\%\) & \(-0.36\%\) & \(-0.38\%\) & \texttt{split-laplace} \\
Broad-sech (\(\alpha=12\)) & \(3.00\) & \(18.1539\) & \(-18.50\%\) & \(-20.85\%\) & \(-2.52\%\) & \(-2.62\%\) & \texttt{split-laplace} \\
\midrule
Lorentz\(^{-2}\) (\(\alpha=12\)) & \(0.80\) & \(1.1262\) & refused & \(-14.23\%\) & \(-0.03\%\) & \(-0.03\%\) & \texttt{split-laplace} \\
Lorentz\(^{-2}\) (\(\alpha=12\)) & \(1.00\) & \(1.7690\) & refused & \(-16.28\%\) & \(-0.02\%\) & \(-0.02\%\) & \texttt{split-laplace} \\
Lorentz\(^{-2}\) (\(\alpha=12\)) & \(1.20\) & \(2.5994\) & \(+13.88\%\) & \(-17.55\%\) & \(-0.01\%\) & \(-0.01\%\) & \texttt{split-laplace} \\
Lorentz\(^{-2}\) (\(\alpha=12\)) & \(2.00\) & \(7.8496\) & \(-17.20\%\) & \(-17.16\%\) & \(+0.05\%\) & \(+0.05\%\) & \texttt{split-laplace} \\
Lorentz\(^{-2}\) (\(\alpha=12\)) & \(3.00\) & \(17.0732\) & \(-14.83\%\) & \(-14.96\%\) & \(-0.47\%\) & \(-0.47\%\) & \texttt{split-laplace} \\

%% file: tables/si-goswami-stan.tex
Eckart (\(\alpha=6\)) & \(0.6\) & \(0.64435\) & \(0.64640\) & \(0.65173\) & \(+0.53\%\) & \num{7.81e-03} & \(+0.05\) & \texttt{slice-bridge} \\
Eckart (\(\alpha=6\)) & \(1.0\) & \(1.54304\) & \(1.53934\) & \(1.53769\) & \(-0.16\%\) & \num{7.73e-03} & \(-1.03\) & \texttt{split-laplace} \\
Eckart (\(\alpha=6\)) & \(1.2\) & \(2.12187\) & \(2.11885\) & \(2.10891\) & \(-0.99\%\) & \num{8.19e-03} & \(-1.22\) & \texttt{split-laplace} \\
Eckart (\(\alpha=6\)) & \(2.0\) & \(5.15906\) & \(5.16809\) & \(5.17832\) & \(+1.03\%\) & \num{8.88e-03} & \(-1.12\) & \texttt{split-laplace} \\
Eckart (\(\alpha=6\)) & \(3.0\) & \(9.97709\) & \(10.01980\) & \(10.01124\) & \(-0.85\%\) & \num{1.05e-02} & \(-0.26\) & \texttt{split-laplace} \\
\midrule
Eckart (\(\alpha=12\)) & \(0.6\) & \(0.64956\) & \(0.64910\) & \(0.65446\) & \(+0.54\%\) & \num{7.19e-03} & \(+1.23\) & \texttt{split-laplace} \\
Eckart (\(\alpha=12\)) & \(1.0\) & \(1.81735\) & \(1.81664\) & \(1.83214\) & \(+1.56\%\) & \num{6.41e-03} & \(-0.92\) & \texttt{split-laplace} \\
Eckart (\(\alpha=12\)) & \(1.2\) & \(2.70020\) & \(2.69943\) & \(2.69485\) & \(-0.46\%\) & \num{7.30e-03} & \(-1.22\) & \texttt{split-laplace} \\
Eckart (\(\alpha=12\)) & \(2.0\) & \(8.36475\) & \(8.36442\) & \(8.36755\) & \(+0.31\%\) & \num{8.45e-03} & \(-1.09\) & \texttt{split-laplace} \\
Eckart (\(\alpha=12\)) & \(3.0\) & \(18.16046\) & \(18.16422\) & \(18.16774\) & \(+0.35\%\) & \num{9.88e-03} & \(-0.77\) & \texttt{split-laplace} \\

%% file: tables/si-goswami-kie.tex
Symmetric Eckart & \(0.40\) & \(23.873\) & div & \(-8.78\%\) & \(-8.09\%\) & \(+0.70\%\) & \(+0.70\%\) \\
Symmetric Eckart & \(0.60\) & \(6.535\) & div & \(-32.72\%\) & \(-9.75\%\) & \(-0.02\%\) & \(-0.02\%\) \\
Symmetric Eckart & \(0.70\) & \(4.259\) & div & \(-53.61\%\) & \(-10.20\%\) & \(-0.11\%\) & \(-0.11\%\) \\
Symmetric Eckart & \(0.80\) & \(3.134\) & div & refused & \(-10.28\%\) & \(-0.14\%\) & \(-0.14\%\) \\
Symmetric Eckart & \(0.90\) & \(2.515\) & div & refused & \(-10.12\%\) & \(-0.15\%\) & \(-0.15\%\) \\
Symmetric Eckart & \(1.00\) & \(2.139\) & div & refused & \(-9.81\%\) & \(-0.15\%\) & \(-0.15\%\) \\
Symmetric Eckart & \(1.15\) & \(1.803\) & \(+84.17\%\) & refused & \(-9.23\%\) & \(-0.15\%\) & \(-0.15\%\) \\
\midrule
Asymmetric Eckart (\(\Delta V=-0.5\)) & \(0.40\) & \(27.577\) & div & \(-7.16\%\) & \(-6.11\%\) & \(+0.77\%\) & \(+0.77\%\) \\
Asymmetric Eckart (\(\Delta V=-0.5\)) & \(0.60\) & \(7.673\) & div & \(-28.95\%\) & \(-7.54\%\) & \(+0.09\%\) & \(+0.09\%\) \\
Asymmetric Eckart (\(\Delta V=-0.5\)) & \(0.70\) & \(4.791\) & div & \(-52.94\%\) & \(-8.03\%\) & \(-0.00\%\) & \(-0.00\%\) \\
Asymmetric Eckart (\(\Delta V=-0.5\)) & \(0.80\) & \(3.399\) & div & refused & \(-8.20\%\) & \(-0.04\%\) & \(-0.04\%\) \\
Asymmetric Eckart (\(\Delta V=-0.5\)) & \(0.90\) & \(2.655\) & div & refused & \(-8.12\%\) & \(-0.06\%\) & \(-0.06\%\) \\
Asymmetric Eckart (\(\Delta V=-0.5\)) & \(1.00\) & \(2.218\) & div & refused & \(-7.90\%\) & \(-0.06\%\) & \(-0.06\%\) \\
Asymmetric Eckart (\(\Delta V=-0.5\)) & \(1.15\) & \(1.838\) & \(+80.65\%\) & refused & \(-7.44\%\) & \(-0.07\%\) & \(-0.07\%\) \\
\midrule
Non-Eckart Gaussian & \(0.40\) & \(29.736\) & div & \(-12.44\%\) & \(-12.54\%\) & \(+12.08\%\) & \(+1.03\%\) \\
Non-Eckart Gaussian & \(0.60\) & \(8.797\) & div & \(-35.56\%\) & \(-16.41\%\) & \(+1.07\%\) & \(-4.14\%\) \\
Non-Eckart Gaussian & \(0.70\) & \(5.395\) & div & \(-57.82\%\) & \(-15.60\%\) & \(-0.31\%\) & \(-3.92\%\) \\
Non-Eckart Gaussian & \(0.80\) & \(3.740\) & div & refused & \(-14.31\%\) & \(-0.75\%\) & \(-3.30\%\) \\
Non-Eckart Gaussian & \(0.90\) & \(2.863\) & div & refused & \(-12.99\%\) & \(-0.81\%\) & \(-2.67\%\) \\
Non-Eckart Gaussian & \(1.00\) & \(2.355\) & div & refused & \(-11.79\%\) & \(-0.75\%\) & \(-2.15\%\) \\
Non-Eckart Gaussian & \(1.15\) & \(1.919\) & \(+73.07\%\) & refused & \(-10.28\%\) & \(-0.60\%\) & \(-1.58\%\) \\

%% file: tables/si-goswami-cbe.tex
\(\mathrm{H+CH_4}\) (18-DOF) & \(200.0\) & \(1.7036\) & \(5.2441\) & div & \(+0.1300\) & \(5.3741\) & \num{1.91e-03} \\
\(\mathrm{H+CH_4}\) (18-DOF) & \(225.0\) & \(1.5143\) & \(3.7906\) & div & \(+0.0821\) & \(3.8727\) & \num{5.90e-04} \\
\(\mathrm{H+CH_4}\) (18-DOF) & \(250.0\) & \(1.3629\) & \(2.9331\) & div & \(-0.0036\) & \(2.9295\) & \num{5.70e-04} \\
\(\mathrm{H+CH_4}\) (18-DOF) & \(275.0\) & \(1.2390\) & \(2.4712\) & div & \(-0.1316\) & \(2.3397\) & \num{9.89e-04} \\
\(\mathrm{H+CH_4}\) (18-DOF) & \(300.0\) & \(1.1357\) & \(2.2734\) & div & \(-0.2959\) & \(1.9775\) & \num{1.60e-03} \\
\(\mathrm{H+CH_4}\) (18-DOF) & \(320.0\) & \(1.0647\) & \(2.2430\) & div & \(-0.4458\) & \(1.7973\) & \num{2.12e-03} \\
\(\mathrm{H+CH_4}\) (18-DOF) & \(330.0\) & \(1.0325\) & \(2.2579\) & div & \(-0.5245\) & \(1.7333\) & \num{2.26e-03} \\
\(\mathrm{H+CH_4}\) (18-DOF) & \(340.7\) & \(1.0000\) & -- & div & \(-0.6125\) & \(1.6788\)\textsuperscript{a} & \num{4.17e-03} \\
\(\mathrm{H+CH_4}\) (18-DOF) & \(351.0\) & \(0.9707\) & -- & \(3.5018\) & -- & \(1.5752\)\textsuperscript{a} & \num{3.13e-03} \\
\(\mathrm{H+CH_4}\) (18-DOF) & \(382.0\) & \(0.8919\) & -- & \(2.1298\) & -- & \(1.3186\)\textsuperscript{a} & \num{4.11e-03} \\
\(\mathrm{H+CH_4}\) (18-DOF) & \(460.0\) & \(0.7407\) & -- & \(1.1627\) & -- & \(0.9051\)\textsuperscript{a} & \num{6.32e-03} \\
\midrule
Coupled 2D well & \(100.0\) & \(4.6901\) & \(2150.622\) & div & \(+1.3913\) & \(2152.013\) & \num{2.96e+00} \\
Coupled 2D well & \(125.0\) & \(3.7521\) & \(1527.122\) & div & \(+0.3094\) & \(1527.432\) & \num{8.45e-01} \\
Coupled 2D well & \(150.0\) & \(3.1268\) & \(1114.397\) & div & \(+0.0279\) & \(1114.425\) & \num{1.21e-02} \\
Coupled 2D well & \(175.0\) & \(2.6801\) & \(824.166\) & div & \(+0.0105\) & \(824.176\) & \num{1.91e-05} \\
Coupled 2D well & \(200.0\) & \(2.3451\) & -- & div & \(+0.0058\) & -- & \num{3.26e-05} \\
Coupled 2D well & \(250.0\) & \(1.8761\) & \(333.623\) & div & \(+0.0028\) & \(333.626\) & \num{1.60e-05} \\
Coupled 2D well & \(300.0\) & \(1.5634\) & \(171.449\) & div & \(+0.0025\) & \(171.451\) & \num{5.75e-06} \\

%% file: tables/si-mlip-instanton.tex
\texttt{MACE-OFF23-M} & \(\mathrm{H+H_2}\) & barrier check & -- & \(-39.75\) & -- & -- & -- & -- & -- & -- \\
\texttt{MACE-OFF23-M} & Malonaldehyde & spectral (\(K=12\)) & 600 & \(5.34\) & \(3322i\) & \(760.7\) & \(1.6995\) & 75 & 700 & 75.9 \\
\texttt{MACE-OFF23-M} & Malonaldehyde & spectral (\(K=12\)) & 500 & \(5.34\) & \(3322i\) & \(760.7\) & \(1.7454\) & 125 & 150 & 97.5 \\
\texttt{MACE-OFF23-M} & Malonaldehyde & spectral (\(K=12\)) & 420 & \(5.34\) & \(3322i\) & \(760.7\) & \(1.9381\) & 100 & 125 & 78.1 \\
\texttt{MACE-OFF23-M} & Malonaldehyde & bead (\(N=16\)) & 420 & \(5.34\) & \(3322i\) & \(760.7\) & \(2.3213\) & 27 & 36 & 21.1 \\
\texttt{MACE-OFF23-M} & Malonaldehyde & bead (\(N=32\)) & 420 & \(5.34\) & \(3322i\) & \(760.7\) & \(2.0440\) & 34 & 51 & 26.8 \\
\texttt{MACE-OFF23-M} & Malonaldehyde & bead (\(N=64\)) & 420 & \(5.34\) & \(3322i\) & \(760.7\) & \(1.9651\) & 66 & 99 & 52.0 \\
\texttt{MACE-OFF23-M} & \(\mathrm{H+CH_4}\) & TS (\(n_{\mathrm{neg}}=3\)) & -- & \(12.17\) & \(1477i\) & \(338.3\) & -- & -- & -- & 23.9 \\
\midrule
\texttt{PET-MAD} & \(\mathrm{H+H_2}\) & barrier check & -- & \(-12.65\) & -- & -- & -- & -- & -- & -- \\
\texttt{PET-MAD} & Malonaldehyde & spectral (\(K=12\)) & 150 & \(0.67\) & \(970i\) & \(222.1\) & \(1.9477\) & 100 & 6175 & 119.0 \\
\texttt{PET-MAD} & Malonaldehyde & spectral (\(K=12\)) & 125 & \(0.67\) & \(970i\) & \(222.1\) & \(1.7414\) & 150 & 8275 & 157.7 \\
\texttt{PET-MAD} & Malonaldehyde & bead (\(N=16\)) & 125 & \(0.67\) & \(970i\) & \(222.1\) & \(12.2342\) & 27 & 1494 & 28.7 \\
\texttt{PET-MAD} & Malonaldehyde & bead (\(N=32\)) & 125 & \(0.67\) & \(970i\) & \(222.1\) & \(4.9999\) & 34 & 1887 & 36.3 \\
\texttt{PET-MAD} & Malonaldehyde & bead (\(N=64\)) & 125 & \(0.67\) & \(970i\) & \(222.1\) & \(2.6186\) & 66 & 3663 & 70.9 \\
\texttt{PET-MAD} & \(\mathrm{H+CH_4}\) & TS (\(n_{\mathrm{neg}}=1\)) & -- & \(-15.30\) & \(1262i\) & \(288.9\) & -- & -- & -- & 8.7 \\

%% file: tables/si-qmc-dmc-points.tex
1 & \texttt{reactant\_eq} & 14.00, 1.40, 180\(^\circ\) & -1.66964 & -1.67246 & \(-1.67421 \pm 0.00063\) & 2/160/0 (yes) & \(-2.87\) & \(-3.01 \pm 0.27\) \\
2 & \texttt{reactant\_stretch} & 14.00, 1.55, 180\(^\circ\) & -1.66647 & -1.66911 & \(-1.67017 \pm 0.00055\) & 2/160/0 (yes) & \(-2.32\) & \(-2.38 \pm 0.30\) \\
3 & \texttt{reactant\_comp} & 14.00, 1.26, 180\(^\circ\) & -1.66479 & -1.66790 & \(-1.67196 \pm 0.00104\) & 2/160/0 (yes) & \(-4.50\) & \(-3.78 \pm 0.47\) \\
4 & \texttt{saddle} & 1.76, 1.76, 180\(^\circ\) & -1.66063 & -1.65689 & \(-1.65750 \pm 0.00082\) & 2/160/0 (yes) & \(+1.97\) & \(+1.40 \pm 0.19\) \\
5 & \texttt{sym\_tight} & 1.60, 1.60, 180\(^\circ\) & -1.65590 & -1.65210 & \(-1.65449 \pm 0.00072\) & 2/160/0 (yes) & \(+0.88\) & \(+1.10 \pm 0.38\) \\
6 & \texttt{sym\_loose} & 1.92, 1.92, 180\(^\circ\) & -1.65696 & -1.65338 & \(-1.65580 \pm 0.00133\) & 2/160/0 (yes) & \(+0.73\) & \(+1.08 \pm 0.41\) \\
7 & \texttt{asym\_1} & 1.58, 1.98, 180\(^\circ\) & -1.66096 & -1.65793 & \(-1.65964 \pm 0.00075\) & 2/160/0 (yes) & \(+0.83\) & \(+0.86 \pm 0.15\) \\
8 & \texttt{asym\_2} & 1.48, 2.25, 180\(^\circ\) & -1.66193 & -1.66041 & \(-1.66275 \pm 0.00056\) & 3/221/19 (yes) & \(-0.51\) & \(-0.17 \pm 0.20\) \\
9 & \texttt{asym\_3} & 1.43, 2.60, 180\(^\circ\) & -1.66378 & -1.66397 & \(-1.66540 \pm 0.00108\) & 3/232/8 (no) & \(-1.02\) & \(-1.15 \pm 0.27\) \\
10 & \texttt{asym\_4} & 1.41, 3.15, 180\(^\circ\) & -1.66658 & -1.66839 & \(-1.67064 \pm 0.00095\) & 2/160/0 (yes) & \(-2.55\) & \(-1.98 \pm 0.34\) \\
11 & \texttt{asym\_5} & 1.40, 4.00, 180\(^\circ\) & -1.66885 & -1.67157 & \(-1.67130 \pm 0.00132\) & 3/230/10 (no) & \(-1.54\) & \(-2.53 \pm 0.43\) \\
12 & \texttt{corner\_1} & 1.66, 1.88, 180\(^\circ\) & -1.66075 & -1.65723 & \(-1.66009 \pm 0.00071\) & 2/160/0 (yes) & \(+0.41\) & \(+1.23 \pm 0.17\) \\
13 & \texttt{corner\_2} & 1.52, 2.08, 180\(^\circ\) & -1.66117 & -1.65873 & \(-1.65983 \pm 0.00093\) & 2/160/0 (yes) & \(+0.84\) & \(+0.42 \pm 0.17\) \\
14 & \texttt{corner\_3} & 1.62, 2.35, 180\(^\circ\) & -1.66070 & -1.65906 & \(-1.66114 \pm 0.00079\) & 2/160/0 (yes) & \(-0.28\) & \(+0.08 \pm 0.27\) \\
15 & \texttt{bend\_15} & 1.76, 1.76, 165\(^\circ\) & -1.66010 & -1.65635 & \(-1.65676 \pm 0.00052\) & 3/236/4 (yes) & \(+2.09\) & \(+1.40 \pm 0.19\) \\
16 & \texttt{bend\_30} & 1.76, 1.76, 150\(^\circ\) & -1.65840 & -1.65464 & \(-1.65788 \pm 0.00095\) & 3/239/1 (no) & \(+0.33\) & \(+1.40 \pm 0.19\) \\
17 & \texttt{bend\_asym} & 1.52, 2.20, 165\(^\circ\) & -1.66142 & -1.65950 & \(-1.66015 \pm 0.00068\) & 2/160/0 (yes) & \(+0.80\) & \(+0.13 \pm 0.17\) \\

%% file: tables/si-qmc-rates.tex
200 & \(2.79\times 10^{-15}\) & \(3.94\times 10^{-19}\) & \(1.61\times 10^{-18}\) & [\(3.74\times 10^{-19}\), \(7.34\times 10^{-18}\)] & \(2.01\times 10^{-18}\) & \(0.80\) \\
250 & \(1.84\times 10^{-14}\) & \(1.37\times 10^{-17}\) & \(2.86\times 10^{-17}\) & [\(8.83\times 10^{-18}\), \(9.76\times 10^{-17}\)] & \(3.67\times 10^{-17}\) & \(0.78\) \\
300 & \(6.90\times 10^{-14}\) & \(1.55\times 10^{-16}\) & \(2.44\times 10^{-16}\) & [\(9.37\times 10^{-17}\), \(6.40\times 10^{-16}\)] & \(3.24\times 10^{-16}\) & \(0.75\) \\
350 & \(1.82\times 10^{-13}\) & \(9.18\times 10^{-16}\) & \(1.26\times 10^{-15}\) & [\(5.62\times 10^{-16}\), \(2.78\times 10^{-15}\)] & \(1.71\times 10^{-15}\) & \(0.73\) \\
400 & \(3.86\times 10^{-13}\) & \(3.59\times 10^{-15}\) & \(4.53\times 10^{-15}\) & [\(2.24\times 10^{-15}\), \(9.05\times 10^{-15}\)] & \(6.30\times 10^{-15}\) & \(0.72\) \\

%% file: tables/si-doublet-disk.tex
\(9\times3\) & 0.8348903 & 0.8519530 & 0.8660563 \\
\(17\times3\) & 0.8336286 & 0.8506795 & 0.8647917 \\
\(33\times5\) & 0.8335663 & 0.8506242 & 0.8647383 \\

%% file: tables/si-doublet-moments.tex
9 & \num{6.83e-4} & \num{5.8e-1} & no & 0.3011 & 0.4041 & -- & -- \\
17 & \num{5.64e-4} & \num{5.2e-1} & no & 0.3241 & 0.4148 & -- & -- \\
25 & \num{1.51e-4} & \num{3.3e-1} & no & 0.6440 & 0.5174 & -- & -- \\
33 & \num{5.64e-5} & \num{1.3e-1} & no & 0.8929 & 0.4903 & -- & -- \\
41 & \num{7.37e-5} & \num{9.5e-2} & no & 0.6983 & 0.4524 & -- & -- \\
49 & \num{5.84e-5} & \num{7.7e-2} & no & 0.7761 & 0.4486 & -- & -- \\
57 & \num{1.04e-5} & \num{5.3e-9} & yes & 0.8854 & 0.1195 & 0.8854 & 0.1195 \\
65 & \num{1.06e-6} & 0 & yes & 0.8400 & 0.0108 & 0.8400 & 0.0108 \\
73 & \num{7.70e-7} & 0 & yes & 0.8389 & 0.0078 & 0.8389 & 0.0078 \\

%% file: tables/si-doublet-acquisition.tex
on-orbit gradient variance & 9 & 9 & -- & -- & 33 & 0.530 & 18.531 \\
saddle-axis pairs, variance ranked & 6 & 6 & 5 & 5 & 73 & 0.000 & 4.258 \\
local pairs, variance ranked & 5 & 5 & 4 & 3 & 73 & 0.263 & 2.226 \\
block and linear log score & 1 & 2 & 1 & 1 & 73 & 1.000 & 0.555 \\
block and moment gate & 1 & 2 & 1 & 1 & 73 & 1.000 & 0.051 \\
block and moment gate, refit length & 1 & 2 & 1 & 1 & 73 & 1.000 & 1.375 \\

%% file: tables/si-doublet-signed-chart.tex
0.25 & 85 & 80 & \num{4.0e-10} & 0 & \num{3.7e-6} & \num{5.4e-4} & \num{1.0e-6} & \num{5.4e-5} \\
0.5 & 45 & 120 & \num{5.8e-8} & 0 & \num{4.9e-5} & \num{2.2e-3} & \num{1.6e-5} & \num{1.9e-3} \\
1 & 25 & 140 & \num{1.6e-5} & 5 & \num{7.7e-4} & \num{8.7e-3} & \num{7.8e-4} & \num{1.9e-2} \\
2 & 15 & 150 & \num{4.1e-3} & 0 & \num{3.9e-3} & \num{3.5e-2} & \num{8.4e-3} & \num{1.6e-1} \\

%% file: methane.tex
\section{Force conventions and rate comparisons on the CBE surface}\label{sec:si-response}

We distinguish changes to the potential derivative, the projected fluctuation factor and the thermal rate. Only the last of these has units of volume per molecule per time.
The numerical inputs in this section are grouped by calculation under \texttt{data/\allowbreak records/\allowbreak cbe-\allowbreak checks/} in the dataset.

\subsection{Force conversion}
The CBE routine converts the input length, output energy and analytic Cartesian derivative using factors \(0.52918\), \(0.03812\) and \(0.0201723\), respectively.
The ratio of the derivative of the returned energy to the returned gradient is
\begin{equation}
s_g=\frac{0.52918\times0.03812}{0.0201723}=\V{response.gradientRatio}.
\end{equation}
To check this ratio we displaced the first Cartesian coordinate of the saddle by \(0.08\,a_0\) and differentiated the energy along the normalized gradient with a five-point stencil of spacing \(2\times10^{-4}\,a_0\).
The observed ratio agrees with \(s_g\) to ten decimal places.
The ring reference and its spectral comparison both use the returned gradient.
A separate calculation multiplies gradients and their finite-difference Hessians by \(s_g\), including the Hessian at the saddle. The energy function is unchanged.
The resulting changes in \(\ln\kappa\) are \(\V{response.force300}\) at 300~K and \(\V{response.force150}\) at 150~K.
The real primitive and the soft-disk data below use the driver convention. The half-period test, complex continuations and energy integral use the derivative of the converted energy. This distinction matters for comparisons at part-per-million precision.

\subsection{Half-period translation and the projected prefactor}\label{sec:si-halfshift}

Time reflection sends bead \(j\) to \(-j\bmod N\).
Here we use a different symmetry of the free ring, translation by \(N/2\) beads.
At a fixed path we remove the six rigid directions constructed at the centroid and the first cosine and sine harmonics along the direction of the orbit's first cosine coefficient.
This projection removes two directions in addition to the rigid ones. It isolates the hard fluctuation problem near collapse, whereas the thermal instanton determinant omits only the phase direction in addition to the rigid ones.

Curvature averaged over paired beads preserves the two translation sectors. Half their difference couples the sectors.
Write the projected matrix as
\begin{equation}
H(t)=
\begin{pmatrix} A&tB\\tB^{\mathsf T}&D\end{pmatrix},
\quad
W=|A|^{-1/2}BD^{-1/2},
\quad X=W^{\mathsf T}\operatorname{sgn}(A)W .
\end{equation}
Here \(t=0\) suppresses the coupling and \(t=1\) restores it.
For all four paths \(A\) has one negative eigenvalue, \(D\) is positive definite, and \(\lambda_{\max}(X)<1\).
Block elimination gives
\begin{align}
L(t)&=-\tfrac12\ln\left|\frac{\det H(t)}{\det H(0)}\right|
=-\tfrac12\ln\det(I-t^2 X),\\
L'(0)&=0,\qquad L''(0)=\operatorname{tr}X .
\end{align}
Although \(L\) uses the determinant magnitude, the Schur complement contains the signed inverse \(A^{-1}\).
For \(t=1\), integrate \(x^2u/(1-ux)\) over \(0\le u\le1\) for each eigenvalue \(x\) of \(X\). This gives
\begin{equation}
\frac{\operatorname{tr}X^2}{4[1+\max(0,-\lambda_{\min})]}
\le L(1)-\tfrac12\operatorname{tr}X
\le\frac{\operatorname{tr}X^2}{4[1-\max(0,\lambda_{\max})]} .
\end{equation}
These inequalities concern the finite projected matrices only.
Both Schur complements and the full eigenspectrum give the same log change to \(10^{-9}\).
Doubling the Hessian stencil from \(10^{-5}\) to \(2\times10^{-5}\,a_0\) on three paths changes it by less than \(10^{-8}\).

\begin{figure*}[tbp]\centering
\includegraphics[width=\textwidth]{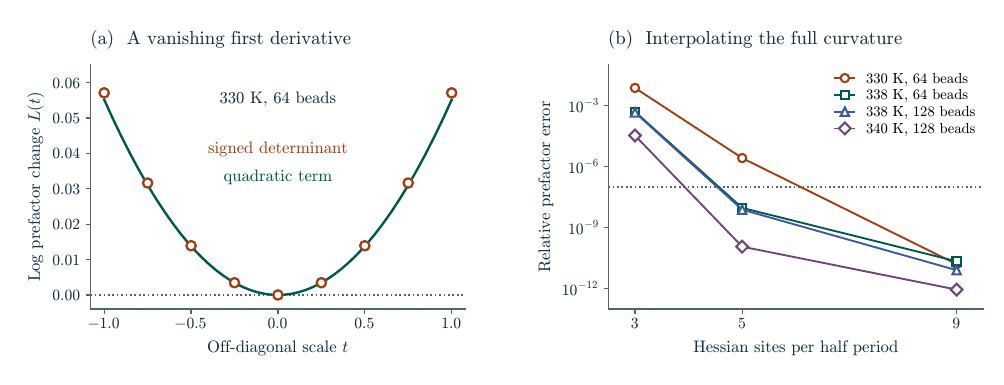}
\caption{Curvature coupling on four fixed CBE paths.
(a) Open circles show the signed block calculation. The line gives the quadratic expansion at zero coupling. Negative \(t\) follows by symmetry.
(b) Absolute relative error in the projected prefactor when cosine interpolation replaces the full set of bead Hessians. The dotted line marks \(10^{-7}\).}
\label{fig:si-halfshift}
\SIalt{Reversing the path amplitude changes the sign of the coupling between the two sectors. The hard determinant responds equally to either sign, so its leading change is quadratic.}

\end{figure*}

The prefactor change \(100[\exp L(1)-1]\) is \V{response.odd330.64}\% at 330~K with 64 beads.
At 338~K it is \V{response.odd338.64}\% and \V{response.odd338.128}\% with 64 and 128 beads, respectively, and at 340~K it is \V{response.odd340.128}\% with 128 beads.
Despite the vanishing derivative, removing the coupling changes the prefactor appreciably.
Interpolating the entire Hessian from three equidistant sites, including both turning points, incurs up to \V{response.threePct}\% relative error.
Five sites require \(5\times36=180\) Cartesian gradient evaluations and reduce the largest error to \V{response.fivePPM} parts per million (Figure~\ref{fig:si-halfshift}).
These counts exclude locating the path.

This example also illustrates a limitation of choosing observations by linear sensitivity alone.
For a centered Gaussian vector \(x\) and \(f=a^{\mathsf T}x+x^{\mathsf T}Qx/2\) with \(Q=Q^{\mathsf T}\), let \(y\) be a jointly Gaussian observation with nonsingular covariance \(C\).
Write \(U=\operatorname{Cov}(x,y)C^{-1/2}\).
Conditioning on \(y\) leaves a constant residual covariance. The expected reduction in variance is therefore
\begin{equation}
\operatorname{Var}\{\mathbb{E}[f\mid y]\}
=\|U^{\mathsf T}a\|^2+\tfrac12\|U^{\mathsf T}QU\|_F^2 .
\end{equation}
For two independent standard normals and \(f=x_1x_2\), observing either variable alone gives zero reduction. Observing both gives one.
This algebraic check uses no trained potential.

\subsection{Local disk integrals at three temperatures}

We follow the nonconstant orbit by varying \(\ln T\).
For a ring with spring matrix \(K_0\) and step \(h=\beta/N\), the action gradient is \(F=K_0q/h+h\nabla V\). At stationarity its explicit derivative with respect to \(\ln T\) is \(2K_0q/h\).
The projected linear solve gives a predictor which we correct using the nonlinear force.
The overlaps of the totally symmetric response of the action curvature with the temperature direction are \V{response.overlap150}, \V{response.overlap250} and \V{response.overlap300} on 64 beads at 150, 250 and 300~K, respectively.

For the soft pair of Section~\ref{sec:si-doublet-disk}, let \(s\) be radius in harmonic widths, \(\phi\) the angle and \(J_h\) the change in log amplitude from the hard determinant and the collective-coordinate Jacobian.
The relative local weight is
\begin{equation}
D_R=\frac{3}{\pi}\int_0^{\pi/3}d\phi\int_0^R s\,ds\,
\exp[-\Delta S(s,\phi)+J_h(s,\phi)] .
\end{equation}
We use the full two-dimensional harmonic normalization. A harmonic disk of radius 4 then gives \(1-\exp(-8)\).
Composite Simpson quadrature uses five angles and 33 radial nodes at \(R=4\).
At 250~K, the 64- and 128-bead values are \V{response.disk250.64.4} and \V{response.disk250.128.4}. Increasing the radius to 6 at the same radial spacing on 64 beads gives \V{response.disk250.64.6}.
At 300~K the corresponding values for radius 4 are \V{response.disk300.64.4} and \V{response.disk300.128.4}.
The 150~K value of \V{response.anchor1} on 64 beads would overstate the size of the reduction at either higher temperature.

At 150~K we also evaluated the hard amplitude at sparse radial anchors.
For the stationary hard coordinates \(z\), differentiating the constraint \(F_h(s,z)=0\) gives \(z'=-(\partial_zF_h)^{-1}\partial_s F_h\).
The adjoint equation \((\partial_zF_h)^{\mathsf T}p=\nabla_z J_h\) gives the derivative along the chart as
\(\partial_s J_h-p^{\mathsf T}\partial_sF_h\).
The linear solves keep the negative direction.
Cubic Hermite interpolation of both \(z\) and \(J_h\) supplies the intervening nodes. We evaluate the action on the displaced configurations there.
Table~\ref{tab:si-adjoint} compares the combined weights.
We count one force evaluation over all beads as one batch, a finite-difference Hessian as 36 batches and a directional trace as 31. These are counts for this implementation and omit the shared center calculation.
\begin{table}[tbp]\centering
\begin{tabular}{rrrr}
\toprule
Stride & \(D_4\) & Change (\%) & Batches\\
\midrule
1 & \V{response.anchor1} & 0 & \V{response.cost1}\\
4 & \V{response.anchor4} & \V{response.shift4} & \V{response.cost4}\\
8 & \V{response.anchor8} & \V{response.shift8} & \V{response.cost8}\\
16 & \V{response.anchor16} & \V{response.shift16} & \V{response.cost16}\\
\bottomrule
\end{tabular}
\caption{Sparse hard-amplitude calculation at 150~K on 64 beads.
Stride is the number of radial intervals between anchors. The percentage is relative to stride one.}
\label{tab:si-adjoint}
\SIalt{Larger strides mean fewer direct samples of the radial dependence. A stride of eight cuts the work to about a third of the dense calculation with a small change in the integral.}

\end{table}

\subsection{Uniform comparison and complex repeats}\label{sec:si-lawrence}

We evaluate a finite sum of the uniform expansion of Lawrence~\cite{lawrence2024uniform}.
The sign of the static inverse matters already at the endpoint.
In the mass-weighted amplitude convention \(q=q^\ddagger+r e\cos(2\pi\tau/\beta)+O(r^2)\), \(e\) is the normalized unstable eigenvector, \(H\) the saddle Hessian and \(g=V^{(3)}[e,e,\cdot]\).
The quartic response in the continuation uses
\begin{align}
c_4 &= \tfrac1{16}V^{(4)}[e,e,e,e] -\tfrac18(d_0+\tfrac12 d_2),\\
d_0 &= g^{\mathsf T}H^+g,\qquad
d_2 = g^{\mathsf T}(H+4\omega_b^2 I)^{-1}g .
\end{align}
Here the pseudoinverse removes only the rigid directions. The second harmonic carries the kinetic shift in all Cartesian directions.
On the finest derivative stencil \(c_4=\V{response.signed}\) in atomic units.
Replacing \(H^+\) by \(|H|^+\) reverses the sign, giving \(\V{response.unsigned}\).

For the first term write \(x=\pi\beta/\beta_c\), \(d=\beta V^\ddagger-S_1>0\), and \(\Phi\) for the standard normal cumulative distribution.
With the isolated-orbit factor \(\kappa_1\) on 256 beads, the uniform expression below crossover is
\begin{equation}
U_1=\frac{x}{\sin x}
+\kappa_1\left[\Phi(\sqrt{2d})+\frac{e^{-d}}{\sqrt{4\pi d}}\right].
\end{equation}
The data use the crossover period of this finite ring.
For \(n=2,3,4\), the primitive at period \(\beta/n\) lies on the complex continuation of the orbit.
Writing \(d_n>0\) for the action gap, \(B_n\) for the positive period response and \(Z_n/Z^\ddagger\) for the transverse ratio on the repeated orbit, the signed additions are
\begin{equation}
\Delta U_n=\frac{(-1)^n\beta\sqrt{2\pi B_n}}{2}
\frac{Z_n}{Z^\ddagger}
\left[\frac1{\sqrt{\pi d_n}}-\operatorname{erfcx}(\sqrt{d_n})\right].
\end{equation}
Here \(\operatorname{erfcx}(y)=e^{y^2}\operatorname{erfc}(y)\).
We reconstruct the partial rates as \(k_{\mathrm{TST}}(U_1+\sum_{j=2}^{n}\Delta U_j)\) from the recorded orbit quantities.

Continuation through negative squared amplitude uses real even harmonics and imaginary odd harmonics.
The complex Hessian contractions are bilinear. The phase and the next Floquet growth exponent test the separation of the eleven transverse directions from the neutral directions.
The second and third terms use 128 beads per primitive. For the fourth at 300~K, the primitive has temperature parameter 1200~K.
The extra growth exponent is \V{response.coarseGrowth} on 128 beads, far above the \(0.01\) diagnostic threshold.
With 256 beads it is \V{response.refinedGrowth}.
We use this finer mesh for both fourth terms. Passing the test does not give a bound on further repeats or prove uniqueness of the analytic branch.

\begin{table}[tbp]\centering
\begin{tabular}{lrr}
\toprule
Model & 250~K & 300~K\\
\midrule
Isolated orbit & \V{response.conventional250} & \V{response.conventional300}\\
\(U_1\) & \V{response.first250} & \V{response.first300}\\
Through \(n=2\) & \V{response.n2250} & \V{response.n2300}\\
Through \(n=3\) & \V{response.n3250} & \V{response.n3300}\\
Through \(n=4\) & \V{response.n4250} & \V{response.n4300}\\
Energy window & \V{response.energy250} & \V{response.energy300}\\
\bottomrule
\end{tabular}
\caption{Partial rates relative to the CBE quantum rates of \(3.1\times10^{-21}\) and \(8.4\times10^{-20}\,\mathrm{cm^3\,molecule^{-1}\,s^{-1}}\) at 250 and 300~K, respectively~\cite{schiffel2010,karandashev2017}.
Extra digits distinguish successive sums computed with the same tabulated denominator.}
\label{tab:si-uniform-sums}
\SIalt{At both temperatures the single traversal compares more closely with the quantum reference than the displayed sum over repeated traversals. Adding terms need not improve agreement.}

\end{table}

\subsection{Energy window and transverse resonance}\label{sec:si-resonance}

A separate energy integral tests the effect of replacing discrete repeats by a positive transmission density.
We use the energy-resolved orbit action and transverse frequencies as in microcanonical instanton theory~\cite{fang2021dos,lawrence2022microcanonical}.
For longitudinal energy \(e\), let \(W=S-\tau e\), \(W'=-\tau\), \(p=1/(1+e^W)\) and \(Z(e)\) be the harmonic transverse partition function divided by its saddle value.
The model factor and its integration-by-parts identity on the sampled interval are
\begin{align}
K &= \int_{e_l}^{e_h} b(e) Z(e) p'(e)\,de,\qquad
 b(e)=\exp[-\beta(e-V^\ddagger)],\\
K &= [bZp]_{e_l}^{e_h}+\int_{e_l}^{e_h} b p\,(\beta Z-Z')\,de .
\end{align}
The second expression displays both the boundary contribution and the change in transverse weight.
We extrapolate the actions, energies and frequencies at matched primitive periods linearly in \(N^{-2}\) from 64 and 128 beads, interpolating the coarse complex branch only within its sampled interval.
The thermal calculation retains 52 nodes with primitive temperature parameters from 110 to 900~K.
A cubic Hermite spline for \(W\) uses the known endpoint slopes on each interval. A shape-preserving cubic interpolates \(\ln Z\).
The two integrals agree to a relative tolerance of \(2\times10^{-11}\) under composite Gauss--Legendre integration with 48 and 96 nodes per interval.
This is a quadrature check within a finite window. Neither the omitted energies nor all transverse anharmonicities are bounded by it.
Table~\ref{tab:si-uniform-sums} shows the resulting model rates alongside the uniform calculations.

At the saddle consider two nearly degenerate low modes \(a\) and a higher pair \(b\).
The symmetric two-quantum space of \(a\) has dimension three.
With the two one-quantum states of \(b\) it forms a five-state block with a \(3\times2\) cubic coupling matrix.
The largest singular value of this matrix is \(\V{response.coupling}\,E_h\).
The detuning of the mean upper frequency from the sum of the two lower frequencies is only \(\V{response.detuning}\,E_h\).
We diagonalize the full block and check the singular values against the stored matrix elements.
Along the real primitive family the detuning changes sign twice.
Refining the ring from 128 to 256 beads moves the roots from \V{response.root128.0} and \V{response.root128.1}~K to \V{response.root256.0} and \V{response.root256.1}~K.
The projected couplings have largest singular values \(\V{response.cubic0}\) and \(\V{response.cubic1}\,E_h\) at the refined roots.
These temperatures label primitive orbits. A crossing of the uncoupled levels does not imply a pole in a thermal rate.

%% file: tables/si-feshbach.tex
1 & \num{7.3e-5} & \num{1.2e-5} & \num{9.7e-6} & \num{5.9e-4} & \num{1.5e-3} & 2 \\
2 & \num{2.1e-6} & \num{3.5e-7} & \num{2.0e-7} & \num{1.7e-5} & \num{4.4e-5} & 2 \\
4 & \num{1.8e-9} & \num{3.0e-10} & \num{1.6e-10} & \num{1.5e-8} & \num{3.7e-8} & 2 \\
8 & \num{1.3e-15} & \num{2.1e-16} & \num{5.7e-17} & \num{1.0e-14} & \num{2.8e-14} & 2 \\

%% file: tables/si-wiener-tree.tex
4 & 8 & 6 & 4{,}096 & 0.636578 & 0.0 & 0.0 & 5.0\% \\
8 & 16 & 6 & 65{,}536 & 0.066755 & \num{2e-16} & -- & 116.2\% \\
16 & 32 & 6 & 1{,}048{,}576 & 1.864828 & \num{2e-16} & -- & 9.0\% \\
32 & 64 & 6 & 16{,}777{,}216 & 3.407328 & \num{4e-16} & -- & 7.6\% \\

%% file: tables/si-soft-mode.tex
Sym.\ Eckart & 0.6 & 1.9147 & 3.86\% & 3.86\% & 6.25\% & 6.16\% \\
Sym.\ Eckart & 0.8 & 3.1400 & 2.11\% & 2.11\% & 6.93\% & 6.61\% \\
Sym.\ Eckart & 0.9 & 4.2907 & 1.01\% & 1.01\% & 6.87\% & 6.32\% \\
Sym.\ Eckart & 1.0 & 6.1555 & 0.25\% & 0.25\% & 6.49\% & 5.57\% \\
Sym.\ Eckart & 1.1 & 9.3080 & 0.31\% & 0.31\% & 5.72\% & 4.21\% \\
Sym.\ Eckart & 1.2 & 14.8827 & 1.60\% & 1.60\% & 4.50\% & 2.03\% \\
Sym.\ Eckart & 1.4 & 45.2477 & 8.15\% & 8.15\% & 0.26\% & 6.25\% \\
Asym.\ Eckart ($A=0.5$) & 0.6 & 1.8520 & 2.21\% & 4.25\% & 6.83\% & 6.71\% \\
Asym.\ Eckart ($A=0.5$) & 0.8 & 2.8094 & 4.09\% & 1.64\% & 6.51\% & 6.07\% \\
Asym.\ Eckart ($A=0.5$) & 0.9 & 3.5966 & 9.15\% & 0.46\% & 5.67\% & 4.90\% \\
Asym.\ Eckart ($A=0.5$) & 1.0 & 4.7231 & 15.62\% & 3.23\% & 4.31\% & 3.00\% \\
Asym.\ Eckart ($A=0.5$) & 1.1 & 6.3587 & 23.72\% & 6.96\% & 2.38\% & 0.20\% \\
Asym.\ Eckart ($A=0.5$) & 1.2 & 8.7698 & 33.78\% & 12.23\% & 0.20\% & 3.76\% \\
Asym.\ Eckart ($A=0.5$) & 1.4 & 17.8549 & 63.10\% & 33.27\% & 7.57\% & 17.13\% \\

%% file: tables/si-unified-calculus.tex
Telescoping compression (2-stage) & $|\Gamma_{\mathrm{exact}}-\Gamma_{\mathrm{comp}}|$ & \num{1.7e-3} & \num{6.8e-2} & depth-free sum of local chaos bounds \\
Nelson hypercontractivity ($3^3=27$) & $\|Q'-\widetilde Q'\|_2$ & \num{2.1e-2} & \num{8.3e-1} & intermediate $L^2$ retained quartic certificate \\
Signed-factor coupling ($10^{-6}$ gap) & $\|T[(I+F)^{-1/2}-I]\|_2$ & $\le$\num{9.4e-3} & \num{9.4e-3} & indefinite Schur ($\|F\|_2\le$\num{1.7e-2}) \\
Radii polynomial + DWR action & $|S_*-S_{\mathrm{corr}}|$ & \num{1.5e-7} & \num{1.9e-7} & 68$\times$ below raw $|S_*-S|$ \\
Radii polynomial + DWR log-prefactor & $|A_*-A_{\mathrm{corr}}|$ & \num{1.5e-5} & \num{6.2e-5} & 139$\times$ below raw $|A_*-A|$ \\
Two-solve temporal elimination & $|\Gamma_{\mathrm{2\text{-}solve}}-\Gamma_{\mathrm{joint}}|$ & \num{5.6e-17} & exact identity & $F''=-2.569$, zero $\tau$ finite differences \\
Moment-Abel tomography ($A$-free) & $\max|V_{\mathrm{rec}}-V|$ & \num{1.3e-12} & \num{1.2e-10} (curv.) & 25 orbits, asymmetry 0.347 \\

%% file: tables/si-composition-hpc-parity.tex
OH-TST geometric relaxation ($\beta=2$) & $L_{\mathrm{opt}}''(\beta)$ vs FD & \num{4.0e-8} & 27.83\% shift & flux $-17.44\%$, $L_{\mathrm{opt}}''=0.1230350$ \\
OH-TST geometric relaxation ($\beta=10$) & $L_{\mathrm{opt}}''(\beta)$ vs FD & \num{5.5e-8} & exact $-c^{\mathsf T}H^{-1}c$ & $L_{\mathrm{opt}}''=0.005088320$ \\
Kubo--Mori composition (2-ch. Pauli) & $|\Delta_{\mathrm{int}}-\iint L_{12}|$ & \num{8.9e-16} & naive err.\ $+18.66\%$ & joint $1.245178$ vs prod.\ $1.477562$ \\
4th-order Gauss--Lobatto ($\beta\in[0.5,8]$) & worst $(U-L)/Z$ & 0.00114\% (256) & 35.39\% (16) & reusable across all $\beta$, zero re-evals \\
Variational closed-sector Schur ($r=18$) & Loewner trace width & \num{4.8e-9} ($E=0.8$) & \num{3.6e-5} ($E=0.95$) & Hutch++ cross-term residual $\num{0}$ \\
Positive rational Ohmic ($s\in[1,10^6]$) & $\max|\hat r/\sqrt{s}-1|$ & \num{5.9e-13} & \num{9.6e-13} (bound) & 96 poles ($10^{-8}$), 194 poles ($10^{-12}$) \\
Continuum dissipative Hill (no beads) & $|\ln|\det|_{48}-\ln|\det|_{96}|$ & \num{1.5e-8} & \num{1.2e-9} (tail) & closed-form digamma $\operatorname{tr}C$ + cubic tail \\
Forbidden-core Volterra enclosure & $(T_{\mathrm{hi}}-T_{\mathrm{lo}})/\sqrt{T_{\mathrm{lo}}T_{\mathrm{hi}}}$ & \num{2.3e-5} & $O(n^{-2})$ monotone & Gaussian barrier ($E=0.2$, $\hbar=0.2$, 2048 cells) \\
Two-pass scalar-terminal NLO (32-site ring) & $|\Gamma_{\mathrm{2\text{-}pass}}-\Gamma_{\mathrm{tree}}|$ & \num{4.4e-16} & zero quartic msgs & odd-$P$ upward pass + Takahashi covariance pass \\
Isotope ray + Rao--Blackwell (3D / 16D) & $\mathrm{CV}^2$ reduction & 56.0$\times$ / 599$\times$ & RB 74.5$\times$ (3D) & $Z_B/Z_A=0.617244$; 16D whitened $\mathrm{CV}^2=0.0127$ \\
Optical Schur CAP channel ($5\to 2$) & $|P_{\mathrm{Schur}}-P_{\mathrm{full}}|/P$ & \num{3.1e-15} & tail $\le$\num{5.1e-5} & actual tail \num{3.9e-10}, $\sigma_{\max}=0.7101\le 1$ \\
On-shell GP goal + signed remainder & $|\ln|\det(I+M)|-\operatorname{tr}M|$ & \num{9.3e-3} & \num{1.3e-2} ($r=0.127$) & goal var 1.010$\to$\num{1.1e-12}; lemma diff \num{1.1e-15} \\